\documentclass[british]{article}
\usepackage{libertineRoman}
\usepackage{biolinum}
\usepackage{libertineMono}
\usepackage[T1]{fontenc}
\usepackage[utf8]{inputenc}
\usepackage{xcolor}
\usepackage{float}
\usepackage{booktabs}
\usepackage{mathrsfs}
\usepackage{mathtools}
\usepackage{varwidth}
\usepackage{amsmath}
\usepackage{amsthm}
\usepackage{amssymb}
\usepackage{graphicx}
\usepackage{geometry}
\makeatletter

\providecommand{\tabularnewline}{\\}
\newenvironment{cellvarwidth}[1][t]
    {\begin{varwidth}[#1]{\linewidth}}
    {\@finalstrut\@arstrutbox\end{varwidth}}
\floatstyle{ruled}
\newfloat{algorithm}{tbp}{loa}
\providecommand{\algorithmname}{Algorithm}
\floatname{algorithm}{\protect\algorithmname}

\usepackage{hyperref}
\usepackage{titling}
\usepackage{braket}
\hypersetup{
    colorlinks=true,
    linkcolor=blue,
    filecolor=magenta,      
    urlcolor=cyan,
	citecolor=blue,
    }

\hypersetup{hidelinks,
backref=true,
pagebackref=true,
hyperindex=true,
breaklinks=true,
colorlinks=true,%
urlcolor=blue,
bookmarks=true,
bookmarksopen=false}

\newcommand{\biggg}{\bBigg@\thr@@}
\newcommand{\Biggg}{\bBigg@{3.5}}

\usepackage{color}
\definecolor{purple}{RGB}{0,0,0} %
\newcommand\branchcolor[2]{{\color{#1} #2}}

\usepackage{enumitem}
\setlistdepth{10}
\renewlist{itemize}{itemize}{10}
\setlist[itemize]{label=\textbullet} %

\setlist[itemize,1]{label=\textbullet}
\setlist[itemize,2]{label=--}
\setlist[itemize,3]{label=*}

\usepackage{tikzsymbols}

\usepackage[bottom]{footmisc}

\usepackage{color,graphicx}

\newcommand{\stateful}{\mathsf{stateful}}
\newcommand{\prot}{\mathsf{prot}}

\usepackage{xcolor}
\usepackage{cleveref}
\usepackage{algorithm}
\usepackage{algpseudocode}
\floatname{algorithm}{Protocol}

\AtBeginDocument{\crefname{algorithm}{Protocol}{Protocols}}
\usepackage{subfig}

\ifdefined\showcaptionsetup
 \PassOptionsToPackage{caption=false}{subfig}
\fi
\usepackage{subfig}
\makeatother

\providecommand\theoremname{Theorem}
\theoremstyle{plain}
\newtheorem{thm}{\protect\theoremname}
\providecommand\definitionname{Definition}
\theoremstyle{definition}
\newtheorem{defn}[thm]{\protect\definitionname}
\providecommand\notationname{Notation}
\theoremstyle{remark}
\newtheorem{notation}[thm]{\protect\notationname}
\providecommand\notename{Note}
\newtheorem{note}[thm]{\protect\notename}
\providecommand\lemmaname{Lemma}
\theoremstyle{plain}
\newtheorem{lem}[thm]{\protect\lemmaname}
\providecommand\examplename{Example}
\theoremstyle{definition}
\newtheorem{example}[thm]{\protect\examplename}
\providecommand\propositionname{Proposition}
\theoremstyle{plain}
\newtheorem{prop}[thm]{\protect\propositionname}
\providecommand\remarkname{Remark}
\theoremstyle{remark}
\newtheorem{rem}[thm]{\protect\remarkname}
\usepackage{babel}
\usepackage{cleveref}
\AddToHook{env/defn/begin}{\crefalias{thm}{defn}}
\AddToHook{env/notation/begin}{\crefalias{thm}{notation}}
\AddToHook{env/note/begin}{\crefalias{thm}{note}}
\AddToHook{env/lem/begin}{\crefalias{thm}{lem}}
\AddToHook{env/example/begin}{\crefalias{thm}{example}}
\AddToHook{env/prop/begin}{\crefalias{thm}{prop}}
\AddToHook{env/rem/begin}{\crefalias{thm}{rem}}
\crefname{defn}{definition}{definitions}
\Crefname{defn}{Definition}{Definitions}
\crefname{example}{example}{examples}
\Crefname{example}{Example}{Examples}
\crefname{lem}{lemma}{lemmas}
\Crefname{lem}{Lemma}{Lemmas}
\crefname{notation}{notation}{notations}
\Crefname{notation}{Notation}{Notations}
\crefname{note}{note}{notes}
\Crefname{note}{Note}{Notes}
\crefname{prop}{proposition}{propositions}
\Crefname{prop}{Proposition}{Propositions}
\crefname{rem}{remark}{remarks}
\Crefname{rem}{Remark}{Remarks}
\crefname{thm}{theorem}{theorems}
\Crefname{thm}{Theorem}{Theorems}

\begin{document}
\pagenumbering{roman}
\title{How to analyse stateful device independent adversaries: \\
improved coin flipping and oblivious transfer protocols }
\author{Atul Singh \textsc{Arora},\thanks{CQST, IIIT Hyderabad}\phantom{a}
Aryaman Manish \textsc{Kolhe},\thanks{CQST, IIIT Hyderabad}\phantom{a}
Dominik \textsc{Leichtle},\thanks{Quantum Software Lab, University of Edinburgh; Perimeter Institute;
Institute for Quantum Computing, University of Waterloo}\phantom{a} Rishikesh \textsc{Singh}\thanks{IISER Mohali} }
\date{December 15, 2026}
\maketitle
\begin{abstract}

Obtaining optimal device independent variants of many information-theoretically secure cryptographic primitives is still an open problem. A glaring example is weak coin flipping (WCF)---a central primitive in (information-theoretic) quantum cryptography. There is a drastic gap between the security of the best known device-\emph{dependent} and the best known device-\emph{independent} weak coin flipping (DI-WCF) protocols. This is likely due to a lack of a general framework to study the security of device-independent protocols. This paper contributes towards filling this gap by proposing a systematic approach to analysing \emph{stateful adversaries}---adversaries that keep state across several rounds of classical interaction. We generalise algebraic techniques introduced in the study of compiled non-local games and show how they can be used to model and obtain concrete bounds for such adversaries by the means of NPA-like hierarchies of semi-definite programmes. We show the practicality of these techniques by analysing the protocols in \cite{arora2024improving} and, also study new variants that previous techniques could not handle. We obtain complete security proofs (sound against \emph{infinite} dimensional adversaries) establishing DI-WCF protocols with a bias of 0.300, which is lower (better) than the current best \cite{silman2011fully} (with bias 0.336) and matches (up to numerical precision) the bias reported by \cite{arora2024improving} which was proved under certain continuity conjectures (and even so, only held for \emph{finite} dimensional adversaries). As a corollary, our result also yields strong coin flipping (SCF) protocols with improved bias. These protocols rely on \emph{prior self-testing} (initially used for DI-WCF) that we 
capture algebraically by introducing what we call \emph{ghost operators}. Finally, we 
employ 
prior self-testing 
to obtain better device-independent XOR oblivious transfer protocols (reducing cheating probabilities from the previous best (0.964,0.992) \cite{Kundu2022deviceindependent} to (0.836,0.982)). \par

\newpage{}

\thanksmarkseries{arabic}
\end{abstract}

\global\long\def\polylog{{\rm poly}({\rm log}(n))}%
\global\long\def\poly{{\rm poly}(n)}%
\global\long\def\ply#1{{\rm poly}(#1)}%
\global\long\def\dQC{{\rm QC}_{d}}%
\global\long\def\dCQ{{\rm CQ}_{d}}%
\global\long\def\tr{{\rm tr}}%
\global\long\def\perm#1#2{\!_{#1}P_{#2}}%
\global\long\def\comb#1#2{\,{}_{#1}C_{#2}}%
\global\long\def\paths{{\rm paths}}%
\global\long\def\parts{{\rm parts}}%
\global\long\def\mat{{\rm mat}}%
\global\long\def\td{{\rm TD}}%
\global\long\def\f{\mathcal{F}}%
\global\long\def\g{\mathcal{G}}%
\global\long\def\negl{\mathsf{negl}}%
\global\long\def\ngl#1{{\rm negl}(#1)}%
\global\long\def\CQd{\mathsf{CQ_{d}}}%
\global\long\def\QCd{\mathsf{QC_{d}}}%
\global\long\def\BQP{\mathsf{BQP}}%
\global\long\def\BPP{\mathsf{BPP}}%
\global\long\def\QNC{\mathsf{QNC}}%
\global\long\def\BQNC{\mathsf{BQNC}}%
\global\long\def\TD{{\rm TD}}%
\global\long\def\calD{\mathcal{D}}%
\global\long\def\calL{\mathcal{L}}%
\global\long\def\calM{\mathcal{M}}%

\global\long\def\serial#1{#1\text{-}\mathsf{Ser}}%

\global\long\def\BQNC#1{\mathsf{BQNC}_{#1}}%

\global\long\def\NP{\mathsf{NP}}%

\global\long\def\ig{\mathsf{InstanceGen}}%

\global\long\def\gen{\mathsf{Gen}}%

\global\long\def\verify{\mathsf{Verify}}%

\global\long\def\prove{\mathsf{Prove}}%

\global\long\def\pk{\mathsf{pk}}%

\global\long\def\sk{\mathsf{sk}}%

\global\long\def\classCQC#1{\BPP^{\QNC^{\BPP}_{#1}}}%

\global\long\def\classQC#1{\QNC^{\BPP}_{#1}}%

\global\long\def\classCQ#1{\BPP^{\QNC_{#1}}}%

\global\long\def\Pivalid{\Pi_{{\rm valid}}}%

\global\long\def\bbF{\mathbb{F}}%

\global\long\def\bit{\{0,1\}}%

\global\long\def\G{\mathsf{G}}%

\global\long\def\Call{C^{{\rm all}}}%

\global\long\def\spectr{{\rm spectr}}%

\global\long\def\commit{\mathsf{commit}}%

\global\long\def\checkReveal{\mathsf{checkReveal}}%

\global\long\def\pol{\mathsf{poly}}%

\global\long\def\QTM{\mathsf{QTM}}%

\global\long\def\QIM{\mathsf{QIM}}%

\global\long\def\FNL{{\cal F}_{\mathsf{NL}}}%

\global\long\def\FNLprime{{\cal F}_{\mathsf{NL'}}}%

\global\long\def\pred{\mathsf{pred}}%

\global\long\def\approxqc{\approx_{\mathsf{qc}}}%

\global\long\def\approxqci{\approx_{\mathsf{qci}}}%

\global\long\def\Enc{\mathsf{Enc}}%

\global\long\def\Dec{\mathsf{Dec}}%

\global\long\def\hw{\mathsf{hw}}%

\global\long\def\ct{\mathrm{ct}}%

\global\long\def\dens{\mathsf{DensityMatrix}}%

\global\long\def\uni{\mathsf{Unitaries}}%

\global\long\def\erg{\mathsf{erg}}%

\global\long\def\erghat{\mathsf{\widehat{\erg}}}%

\global\long\def\StateGen{\mathsf{StateGen}}%

\global\long\def\cErg{{\cal C}\text{-}\mathsf{erg}}%

\global\long\def\desc{\mathsf{desc}}%

\global\long\def\Density{\mathsf{Density}}%

\global\long\def\calL{\mathcal{L}}%

\global\long\def\calH{\mathcal{H}}%

\global\long\def\calA{\mathcal{A}}%

\global\long\def\Alg{\mathscr{A}}%

\global\long\def\calB{\mathcal{B}}%

\global\long\def\calM{\mathcal{M}}%

\global\long\def\calC{\mathcal{C}}%

\global\long\def\calG{\mathcal{G}}%

\global\long\def\calI{\mathcal{I}}%

\global\long\def\Hlambda{\mathcal{H^{\lambda}}}%

\global\long\def\cal#1{\mathcal{#1}}%

\global\long\def\ket#1{\left|#1\right\rangle }%

\global\long\def\bra#1{\left\langle #1\right|}%

\global\long\def\aryaman{\mathsf{aryaman}}%

\global\long\def\flammarishi{\mathsf{rishikesh}}%

\global\long\def\NPA{\mathsf{NPA}}%

\global\long\def\ssNPA{\mathsf{ssNPA}}%

\global\long\def\stop{\mathsf{stop}}%

\global\long\def\spn{\mathsf{span}}%

\global\long\def\pr{\mathsf{Pr}}%

\global\long\def\qc{\mathsf{qc}}%

\global\long\def\ss{\mathsf{seq}\text{-}\mathsf{sym}}%

\global\long\def\seq{\mathsf{seq}}%

\global\long\def\qs{\mathsf{qs}}%

\global\long\def\I{\mathbb{I}}%

\global\long\def\omegaG{\omega_{\cal G}}%

\global\long\def\obj{\mathsf{obj}}%

\global\long\def\fk#1{\mathfrak{#1}}%

\global\long\def\den#1{\ket{#1}\bra{#1}}%

\global\long\def\B{\Box}%

\global\long\def\desc{\mathsf{desc}}%

\global\long\def\MeasureBox{\mathsf{MeasureBox}}%

\global\long\def\veb#1{\mathbf{#1}}%

\global\long\def\prob{\mathsf{prob}}%

\global\long\def\Comp{\mathsf{Comp}}%

\global\long\def\view{\mathsf{view}}%

\global\long\def\of{\text{-}}%

\global\long\def\alg{\mathsf{alg}}%

\tableofcontents{}

\newpage{}

\pagenumbering{arabic}

\section{Introduction}

There is a very close connection between cryptography and quantum mechanics. It is well known that quantum mechanics allows us to perform cryptographic tasks, that are impossible using classical computation/communication. However, it is also well known that almost no classical cryptography is possible without computational assumptions. Given the recent AI breakthroughs in mathematics, it is not very clear whether problems that were previously thought to be computationally intractable, will continue to remain so. This makes information theoretic security all the more appealing. Quantum mechanics does allow some form of information theoretic security. For instance, for certain tasks, such as key distribution (assuming authentication has already happened), quantum cryptography allows one to obtain information theoretic security. Quantum mechanics is also known to provide better security for other cryptographic tasks, such as variants of coin flipping, bit commitment and oblivious transfer---all fundamental tasks in ``two-party'' cryptography.

\emph{Device Dependence.} However, these results suffer from certain systematic problems. For readers who are not as familiar with quantum cryptography, there is something called ``device dependence'' in quantum cryptography. This amounts to trusting the quantum hardware to perform as prescribed. This assumption can be quite problematic in practice: for instance, protocols that use photons sent over photon---it is very difficult to ensure that the fundamentally infinite dimensional state space of a photon can be restricted to having finite dimensions. It is also delicate to make these protocols work fault-tolerantly without compromising security (we revisit this later).

\emph{Device Independence.} This has been dealt with in the case of key distribution, using what is termed ``Device Independence''. The idea here is that one allows the adversary to prepare the quantum device as well---only classical operations are trusted.

Even with quantum, most ``two-party'' cryptographic primitives cannot be realised with perfect security---even though in most cases, they do offer better security than the best classical algorithms.

\paragraph{Cryptography helps quantum. }

So far, we looked at how quantum mechanics allows us to realise cryptographic functionalities that were otherwise impossible. It turns out that building cryptographic primitives using quantum mechanics, also reveals new features of quantum mechanics and sharpens existing ones.

\emph{Uncloneability} of quantum states in general was identified back in 1983 \cite{wiesner83} but it took years to identify and build a stronger notion, i.e. a version of a ``monogamy of entanglement'' game, that allows us to use it in cryptography (see, e.g. \cite{ananth2026unconditionalunclonableencryption}).

Another striking example is that of ``\emph{collapsing} hash functions'' or ``\emph{collapse-binding} commitments'' \cite{cryptoeprint:2015/361,3081738.3081756,cryptoeprint:2016/508}. At a high level, the idea behind a commitment is that a party cryptographically \emph{commits} to a message (think of locking a message in a safe and handing over the safe) and then at a later point, reveals the message by sending an \emph{opening} (think of this as giving the key). The security of this notion may be formulated as: after sending a commitment, no adversary can produce two openings, that open to distinct messages. It turns out, that in the quantum setting this notion is inadequate---there are schemes where a quantum adversary cannot produce two such openings, but still breaks the intuitive notion of commitment. At its heart, the quantum adversary may hold a superposition over two openings (to distinct messages) and from this, it may not be able to produce both openings---and yet, this security notion is not enough because with some constant probability, the adversary can output an opening to corresponding to a message he did not commit to. The correct notion turns out to involve ``collapsing'' which intuitively says that in some situations, one cannot distinguish superpositions from mixtures. An easy way to see this is to consider a superposition register containing pre-images of $y$ under random function $f:X \to Y$. With appropriately sized domain and co-domain, one can show that it is not possible to distinguish between superpositions over pre-images from mixtures. In other words, there is a \emph{quantum property} of a classical function. This connection is rather deep because it turns out that for notions of zero-knowledge, commitments are often used a building block. Showing that a construction remain zero-knowledge even in the presence of quantum adversaries, requires one to first have the correct notion of commitments. And collapsing commitments seem to be the correct notion as using it, many constructions have now been shown to have the zero-knowledge, even against quantum adversaries (e.g. \cite{cryptoeprint:2019/1279,cryptoeprint:2019/262}). In summary, here, the very definition of the cryptographic primitive changes fundamentally---enriching our understanding of quantum mechanics in the process of solving a cryptographic problem.

The machinery of \emph{device independence} in the context of key distribution, was later generalised to the two-prover setting (where two quantum provers may be entangled but cannot communicate) for more general cryptographic tasks such as verification of quantum computations (e.g. \cite{RUV12,RUV13,grilo2020simpleprotocolverifiabledelegation}). This line of investigation eventually resulted in the resolution of the celebrated MIP*=RE result \cite{10.1145/3485628,ji2026mipre}---a fundamental insight into the nature of computation and entanglement.

A very fruitful direction was initiated by the work of Kalai, Lombardi, Vaikuntanathan and Yang \cite{KLVY23} who showed, very informally, that one can \emph{enforce ``spatial separations'' by using tools from cryptography}. They initially showed that one can \emph{compile non-local games} (this involves a single classical referee, interacting with \emph{multiple} untrusted \emph{non-interactive} quantum provers) into a quantum advantage protocol (this has a single classical ``verifier'' who interacts with a \emph{single} \emph{efficient} untrusted quantum prover). In a bit more detail, they showed that ``classical soundness'' of the non-local game is preserved: if one wins the non-local with probability at most $\omega_{c}$ using a purely classical strategy, then essentially the same bound applies for the compiled non-local game as well. They also showed that if there is a quantum strategy that wins the non-local game with probability $\omega_{q}$ then there is a corresponding strategy for the compiled non-local game that wins with essentially the same probability. They did, however, leave open the question of finding of whether ``quantum soundness'' holds, i.e. whether an analogue of Tsirelsen's bound holds for compiled games: if no quantum strategy wins the non-local game with probability more than $\omega_{q}$ then can one show that no efficient quantum prover can do better than $\omega_{q}$ in the corresponding compiled game. It turned out answering this question involved revisiting algebraic formulations of quantum mechanics---but now instead of non-commutative algebras where certain elements commute (corresponding to the non-communication condition), one must now somehow formalise ``almost commuting'' algebras by allowing vanishing amount of signalling \cite{10.1145/3717823.3718237,cui2025convergentsumofsquareshierarchycompiled,baroni2026bounding,baroni2025quantitative}.

In this work, we therefore push the limits of certain cryptographic primitives with the goal of both, improving these protocols and introducing techniques that help us better understand quantum mechanics itself. More concretely, we look at \emph{device independent} protocols for weak \emph{coin flipping} and XOR-\emph{oblivious transfer}. Let us first look at the simpler and better studied \emph{device dependent} setting.

\paragraph{Two-party cryptography.}
Both coin flipping and oblivious transfer, are building blocks for \emph{``two-party'' protocols} (a term we briefly mentioned above). Here, the idea is that there are two remote parties, call them Alice and Bob, who wish do not trust each other and yet, wish to perform some joint computation by communicating with each other (over say a trusted channel).

\medskip

\noindent \emph{Coin flipping---virtues and limits. }To illustrate this, we consider one interesting example of such a task: \emph{coin flipping} where Alice and Bob (who do not have any pre-shared resource, such as randomness or entanglement) wish to agree on a shared random bit. A coin flipping protocol \cite{10.1145/1008908.1008911} describes how Alice and Bob interact to obtain a single outcome in the end.

We say the protocol is \emph{correct} if, when both Alice and Bob follow the protocol, (i) it holds that they always produce the same output, and (ii) this output is a uniformly random bit, i.e. it is zero and one with equal probability.

For security, we intuitively want that a malicious party who deviates from the protocol, cannot bias the output of a party following the protocol. To make this more quantitative, we say the protocol has security $\left(p_{A}^{\ast},p_{B}^{\star}\right)$ if the following holds:

\begin{itemize}
\item \emph{Malicious Alice.} The maximum probability with which a malicious Alice can force an honest Bob (i.e. one who follows the protocol) to output a specific bit (that Alice can choose), is at most $p_{A}^{\ast}$.
\item \emph{Malicious Bob.} Analogous---a malicious Bob shouldn't be able to force an honest Alice to output a bit of his choosing, with probability more than $p_{B}^{\ast}$.
\end{itemize}

\noindent For a coin flipping protocol with $\left(p_{A}^{\ast},p_{B}^{\ast}\right)$ security, the \emph{bias} is defined to be $\varepsilon:=\max\left\lbrace p_{A}^{\ast},p_{B}^{\ast_{}}\right\rbrace-\frac12$. As the name suggests, this captures how much a malicious party can bias the outcome beyond being uniformly random.

Coin flipping turns out to have a special place in the quantum cryptography landscape. Given the success of quantum mechanics at key distribution, it was natural to see if the field of two-party cryptography could also be revolutionised. In fact, the original \cite{BB84} paper also proposed a protocol for coin flipping---but this turned out to be insecure. In classical cryptography, one can show that ``oblivious transfer'' \cite{OT_start} is ``universal'' for two-party computation \cite{OT_main,OT-uni-kilian} in the same sense that the ``NAND'' gate is universal for computation---any two-party computation can be built, given that one can implement ``oblivious transfer''. We will have occasion to discuss oblivious transfer in more detail but for now, it suffices to note that oblivious transfer cannot be implemented with unconditional security. Bit commitment is another primitive \cite{10.1145/1008908.1008911,DBLP:journals/jcss/BrassardCC88} which classically is believed to be weaker than oblivious transfer---but nonetheless allows one to construct various protocols. It turns out that quantumly, bit commitment and oblivious transfer are equivalent. And Lo and Chao and Mayers independently showed that bit-commitment cannot be implemented with perfect information security, even quantumly \cite{LO1998177,Mayers1997}.

The question then became: \emph{what is the strongest cryptographic primitive that one can construct with (near) perfect information theoretic security using quantum?}

As one can probably guess, the next candidate was coin flipping. Coin flipping can be easily realised using bit commitment (but the other way is unlikely). For a while, the best known quantum protocol for coin flipping had bias $\frac14$ \cite{Ambainis04b}. Then Kitaev \cite{Kitaev03} proved his famous lower bound for coin flipping and showed that no quantum protocol can have bias less than $\frac{1}{\sqrt2}-\frac12$. Consequently, a weakening of the coin flipping primitive was considered: this is the same as coin flipping---except that each party has known a priori opposite preferences. This is called \emph{weak coin flipping} and, as we will see, this occupies an interesting place in this corner of the quantum cryptography landscape. Amusingly, Spekkens and Rudolph \cite{SR02} reported a weak coin flipping protocol whose bias matched exactly the lower bound for ``strong'' (to distinguish it from weak) coin flipping, i.e. it had bias $\frac{1}{\sqrt2}-\frac12\approx0.207$. Thus, for a while it wasn't clear whether weak coin flipping will suffer the same fate as strong coin flipping---or if indeed, Kitaev's lower bound did not apply for weak coin flipping. This question was settled by Mochon who first reported protocols \cite{Mochon05} approaching bias $\frac16\approx0.167$. This established that the strong coin flipping lower bound cannot be generalised to weak coin flipping.

Thus, the quest for better weak coin flipping protocols began in earnest. This turned out to be quite involved. Kitaev and Mochon \cite{Mochon07} first constructed the so-called ``point games'' formalism for studying these protocols. These are equivalent descriptions of coin flipping protocols (together with their security guarantees). Mochon then used this point game formalism to construct families of ``point games'' that correspond to protocols with vanishing bias. This proved that \emph{weak coin flipping} is the \emph{strongest known primitive} in the two-party setting that can be realised with (arbitrarily close to) perfect information theoretic security (i.e. with arbitrarily small bias).

Kerenidis and Chailloux then showed that using weak coin flipping as a black-box, one can construct optimally secure (i.e. with the best security possible---but necessarily imperfect) strong coin flipping \cite{CK09}  and bit commitment protocols \cite{CK11}. Subsequent works also showed how to optimally construct variants of oblivious transfer \cite{Chailloux2013} and die rolling using weak coin flipping as a black-box \cite{Aharon_2010}.

Given that weak coin flipping seems to be at the heart of all these constructions, ACGKM \cite{ACG+14} simplified Mochon's (unpublished and highly technical) result and managed to get it peer reviewed. However, in both Mochon's result and ACGKM's simplification, there was a major limitation: they had a non-constructive step in showing the equivalence of the various point game formalisms and weak coin flipping. This meant that even though the existence of weak coin flipping protocols was known, an explicit protocol could not be extracted from this proof of existence. Later works \cite{10.1145/3313276.3316306,doi:10.1137/1.9781611976465.58,theoretics:13198} gave a systematic procedures for extracting explicit weak coin flipping protocols.

In a bit of a tragic twist, Miller \cite{10.1145/3357713.3384276} showed that the round complexity of any family of weak coin flipping protocols must scale doubly exponentially in the inverse of the bias. Thus, while weak coin flipping is the strongest cryptographic primitive one can realise with near-perfect information theoretic security, the protocol must be inefficient. The question of which weaker primitive (weaker than even weak coin flipping) simultaneously admits perfect security and an efficient protocol, remains open---although there is some indication that a cheat-penalised variant of weak coin flipping might fit the bill. Here, however, we focus on another perhaps more crucial question. To motivate it, we observe the following.

\medskip

\emph{Noise, device dependence and two-party protocols.}

One key limitation of all these protocols based on weak coin flipping, is that compared to key distribution (where the protocols are often simple, even if their analysis is involved), here the protocols themselves get quite involved as one approaches vanishing bias. More concretely, this requires elaborate local quantum computation. The only realistic path towards doing such elaborate quantum computations is to rely on error correction/fault tolerance.

This poses a serious challenge---none of the security guarantees apply if one applies the gates at the ``logical level'', since now the adversary can potentially exploit the details of the physical implementation that we did not include in our security analysis.

This is, in addition to the concerns that are already present with communicating using, say, photons (where there is no clear way of knowing the dimension of the incoming system). The analysis typically only handles incoming systems of known finite dimensions and therefore fails to model such implementations---nullifying any security guarantees. Concretely, any result that is based on the point game formalism, will not apply in this setting involving photons.

A related concern is the role of noise: one may want to simply implement the protocol on noisy quantum hardware. While in key distribution, one can often account for noisy channels in the analysis at the cost of key rate, the situation in two-party protocols is more subtle. Since one does not trust any other party, one cannot easily allow for ``abort and repeat''---for example, a malicious party may run a weak coin flipping protocol until the very end and then if they don't like the outcome, they could simply say the last message got lost because of noise and ask for the protocol to be repeated. Clearly, this makes any weak coin flipping completely insecure.

\paragraph{Two-party cryptography and device independence.}
One approach that resolves all these issues at once, is to simply work in the \emph{device independent} (DI) setting. As we briefly mentioned, in this setting, one assume that the adversary prepares the quantum devices used by each party while each party trusts its own classical computations. One also assumes that any device that is held by an honest party, is inaccessible to the adversary. We will explain this setting in some more detail later. For now, we note that not too much is known in the device independent two-party setting---at least in the information theoretic setting.

\textbf{Bit-commitment \& SCF.}  \cite{silman2011fully} showed how to construct a DI bit commitment protocol and used that to construct a DI strong coin flipping protocol, with bias $0.336637$.

\textbf{OT.} \cite{Kundu2022deviceindependent} showed how one can construct a DI protocol for what they call DI XOR-oblivious transfer. This is a variant of oblivious transfer where (for readers familiar with oblivious transfer) one party (let's say Alice) must output $x_0,x_1,\underbrace{x_0\oplus x_1}_{x_2}$ and the other must output $d,x_{d}$ where $d\in\left\lbrace0,1,2\right\rbrace$. We discuss this in more detail later but informally the correctness condition is that $x_0,x_1,x_2$ should be uniform (subject to the condition stated before), as should $d$. The security condition is that a malicious Alice cannot guess $d$ when Bob is honest and a malicious Bob cannot guess all three $x_0,x_1,x_2$ when Alice is honest---by guess we mean guess better than what they could without interacting with the other party. Denote these cheating probabilities by $p_{A}^{\ast}$ and $p^{\ast}$. For DI XOR-oblivious transfer, Skiora et al gave a construction where $p_{A}^{*}$ and $p_{B}^{*}$ are at most $0.964$ and $0.992$ respectively.

\textbf{WCF.} \cite{arora2024improving} showed how to construct DI weak coin flipping protocols under certain continuity conjectures---that have lower bias than the DI strong coin flipping protocols reported by \cite{silman2011fully}. They also showed these DI weak coin flipping protocols can be used to obtain DI strong coin flipping protocols (assuming the continuity conjectures). They achieved this by introducing two techniques that one could potentially use to improve other DI protocols as well: \emph{prior self-testing} and \emph{abort-phobic compositions}.

A natural question here is whether one can construct DI variants of SCF, WCF, and OT that match the security guarantees of their device dependent variants.

While the question sounds simple enough, its resolution will likely be quite challenging. As we stated earlier, optimal constructions for SCF and OT in the device dependent setting, rely on WCF and WCF itself relies on the point game formalism. The point game formalism is very hard to generalise even to (device dependent) SCF directly. A generalisation to the device independent setting seems even more difficult. All the constructions for these DI protocols (for SCF, OT, WCF) seem ad-hoc and it is unclear if there is a systematic procedure for studying these.

\subsection{Main Results }

\emph{Techniques. }In this work, we introduce new methods for analysing interactions with stateful device-independent machines---untrusted quantum machines which one interacts with classically and ones that can maintain coherence across different rounds of interaction. These methods are inspired by the algebraic techniques introduced to study \cite{baroni2026bounding} compiled non-local games (that we briefly mentioned earlier).

We also make a conceptual contribution: we show that using projective constraints in the algebra, ``sequentially symmetric'' constraints correspond to exactly ``commuting'' algebras.

We explain and then summarise these general results in the Technical Overview below (see also \Cref{thm:inf-seq-sym-alg,thm:qs-alg-stateful,thm:qs-alg-prot,thm:box-protocol-prior-st}).

\noindent \medskip

\noindent \emph{Applications. }Using this new method, and combining it with the ``prior self-testing'' technique and ``abort-phobic'' compositions, we show the following.

\begin{thm}
There is a DI-WCF protocol with bias $\varepsilon\le0.300$; as a corollary, we also obtain a DI-SCF protocol with bias $\varepsilon\le0.3328$.
\end{thm}

\noindent The previous best DI-WCF had bias $0.336637$ (due to \cite{silman2011fully} who construct a DI-\emph{S}CF protocol) and while \cite{arora2024improving} report a bias of $0.29014$, their result is under continuity conjectures---and even so, their security only holds against finite dimensional adversaries.

Similarly, the previous best DI-SCF protocol had bias $0.336637$ \cite{silman2011fully}, and while \cite{arora2024improving} report one with bias $0.33192$, it suffers from the same issue as the DI-WCF result.

\medskip

Our techniques are quite general and consequently, we add a ``prior self-testing'' step to the DI-XOR-OT protocol introduced by \cite{Kundu2022deviceindependent} to obtain a more secure protocol.
\begin{thm}
There is a DI-XOR-OT protocol with cheating probabilities $p_{A}^{*}\le0.836$ and $p_{B}^{*}\le0.982$.
\end{thm}

\noindent For comparison, we recall that the original DI-XOR-OT protocol\footnote{What about Bit Commitment? Curiously, the only known DI-Bit Commitment protocol (again due to \cite{silman2011fully}) admits  optimal cheating strategies that use the GHZ state! Thus, adding the ``prior self-test'' step results in no improvement.} due to \cite{Kundu2022deviceindependent}, had $p_{A}^{*}\le0.964$ and $p_{B}^{*}\le0.992$.

\smallskip

We end this discussion by noting that these techniques also allow us to construct more efficient WCF protocols, for certain biases. We defer these results to \Cref{subsec:prior-ST-for-generic-improvements} of the Technical Overview.

\subsection{Organisation}

We first highlight our techniques in \Cref{sec:Tech-Overview}, wherein we first discuss how one can view stateless interactions as ones involving a single sequential referee that can make adaptive queries to an adversary that cannot signal/send information forwards in time. We show one can model stateless interactions using tensor product, quantum commuting, and commuting algebraic strategies. Next, we describe how one can do the same, but for stateful interactions, in which the adversary is allowed to signal forwards in time and provide answers that can be based on messages that were previously sent by the referee. Then, we discuss interactions that involve both stateful and stateless components in their description. In \Cref{subsec:tech-ov-stateful-stateless-in-DI-2PC}, we highlight how stateless-then-stateful interactions can be used to build the abstract idea of  ``Box Protocols'' that model device-independent protocols involving 2-rounds of interaction. Finally, in \Cref{subsec:prior-ST-for-generic-improvements}, we discuss how an honest party can have a ``guarantee'' on boxes in its possession through a subroutine we call ``prior self-testing''.

In \ref{sec:Preliminaries}, we first recap nonlocal games (\Cref{subsec:Nonlocal-Games}) and the necessary background on $C^*$-algebras (\Cref{subsec:-Algebras--Commuting-Algebraic}) and how one can construct NPA-like hierarchies using their generators (\Cref{subsec:The-NPA-Hierarchy}). We then we examine how weak coin flipping and XOR oblivious transfer can be formalised as two-party protocols (\Cref{subsec:Two-Party-Protocols}), and review the progress made in the literature regarding their device-independent implementations (\Cref{subsec:Device-Independent-Two-party}).

Our formal results are detailed in \Cref{sec:Improved-DI-2PC-Protocols}. We first see how nonlocal games can be viewed as sequential interactions and how the algebraic strategies they give are essentially the same as the commuting algebraic variants for nonlocal games (see \Cref{subsec:Sequentially-Symmetric-Algebraic}). Next, we provide the analysis for Protocol W, for when Alice is honest (as in \Cref{subsec:Analysis-Prot-W-Honest-Alice}), and for when Bob is honest (as in \Cref{subsec:Analysis-Prot-W-Honest-Bob}). In \Cref{subsec:Analysis-for-Protocols-P-and-Q}, we show how to incorporate ghost operators in the adversary's algebraic strategies to enforce the prior self-test guarantee for Protocols P and Q. Finally, in \Cref{subsec:Numerical-Bounds}, we present the numerical upper bounds obtained on solving the SDPs in the NPA-like hierarchies for adversaries in Protocols W, P, and Q. This includes an analysis of both standard and abort-phobic compositions.

Finally, we show the generality of our techniques by applying them to device-independent XOR oblivious transfer in \Cref{subsec:Improving-DI-XOR-OT}. We first give an analysis for Protocol $\mathsf{OT_4}$ (see \Cref{subsec:Improving-DI-XOR-OT}). Then, we apply the ghost operator framework to give better protocols for DI-XOR-OT in \Cref{subsec:Improved-Protocols-for-OT}. Finally, we present the numerical upper bounds for $\mathsf{OT_4}$, that match the ones in \cite{Kundu2022deviceindependent} (which were also obtained by applying the NPA), along with the upper bounds for the newly proposed protocols.

\subsection{Acknowledgements}

Research at Perimeter Institute is supported in part by the Government of Canada through the Department of Innovation, Science and Economic Development and by the Province of Ontario through the Ministry of Colleges, Universities, Research Excellence and Security.

ASA and RS acknowledge support from IIIT Hyderabad's startup and seed grants, part of which was used to host RS at IIIT Hyderabad where part of this research was conducted. ASA and AMK acknowledge funding from the National Quantum Mission, an initiative of the Department of Science and Technology, Govt of India. ASA and AMK also acknowledge support provided by the Foundation for QC Innovation (FQCI), DST-NQM T-Hub at IISc Bengaluru, in facilitating this project. ASA acknowledge funding from ANRF, Government of India, under Grant No. ANRF/ARG/2025/010779/MS.

AMK is grateful to Varun Narasimhachar for hosting him at A$^*$STAR, where part of this research was conducted. AMK thanks Sreyas Saminathan for helpful discussions.

\subsection{Concurrent Work}

We are aware of two concurrent/upcoming works, through private correspondence. The first uses AI tools to prove the continuity conjectures in \cite{arora2024improving} while the authors of \cite{arora2024improving} (ASA is also a co-author there) are preparing a revision of their manuscript with similar results using AI tools. Once these results are publicly available, we will add appropriate citations.

\subsection{AI-Use Statement}

No substantial use. AI was used to understand existing results. All results and the writing were carried out by us without the use of AI/LLM. LLMs were used to aid conversion of hand drawn diagrams into TikZ.

\section{Technical Overview}\label{sec:Tech-Overview}

In this section, we first introduce the various kinds of \emph{stateful} adversaries our algebraic techniques can handle and subsequently explain how one can view adversaries in a broad class of device independent two-party protocols as exactly these stateful adversaries.
We also explain what the ``prior self-test'' step means for DI-2PC protocols and how one can encode this using what we call ``ghost operators'', into our algebraic technique.

\subsection{Stateful adversaries and their algebraic modeling}\label{subsec:tech-overview-stateful-adv}

\begin{figure}[t]
  \centering
  \subfloat[A referee plays a $k$-player game.\label{fig:ref-parallel}]{%
    \includegraphics[width=0.48\linewidth]{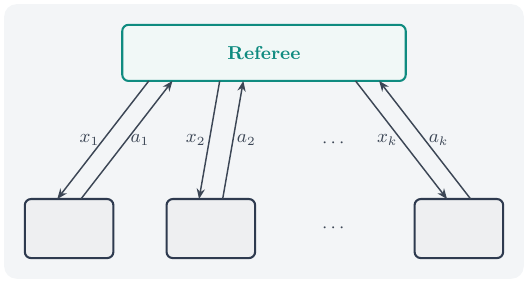}}%
  \hfill
  \subfloat[The players measure a shared state $|\psi\rangle$.\label{fig:ref-parallel-quantum}]{%
    \includegraphics[width=0.48\linewidth]{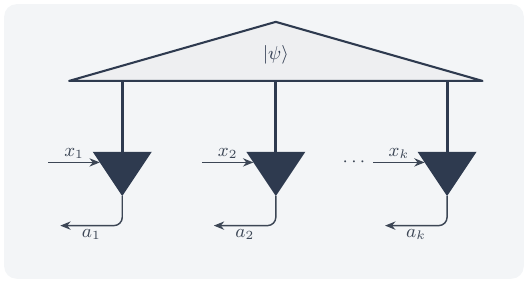}}

  \vspace{1em}

  \subfloat[A sequential referee queries the players one after another.\label{fig:ref-seq}]{%
    \includegraphics[width=0.48\linewidth]{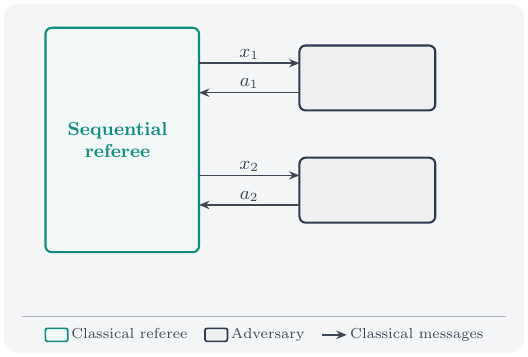}}%
  \hfill
  \subfloat[Sequential measurements of a shared state $|\psi\rangle$.\label{fig:ref-seq-quantum}]{%
    \includegraphics[width=0.48\linewidth]{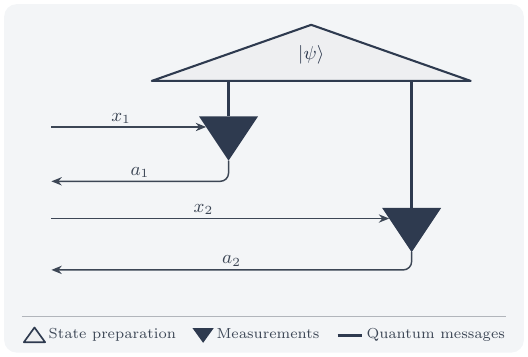}}

  \caption{Stateless interactions: parallel (top) and sequential (bottom), with the
           players' quantum strategies on the right.}
  \label{fig:StatelessAdv}
\end{figure}

\paragraph{Stateless Adversaries and Non-local Games}\label{para:tech-ov-stateless-adv}
As a warm-up, we start by considering ``stateless adversaries'' which intuitively means that the adversary does not ``remember'' what question was asked and what its answer was.

To illustrate this, recall that in a \emph{non-local game} (see \Cref{fig:ref-parallel}) a referee asks questions $x_1,x_2\dots x_{k}$ to $k$ ``boxes'' that are not allowed to communicate with each other (once the game begins).
When these ``boxes'' constitute a ``quantum device'', they can be modeled using a state $\ket{\psi}$ on $k$ distinct registers, i.e. on the tensor product of $k$ Hilbert spaces each modelling a separate register, which are measured using measurements $\left\lbrace\Pi_{a_{i}\left|x_{i}\right.}\right\rbrace_{a_{i}}$ indexed by $x_1,x_2\dots x_{k}$ to obtain outcomes $a_1,a_2\dots a_{k}$ (see \Cref{fig:ref-parallel-quantum}). We assume the measurements are projective, which is without loss of generality.\footnote{In the sense that the set of correlations one can produce, remains unchanged.} These are also referred to as ``tensor product'' strategies.

Another (more general) option is to model the ``quantum device'' as a quantum state $\ket{\psi}$ on a single register and ``commuting projective measurements'', i.e. measurements $\left\lbrace\Pi_{a_{i}\left|x_{i}\right.}\rbrace_{a_{i}}\right.$ indexed by $x_1,\dots x_{k}$ that satisfy $\left\lbrack\Pi_{a_{i}\left|x_{i}\right.},\Pi_{a_{j}\left|x_{j}\right.}\right\rbrack=0$ when $x_{i}\neq x_{j}$. These are referred to as ``commuting operator'' strategies. %

Clearly, every tensor product strategy is a commuting operator strategy. The latter turns out to be more natural in some contexts. In fact, it would be more convenient for us later to consider a reformulation as ``commuting algebraic'' strategies. 
These are specified by a $C^{*}$-algebra $\Alg$, together with a positive linear functional $\phi:\Alg\to\mathbb{C}$. We briefly review the details in the preliminaries. For now, it suffices to think of $C^{*}$-algebras generated by taking elements from a set $\mathscr{F}$ (such as $\mathscr{F}=\left\lbrace \fk{f}_{a_{i}\left|x_{i}\right.}\right\rbrace_{a_{i},x_{i}}$), and creating polynomials using them while identifying terms that are the same, as per the set of relations $R$ ($R$ could contain equalities such as $\fk{f}_{a_{i}\left|x_{i}\right.}^{*}=\fk{f}_{a_{i}\left|x_{i}\right.}$, $\fk{f}_{a_{i}\left|x_{i}\right.}\fk{f}_{a_{i}^{\prime}\left|\right.x_{i}}=\delta_{a_{i}a_{i}^{\prime}}\fk{f}_{x_{i}}$, $\left\lbrack \fk{f}_{a_{i}\left|x_{i}\right.},\fk{f}_{a_{j}\left|x_{j}\right.}\right\rbrack=0$ for $i\neq j$). Finally, by $\phi$ being positive we mean $\phi\left(\fk{f}^{*}\fk{f}\right)\ge0$ for all $\fk{f}\in\Alg$ and we typically require that $\phi\left(\mathfrak{1}\right)=1$ (where $\mathfrak{1}\in\Alg$ acts as identity). We call such $\phi$'s ``states on $\Alg$''. The $\Alg$ generated by $\mathscr{F}$ and $R$ as suggested, together with a linear functional, constitutes a ``commuting algebraic strategy'' for non-local games.

In each case discussed above (i.e. tensor product strategy, commuting operator strategy, commuting algebraic strategy), the probability of obtaining outcomes $\veb{a}=a_1a_2\dots a_{k}$ given $\veb{x}=x_1,x_2\dots x_{k}$ were asked, is given by
\begin{itemize}
\item $p\left(\veb{a}\left|\veb{x}\right.\right)=\bra{\psi}\Pi_{a_1\left|x_1\right.}\otimes\cdots\otimes\Pi_{a_{k}\left|x_{k}\right.}\ket{\psi}$\hfill(tensor product)
\item $p\left(\veb{a}\left|\veb{x}\right.\right)=\bra{\psi}\Pi_{a_1\left|x_1\right.}\cdots\Pi_{a_{k}\left|x_{k}\right.}\ket{\psi}$\hfill(commuting operator)
\item $p\left(\veb{a}\left|\veb{x}\right.\right)=\phi\left(\fk f_{a_1\left|x_1\right.}\fk{f}_{a_2\left|x_2\right.}\dots \fk{f}_{a_{k}\left|x_{k}\right.}\right)$\hfill(commuting algebraic)
\end{itemize}

We already noted that a tensor product strategy is also a commuting operator strategy. Similarly, one can verify that, using $\fk{f}_{a_{i}\left|x_{i}\right.}\coloneq\Pi_{a_{i}\left|x_{i}\right.}$ and $\phi\left(\cdot\right)\coloneq\bra{\psi}\cdot\ket{\psi}$, a commuting operator strategy also forms a commuting algebraic strategy.

Writing the set correlations $p\left(\veb{a}\left|\veb{x}\right.\right)$ as $\cal{C}_{\qs}$, $\cal{C}_{\qc}$ and $\cal{C}_{\alg}$ (for the tensor product (quantum spatial), quantum commuting and commuting algebraic strategies), one clearly has $\cal{C}_{\qs}\subseteq\cal{C}_{\qc}\subseteq\cal{C}_{\alg}$.\footnote{In fact, it holds that $\cal{C}_{\qc} = \cal{C}_{\alg}$ which is a direct consequence of GNS representations, and in general $\cal{C}_{\qs}\subsetneq\cal{C}_{\qc}$ which is a consequence of the famous MIP*=RE result. Both of these statements are however not essential for our purposes, since we are mainly interested in deriving upper bounds, for which the inclusions are sufficient.}

This means that when analysing security of protocols, it suffices to optimise over the set of correlations generated by commuting algebraic strategies.
Given a $C^{*}$ algebra generated by a set $\mathscr{F}$ (subject to some relations $R$), it is straightforward to define an NPA-like hierarchy of SDP relaxations that give successively better bounds. We revisit this towards the end.

Returning to the game itself, one can choose to make the \emph{referee sequential}. For illustration (see \Cref{fig:ref-seq}), suppose the referee first sends $x_1$ waits for a response $a_1$, and then sends $x_2$ and waits for the second response $a_2$. Adversaries who do not communicate between the two rounds of interaction (i.e. between $x_1a_1$ and $x_2a_2$) we think of as being ``stateless''. Such (quantum) adversaries can be modeled essentially as we modeled adversaries playing non-local games---as a tensor product strategy (see \Cref{fig:ref-seq-quantum}), a commuting operator strategy and as a commuting algebraic strategy.

However, one can now consider a different algebraic strategy, inspired by the sequential nature of the referee.
Consider the algebra $\Alg$ generated by $\mathscr{F}=\left\lbrace \fk{f}_{a_1a_2\left|x_1x_2\right.}\right\rbrace$ subject to the relations $R$ that contain $\fk{f}_{a_1a_2\left|x_1x_2\right.}^{*}=\fk{f}_{a_1a_2\left|x_1x_2\right.}$, $\fk{f}_{a_1a_2\left|x_1x_2\right.}\fk{f}_{a_1^{\prime}a_2^{\prime}\left|x_1x_2\right.}=\delta_{a_1a_1^{\prime}}\delta_{a_2a_2^{\prime}}\fk{f}_{a_1a_2\left|x_1x_2\right.}$. So far, we have essentially said that $\fk{f}$ has indices for both outcomes and inputs, and that it is projective.
We now add to $R$ a ``sequential constraint'' that says that no signal can be sent from the future into the past, i.e. $\sum_{a_2}\fk{f}_{a_1a_2\left|x_1x_2\right.}=\sum_{a_2}\fk{f}_{a_1a_2\left|x_1x_2^{\prime}\right.}$. In other words, if the outcome $a_2$ is not known, then the rest cannot depend on the input $x_2$.
In fact, we know also know that in our case, no signal can be sent from the past to the future either---simply because the two ``boxes'' are not allowed to communicate. This means $\sum_{a_1}\fk{f}_{a_1a_2\left|x_1x_2\right.}=\sum_{a_1}\fk{f}_{a_1a_2\left|x_1^{\prime}x_2\right.}$ can also be added to $R$.
We say this algebra $\Alg$ (together with a ``state'' $\phi$ on $\Alg$) defines a ``sequentially symmetric algebraic strategy''.

Somewhat surprisingly, it turns out that ``sequentially symmetric'' algebraic strategies produce exactly the same correlations (i.e. set of probability distributions $p\left(a_1a_2\left|x_1x_2\right.\right)$) as those generated by commuting algebraic strategies.
The association is the intuitive one: one can start with $\fk{f}_{a_1\left|x_1\right.},\fk{f}_{a_2\left|x_2\right.}$ and define the ``joint variable'' to be $\fk{f}_{a_1a_2\left|x_1x_2\right.}\coloneq \fk{f}_{a_1\left|x_1\right.}\fk{f}_{a_2\left|x_2\right.}$ or, conversely, start with $\fk{f}_{a_1a_2\left|x_1x_2\right.}$ and define the ``marginals'' to be $\fk{f}_{a_1\left|x_1\right.}\coloneq\sum_{a_2}\fk{f}_{a_1a_2\left|x_1x_2\right.}$, $\fk{f}_{a_2\left|x_2\right.}\coloneq\sum_{a_1}\fk{f}_{a_1a_2\left|x_1x_2\right.}$.
It turns out that it is crucial that one works with projections---with POVMs, this equivalence breaks.
A simple PR-box strategy can be used to see this.

\begin{thm}[Informal]\label{thm:inf-seq-sym-alg}
Denote by $\cal{}\cal{C}_{\ss}$ the set of correlations corresponding to ``sequentially symmetric'' algebraic strategies and $\cal{C}_{\alg}$ that of commuting algebraic strategies (as explained above) for stateless adversaries in \Cref{fig:ref-seq}. Then, it holds that $\cal{C}_{\ss}=\cal{C}_{\alg}$.
\end{thm}

In fact, it is not too difficult to show that the two algebras are isomorphic. The advantage of using the ``sequentially symmetric'' algebraic formulation (as opposed to the ``commuting algebraic'' formulation) is that it readily generalises to cases where the adversary maintains state (i.e. may signal from the past to the future).

\paragraph{Stateful Adversaries.}
\begin{figure}[t]
  \centering
  \subfloat[A sequential referee interacts with a single (stateful) adversary.\label{fig:ref-seq-single}]{%
    \includegraphics[width=0.48\linewidth]{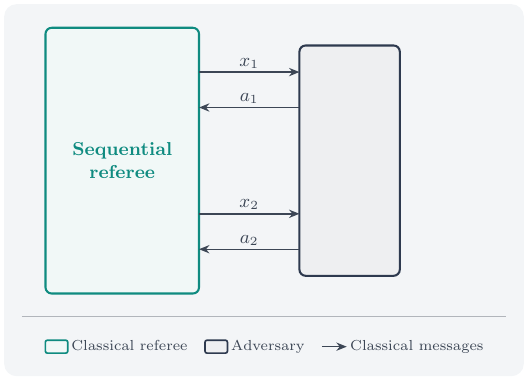}}%
  \hfill
  \subfloat[The adversary applies $U_{x_1}$ to the shared state $|\psi\rangle$ before measuring.\label{fig:ref-seq-single-quantum}]{%
    \includegraphics[width=0.48\linewidth]{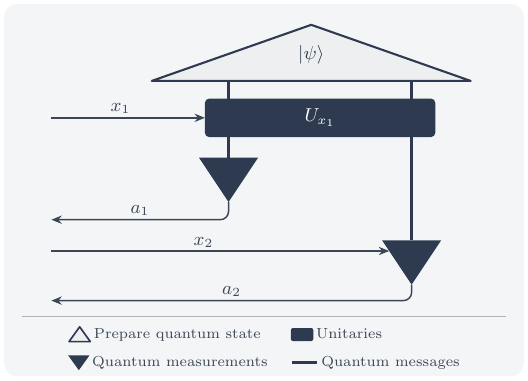}}

  \caption{Stateful adversary: a sequential referee against a single player (left)
           and the player's quantum strategy (right).}
  \label{fig:StatefulAdv}
\end{figure}
Consider the same sequential referee setting (sends $x_1$, receives $a_1$ and then sends $x_2$, receives $a_2$) as we did above (as in \Cref{fig:ref-seq}), but now allow the adversary to maintain state (see \Cref{fig:ref-seq-single}). Let us work out the tensor product and the sequential algebraic strategy for such an adversary.

\emph{Tensor product strategies.}
As illustrated in \Cref{fig:ref-seq-single-quantum}, such an adversary can be modeled by considering a state $\ket{\psi}$ over two registers, a unitary $U_{x_1}$ that acts on both registers, and two projective measurements $\left\lbrace\Pi_{a}\right\rbrace_{}$ and $\left\lbrace\Pi_{a_2\left|x_2\right.}\right\rbrace$ acting on the first and second registers, respectively.
Proceeding as before one can write $p\left(a_1a_2\left|x_1x_2\right.\right)=\left\|(\Pi_{a_2\left|x_2\right.}\otimes\Pi_{a_1})U_{x_1}\ket{\psi}\right\|^2$.

\emph{Sequential algebraic strategies.}
Let us essentially write down the ``sequentially symmetric'' algebraic strategy---except with sequentiality enforced from the past to the future only. Concretely, define a $C^{*}$-algebra using the generating set $\mathscr{F}=\left\lbrace \fk{f}_{a_1a_2\left|x_1x_2\right.}\right\rbrace$ and in addition to the usual relations in $R$ (i.e. projectiveness), add no-signalling from the future to the past, i.e.
\[
\sum_{a_2}\fk{f}_{a_1a_2\left|x_1x_2\right.}=\sum_{a_2}\fk{f}_{a_1a_2\left|x_1x_2^{\prime}\right.},
\]
for all $x_2,x_2'$.

Intuitively, since $U_{x}$ can send an arbitrary signal to the second register, while there is no way for $x_2$ to do the same, it seems reasonable that in the tensor product strategy, signals can only be sent from the past to the future.
More concretely, one can verify that with $\fk{f}_{a_1a_2\left|x_1x_2\right.}\coloneq U_{x_1}^{\dagger}\left(\Pi_{a_2\left|x_2\right.}\otimes\Pi_{a_1}\right)U_{x_1}$ and $\phi\left(\cdot\right)\coloneq\bra{\psi}\cdot\ket{\psi}$, a tensor product strategy can be turned into a sequential algebraic strategy with the same correlations.
When there are more rounds of interaction, one simply writes the ``Heisenberg operator'' (as suggested in \cite{baroni2026bounding}), i.e. starting with the last measurement, evolve backwards to obtain an object with all the indices and identify it with $\fk{f}_{\veb{a}\left|\veb{x}\right.}$; we restrict to the two-round (four-message) setting for ease of exposition.

Indeed, we therefore have the following.
\begin{thm}[Informal]\label{thm:qs-alg-stateful}
Denote by $\cal{}\cal{C}_{\qs}^{\stateful}$ the set of correlations corresponding to tensor product strategies and $\cal{C}_{\alg}^{\stateful}$ that of sequential algebraic strategies (as explained above) for stateless adversaries in \Cref{fig:ref-seq-single}. Then, it holds that $\cal{C}_{\qs}^{\stateful}\subseteq\cal{}\cal{C}_{\alg}^{\stateful}$.
\end{thm}

Now that we know how to write algebraic strategies for stateful adversaries, we look at how to analyse adversaries that are stateless at first but become stateful subsequently. This is a fairly straightforward combination of the discussion so far but with a small simplification. It paves the path for analysing device independent cryptographic protocols.

\paragraph{Stateless-then-stateful adversaries.}
\begin{figure}[t]
  \centering
  \subfloat[The referee's algorithms $\mathcal{A}_1,\mathcal{A}_2,\mathcal{A}_3$ against a stateless and a stateful adversary.\label{fig:mixed-adv}]{%
    \includegraphics[width=0.48\linewidth]{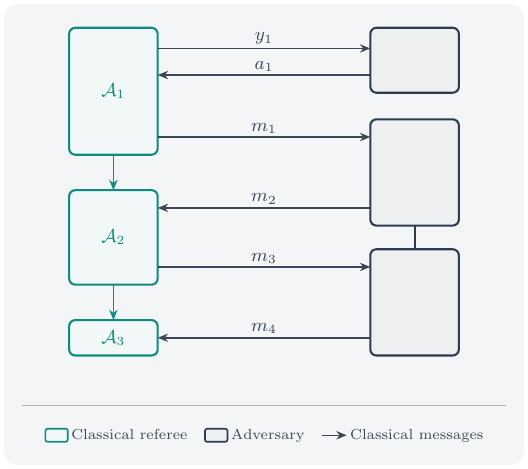}}%
  \hfill
  \subfloat[The adversaries' quantum strategy on a shared state $|\psi\rangle$.\label{fig:mixed-adv-quantum}]{%
    \includegraphics[width=0.48\linewidth]{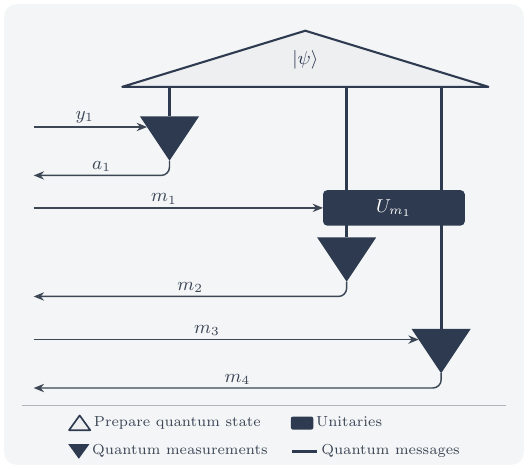}}

  \caption{Stateless and stateful adversaries: the referee's algorithms against both adversaries (left) and their quantum strategy (right).\label{fig:mixed-adv-full-fig}}
  \label{fig:MixedAdv}
\end{figure}
Consider a sequential classical referee (see \Cref{fig:mixed-adv}) that sequentially sends $y_1,m_1,m_3$ to the adversary and expects a response after each message denoted by $a_1,m_2,m_4$. Crucially, we assume that the adversary is such that it cannot maintain state after sending the response $a_1$ and until it receives the message $m_1$. However, it \emph{can} maintain state thereafter.

As before, let us work out the tensor product and algebraic strategies.

\emph{Tensor product strategies.}
As illustrated in \Cref{fig:mixed-adv-quantum}, it is clear that such an adversary can be modeled by considering a state $\ket{\psi}$ over three registers, projective measurements $\left\lbrace\Pi_{a_1\left|y_1\right.}\right\rbrace_{a_1}$ acting on the first register, a unitary $U_{m_1}$ acting on the remaining two registers, a projective measurement $\left\lbrace\Pi_{m_2}\right\rbrace_{m_2}$ acting on the second register and finally, projective measurements $\left\lbrace\Pi_{m_4\left|m_3\right.}\right\rbrace_{m_4}$ acting on the last register.

The probability of obtaining responses $m_4,m_2,a_1$ given $y_1,m_1,m_3$ as inputs is $p\left(m_4,m_2,a_1\left|y_1,m_1,m_3\right.\right)\coloneq\left\|((\Pi_{m_4\left|m_3\right.} \otimes \Pi_{m_2})U_{m_1} \otimes \Pi_{y_1\left|a_1\right.} )\ket{\psi}\right\|^2.$

\emph{Algebraic strategies.}
This time, we use two different symbols corresponding to the two ``non-communicating'' parts of the adversary. Consider the $C^{*}$-algebra $\Alg$ generated by $\mathscr{F}=\left\lbrace \fk{s}_{a_1\left|y_1\right.}\right\rbrace_{a_1y_1}\cup\left\lbrace \fk{f}_{m_2m_4\left|m_1m_3\right.}\right\rbrace_{m_1m_2m_3m_4}$ together with the usual relations $R$ (i.e. projectiveness) and the following additional ones:
\begin{itemize}
\item Clearly, $\fk{s}$'s and $\fk{f}$'s must commute (we could also have enforced this by proceeding as we did in the ``sequentially symmetric'' setting but as \Cref{thm:inf-seq-sym-alg} shows, this is equivalent and easier): $\left\lbrack \fk{s}_{a_1\left|y_1\right.},\fk{f}_{m_2m_4\left|m_1m_3\right.}\right\rbrack=0$ for all indices.
\item Within $\fk{f}$'s, one should not be able to send signals from the future to the past, i.e. $\sum_{m_4}\fk{f}_{m_2m_4\left|m_1m_3\right.}=\sum_{m_4}\fk{f}_{m_2m_4\left|m_1m_3^{\prime}\right.}$.
\end{itemize}

Proceeding as we did in the previous two cases (with $\fk{s}_{a_1\left|y_1\right.}\coloneq\Pi_{a_1|y_1}$ and $\fk{f}_{m_2m_4\left|m_1m_3\right.}\coloneq U_{m_1}^{\dagger}\Pi_{m_4\left|m_3\right.}\Pi_{m_2}U_{m_1}$) one can show the following result.

\begin{thm}[informal]\label{thm:qs-alg-prot}
Denote by $\cal{}\cal{C}_{\qs}^{\prot}$ the set of correlations corresponding to tensor product strategies and $\cal{C}_{\alg}^{\prot}$ that of sequential algebraic strategies (as explained above) for stateless-then-stateful adversaries in \Cref{fig:mixed-adv-quantum}. Then, it holds that $\cal{C}_{\qs}^{\prot}\subseteq\cal{C}_{\alg}^{\prot}$.
\end{thm}

\subsection{Stateless-then-stateful adversaries in device independent cryptography}\label{subsec:tech-ov-stateful-stateless-in-DI-2PC}

\begin{figure}[t]
  \centering
  \includegraphics[width=0.57\linewidth]{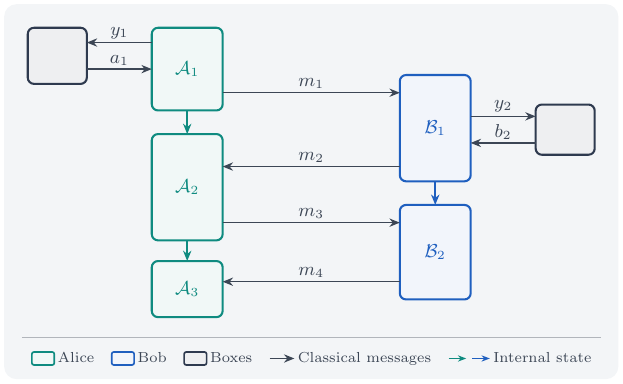}
  \caption{An abstract ``box'' protocol: Alice's algorithms $\mathcal{A}_1,\mathcal{A}_2,\mathcal{A}_3$
           and Bob's algorithms $\mathcal{B}_1,\mathcal{B}_2$ each query their own box and
           exchange the messages $m_1,\dots,m_4$.}
  \label{fig:BoxProtocol}
\end{figure}

\paragraph{Abstract ``Box Protocol'' with two rounds of interactions.}\label{para:abstract-box-protocol}
While, at this point, it may be clear to some readers that this approach is quite general and applicable broadly, here we consider so-called ``box'' protocols (that many DI protocols fall into) and show how this approach works more explicitly: We apply it to obtain an algebraic modelling of the adversaries that arise naturally in the analysis of ``box'' protocols.

Consider a two-party device independent protocol (see \Cref{fig:BoxProtocol}) between Alice and Bob where Alice's actions are specified by classical algorithms $\cal{A}_1,\cal{A}_2,\cal{A}_3$ while Bob's are specified by classical algorithms $\cal{B}_1,\cal{B}_2$. All the ``untrusted quantum computation'' is restricted to two ``boxes'' that constitute an (untrusted) quantum device. These ``boxes'' are not allowed to communicate but can have shared entanglement to begin with. (We are borrowing the ``box'' notation from our non-local games discussion). Alice has one ``box'' and Bob has the other.
\begin{itemize}
\item The protocol begins with $\cal{A}_1$ querying  Alice's box and based on the response, it sends $m_1$ to Bob.
\item Bob's $\calB_1$ receives $m_1$, queries his box, and based on this interaction, replies with $m_2$.
\item $\calA_2$ receives $m_2$ (together with a transcript so far from $\calA_1$) and computes its response $m_3$.
\item Finally, $\calB_2$ receives this $m_3$ (together with a transcript from $\calB_1$) and responds with the final message $m_4$. It also computes the output of the protocol (which is omitted from the figure).
\item $\calA_3$ receives $m_4$ (and the transcript so far from $\calA_2$) and computes the output of the protocol (again, omitted from the figure).
\end{itemize}
This is essentially a ``minimal'' setting that already captures real protocols and allows us to demonstrate our techniques when one analyses its security.
\begin{itemize}
\item \emph{Malicious Bob.} Since we pre-empted the notation a bit, it is not difficult to see that the most general (tensor-product quantum) adversary that corrupts Bob (and prepares the device), falls in exactly the stateless-then-stateful setting that we had described in \Cref{fig:mixed-adv-full-fig}.
The key observation was that one can model both ``Alice's box'' and Bob's arbitrary quantum strategy, as a single entity, namely, a stateless-then-stateful adversary.
This idea extends readily when more boxes are involved, such as the protocol in \cite{silman2011fully} which uses a GHZ device (involving \emph{three} boxes) for a bit-commitment and coin flipping protocol between \emph{two} parties.
\item \emph{Malicious Alice.} One can proceed similarly for the case where the adversary corrupts Alice (and prepares the device).
\end{itemize}

\paragraph{Concrete applications.}
Let us first look at how having an algebraic strategy is more useful compared to the tensor product strategy. We then list some protocols that fall into the minimal setting we described above.

\emph{Challenges with tensor product quantum strategies.}
To obtain any useful security guarantee in the device independent setting, one would have to argue that no matter which tensor product strategy is used (see \Cref{fig:mixed-adv-quantum}), the adversary cannot succeed with probability beyond, let's say $p_{B}^{*}$. However, this optimisation must be done over Hilbert spaces of arbitrary dimension (even if one is satisfied with restricting to finite dimensions, one has to show security against \emph{all} possible finite dimensional adversaries).

Furthermore, this problem is in general non-convex since one must optimise over both the initial state, the intermediate unitaries and the measurements.

It is well known that optimising over states (density matrices) is convex and in fact, in the device-\emph{dependent} setting, one can show that even the analysis of interactive protocols can be cast into semi-definite programmes (SDPs).

One possibility, that was explored in \cite{arora2024improving}, is to add a ``prior self-testing'' step to reduce the analysis of one party to the device dependent setting. While intuitive, this requires the proof of apprporiate continuity statements---and even then, only works against \emph{finite} dimensional adversaries. We discuss this at length later.

In the device-independent setting, the only setting for which we have a systematic method, is the non-local games case---where one can use the so-called NPA hierarchy.
However, the standard NPA hierarchy relies crucially on the ``non-communicating'' structure of the ``boxes''. It is unclear how to extend this to any setting that involves communication. In other words, the NPA hierarchy works for stateless adversaries. Its extension to stateful adversaries is not known.

\emph{How do algebraic strategies solve this?}
Suppose one has a $C^{*}$-algebra $\Alg$ (generated by some finite set $\mathscr{F}$, subject to some relations $R$) together with some kind of objective $\obj$ let's say $\phi\left(\sum_{\veb{ax}}\beta_{\veb{ax}}\fk{f}_{\veb{a}\left|\veb{x}\right.}\right)$ that needs to be maximised over all possible ``states'' $\phi$ (recall positive linear functional $\phi:\Alg\to\mathbb{C}$ satisfying $\phi(\mathfrak{1})=1$).

It is not to difficult to see that one can write down the linear coefficients $\beta$ from the actions of the classical algorithms and what the adversary wishes to maximise (e.g. by writing $\cal{A}_1,\dots\cal{A}_3$ as conditional probability distributions and incorporating the desired security guarentee). For example, for a ``coin flipping'' protocol, the coefficients $\beta$ would encode the probability of the outcome that Bob succeeds at convinces Alice that the coin was heads (for instance).

Corresponding to this optimisation problem over algebraic strategies, one can write down an NPA-like hierarchy of semi-definite programmes that yield successively tighter upper bounds on $\obj$.
The idea is very similar to that of the standard NPA---once an appropriate algebraic strategy has been formulated.
One can define finite dimensional ``moment matrices'' $\Gamma$ that must be positive semi-definite, satisfy constraints induced by $R$ and a linear combination of its elements can be used to express $\obj$.
Crucially, for every algebraic strategy, there is a corresponding moment matrix $\Gamma$.
The size of this matrix $\Gamma$ is controlled by the level $\ell$ of the hierarchy---the higher the level, the tighter the result.

Since, in the previous sections we derived the appropriate algebraic strategies already, we can directly construct the corresponding NPA-like hierarchy and compute bounds on cheating probabilities numerically.

Crucially, note that (even though we glossed over this) this method places no restriction on the dimension of the Hilbert space used by the adversary. Consequently, the numerical bounds obtained using this technique work for infinite dimensional adversaries as well.

For readers familiar with the literature in this area, we briefly list the device-independent protocols that one can analyse using the ``minimal'' example (i.e. \Cref{fig:BoxProtocol}): Bit commitment and (strong) coin flipping protocols in \cite{silman2011fully}, weak coin flipping protocol W in \cite{arora2024improving}, and XOR oblivious transfer protocol in \cite{Kundu2022deviceindependent}. \par

It should be mentioned at this point that our techniques further allow us to analyse the security of compositions of these protocols that we did not know how to analyse previously.
In particular, we consider new protocols under abort-phobic compositions which we denote as $\Comp^{\bot\bot}$.
These compositions will be discussed in detail in \Cref{subsec:Abort-phobic-compositions}.

\subsection{Prior self-testing for generic improvements}\label{subsec:prior-ST-for-generic-improvements}
\paragraph{Prior self-testing and ``box'' protocols. }
We review this idea that was introduced in the context of DI two-party protocols by \cite{arora2024improving}.

Consider the ``box protocol'' we discussed earlier (see \Cref{fig:BoxProtocol}) and denote it by $\mathsf{prot}$. Suppose, the ``boxes'' in this protocol are designed to play a non-local game, let's say the magic square game.
The prior self-testing idea is to modify $\mathsf{prot}$ by
\begin{enumerate}
\item starting with $n$ devices (i.e. $n$ pairs of boxes, instead of just one pair), and
\item having one party, let's say Alice, ``test'' $n-1$ randomly chosen devices, before the protocol begins.
\end{enumerate}
Let us denote this protocol by $\mathsf{prot}^{\prime}$.
In step (2) above, Alice asks Bob to ``send'' the $n-1$ boxes in his possesion, corresponding to the $n-1$ devices Alice decided to test.\footnote{For simplicity here, let us pretend that the two parties can "exchange boxes". See the main text for a proper justification.}

Once these $n-1$ devices are in Alice's possession, she prevents communication between the boxes and plays the magic square game. She aborts if any pair fails at the magic square game. Recall that the magic square game has perfect quantum completeness, i.e. there is a quantum strategy that wins the game with certainty. 

Intuitively, it is clear that in the large $n$ limit, if Alice does not abort, she can be quite confident that the remaining box in her possession was part of a device, that could have won the magic square game with almost perfect probability.

For instance, from guarantees of self-testing for the magic square game, she knows her box contains part of the maximally entangled state and even knows her measurements (up to a single isometry acting on her box).
For readers unfamiliar with self-testing, it is enough to know that certain non-local games have the following curious property:
If one wins the game (using non-communicating quantum ``boxes'') with optimal probability (i.e. as large as possible using such ``boxes''), then one can make a strong statement about the \emph{contents} of the boxes.

One can show that the state across the boxes, must be a unique entangled state (up to local relabeling by isometries)
A similar statement holds for measurements.

Knowing that a certain game or correlation self-tests specific resources (state/measurements), might prove helpful in finding a good design for a protocol, in the sense that it helps us choose a game with strong security properties.
Importantly, however, knowing that such a game is a self-test is \emph{not} necessary to conclude security of the full DI protocol, as this is already taken care of by the soundness bounds arising from the previously described SDP hierarchy.
In fact, it is entirely imaginable that games that do not act as self-tests in the strict sense of the word turn out to be very useful as part of a ``prior self-testing'' building block of a DI protocol.

We therefore say $\mathsf{prot}^{\prime}$ is a prior ``self-test variant'' of $\mathsf{prot}$.

One may be tempted to imagine a ``double-sided'' prior self-test; perhaps Alice first chooses and self-tests a subset of devices, and then from the rest, Bob chooses one and self-tests the rest. It turns out that no such procedure can give simultaneous self-test guarantees to both Alice and Bob---this is easy to see because, for instance, double-sided self-testing of an EPR/Bell state would imply coin flipping which is known to be impossible.

Like we briefly mentioned earlier, the prior self-test idea (assuming the limits can be properly formalised and proved---which is not always straightforward) allows one to reduce the analysis to the device dependent case.

That, in turn, can often be analysed numerically since it results in semi-definite programmes of sizes that modern computers can often handle.

However, it is unclear how one would write an algebraic strategy corresponding to $\prot^{\prime}$.
For instance, one might start with the algebraic strategy for $\prot$ and somehow try to demand that the ``state'' and ``measurements'' are up to ``local isometries'' unique.
This is easier said than done. Issues arise at almost every step.

\emph{Measurements.} In an algebraic strategy, the ``measurements'' are essentially ``fixed''---all algebraic strategies for $\prot$ satisfy the same constraints we specified in the $C^{*}$-algebra. It is not clear what ``unique measurements'' would even correspond to.

\emph{Local isometries.} The standard formulations of self-testing implicitly assume some kind of a tensor product structure. This makes the notion of ``local isometries'' natural. However, in algebraic strategies, there is no clear analogue of a tensor product, making it difficult to port this notion to the algebraic setting.

\emph{States.} For instance, already at the level of the state, for algebraic strategies where a state $\phi$ is a positive linear functional from the algebra to complex numbers ($\Alg\to\mathbb{C}$), it is not immediate what one even means by entanglement (in the usual sense)---let alone uniqueness under ``local isometries''.

The other option is to generalise or adapt the notion of self-testing to the algebraic setting. Indeed, this has been considered recently \cite{paddock2024operator}.
However, this alone does not seem to be a solution by itself. For instance, one first needs a robust variant of this notion and then deal with the appropriate limits and establish continuity/convergence---which is one of the problems we do not know how to handle in general.

Our solution is to entirely skip having to explicitly go through the self-testing results and simply allow the algebraic constraints to impose the self-testing results automatically.
Almost as a side effect, this also allows us to obtain concrete bounds for real-world protocols that only use a finite number of rounds of prior self-testing and thus goes beyond the purely asymptotic case.

\paragraph{Prior self-testing using ``ghost operators''.}

To explain our key idea, it suffices to focus on a slightly simpler problem: Suppose one is guaranteed that the ``box'' held by Alice in $\mathsf{prot}$ (see \Cref{fig:BoxProtocol}) is guaranteed to be such that it can win the magic square game with probability at least $1-\epsilon$. Call this $\mathsf{prot}\mathrm{\left(\epsilon\right)}$ and note that the original protocol $\prot=\prot\left(1\right)$. How would one model the algebraic strategy of an adversary that corrupts Bob in protocol $\mathsf{prot}\left(\epsilon\right)$?

It is evident that whatever algebraic strategy we describe, it must, in particular, be an algebraic strategy for the initial protocol $\prot$---the prior guarantee on the boxes can only constrain the strategy further.

We therefore start with an algebraic strategy corresponding to $\prot$ and recall that $\fk{s}_{a_1\left|y_1\right.}$ was the operator corresponding to Alice's box while $\fk{f}_{m_2m_4\left|m_1m_3\right.}$ were the operators corresponding to corrupted Bob. These constituted the set of generators $\left\lbrace \fk{s}_{a_1\left|y_1\right.}\right\rbrace\cup\left\lbrace \fk{f}_{m_2m_4\left|m_1m_3\right.}\right\rbrace.$

We now simply append ``ghost operators'' $\fk{g}_{a_2\left|y_2\right.}$ to the set of generators, i.e. $\mathscr{F}\coloneq\left\lbrace \fk{s}_{a_1\left|y_1\right.}\right\rbrace\cup\left\lbrace \fk{f}_{m_2m_4\left|m_1m_3\right.}\right\rbrace\cup\left\lbrace \fk{g}_{a_2\left|y_2\right.}\right\rbrace$, where the indices $a_1a_2\left|y_1y_2\right.$ are implicitly taken to be consistent with playing the magic square game.

In addition to the usual relations (i.e. $\fk{g}_{a_2\left|y_2\right.}^{*}=\fk{g}_{a_2\left|y_2\right.}$, $\fk{g}_{a_2\left|y_2\right.}\fk{g}_{a_2^{\prime}\left|y_2\right.}=\delta_{a_2a_{2}^{\prime}}\fk{g}_{a_2\left|y_2\right.}$) we add the usual commuting strategy constraints between $\fk{s}$ and $\fk{g}$, i.e. $\left\lbrack \fk{s}_{a_1\left|y_1\right.},\fk{g}_{a_2\left|y_2\right.}\right\rbrack=0$.
Besides this, $\fk{g}$ can be arbitrarily related with the remaining generators.
For instance, $\fk{f}$ could itself consist of copies of $\fk{g}$. Or $\fk{f}$ could be entirely different.
We simply need to ensure that Bob's algebra has elements with the appropriate algebraic structure that allow it to play the magic square game optimally.
We call them ``ghost operators''  because they %
must exist, but don't directly show up in the real-world protocol.

Finally, we constrain the state $\phi$ by requiring that $\fk{s}$ and $\fk{g}$ win the magic square game with probability at least $1-\epsilon$, i.e.
\begin{equation}\label{eqms-with-eps}
\sum_{a_1a_2y_1y_2}\phi\left(\beta_{a_1a_2y_1y_2}^{\mathsf{ms}}\fk{s}_{a_1\left|y_1\right.}\fk{g}_{a_2\left|y_2\right.}\right)\ge1-\epsilon
\end{equation}
where $\beta_{a_1a_2y_1y_2}^{\mathsf{ms}}$ are coefficients derived from the winning condition and the distribution over the questions for the underlying magic square game.

To obtain a concrete bound, one writes down the NPA-like hierarchy corresponding to this algebraic strategy as we explained above with one small change.
One can use the generic recipe on $\Alg$ described above (excluding the magic square game winning condition) and obtain the moment matrix $\Gamma$ (up to some level $\ell$) together with the constraints induced by all the relations (that we detailed above).
Now, the part that is slightly different---just as we expressed the objective $\obj$ using entries of the moment matrix $\Gamma$ (so that it could be turned into an objective function for the semi-definite programme), one can add \eqref{eqms-with-eps} as a \emph{linear constraint}, using entries of $\Gamma$.
The resulting optimisation problem remains a semi-definite programme and can be solved numerically using standard SPD solvers.

Evidently, this procedure is quite general. Further, one can numerically check that this procedure does seem to automatically enforce the self-testing guarantees as $\epsilon\to0$. This discussion may be summarised as follows.

\begin{thm}[Informal]\label{thm:box-protocol-prior-st}
Suppose an adversary in a "box" protocol $\prot$ admits an algebraic strategy of the form described in Section \ref{para:abstract-box-protocol}. Then, the algebraic strategy corresponding to $\prot(\epsilon)$, i.e. $\prot$ with the guarantee that the boxes win the non-local game with probability $1-\epsilon$, can also be formulated algebraically. \par
\end{thm}

Using our ``ghost operator'' technique to analyse protocols with ``prior self-testing'', we obtain three kinds of results.

\begin{thm}\label{thm:tech-overview-numerics-thm-1}
One can define algebraic strategies using ghost operators that enforce the $\epsilon$-prior self-test guarantee, for finite $\epsilon\in [0,1]$, on Alice's or Bob's boxes
    in Protocols P and Q respectively to get a complete analysis against potentially infinite dimensional adversaries. Numerically we find,
    $$p^*_B(P)\leq 0.668204$$
\end{thm}

\emph{In contrast:} the work \cite{arora2024improving} shows $p^*_B(P)\leq 0.667$ numerically with an analysis contingent on continuity conjectures, for the limit $\epsilon\to 0$, and for finite dimensional adversaries.

\begin{thm}\label{thm:tech-overview-numerics-thm-2}
This formalism can handle both standard, and abort-phobic compositions of Protocols W,P, and Q, including the $\bot\bot$ type compositions, for which no previous analysis was known. Numerically we find,
    \begin{align}
    p^*_{A,B}(\Comp^{\bot\bot}(W))\leq 0.82864\\
    p^*_{A,B}(\Comp^{\bot\bot}(P))\leq 0.80002\\
    p^*_{A,B}(\Comp^{\bot\bot}(W^{r-1},P))\leq 0.81027
    \end{align}
\end{thm}

\emph{In contrast:} This is close (up to numerical precision) to the cheating probability $p^*_{A,B}(\Comp^{L\bot}_{\epsilon}(\text{Q}^{r-1},\text{P}))\approx 0.791044$, computed in \cite{arora2024improving}, with an analysis contingent on continuity conjectures, for the limit $\epsilon\to 0$, and for finite dimensional adversaries.

\begin{thm}\label{thm:tech-overview-numerics-thm-3}
One can also define algebraic strategies using ghost operators to give an analysis of new DI-XOR-OT protocols, in which an honest party could have an $\epsilon$-prior self-test guarantee on the box in its possession. Numerically, we find
    \begin{align}
    p^*_A(\mathsf{OT}_4^B(q_A=0.6, q_B=0,\epsilon=0))\leq 0.83600\\
    p^*_A(\mathsf{OT}_4^B(q_A=0.6, q_B=0,\epsilon=0))\leq 0.98271
    \end{align}
\end{thm}

\emph{In contrast:} The best known work \cite{Kundu2022deviceindependent} gave a protocol which had cheating probabilities $p^*_A\leq 0.96440$ and $p^*_B\leq 0.99204$

\section{Preliminaries\label{sec:Preliminaries}}

\subsection{Notation}

We use the following notation (the concepts are introduced later).
\begin{itemize}
\item $\Alg$ for algebras,
\item $\cal A$ for algorithms,
\item $\cal G$ for (proto) nonlocal games,
\begin{itemize}
\item $\veb a$ denotes the tuple of answers $(a_{1},\dots,a_{k})$ and
\item $\veb x$ denote the tuple of questions $(x_{1},\dots x_{k})$.
\end{itemize}
\item $G$ for graphs,
\item $\cal C$ for the set of all correlations (describing non-local games)
\branchcolor{darkgray}{(we often use subscripts, e.g. $\cal C_{c},\cal C_{q},\cal C_{qs},\cal C_{qa},\cal C_{qc}$,
to denote various kinds of correlations)}
\item $[k]:=\{1,\dots,k\}$, $\mathbb{Z}^{+}:=\{1,2,\dots\}$,
\item $\mathbf{1}_{\cal H}$ for the identity operator on the Hilbert space
$\cal H$ (when we need to be explicit). 
\end{itemize}

\subsection{Nonlocal Games\label{subsec:Nonlocal-Games}}

\branchcolor{darkgray}{In this section we define the notion of nonlocal games. A two-player
nonlocal game is an interaction that involves a classical referee
and two players that can be classical or quantum, or constrained by
other another theory one is interested to study. A player can be thought
of as an algorithm that takes a classical string from an input alphabet,
and outputs a classical string from an output alphabet. In this setup,
before the game begins, the two players can agree on a shared strategy
based on the kind of resources they have access to. Once the game
begins the two players cannot communicate. The referee draws strings
$x_{1}$ and $x_{2}$ from a fixed distribution (that the players
know of), and sends $x_{1}$ to player one and $x_{2}$ to player
two. The players then respond with output strings $a_{1}$ and $a_{2}$
respectively. For a fixed strategy used by the two players, their
winning probability in this game, is termed the corresponding score
or value. This idea easily extends to $k$-players and is formally
defined as follows.}

\begin{defn}[Nonlocal Games]
\label{def:Nonlocal-Games} A $k$-player \emph{nonlocal game} $\cal G=(\left\{ S_{i}\right\} ,\mu,\pred)$
is specified by
\begin{itemize}
\item a pair of finite sets $S_{i}:=(X_{i},A_{i})$ representing the question
and answer, for $i\in\{1,\dots,k\}$,
\item a probability distribution over the questions $\mu$, and
\item a predicate $\pred:\bigtimes_{i}(X_{i}\times A_{i})\to\{0,1\}$.
\end{itemize}
A \emph{correlation }corresponding to a strategy for $\cal G$ is
denoted by the conditional probability distribution $p(\veb a|\veb x)=p(a_{1},\dots a_{k}|x_{1},\dots x_{k})$.
The corresponding \emph{value} of the game is given by 
\begin{equation}
\omega(\cal G,p):=\sum_{i}\sum_{x_{i}\in X_{i}}\sum_{a_{i}\in A_{i}}\mu(\veb x)\pred(\veb a|\veb x)p(\veb a|\veb x)=\sum_{i,x_{i},a_{i}}\beta_{\veb a|\veb x}p(\veb a|\veb x),\label{eq:Nonlocal-Games}
\end{equation}
where $\beta_{\veb a|\veb x}:=\mu(\veb x)\pred(\veb a|\veb x)$. Given
the sets $(X_{i},A_{i})_{i}$, the set of all correlations is denoted
by $\cal C$. 
\end{defn}

\begin{notation}
Here we use $\veb a$ to denote the tuple of answers $(a_{1},\dots,a_{k}),$and
$\veb x$ to denote the tuple of questions $(x_{1},\dots,x_{k})$.
Also, while $\pred$ is simply a predicate, we use the notation $\pred(a_{1},\dots,a_{k}|x_{1},\dots,x_{k})$
for it.
\end{notation}

\branchcolor{darkgray}{To clarify the notion, let us revisit a three-player non-local game:
the GHZ game. This will also prove to be crucial in subsequent discussions. }
\begin{defn}[The GHZ Game]
\label{def:GHZ-Game} The \emph{GHZ game} is a $3$-player nonlocal
game (see \Cref{def:Nonlocal-Games}) specified by:
\begin{enumerate}
\item the set of input and output alphabets $X_{i}=A_{i}=\{0,1\}$ for $i\in[3]$,
\item the input probability distribution $\mu$ on $X_{1}\times X_{2}\times X_{3}$
where 
\[
\mu(x,y,z)=\frac{1}{4}\delta_{x\oplus y\oplus z,1},
\]
\item the predicate $\pred:\bigtimes_{i}(X_{i}\times A_{i})\to\{0,1\}$
where 
\[
\pred(a,b,c|x,y,z)=\delta_{a\oplus b\oplus c,xyz\oplus1}.
\]
\end{enumerate}
\end{defn}

\branchcolor{darkgray}{Another example of a nonlocal game is the \emph{Mermin-Peres magic
square game}, which is played between 2 players. The ``magic square''
refers to a 3x3 grid, where rows and columns are indexed by elements
in $\{0,1,2\}$.
\begin{itemize}
\item In the interaction, the referee samples trits $x,y\in\{0,1,2\}$ uniformly
at random and sends $x$ to Player 1 and $y$ to Player 2. 
\item Player 1 is supposed to output bits corresponding to row $x$, i.e.
$a_{0},a_{1},a_{2}$ such that $a_{0}\oplus a_{1}\oplus a_{2}=0$,
i.e. they have even parity. 
\item Player 2 is supposed to output bits corresponding to column $y$,
i.e. $b_{0},b_{1},b_{2}$ such that the $b_{0}\oplus b_{1}\oplus b_{2}=1$,
i.e. they have odd parity. 
\item The players win if $a_{x}=b_{y}$ holds true (i.e. the predicate is
true).
\end{itemize}
When the players are classical, they can agree on a 3x3 grid before
the interaction begins. Note that the sum of the row-parities is 0
and the sum of the column-parities is 1 (module 2), which means that
no classical assignment fully satisfies the parity constraints placed
on the outputs while still satisfying the predicate. Quantumly, however,
the players can satisfy the predicate with certainty.}
\begin{defn}[The Magic Square Game]
\label{def:Magic-Square-Game} The \emph{Mermin-Peres magic square
}game, or simply the \emph{magic square game}, is a $2$-player nonlocal
game (see \Cref{def:Nonlocal-Games}) specified by:
\begin{enumerate}
\item the set of input alphabets $X_{i}=\{0,1,2\}$ for $i\in[2]$, and
the set of output alphabets
\begin{align*}
A_{1} & :=\{(a_{0},a_{1},a_{2})\in\{0,1\}^{3}|a_{0}\oplus a_{1}\oplus a_{2}=0\},\\
A_{2} & :=\{(b_{0},b_{1},b_{2})\in\{0,1\}^{3}|b_{0}\oplus b_{1}\oplus b_{2}=1\},
\end{align*}
\item the input probability distribution $\mu$ on $X_{1}\times X_{2}$
where, for all $x\in X_{1},y\in X_{2}$,
\[
\mu(x,y)=\frac{1}{9},
\]
\item the predicate $\pred:\bigtimes_{i}(X_{i}\times A_{i})\to\{0,1\}$
where
\[
\pred((a_{0},a_{1},a_{2}),(b_{0},b_{1},b_{2})|x,y)=\delta_{a_{y},b_{x}}
\]
for $(a_{0},a_{1},a_{2})\in A_{1},(b_{0},b_{1},b_{2})\in A_{2},x\in X_{1},y\in X_{2}$.
\end{enumerate}
\end{defn}

\subsubsection{Strategies \& Correlations}

\branchcolor{darkgray}{Let us start with defining the simplest class of correlations: classical
correlations.
\begin{itemize}
\item Going back to the two-player example, the most general classical strategy
one can think of (at least what has been considered so far in the
literature) is to have both players agree on a shared string before
the experiment starts. Or, the players can sample this string from
some distribution they agree on.
\item When the game starts, the players use this shared string, and their
respective questions, to produce an answer according to some arbitrary
distribution.
\end{itemize}
This is formalised as follows.}
\begin{defn}[Classical Strategies \& Correlations $\cal C_{c}$]
\label{def:Classical-Correlations} Let $(X_{i},A_{i})_{i}$ be as
in \Cref{def:Nonlocal-Games}. Then a \emph{classical correlation}
is specified using 
\begin{enumerate}
\item a probability distribution over a finite set $\Lambda$ denoted by
$\Pr(\lambda)$ for $\lambda\in\Lambda$, 
\item a conditional probability distribution for each party $\Pr(a_{i}|x_{i}\lambda)$,
\end{enumerate}
that in turn specify $p(\veb a|\veb x):=\sum_{\lambda}\left(\prod_{i}\Pr(a_{i}|x_{i}\lambda)\right)\ \Pr(\lambda).$
The set of all such conditional distributions $p(\veb a|\veb x)$
is denoted by $\cal C_{c}$.

\branchcolor{darkgray}{\begin{itemize}
\item In the bipartite case, this becomes $p(\veb a|\veb x)=\sum_{\lambda}\prob(a_{1}|x_{1}\lambda)\prob(a_{2}|x_{2}\lambda)\prob(\lambda)$. 
\item In the quantum case, shared entanglement generalises the role of shared
randomness, i.e. the two players are allowed to share an arbitrary
bipartite state $\left|\psi\right\rangle _{AB}$ and their most general
strategy then can be written as performing local measurements on their
respective systems.
\item Subtleties already arise at this point:
\begin{itemize}
\item Can the Hilbert space be infinite dimensional or not? Does it make
a difference?
\item One could also model non-communicating players by simply constraining
their operators to being commuting. Does this make a difference?
\item Perhaps these are all the same up to some closure?
\end{itemize}
\item This problem, that constitutes variants of Tsirelsen's problems, has
been studied extensively and we informally write the corresponding
sets of correlations and mention the known relations between them.
\end{itemize}

We now define all of these correlations formally.}
\end{defn}

\begin{notation}
Let $\cal H$ be a Hilbert space and $A_{i},X_{i}$ be alphabets for
$i\in[k]$. Then, if say 
\[
\bigg\{ M_{x_{i}}:=\{M_{a_{i}|x_{i}}:a_{i}\in A_{i}\}\bigg\}_{x_{i}\in X_{i}}
\]
 are projective measurements (PVMs) over $\cal H$, we write them
as $\left\{ M_{a_{i}|x_{i}}:a_{i}\in A_{i}\right\} _{x_{i}\in X_{i}}$
in short.
\end{notation}

\begin{defn}[Tensor Product Strategies \& Correlations ($\cal C_{q},\cal C_{qs},\cal C_{qa}$)]
\label{def:TP-Correlations} Let $(X_{i},A_{i})$ be as in \Cref{def:Nonlocal-Games}.
Then, a \emph{tensor product strategy} is specified by
\begin{enumerate}
\item Hilbert spaces $\cal H_{i}$,
\item a pure quantum state $\left|\psi\right\rangle $ on $\otimes_{i}\cal H_{i}$,
and 
\item for each $i$, PVMs $\left\{ M_{a_{i}|x_{i}}:a_{i}\in A_{i}\right\} _{x_{i}\in X_{i}}$
acting on $\cal H_{i}$.
\end{enumerate}
The corresponding correlation is given by 
\[
p(\veb a|\veb x):=\left\langle \psi\right|M_{a_{1}|x_{1}}\otimes\dots\otimes M_{a_{k}|x_{k}}\left|\psi\right\rangle .
\]
The set of all such correlations is denoted by
\begin{itemize}
\item $\cal C_{q}$ when all the $\cal H_{i}$'s are finite dimensional,
and
\item $\cal C_{qs}$ when $\cal H_{i}$'s may even be infinite dimensional.
\end{itemize}
$\cal C_{qa}$ is defined to be the closure of $\cal C_{qs}$. 
\end{defn}

\branchcolor{darkgray}{Here, the strategy uses a pure state and PVMs without loss of generality,
as one can always purify a state and the measurements to get these. 

Let us recall the GHZ game from \Cref{def:GHZ-Game}. One can verify
that no classical strategy wins the game with probability better than
$0.75$, while there is a quantum strategy, involving the GHZ state
$\frac{1}{\sqrt{2}}\left(\left|000\right\rangle +\left|111\right\rangle \right)$
and the observables $XXX,XYY,YXY,YYX$, using which the players win
with certainty (i.e. probability $1$).

As for the magic square game from \Cref{def:Magic-Square-Game}, two
classical players cannot win with probability more than $8/9$. However,
two quantum players can share 2 Bell pairs and use Pauli observables
to win with certainty.}
\begin{note}
The fact that the GHZ game (from \Cref{def:GHZ-Game}) and the magic
square game (from \Cref{def:Magic-Square-Game}) both involve quantum
tensor product strategies that win the game with certainty will be
crucial in the device-independent protocols we analyse.
\end{note}

\branchcolor{darkgray}{It remains to define the infamous $\cal C_{qc}$ set.}
\begin{defn}[Quantum Commuting Operator Strategies \& Correlations $\cal C_{qc}$]
\label{def:Commuting-Correlations} Let $(X_{i},A_{i})$ be as in
\Cref{def:Nonlocal-Games}. Then, a \emph{quantum commuting operator
strategy} is specified by 
\begin{enumerate}
\item a Hilbert space $\cal H$,
\item a pure quantum state $\left|\psi\right\rangle $ on $\cal H$, and
\item for each $i$, PVMs $\left\{ M^{(i)}_{a_{i}|x_{i}}:a_{i}\in A_{i}\right\} _{x_{i}\in X_{i}}$
acting on $\cal H$ that satisfy 
\[
[M^{(i)}_{a_{i}|x_{i}},M^{(i)}_{a_{j}|x_{j}}]=0
\]
 for all $i\neq j$.
\end{enumerate}
The corresponding correlation is given by 
\[
p(\veb a|\veb x):=\left\langle \psi\right|M^{(i)}_{a_{1}|x_{1}}\dots M^{(i)}_{a_{k}|x_{k}}\left|\psi\right\rangle .
\]
The set of all such correlations is defined to be $\cal C_{qc}$. 

\end{defn}

\begin{notation}
\label{nota:Meas-drop-superscript}When no confusion arises, we slightly
abuse the notation and drop the superscript and write $M_{a_{i}|x_{i}}$
instead of $M^{(i)}_{a_{i}|x_{i}}$.
\end{notation}

\subsubsection{$C^{*}$-Algebras, Commuting Algebraic Strategies and Correlations\label{subsec:-Algebras--Commuting-Algebraic}}

\branchcolor{darkgray}{Just as a quantum strategy consists of Hilbert spaces, operators on
these spaces and a state, one can define such strategies a bit more
generally in terms of what are called algebraic strategies. Before
we define these, we give the necessary background on $C^{*}$-algebras.
}
\begin{itemize}
\item \textbf{Banach space.} Let $\cal S:=(V,\|\cdot\|)$ be a normed vector
space over $\mathbb{C}$. If $V$ is complete, that is every Cauchy
sequence on it converges in $V$, then $\cal S$ is called a \emph{Banach
space}. 
\item \textbf{Banach Algebra.} A Banach space $\cal S$ (as above) forms
a \emph{Banach algebra} $\Alg'$ if $\Alg'$ additionally specifies
a multiplication map from $V\times V$ to $V$ that is (i) associative,
i.e. $(\mathfrak{a}\mathfrak{b})\mathfrak{c}=\mathfrak{a}(\mathfrak{b}\mathfrak{c})$,
(ii) distributive with respect to scalar multiplication and vector
addition, i.e. $(\lambda\mathfrak{a})\mathfrak{b}=\lambda(\mathfrak{ab}),\mathfrak{a}(\lambda\mathfrak{b})=\lambda(\mathfrak{ab})$
and $\mathfrak{a}(\mathfrak{b}+\mathfrak{c})=\mathfrak{a}\mathfrak{b}+\mathfrak{a}\mathfrak{c},(\mathfrak{a}+\mathfrak{b})\mathfrak{c}=\mathfrak{a}\mathfrak{c}+\mathfrak{b}\mathfrak{c}$,
and (iii) submultiplicative, i.e. $\|\mathfrak{a}\mathfrak{b}\|\leq\|\mathfrak{a}\|\|\mathfrak{b}\|$
for all $\mathfrak{a},\mathfrak{b},\mathfrak{c}\in V$ and $\lambda\in\mathbb{C}$.
If a Banach algebra $\cal S$ has an identity element $\mathfrak{1}$
(i.e. $\mathfrak{1}\mathfrak{a}=\mathfrak{a}\mathfrak{1}=\mathfrak{a}$
for all $\mathfrak{a}\in V$) and $\|\mathfrak{1}\|=1$, then it is
said to be \emph{unital}.
\item \textbf{Involution.} Let $\Alg'$ be a Banach algebra (as above).
Then, an \emph{involution} is defined to be the operation that takes
an element $\mathfrak{a}\in V$ and maps it to $\mathfrak{a}^{*}\in V$
such that it is: (i) conjugate linear, i.e. $(\mathfrak{a}+\lambda\mathfrak{b})^{*}=\mathfrak{a}^{*}+\bar{\lambda}\mathfrak{b}^{*}$,
(ii) anti-multiplicative, i.e. $(\mathfrak{a}\mathfrak{b})^{*}=\mathfrak{b}^{*}\mathfrak{a}^{*}$,
and (iii) involutive, i.e. $(\mathfrak{a}^{*})^{*}=\mathfrak{a}$. 
\end{itemize}
To avoid notational clutter, we use $\mathfrak{a}\in\Alg'$ to denote
an element $\mathfrak{a}\in V$ in the vector space associated with
the algebra. 

\branchcolor{darkgray}{With these notions in place, we can now define $C^{*}$-algebras. }

\begin{defn}[(Unital) $C^{*}$-Algebras \& States]
\label{def:CStar-Algebras} A \emph{$C^{*}$-algebra} $\Alg$ is
a Banach algebra $\Alg'$  together with an involution ($*:\mathfrak{a}\mapsto\mathfrak{a}^{*}$
for $\mathfrak{a}\in\Alg$) that satisfies the $C^{*}$-identity,
$\|\mathfrak{a}\mathfrak{a}^{*}\|=\|\mathfrak{a}\|^{2}$ for all $\mathfrak{a}\in\Alg$.
A $C^{*}$-algebra $\Alg$ is said to be \emph{unital} if its underlying
Banach algebra $\Alg'$ is unital.

A \emph{state} on a $C^{*}$-algebra $\Alg$ is a linear functional
$\phi:\Alg\to\mathbb{C}$ that is: (i) positive: $\phi(\mathfrak{a}^{*}\mathfrak{a})\geq0$
for all $\mathfrak{a}\in\Alg$, and (ii) satisfies normalisation:
$\phi(\mathfrak{1})=1$.
\end{defn}

\branchcolor{darkgray}{All $C^{*}$-algebras we use are taken to be unital. We can now define
algebraic strategies for non-local games. Below, we have $\mathfrak{f}^{(i)}_{a_{i}|x_{i}}$
play the role of $M^{(i)}_{a_{i}|x_{i}}$ and use \Cref{nota:Meas-drop-superscript}
as before and drop the superscript for brevity. }
\begin{defn}[Commuting Algebraic Strategies \& Correlations $\cal C_{\alg}$]
\label{def:Alg-Strat-NL-Games} Let $(X_{i},A_{i})$ be as in \Cref{def:Nonlocal-Games}.
A \emph{commuting algebraic strategy} is specified by $(\Alg,\phi)$
where $\Alg$ is a $C^{*}$ algebra, whose elements are \emph{generated}
by
\[
\mathscr{F}:=\bigcup_{i}\left\{ \mathfrak{f}_{a_{i}|x_{i}}:a_{i}\in A_{i},x_{i}\in X_{i}\right\} \cup\{\mathfrak{1}\}
\]
subject to the \emph{relations} $R$: for each $i\in[k]$
\begin{enumerate}
\item $\mathfrak{f}_{a_{i}|x_{i}}=\mathfrak{f}^{*}_{a_{i}|x_{i}}$\hfill{}(self-adjointness),
\item $\mathfrak{f}_{a_{i}|x_{i}}\mathfrak{f}_{a'_{i}|x_{i}}=\delta_{a_{i},a_{i}'}\mathfrak{f}_{a_{i}|x_{i}}$\hfill{}(orthogonality),
\item $\sum_{a_{i}}\mathfrak{f}_{a_{i}|x_{i}}=\mathfrak{1}$\hspace*{\fill}(normalisation),
\item for all distinct $i,j\in[k]$,\hspace*{\fill}(commutation relations),
\[
[\mathfrak{f}_{a_{i}|x_{i}},\mathfrak{f}_{a_{j}|x_{j}}]=0,
\]
\end{enumerate}
and $\phi:\Alg\to\mathbb{C}$ is a state. The corresponding correlation
is given by $p(\veb a|\veb x):=\phi(\mathfrak{f}_{a_{1}|x_{1}}\dots\mathfrak{f}_{a_{k}|x_{k}})$
and the set of all such correlations is denoted by $\cal C_{\alg}$.
\end{defn}

\branchcolor{darkgray}{Note how since $\phi$ is a state, we have $\phi(\mathfrak{a}^{*}\mathfrak{a})\geq0$
for all $\mathfrak{a}\in\Alg$ and $\phi(\mathfrak{1})=1$, which
gives us a valid probability distribution $p$. With the various strategies
and correlations defined, we now define the corresponding values of
a nonlocal game. }
\begin{defn}[Values of a Nonlocal Game $\omega_{c},\omega_{qs},\omega_{qc},\omega_{\alg}$.]
 \label{def:Values-of-the-Game} Let $\mathsf{type}\in\{c,\qs,\qc,\alg\}$,
$\cal G$ be a non-local game and $\cal C_{c},\cal C_{\qs},\cal C_{\qc},\cal C_{\alg}$
be the corresponding classical, quantum spatial, quantum commuting,
and algebraic correlations. Then, the \emph{value of the game} $\cal G$
is defined as
\[
\omega_{\mathsf{type}}:=\sup_{p\in\cal C_{\mathsf{type}}}\omega(\cal G,p).
\]
\end{defn}

\begin{lem}[Upper bounding the quantum commuting value; $\omega_{\qc}\le\omega_{\alg}$]
\label{lem:Upper-Bounds-on-Wqc-NL-Games} Let $(X_{i},A_{i})$ be
as in \Cref{def:Nonlocal-Games}. Then, the correlations produced
by a quantum commuting strategy can be produced by a commuting algebraic
strategy, i.e. $C_{\qc}\subseteq C_{\alg}$, which implies $\omega_{\qc}\le\omega_{\alg}$.
\end{lem}

\branchcolor{blue}{\begin{proof}
It suffices to show that for every quantum commuting operator strategy,
there is an commuting algebraic strategy with the same correlation.
Concretely, given a quantum commuting operator strategy $(\ket{\psi},\{M_{a_{i}|x_{i}}\})$
on a Hilbert space, define the set of generators 
\[
\mathscr{F}:=\{\fk f_{a_{i}|x_{i}}:a_{i}\in A_{i},x_{i}\in X_{i}\}\cup\{\fk 1\}
\]
where $\fk f_{a_{i}|x_{i}}:=M_{a_{i}|x_{i}}$. The relations $R$
in \Cref{def:Alg-Strat-NL-Games} are directly satisfied as $M_{a_{i}|x_{i}}$
come from projective measurements, which gives us the $C^{*}$-algebra
$\Alg\subseteq\cal B(\cal H)$ generated by $\mathscr{F}$ that satisfies
relations in $R$. To construct the state $\phi:\Alg\to\mathbb{C}$,
define $\phi(\cdot):=\bra{\psi}(\cdot)\ket{\psi}$. The set of correlations
produced by this algebraic strategy is the same as that produced by
the quantum commuting one, i.e.
\[
p(\veb a|\veb x)=\left\langle \psi\right|M^{(i)}_{a_{1}|x_{1}}\dots M^{(i)}_{a_{k}|x_{k}}\left|\psi\right\rangle =\phi(\mathfrak{f}_{a_{1}|x_{1}}\dots\mathfrak{f}_{a_{k}|x_{k}}).
\]
\end{proof}

}

\branchcolor{darkgray}{For readers familiar with the GNS construction: it turns out that
the converse also holds true. That is, for any commuting algebraic
strategy for a nonlocal game, one can construct a quantum commuting
operator strategy which achieves the same correlation. That is, the
commuting algebraic value of a nonlocal game is the same as its quantum
commuting value.}

\subsection{The NPA Hierarchy\label{subsec:The-NPA-Hierarchy}}

\subsubsection{NPA Hierarchy for any $C^{*}$ Algebra}

\branchcolor{darkgray}{In general, since quantum correlations involve states and measurements,
it is not always possible to pose the maximum value attained in nonlocal
games in terms of a convex optimisation problem. For this reason,
we use the NPA hierarchy, introduced by Navascués, Pironio, and Acín
(in the context of quantum information), which involves a hierarchy
of increasingly tight SDP relaxations which converge to the quantum
commuting value of the given nonlocal game. The hierarchy itself can
be defined more generally using $C^{*}$-algebras.
\begin{itemize}
\item The idea behind the NPA hierarchy is to start with a $C^{*}$-algebra
that is generated by letters in a generator set $\mathscr{F}$ that
is subject to certain relations in a set $R$. 
\item Then, for level $\ell$ in the hierarchy, one can define the word
set $\cal W^{(\ell)}$ which consists of all monomials generated using
$\mathscr{F}$ that have degree at most $\ell$. 
\item With this word set, we can express a certain objective function $\obj$
as a linear combination of words from this word set (with real coefficients). 
\item It may be that for certain kinds of objective functions, there are
terms that involve monomials with degree larger than $\ell$, which
means that depending on the problem instance, the level at which the
objective function is expressible by words in the word set may vary. 
\item Here we take the smallest level with which one can define the required
objective function to be $\ell'$. This gives us the SDP hierarchy
for all levels $\ell\geq\ell'$.
\end{itemize}
}
\begin{defn}[NPA Hierarchy]
 \label{def:The-NPA-Hierarchy} Let $\Alg$ be a $C^{*}$-algebra
generated by $\mathscr{F}=\{\mathfrak{f}_{1},\mathfrak{f}_{2}\dots\mathfrak{f}_{q}\}$
that satisfies relations in a set $R$. For each level $\ell\in\mathbb{Z}^{+}$,
define the \emph{word set} to be the set of monomials generated by
letters in $\mathscr{F}$ of degree at most $\ell$, i.e. 
\[
\cal W^{(\ell)}:=\left\{ \mathfrak{m}_{1}\mathfrak{m}_{2}\dots\mathfrak{m}_{d}|1\le d\le\ell,\mathfrak{m}_{i}\in\mathscr{F}\right\} \cup\{\mathfrak{1}\}\subseteq\Alg,
\]
and let $\Gamma^{(\ell)}$ be a $\left|\cal W^{(\ell)}\right|\times\left|\cal W^{(\ell)}\right|$
matrix over $\mathbb{C}$, whose entries are indexed by $\cal W^{(\ell)}$.
Let $\obj:=\sum_{\mathfrak{a}\in\cal W^{(\ell')}}\beta_{\mathfrak{a}}\Gamma^{(\ell)}_{\mathfrak{1},a}$
be a linear function on $\Gamma^{(\ell)}$, specified by $\beta_{\mathfrak{a}}\in\mathbb{R}$
for some fixed $\ell'\in\mathbb{Z}^{+}$. Then, for every $\ell\ge\ell'$,
the NPA Hierarchy of level $\ell$, for $\obj$ is given by 
\begin{align}
\max_{\Gamma^{(\ell)}}\obj(\Gamma^{(\ell)})\nonumber \\
\text{s.t.}\label{eq:constraintsForSDP}\\
\Gamma^{(\ell)}\succeq0 &  & \text{(PSD)}\nonumber \\
\Gamma^{(\ell)}_{\mathfrak{1},\mathfrak{1}}=1 &  & \text{(Normalisation)}\nonumber \\
\Gamma^{(\ell)}_{\mathfrak{b},\mathfrak{c}}=\Gamma^{(\ell)}_{\mathfrak{b}',\mathfrak{c}'} & \text{ whenever }\mathfrak{b}^{*}\mathfrak{c}=\mathfrak{b}^{\prime*}\mathfrak{c}'. & \text{(Hankel Conditions)}\nonumber 
\end{align}
A matrix $\Gamma^{(\ell)}$ satisfying the constraints above is also
referred to as a \emph{moment matrix }at level $\ell$. 
\end{defn}

\branchcolor{darkgray}{When a set is compact, one can replace supremum over the set with
maximum (i.e. the superemum can be achieved using an element in the
set). To this end, we note the following.}

\branchcolor{darkgray}{Let us immediately make use of this in the following observation.}
\begin{thm}[Essentially NPA]
\label{thm:Essentially-NPA} Let $\Alg$ be a $C^{*}$-algebra and
$\beta_{\mathfrak{a}}\in\mathbb{R}$ for each $\mathfrak{a}\in\cal W^{(\ell')}$.
Then, it holds that for every $\ell\ge\ell'$, 
\begin{equation}
\sup_{\phi}\sum_{\mathfrak{a}\in\cal W^{(\ell')}}\beta_{\mathfrak{a}}\phi(\mathfrak{a})\le\max_{\Gamma^{(\ell)}}\sum_{\mathfrak{a}\in\cal W^{(\ell')}}\beta_{\mathfrak{a}}\Gamma^{(\ell)}_{\mathfrak{1},\mathfrak{a}}\label{eq:essentially-npa}
\end{equation}
 subject to the constraints in \Cref{eq:constraintsForSDP}. 
\end{thm}

\branchcolor{blue}{\begin{proof}
We will show that for every $\phi$, there is a $\Gamma^{(\ell)}$
such that $\sum_{\mathfrak{a}\in\cal W^{(\ell')}}\beta_{\mathfrak{a}}\phi(\mathfrak{a})=\sum_{\mathfrak{a}\in\cal W^{(\ell')}}\beta_{\mathfrak{a}}\Gamma^{(\ell)}_{\mathfrak{1},\mathfrak{a}}$.
Taking supremum, one obtains \Cref{eq:essentially-npa}. 

For any state $\phi:\Alg\to\mathbb{C}$ and $\ell\geq\ell'$, define
the matrix $\Gamma^{(\ell)}$ with elements $\Gamma^{(\ell)}_{\mathfrak{b},\fk c}:=\phi(\fk b^{*}\fk c)$.
Then to show that \Cref{eq:essentially-npa} holds, it is sufficient
to show that $\Gamma^{(l)}$ is a valid moment matrix. From \Cref{lem:GramInfiinte}
we know that $\Gamma^{(\ell)}\succeq0$. Since $\phi$ is a state
on $\Alg$, normalisation also holds, i.e. $\Gamma^{(\ell)}_{\mathfrak{1},\mathfrak{1}}=\phi(\mathfrak{1})=1$.
Finally, the Hankel conditions also follow as for $\mathfrak{b},\mathfrak{b}',\mathfrak{c},\mathfrak{c}'\in\cal W^{(\ell)}$,
when $\mathfrak{b}^{*}\mathfrak{c}=\mathfrak{b}'^{*}\mathfrak{c}'$,
we have $\Gamma^{(\ell)}_{\mathfrak{b},\mathfrak{c}}=\phi(\mathfrak{b}^{*}\mathfrak{c})=\phi(\mathfrak{b}'^{*}\mathfrak{c}')=\Gamma^{(\ell)}_{\mathfrak{b}',\mathfrak{c'}}$.
\end{proof}

}
\begin{lem}
\label{lem:GramInfiinte}Let $\Alg$ be a $C^{*}$ algebra, $\phi:\Alg\to\mathbb{C}$
be a state and $\cal W^{(\ell)}$ be as in \Cref{def:The-NPA-Hierarchy}.
Let $\Gamma_{i,j}:=\phi(\fk a^{*}_{i}\fk a_{j})$ where $\{\fk a_{1},\dots\fk a_{n}\}:=\cal W^{(\ell)}$
for some $n\in\mathbb{Z}^{+}$. Then $\Gamma\in\mathbb{C}^{n\times n}$
is PSD, i.e. $\Gamma\succeq0$. 
\end{lem}

\branchcolor{blue}{\begin{proof}
Let $\left|0\right\rangle ,\dots,\left|n-1\right\rangle \in\mathbb{C}^{n}$
denote the standard basis vectors. Then, one can write $\Gamma=\sum_{ij}\left|i\right\rangle \left\langle j\right|\phi(\fk a^{*}_{i}\fk a_{j})$.
Note that $\Gamma\succeq0\iff\left\langle v\right|\Gamma\left|v\right\rangle \ge0$
for all vectors $\left|v\right\rangle \in\mathbb{C}^{n}$. Let $\ket v=\sum_{i}\alpha_{i}\ket i$
be an arbitrary vector in $\mathbb{C}^{n}$. Then, 
\begin{align*}
\bra v\Gamma\ket v & =\sum_{i,j}\alpha^{*}_{i}\alpha_{j}\phi(\mathfrak{a}^{*}_{i}\fk{a_{j}}) & \because\{\ket i_{i=0.\dots,n-1}\}\text{ is orthonormal}\\
 & =\phi\Bigg(\underbrace{\Big(\sum_{i}\alpha_{i}\fk a_{i}\Big)^{*}}_{\fk b^{*}}\underbrace{\Big(\sum_{j}\alpha_{j}\fk a_{j}}_{\fk b}\Big)\Bigg) & \because\text{by linearity of \ensuremath{\phi}}\\
 & \ge0 & \because\phi\text{ is a state.}.
\end{align*}
\end{proof}

}

\subsubsection{NPA Hierarchy for non-local games}

\branchcolor{darkgray}{As an example, let us see how one can write the NPA hierarchy for
non-local games. }
\begin{example}
Let $\cal G$ be any nonlocal game (see \Cref{def:Nonlocal-Games})
with alphabets $(X_{i},A_{i})$. Then, define a $C^{*}$-algebra $\Alg$,
whose elements are generated by $\mathscr{F}:=\bigcup_{i}\left\{ \mathfrak{f}_{a_{i}|x_{i}}:a_{i}\in A_{i},x_{i}\in X_{i}\right\} \cup\{\mathfrak{1}\}$
subject to the relations in \Cref{def:Alg-Strat-NL-Games}. {[}{*}{*}fix
env{*}{]}
\end{example}

As an example, one can take a $C^{*}$-algebra $\Alg$, whose elements
are generated by $\mathscr{F}:=\bigcup_{i}\left\{ \mathfrak{f}_{a_{i}|x_{i}}:a_{i}\in A_{i},x_{i}\in X_{i}\right\} \cup\{\mathfrak{1}\}$
subject to the relations in \Cref{def:Alg-Strat-NL-Games}. Then,
for any nonlocal game $\cal G$ with alphabets $(X_{i},A_{i})$, and
value of the game $\omega(\cal G,p)=\sum_{i,x_{i},a_{i}}\beta_{\veb a|\veb x}p(\veb a|\veb x)$,
one can define the NPA hierarchy using moment matrices indexed by
words in the word set generated using $\mathscr{F}$, and with the
objective function 
\[
\omega^{(\ell)}_{\NPA}(\cal G):=\max_{\Gamma^{(\ell)}}\sum_{i,x_{i},a_{i}}\beta_{\veb a|\veb x}\Gamma_{\mathfrak{1},\mathfrak{f}_{a_{1}|x_{1}}\dots\mathfrak{f}_{a_{k}|x_{k}}}.
\]

Then, from \Cref{thm:Essentially-NPA} we get that the value of any
algebraic strategy $\omega(\cal G,p)$ that produces a correlation
$p$ is always upper bounded by $\omega^{(\ell)}_{\NPA}(\cal G)$. 

\branchcolor{darkgray}{Moreover, in the limit, $\lim_{l\to\infty}\omega^{(\ell)}_{\NPA}(\cal G)$
is equal to the algebraic value of the nonlocal game. What is useful
about the NPA hierarchy is that for each level $\ell\geq\ell'$, \Cref{eq:constraintsForSDP}
gives us an SDP which can be solved to get upper bounds on the value
of the nonlocal game.}

\subsection{Two-Party Protocols\label{subsec:Two-Party-Protocols}}

\branchcolor{darkgray}{\begin{itemize}
\item There are mutually distrustful parties, that nonetheless, want to
compute something jointly. 
\begin{itemize}
\item A canonical example is the millionaire's problem---there are a group
of $n$ millionaires who do not wish to reveal their net worth but
still wish to find out who is the richest. In this case, one can imagine
that each party has input $x_{i}$ that encodes their net-worth and
they wish to jointly compute $f(x_{1},\dots x_{n}):=\mathsf{argmax}_{i\in[n]}x_{i}$. 
\item The function $f$ can be more general and the security requirement
is often that no malicious party should be able to learn anything
about the other party's inputs, beyond what is revealed by the function
evaluation. 
\end{itemize}
\item For us, it would help to recall two specific 2-party primitives (i.e.
$f$s that typically serve as building blocks in more involved cryptographic
constructions). 
\begin{itemize}
\item We look at (weak) coin flipping and oblivious transfer to illustrate
how security for such protocols may be formalised.\footnote{We stress that here, we do not consider the more composable notion
of security---which is goes through the simulation formalism. This
stronger notion allows one to ensure that when the primitive is executed
in conjunction with other cryptographic primitives, the security notion
extends in the expected sense.}
\item Coin flipping: Two remote parties, Alice and Bob wish to agree on
a uniform random bit (starting with no pre-shared correlations).
\begin{itemize}
\item Clearly, if the parties trusted each other, Alice could simply sample
a uniform bit (or coin) $b\leftarrow\{0,1\}$ and send it to Bob. 
\item However, we are in the mutually distrustful setting. So we need to
be clear about what notion of security we want first. We require the
following. 
\begin{itemize}
\item \emph{Correctness.} When Alice and Bob both follow the protocol, then
they agree on the outcome $b$ and $b$ is uniform. 
\item \emph{$(p^{*}_{A},p^{*}_{B})$-Security.} When Alice is honest, Bob
cannot sway her outcome to being any specific value, with probability
more than $p^{*}_{A}$. Similarly when Bob is honest, Alice cannot
sway Bob's outcome with probability more than $p^{*}_{B}$.
\end{itemize}
\item A few remarks are in order.
\begin{itemize}
\item If one can show that for a protocol, $p^{*}_{A}=p^{*}_{B}=1/2$, then
we have a perfectly secure coin flipping protocol.
\item Depending on the context, it may be perfectly reasonable to consider
protocols with $\epsilon$ \emph{bias}, i.e. $p^{*}_{A}\le1/2+\epsilon$
and $p^{*}_{B}\le1/2+\epsilon$. 
\item Of course, we have not specified the power the malicious parties---for
instance, if they are computationally bounded, then there are standard
constructions for realising coin flipping with $\epsilon$ being a
negligible function. 
\end{itemize}
\item In this work: 
\begin{itemize}
\item We focus on information theoretic security---and in fact, we work
in the device independent model. 
\item We work on a simpler problem, called \emph{weak}\textcolor{gray}{{}
coin flipping where, we assume that each party has opposite preferences
(e.g. Alice wants heads and Bob wants tails) and these preferences
are known to both parties, prior to the start of the protocol. }
\end{itemize}
\item Before moving on to oblivious transfer, we formally state the weak
coin flipping problem. 
\begin{itemize}
\item In the following, we will not explicitly state the model of interaction
and computation used by the parties (and adversaries). 
\item For instance, this could be entirely classical, with computationally
bounded parties/adversaries as we mentioned. Or it could be in the
device independent setting we describe later.
\end{itemize}
\end{itemize}
We use the following notation. 
\end{itemize}
\end{itemize}
}

Let $\cal X$ denote an interactive protocol between two parties $\cal A$
(Alice) and $\cal B$ (Bob). Denote by $(\mathsf{out}_{1},\mathsf{out}_{2})\leftarrow\left\langle \cal A,\cal B\right\rangle $
the event that $\cal X$ was executed and at the end of the interaction,
Alice output $\mathsf{out}_{1}$ and Bob output $\mathsf{out}_{2}$.

\branchcolor{darkgray}{Without loss of generality, for weak coin flipping we use outcome
$0$ to denote ``Alice wins'' and $1$ to denote ``Bob wins''.}
\begin{defn}[Weak Coin Flipping]
\label{def:WCF} We say that an interactive protocol $\cal X$ between
Alice and Bob performs \emph{weak coin flipping} with with soundness
$p^{*}_{A},p^{*}_{B}$ if the following holds:
\begin{enumerate}
\item \emph{Correctness.} When both Alice and Bob follow the protocol $\cal X$
(i.e. both are honest), then 
\[
\Pr[(c_{A},c_{B})\leftarrow\left\langle \cal A,\cal B\right\rangle ]=\begin{cases}
1/2 & c_{A}=c_{B}\\
0 & \text{otherwise}.
\end{cases}
\]
\item \emph{Security against malicious Alice.} Denote by 
\[
p^{*}_{A}(\cal X):=\sum_{c_{A}\in\{0,1\}}\max_{\cal A^{*}}\Pr[(c_{A},0)\leftarrow\left\langle \cal A^{*},\cal B\right\rangle ],
\]
 the probability with which a malicious Alice $\cal A^{*}$ can make
an honest Bob $\cal B$ (i.e. one that follows $\cal X$) output $0$. 
\item \emph{Security against malicious Bob.} Denote by 
\[
p^{*}_{B}(\cal X):=\sum_{c_{B}\in\{0,1\}}\max_{\cal B^{*}}\Pr[(1,c_{B})\leftarrow\left\langle \cal A,\cal B^{*}\right\rangle ],
\]
the probability with which a malicious Bob $\cal B^{*}$ can make
an honest Alice $\cal A$ (i.e. one that follows $\cal X$) output
$1$. 
\end{enumerate}
\end{defn}

\branchcolor{darkgray}{\begin{itemize}
\item In an ideal scenario, we want both Alice and Bob to win with half
probability each, which gives the trivial lower bound $p^{*}_{A}(\cal X),p^{*}_{B}(\cal X)\geq\frac{1}{2}$. 
\item To quantify how far away a protocol is from the ideal case, the term
\emph{bias }is used which is defined as: 
\[
\text{bias}(\cal X):=\max\{p^{*}_{A}(\cal X),p^{*}_{B}(\cal X)\}-1/2.
\]
\end{itemize}
}

\branchcolor{darkgray}{\begin{itemize}
\item Oblivious Transfer: There are two parties, Alice and Bob, who partake
in the protocol. We require the following. 
\begin{itemize}
\item Alice starts with a set of strings $s_{1},\dots,s_{k}$, and Bob starts
with an index $j\in[k]$. After the interaction we want the following
to hold:
\begin{itemize}
\item Bob should learn string $s_{j}$ but no other string $s_{i}$ where
$i\neq j$. 
\item Alice should not be able to learn the index $j$.
\end{itemize}
\end{itemize}
\item With only one of the above requirements, the interaction can be modelled
trivially. 
\item When $k=2$, we get 1-out-of-2 oblivious transfer. 
\item Under computational assumptions, there are standard constructions
for oblivious transfer. In this work, we consider a variant called
exclusive OR oblivious transfer (XOR-OT)---as this turns out to be
a more relevant notion when we consider information theoretic security
in the device independent setting later. 
\item In XOR-OT (introduced by \cite{Kundu2022deviceindependent}), the
parties do not receive any inputs. They simply produce correlated
outputs (in the same spirit as coin flipping). More concretely, in
XOR-OT. There are two parties Alice and Bob who interact to satisfy
the following requirements.\footnote{Note that for readers familiar with \cite{Kundu2022deviceindependent},
the interaction's output is given by $x_{i}$'s instead of $a_{i}$'s.
We stick to using $a_{i}$'s to stay consistent with the notation
used in \Cref{def:Nonlocal-Games} as in later sections we will see
how to do XOR-OT in the device independent setting using the magic
square game (as in \Cref{def:Magic-Square-Game}).}
\begin{itemize}
\item \emph{Correctness:} Alice outputs three bits $a_{0},a_{1},a_{2}$
uniformly constrained to $a_{2}:=a_{0}\oplus a_{1}$. Bob outputs
$(y,a_{y})$ where $y\in\{0,1,2\}$ is a uniform trit.
\item \emph{$(p^{*}_{A},p^{*}_{B})$-Soundness.} If Alice is malicious,
then she learns Bob's trit $y$ with probability at most $p^{*}_{A}$.
If Bob is malicious, he learns all three bits $a_{0},a_{1},a_{2}$
with probability at most $p^{*}_{B}$. 
\end{itemize}
\textcolor{gray}{}
\item A few remarks. 
\begin{itemize}
\item A malicious party is said to ``win'' in XOR-OT if it can output
the information it is trying to learn.
\item Given that a malicious Alice can simply guess the trit, she will win
with probability 1/3. We want a protocol that will bring us close
to this. 
\item Similarly, for malicious Bob, he can use the honest protocol to learn
one bit (say $a_{0}$) and simply guess $a_{1}$ (and compute $a_{2}:=a_{0}\oplus a_{1}$)---this
lets him win with probability at least half. 
\end{itemize}
\item As we did for weak coin flipping, we will formally describe this protocol
without explicitly stating the model of interaction (e.g. device independence)
in this section. 
\end{itemize}
}
\begin{defn}[XOR Oblivious Transfer]
\label{def:XOR-OT} We say that an interactive protocol $\cal X$
between Alice and Bob performs \emph{XOR oblivious transfer} with
soundness $p^{*}_{A},p^{*}_{B}$ if the following holds:
\begin{enumerate}
\item \emph{Correctness. }When Alice and Bob follow the protocol $\cal X$
(i.e. both are honest), then 
\[
p_{a_{0},a_{1},a_{2},y,a_{y}}:=\Pr[((a_{0},a_{1},a_{2}),(y,a'))\leftarrow\left\langle \cal A,\cal B\right\rangle ]=\begin{cases}
1 & a_{2}=a_{0}\oplus a_{1}\ \ \text{and}\ \ a'=a_{y}\\
0 & \text{otherwise}.
\end{cases}
\]
where the marginals satisfy 
\begin{enumerate}
\item $p_{a_{0},a_{1}}=1/4$ (i.e. $a_{0},a_{1},a_{2}$ are uniform, subject
to $a_{2}=a_{0}\oplus a_{1}$) and 
\item $p_{y}=1/3$ (i.e. $y$ is a uniform trit) for all $a_{0},a_{1}\in\{0,1\}$
and $y\in\{0,1,2\}$.
\end{enumerate}
\item \emph{Security against malicious Alice. }Denote by
\[
p^{*}_{A}(\cal X):=\max_{\cal A^{*}}\pr[(y,(y,a_{y}))\leftarrow\left\langle \cal A^{*},\cal B\right\rangle ]
\]
the probability with which a malicious Alice $\cal A^{*}$ correctly
guesses Bob's trit $y$.
\item \emph{Security against malicious Bob. }Denote by 
\[
p^{*}_{B}(\cal X)=\max_{\cal B^{*}}\pr[((a_{0},a_{1},a_{2}),(a_{0},a_{1},a_{2}))\leftarrow\left\langle \cal A,\cal B^{*}\right\rangle ]
\]
the probability with which a malicious Bob $\cal B^{*}$ can correctly
guess Alice's bits $(a_{0},a_{1},a_{2})$.
\end{enumerate}
\branchcolor{darkgray}{We end this discussion by clarifying what we mean by protocols in
the two-party setting. This would, of course, depend on the communication
and computation model used by the honest parties and the adversaries---and
also on the power one gives to the adversary. For us, the following
three settings are instructive. In all three, we place no computational
bounds on the adversary.\footnote{We also assume there is no (trusted) shared resource between the parties,
before the protocol begins. }
\begin{itemize}
\item Classical. The protocol is specified by two classical interactive
algorithms (that are designed to interact with each other). The interaction
involves the exchange of classical messages between the two parties.
An adversary is allowed to replace one of the parties with an arbitrary
classical interactive algorithm (still consistent with the interaction). 
\item Quantum. This is just the quantum analogue of the classical case---it
is specified by two quantum interactive algorithms (that are designed
to interact with each other). The interaction involves the exchange
of quantum messages between the two parties. An adversary is allowed
to replace one of the parties with an arbitrary interactive quantum
algorithm (still consistent with the interaction). 
\item Device Independent. This is the setting we describe in detail in the
following section. The idea here is that one trusts ones's classical
computation but not quantum. 
\end{itemize}
}
\end{defn}

\subsection{Device Independent Two-party protocols\label{subsec:Device-Independent-Two-party}}

\branchcolor{darkgray}{The rationale for device independence is that quantum devices are
still in their infancy and tend to be very sensitive to the environment.
Further, quantum mechanics itself imposes limitations on what one
can verify without changing the state of the system. It is thus, in
general, significantly harder to ensure that a quantum machine behaves
as it is claimed to. In the cryptographic context, one of the best
strategies is to fully mistrust the quantum device.

For our purposes here, it would help to first formalise what one means
by a quantum device and then return to the security notion associated
with device independent two-party protocols. Intuitively, a quantum
device essentially consists of spatially separable parts, that we
refer to as boxes. There is a quantum state shared between these boxes
that could potentially be entangled. ``Honest parties'' interact
with these boxes classically---they input a string and receive a
string as an output. Internally, the box performs a measurement, based
on the classical input, and returns the outcome it received. It helps
to formalise these boxes in terms of classical-quantum registers,
since this makes it very clear that one can exchange ``boxes''---one
simply exchanges them as one would qubits and bits. It also helps
clarify how a malicious party could modify the device; it can change
the state in these registers arbitrarily. 

}
\begin{defn}[Quantum Device]
\label{def:Devices-and-Boxes} Consider alphabets $X_{1},\dots X_{k},A_{1},\dots A_{k}$
for some $k\in\mathbb{Z}^{+}$. A quantum device (or simply device)
is specified by a state $\Psi$ on $k$ registers $\B{}_{1},\dots\B{}_{k}$
where each register (also referred to as a \emph{box}) $\B{}_{i}=\mathsf{S}_{i}\otimes\mathsf{H}_{i}$
where $\mathsf{S}_{i}$ is a classical register and $\mathsf{H}_{i}$
is a quantum register. The quantum registers across $\B{}_{1}\dots\B{}_{k}$
may contain an entangled state. The $i$th classical register contains
some canonical encoding of projective measurements $M_{x_{i}}:=\left\{ M_{a_{i}|x_{i}}\right\} _{a_{i}\in A_{i}}$
for each $x_{i}\in X_{i}$ that act on register $\mathsf{H}_{i}$.
Concretely, the quantum device is specified by $\Psi_{\B{}_{1}\dots\B{}_{k}}=\den{\Psi}_{\B{}_{1}\dots\B{}_{k}}$
where 
\[
\left|\Psi\right\rangle =\left(\bigotimes_{i\in[k]}\left|\desc(\{M_{x_{i}}\}_{x_{i}\in X_{i}})\right\rangle _{\mathsf{S}_{i}}\right)\otimes\left|\psi\right\rangle _{\mathsf{H}_{1}\dots\mathsf{H}_{k}}.
\]
Furthermore, we define the procedure $\MeasureBox(\B{}_{i},x_{i})$
to mean that the register $\mathsf{H}_{i}$ is measured using the
measurement $x_{i}$ described in register $\mathsf{S}_{i}$, to obtain
an outcome $a_{i}\in A_{i}$. 

\end{defn}

\branchcolor{darkgray}{We now informally describe what we mean by a device independent (DI)
two-party protocol and illustrate this using weak coin flipping and
XOR oblivious transfer protocols. 

In this work, a \emph{device independent two-party protocol} is specified
by a collection of quantum devices, and two interactive classical
algorithms where the interaction can involve the exchange of \emph{boxes}
(i.e. registers constituting the quantum device, as detailed above
in \Cref{def:Devices-and-Boxes}). Unlike the previous settings (where
we allowed no shared resource), here Alice and Bob may share boxes
constituting the \emph{same} quantum device. 

Other than this and how we restricted all the quantumness to these
``quantum devices'', everything else is quite similar to how we
defined quantum two-party protocols. The key difference is in how
the adversary corrupts the parties. 

The adversary is assumed to fully corrupt either Alice or Bob. Furthermore,
the adversary is allowed to arbitrarily prepare any of the quantum
devices before the protocol begins. Finally, as in the quantum case,
the corrupted party can be replaced by an arbitrary interactive quantum
algorithm (that is consistent with the honest party's interactions).

 Informally, in \Cref{def:WCF} of weak coin flipping, the protocol
$\cal X$ is described using quantum devices and classical algorithms
as explained above. When computing $p^{*}_{A}$, the adversary is
allowed to create the devices and control Alice's actions arbitrarily.
Similarly, when computing $p^{*}_{B}$, the adversary is allowed to
create the devices and control Bob's actions arbitrarily. This idea
extends to \Cref{def:XOR-OT} XOR-oblivious transfer as well. We now
review a few protocols for these primitives that we build upon in
this work. 

}
\begin{note}
We reserve the term \emph{players} for entities that play nonlocal
games, and the term \emph{parties} for Alice and Bob, that take part
in DI protocols.
\end{note}

\subsubsection{DI-WCF}

\branchcolor{darkgray}{We start with reviewing the relevant results from \cite{arora2024improving},
where they describe a device independent protocol for weak coin flipping
using the GHZ nonlocal game, introduce the idea of a \emph{self-testing
}phase, which helps reduce Bob's cheating probability, and also the
notion of abort-phobic compositions.}

\renewcommand{\thealgorithm}{W}
\begin{algorithm}[H]
\caption{\label{alg:Protocol-W} DI-WCF with the GHZ Game \cite{arora2024improving}}

Consider a tripartite quantum device (see \Cref{def:Devices-and-Boxes})
$(\B{}_{1},\B{}_{2},\B{}_{3})$ corresponding to the optimal quantum
strategy for the GHZ game (see \Cref{def:GHZ-Game}). Alice starts
with box $\B{}_{1}$, and Bob starts with two boxes $\B{}_{2},\B{}_{3}$,
from this device. 
\begin{enumerate}
\item Alice uniformly samples an input bit $x$ and queries her box to get
outcome $a$. She also uniformly samples a bit $r$, computes $s:=a\oplus x.r$,
and sends $s$ to Bob.
\item Bob uniformly samples a bit $g$ and sends it to Alice.
\item Alice sends $x$ to Bob, and both parties compute the coin $c:=x\oplus g$.
\item The losing party performs an additional test.
\begin{enumerate}
\item If $c=0$, then Bob tests Alice as follows:
\begin{enumerate}
\item Alice sends $a$ to Bob, who checks if $s=a$ or $s=a\oplus x$. If
not, then he aborts.
\item Bob samples bits $y,z$ uniformly, such that $x\oplus y\oplus z=1$,
and queries his boxes with them to obtain output bits $b,c$. If $a\oplus b\oplus c\neq x.y.z\oplus1$,
then he aborts.
\end{enumerate}
\item \label{enu:Protocol-W-Alice-Test}If $c=1$, then Alice tests Bob
as follows:
\begin{enumerate}
\item Alice uniformly samples bits $y,z$ such that $x\oplus y\oplus z=1$,
and sends them to Bob, who queries his boxes with them. Bob sends
the output bits $b,c$ to Alice.
\item Alice aborts if $a\oplus b\oplus c\neq x.y.z\oplus1$.
\end{enumerate}
\end{enumerate}
\item If neither Alice nor Bob abort, then both accept the value of the
coin $c$ as the outcome of the protocol.
\end{enumerate}
\end{algorithm}

In \Cref{alg:Protocol-W}, Alice starts with one box, and Bob starts
with two boxes. The idea is that in the honest case, all the boxes
hold the right states and measurements to win the GHZ game with probability
$1$. In case one party is being dishonest, if it does win, then it
has to convince the honest party that it did not deviate from the
original protocol by taking part in the tests. 

\emph{Honest Bob scenario.} When Bob is honest (and Alice is malicious),
Alice needs to prove that she did indeed use her box's input and output
to compute the commitment $s$. Her cheating probability turns out
to be $p^{*}_{A}(\text{W})=\cos^{2}(\pi/8)\approx0.8536$. 

\emph{Honest Alice scenario.} When Alice is honest (and Bob is malicious),
Bob can cheat by lying about $g$, or, more importantly, Bob can tamper
with Alice's box before the protocol begins. If he does tamper with
Alice's box, then one might think that the probability with which
he passes Alice's test reduces. However, it turns out that regardless
of whether Alice does her test or not (i.e. \cref{enu:Protocol-W-Alice-Test}
in \cref{alg:Protocol-W}), Bob's cheating probability remains the
same, i.e. $p^{*}_{B}(\text{W})=0.75$. 

\branchcolor{darkgray}{Now, if there was a way that Alice had the guarantee that her box
follows an optimal strategy for the GHZ game, then one may expect
Bob's cheating strategies to become more restricted. To discuss this
idea, it helps to introduce some terminology.}

\emph{Terminology.} If a quantum device has three boxes, all that
have the input and output alphabets that correspond to the GHZ game,
then we say that this device is \emph{designed to play the GHZ game},
or is a \emph{GHZ device}. A device designed to play a \emph{non-local
game with perfect completeness} (i.e. the commuting quantum value
is $1$) is said to be \emph{tested} when all the boxes are queried
according to the game's input distribution, and the game's predicate
is evaluated. The test \emph{passes} if the predicate is true, and
otherwise it is said to have\emph{ failed}.

\branchcolor{darkgray}{For the case in which Alice is honest, in \cref{alg:Protocol-W} there
is no guarantee on which state her box is holding. To get some kind
of guarantee on the box she uses in the protocol, both Alice and Bob
can hold multiple devices designed to play the GHZ game. Then, one
can allow Alice to randomly test all but one device at random, and
if these tested devices satisfy the GHZ predicate, then she will have
some confidence that the untested device will also satisfy the predicate.}

With this in mind, the work \cite{arora2024improving} introduces
\cref{alg:Protocol-P}, in which both Alice and Bob start with $n$
devices designed for the GHZ game, out of which Alice holds one box
from each of the $n$ devices. 

She uniformly samples an index $j$, and asks Bob to send all the
boxes he has, except for the ones in the $j$-th device. Alice then
ensures that the boxes cannot communicate, say by shielding them,
and then performs a \emph{GHZ test }on the $n-1$ devices in her possession
(by querying them and checking if the GHZ predicate is satisfied).
If any of these tests fail, then Alice aborts immediately, because
if Bob was honest, then all the $n-1$ devices in her possession should
have passed the test with certainty. We call this the \emph{prior
self-testing }phase to avoid confusion with the self-test that takes
place in \cref{alg:Protocol-W} (see \cref{enu:Protocol-W-Alice-Test}).

\renewcommand{\thealgorithm}{P}
\begin{algorithm}[H]
\caption{\label{alg:Protocol-P} DI-WCF with Prior Self-Testing by Alice \cite{arora2024improving}}

Alice and Bob start with $n$ devices designed to play the GHZ game,
where the $i$-th device is denoted by the tuple of boxes $(\B{}^{(i)}_{1},\B{}^{(i)}_{2},\B{}^{(i)}_{3})$
for $i\in[n]$. At the beginning, Alice holds $\B{}^{(i)}_{1}$ for
all $i\in[n]$, and Bob holds the rest.
\begin{enumerate}
\item Alice uniformly samples an index $j\leftarrow[n]$, and sends it to
Bob.
\item Bob sends boxes $\B{}^{(i)}_{2},\B{}^{(i)}_{3}$ to Alice, for all
$i\in[n]\backslash\{j\}$.
\item Alice performs the GHZ test on all devices $(\B{}^{(i)}_{1},\B{}^{(i)}_{2},\B{}^{(i)}_{3})$
for all $i\in[n]\backslash\{j\}$. If any of these fail the GHZ predicate,
then she aborts.
\item Alice announces to Bob that the tests passed, and they use device
$j$ and run \cref{alg:Protocol-W}.
\end{enumerate}
\end{algorithm}

\branchcolor{darkgray}{Intuitively, in the limit of testing infinite devices, one might expect
the prior self-testing phase to give us this guarantee with certainty.
However, in any concrete realisation, there can only be finitely many
tests. The following result from \cite{arora2024improving} computes
an exact error bound on the probability that the $j$th device will
pass the test, when finitely many devices are tested in the prior
self-test phase. In fact, their result works for any non-local game
with perfect completeness.}

Consider $n\in\mathbb{Z}^{+}$ devices designed to play a non-local
game $\cal G=(\left\{ S_{i}\right\} ^{k}_{i=1},\mu,\pred)$ (see \Cref{def:Nonlocal-Games};
where $\mu$ is the input distribution and $\pred$ is the predicate)
with perfect completeness (i.e. $\omega_{\qc}(\cal G)=1$). Denote
the $i$-th device by $(\B{}^{(i)}_{1},\dots\B{}^{(i)}_{k})$. Further,
consider two parties Alice and Bob where Alice holds the first $\ell<k$
boxes for each device (i.e. $\left\{ \B{}^{(i)}_{1},\dots\B{}^{(i)}_{\ell}\right\} _{i\in[k]}$)
while Bob holds the rest. 

\emph{Prior self-test performed by Alice.} Alice uniformly samples
an index $j\leftarrow[n]$ and sends it to Bob. Bob sends all but
the $j$th device's boxes (i.e. $\{\B{}^{(i)}_{\ell+1},\dots\B{}^{(i)}_{k}\}_{i\in[k]\backslash\{j\}}$)
to Alice. Alice tests (using $\cal G$) all but $j$th device (i.e.
$\{\B{}^{(i)}_{1},\dots\B{}^{(i)}_{k}\}_{i\in[k]\backslash\{j\}}$).
If all tests pass, the prior self-test passes.

\emph{Prior self-test performed by Bob. }Analogous to the statement
above---now Bob samples $j$ and Alice sends the boxes.
\begin{note}
It is important that the prior self-test guarantee can be given to
either Alice or Bob, but not both. As shown in \cite{bansal2024impossibility},
two distrustful parties cannot perform self-testing in a way that
gives such a guarantee. 

\end{note}

\begin{prop}[\textit{\emph{Prior Self-Test Guarantee (Prop. 23 paraphrased; \cite{arora2024improving})}}]
\label{prop:Prior-Self-Test-Guarantee}Let $0<\epsilon<1$ and assume
the prior self-test passes. Then, with probability at most $\le1/(n\cdot\epsilon)$
the $j$th box fails to satisfy 
\begin{equation}
\sum_{\veb{x,\veb a}}\mu(\veb x)\ \pred(\veb a,\veb x)\ p(\veb a|\veb x)\geq1-\epsilon\label{eq:Prior-Self-Test-Guarantee}
\end{equation}
where $p(\veb a|\veb x)$ denotes the joint probability that on input
$x_{i}$, $a_{i}$ was produced by the $j$th device (i.e. $a_{i}\leftarrow\MeasureBox(\B{}^{(j)}_{i},x_{i})$)
for all $i\in[k]$.
\end{prop}

\branchcolor{darkgray}{In other words, if the prior self-test succeeds, then the party that
performed it can assume (with a small probability of failure) that
if all the boxes in the $j$-th device are queried according to the
game's input distribution, then the probability that the predicate
is true will be at least $1-\epsilon$. }

While \cite{arora2024improving} prove \Cref{prop:Prior-Self-Test-Guarantee},
they are unable to fully analyse protocols using the prior-self testing.
\emph{Under continuity conjectures},\footnote{For \cref{alg:Protocol-P}, a revision of \cite{arora2024improving}
claims to have the full analysis for finite dimensional adversaries.} they show that in the limit $n\to\infty$, Bob's cheating probability
now drops to $p^{*}_{B}(\text{P})\approx0.667$. Naturally, for honest
Bob, Alice's cheating probability is still $p^{*}_{A}(\text{P})\approx0.8536$
(the same as that in \cref{alg:Protocol-W}). One might now wonder
if allowing Bob to use the prior self-testing phase helps reduce Alice's
cheating probability. \cref{alg:Protocol-Q} does exactly that, but
it turns out that it does not provide better security guarantees than
\cref{alg:Protocol-W}. That is, $p^{*}_{A}(\text{Q})=p^{*}_{A}(\text{W})\approx0.8536$
and $p^{*}_{B}(\text{Q})=p^{*}_{B}(\text{W})=0.75$. Recovering these
results without any conjectures/simplifying assumptions, even in the
$n\to\infty$ limit, remains open. 

\renewcommand{\thealgorithm}{Q}
\begin{algorithm}[H]
\caption{\label{alg:Protocol-Q} DI-WCF with Prior Self-Testing by Bob \cite{arora2024improving}}

Alice and Bob start with $n$ devices designed to play the GHZ game,
where the $i$-th device is denoted by the tuple of boxes $(\B{}^{(i)}_{1},\B{}^{(i)}_{2},\B{}^{(i)}_{3})$
for $i\in[n]$. At the beginning, Alice holds $\B{}^{(i)}_{1}$ for
all $i\in[n]$, and Bob holds the rest.
\begin{enumerate}
\item Bob uniformly samples an index $j\leftarrow[n]$, and sends it to
Alice.
\item Alice sends boxes $\B{}^{(i)}_{1}$ to Bob, for all $i\in[n]\backslash\{j\}$.
\item Bob performs the GHZ test on all devices $(\B{}^{(i)}_{1},\B{}^{(i)}_{2},\B{}^{(i)}_{3})$
for all $i\in[n]\backslash\{j\}$. If any of these fail the GHZ predicate,
then he aborts.
\item Bob announces to Alice that the tests passed, and they use device
$j$ and run \cref{alg:Protocol-W}.
\end{enumerate}
\end{algorithm}

\subsubsection{Abort phobic compositions for DI-WCF\label{subsec:Abort-phobic-compositions}}

\branchcolor{darkgray}{As the bias in a WCF protocols depends on the maximum of the two cheating
probabilities $p^{*}_{A}$ and $p^{*}_{B}$, the bias for \cref{alg:Protocol-P}
stays the same as that of \cref{alg:Protocol-W}. One use the asymmetry
in \cref{alg:Protocol-W,alg:Protocol-P,alg:Protocol-Q} to reduce
this bias. }

The work \cite{arora2024improving} also introduced a new technique
to compose weak coin flipping protocols called \emph{abort phobic
compositions}. As \cref{alg:Protocol-W} (as well as \cref{alg:Protocol-P,alg:Protocol-Q})
are asymmetric, one party is always at an advantage. We say that the
protocol is \emph{polarised} towards Alice (resp. Bob), if Alice's
(resp. Bob's) cheating probability is higher. In the context of compositions,
we write $\text{P}_{A}$ to denote \cref{alg:Protocol-P}, as it is
polarised towards Alice, and write $\text{P}_{B}$ to denote: \cref{alg:Protocol-P}
but with the roles of Alice and Bob swapped (i.e, now Bob holds a
single box from each device, and performs the prior self-testing phase).
Similarly, for the other protocols, \cref{alg:Protocol-W,alg:Protocol-Q},
the subscripts $A$ and $B$ demarcate towards which party the protocol
is polarised. 

To reduce Alice's and Bob's cheating probabilities, one can use the
idea of compositions. In \emph{standard compositions}, for example
if we compose \cref{alg:Protocol-Q} with \cref{alg:Protocol-P},
then we first run \cref{alg:Protocol-Q}, which is in fact $\text{Q}_{A}$
as it is polarised towards Alice. Then, if Alice wins, we run protocol
$\text{P}_{A}$, and if she loses, then we run protocol $\text{P}_{B}$.
This way, if Bob loses in the first round, there is still some chance
he can win in the second round. In this single-round composition with
\cref{alg:Protocol-Q,alg:Protocol-P}, whoever wins the first round
gets the better polarity in the second round, and whoever wins the
second round, wins the whole protocol. In standard compositions, in
case Bob detects that Alice has cheated, instead of aborting the protocol,
he declares himself the winner, and both Alice and Bob run the next
protocol in the composition, which is now polarised towards Bob. In
this situation, it is said that Bob is being \emph{lenient} (denoted
by $L$) with Alice, as he is giving her another chance to play (and
maybe even win), even though she got caught cheating. When both Alice
and Bob are lenient on each other, this composition is denoted by
$\Comp{}^{LL}(\text{Q},\text{P})$. 

It is easy to compose the cheating probabilities in standard compositions.
For instance, in the above example, if $p^{*}_{A}(\text{P}_{A})=\alpha$
and $p^{*}_{B}(\text{P}_{A})=\beta$, then by symmetry we have $p^{*}_{A}(\text{P}_{B})=\beta$.
Moreover, if $p^{*}_{A}(\text{Q}_{A})=\alpha'$, then, when Bob is
lenient on Alice and $p^{*}_{A}(\text{Q}_{A})=\alpha'$, we can compute
Alice's cheating probability which is, 
\[
p^{*}_{A}(\Comp{}^{LL}(\text{Q},\text{P}))=\alpha\cdot\alpha'+\beta\cdot(1-\alpha').
\]

\begin{figure}
\begin{centering}
\includegraphics{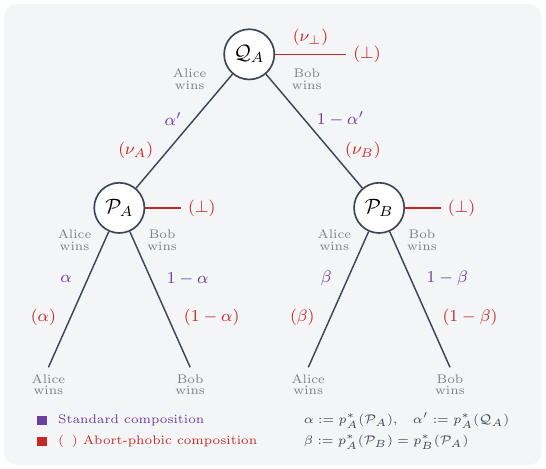}
\par\end{centering}
\caption{\label{fig:Compositions-WCF} A malicious Alice's cheating probability
for when the composition is standard (i.e. Bob is lenient), and when
it is abort-phobic (i.e. Bob is strict).}
\end{figure}

\branchcolor{darkgray}{See the text given in blue in \Cref{fig:Compositions-WCF} for how
to compute Alice's cheating probability when Bob is lenient.}

In abort phobic compositions, if Bob is not lenient on Alice (i.e.
he is being \emph{strict}, denoted by $\bot$), then if he detects
that Alice has cheated, he aborts the protocol immediately and no
further rounds are played. This puts a tighter restriction on Alice's
cheating probability as, if she cheats too much and gets caught, then
her payoff is essentially $0$. Here, it turns out that Alice's cheating
strategy in the first round also becomes an SDP, as she optimises
over a new objective function, which involves Bob's winning probability.
In other words, in the standard composition, if Alice's winning probability
is $\alpha'$ in the first round (see \Cref{fig:Compositions-WCF}),
then Bob's winning probability is $1-\alpha'$. However, in abort
phobic compositions, now we have 3 probabilities, Alice's winning
probability $v_{A}$, Bob's winning probability $v_{B}$, and the
probability that Bob aborts $v_{\bot}$. Note that if Bob was being
lenient, then $v_{\bot}$would be $0$. To compute Alice's cheating
probability in the composed protocol (denoted by $\Comp{}^{L\bot}(\text{Q},\text{P})$,
as Bob is being strict) we need to maximise the following objective
function (over the so called \emph{cheat vector} $(v_{A},v_{B},v_{\bot})$),
\[
p^{*}_{A}(\Comp{}^{L\bot}(\text{Q},\text{P}))=\max_{v_{A},v_{B},v_{\bot}}\alpha.v_{A}+\beta.v_{B}+0.v_{\bot}.
\]
Here the maximisation is done over the cheating probabilities $v_{A},v_{B},v_{\bot}$.
The numbers $\alpha,\beta$ are from protocols $\text{P}_{A},\text{P}_{B}$
which are run at the leaves.

In \cite{arora2024improving}, after composing \cref{alg:Protocol-Q}
with itself many times, keeping Alice lenient and Bob strict, and
then using \cref{alg:Protocol-P} at the end, Alice and Bob's cheating
probabilities were reported to converge to around $0.791044$. We
emphasise again, that these results were under continuity conjectures/assumptions
on the adversary.

\subsubsection{DI-XOR-OT}

\branchcolor{darkgray}{\begin{itemize}
\item We now discuss \cite{Kundu2022deviceindependent} in which the authors
give a protocol for \emph{device independent XOR oblivious transfer}
(DI-XOR-OT). For the definition of XOR oblivious transfer, see \Cref{def:XOR-OT}.
\item The authors first discuss two trivial protocols that one can implement
in the device-independent setting. These protocols are not useful
directly as one of Alice or Bob is guaranteed to have a cheating probability
equal to 1.
\item To make DI-XOR-OT non-trivial, the authors ask whether it is possible
to have a protocol such that the cheating probabilities of both Alice
and Bob are strictly lesser than 1 in the device-independent case.
\item The construction proposed uses a semi-device-independent protocol
as a subroutine, which relies on boxes from a device designed to play
the \emph{Peres-Mermin magic square game} (as in \Cref{def:Magic-Square-Game})
with an optimal strategy. This protocol is analysed in the following
scenarios: 
\begin{itemize}
\item \emph{The device-dependent case:} where the honest party's states
and measurements are trusted. Here both Alice and Bob's cheating probabilities
are strictly less than 1.
\item \emph{The semi-device-independent case:} where the honest party's
measurements are trusted, but the states are not. Here too, both Alice
and Bob's cheating probabilities are strictly less than 1.
\item \emph{The fully-device independent case:} where both the honest party's
states and measurements are not trusted. Here, the protocol allows
a malicious Alice or a malicious Bob to win with probability 1.
\end{itemize}
\item Next, to construct a fully-device independent protocol, in which both
Alice and Bob have cheating probabilities less than 1, the authors
use the prescribed semi-device-independent protocol and the two trivial
protocols as subroutines, along with the idea that the honest party
can, with a small probability, ``choose'' to perform a self-test
to check whether the other party is operating honestly. Indeed this
is the protocol for which both Alice and Bob have cheating probabilities
strictly less than 1.
\item We now discuss the trivial protocols for DI-XOR-OT.
\end{itemize}
}

\renewcommand{\thealgorithm}{$\mathsf{OT}_1$}
\begin{algorithm}[H]
\caption{\label{alg:XOR-OT-Prot-1-fav-Bob} A Trivial DI-XOR-OT Protocol (favoring
Bob) \cite{Kundu2022deviceindependent} }

\begin{enumerate}
\item Alice samples bits $a_{0},a_{1}$ uniformly at random and sends them
to Bob.
\item Bob samples a trit $y\in\{0,1,2\}$ uniformly at random and computes
$a_{2}:=a_{0}\oplus a_{1}$.
\item Alice outputs $(a_{0},a_{1},a_{2}:=a_{0}\oplus a_{1})$ and Bob outputs
$(y,a_{y})$.
\end{enumerate}
\end{algorithm}

In \cref{alg:XOR-OT-Prot-1-fav-Bob}, a malicious Alice never sees
Bob's trit $y$, and therefore can output the correct value of $y$
with probability at most $1/3$. However, since Bob sees both $a_{0}$
and $a_{1}$, a malicious Bob can output $(a_{0},a_{1},a_{2}:=a_{0}\oplus a_{1})$
with probabilty $1$. 

\renewcommand{\thealgorithm}{$\mathsf{OT}_2$}
\begin{algorithm}[H]
\caption{\label{alg:XOR-OT-Prot-2-fav-Alice} Another Trivial DI-XOR-OT Protocol
(favoring Alice) \cite{Kundu2022deviceindependent}}

\begin{enumerate}
\item Bob samples a trit $y\in\{0,1,2\}$ uniformly at random and sends
it to Alice.
\item Alice samples bits $a_{0},a_{1}$ uniformly at random and computes
$a_{2}:=a_{0}\oplus a_{1}$. She then sends $a_{y}$ to Bob.
\item Alice outputs $(a_{0},a_{1},a_{2})$ and Bob outputs $(y,a_{y})$.
\end{enumerate}
\end{algorithm}

In \cref{alg:XOR-OT-Prot-2-fav-Alice}, a malicious Bob receives only
one bit of information from Alice (that is $a_{y}$), which means
that at best he can play honestly to learn $a_{y}$, and guess another
bit from $(a_{0},a_{1},a_{2})$ and get it right with probability
at most $1/2$. However, now Alice sees $y$, which means that a malicious
Alice can output $y$ with probability $1$.

Note how both \cref{alg:XOR-OT-Prot-1-fav-Bob,alg:XOR-OT-Prot-2-fav-Alice}
are device-independent, as they are classical (and classical computation
is trusted for our purposes).

\branchcolor{darkgray}{Now we discuss how one can use the magic square game (see \Cref{def:Magic-Square-Game})
to construct a semi-device-independent protocol.}

\renewcommand{\thealgorithm}{$\mathsf{OT}_3$}
\begin{algorithm}[H]
\caption{\label{alg:XOR-OT-Prot-3} A Semi-DI Protocol for XOR-OT (Protocol
4 in \cite{Kundu2022deviceindependent})}

Consider a bipartite quantum device (see \Cref{def:Devices-and-Boxes})
$(\B{}_{1},\B{}_{2})$ corresponding to the optimal quantum strategy
for the magic square game (see \Cref{def:Magic-Square-Game}). Alice
starts with box $\B{}_{1}$, and Bob starts with box $\B{}_{2}$ from
this device.
\begin{enumerate}
\item Bob samples a trit $y\in\{0,1,2\}$ uniformly at random, queries his
box with $y$ to obtain output bits $(b_{0},b_{1},b_{2})$, such that
$b_{2}=b_{0}\oplus b_{1}\oplus1$. Bob sends $(b_{0},b_{1},b_{2})$
to Alice.
\item Alice samples a trit $x\in\{0,1,2\}$ uniformly at random, and sends
$x$ to Bob. Alice queries her box with $x$ to obtain output bits
$(a_{0},a_{1},a_{2})$, such that $a_{2}=a_{0}\oplus a_{1}$.
\item Alice performs checks: if $(a_{0},a_{1},a_{2})=(0,0,0)$ and Bob has
sent $(b_{0},b_{1},b_{2})$ such that $b_{x}=1$, then she aborts.
Otherwise, Alice outputs $(a_{0},a_{1},a_{2})$ and Bob outputs $(y,b_{x})$.
\end{enumerate}
\end{algorithm}

\branchcolor{darkgray}{Intuitively, Bob sending the bits $b_{0},b_{1},b_{2}$ is analogous
to him ``committing'' to an input $y$. This allows Alice to send
$x$ once $b_{0},b_{1},b_{2}$ are received.}

With the help of SDPs tailored to analyse this protocol, the work
\cite{Kundu2022deviceindependent} reports that when the honest party
trusts its states and measurements (i.e. in the device-dependent setting),
$p^{*}_{A}(\mathsf{OT}_{3})\approx0.83333$ and $p^{*}_{B}(\mathsf{OT}_{3})\approx0.93628$.
In the semi-device-independent setting, when the honest party can
trust its measurements but not the state in the quantum device, the
cheating probabilities are found to be $p^{*}_{A}(\mathsf{OT}_{3})\approx0.87268$
and $p^{*}_{B}(\mathsf{OT}_{3})\approx0.94096$ (again, numerically
computed using SDPs).

In the fully device-independent setting, a dishonest Bob can can force
the outcome $(a_{0},a_{1},a_{2})=(0,1,1)$ no matter which input Alice
provides, which means that he can learn Alice's output with probability
1. Similarly, a dishonest Alice can learn Bob's trit, with probability
1, by forcing his output to be $(b_{0},b_{1},b_{2})$ such that $b_{y}=1$
and the other two bits are 0.

\branchcolor{darkgray}{\begin{itemize}
\item We now highlight how the work \cite{Kundu2022deviceindependent} constructed
a fully device-independent protocol.
\item Recall that the optimal strategy for the magic square game allows
players to win the game with probability 1. When Alice is honest,
while \cref{alg:XOR-OT-Prot-3} allows a malicious Bob to win all
the time in the fully device-independent case, one can think of the
following. Alice starts with a parameter $q_{A}\in(0,1)$, that is
known to Bob.
\begin{itemize}
\item Alice samples a bit $c_{A}$ which turns out to be 0 with probability
$1-q_{A}$ and 1 with probability $q_{A}$.
\item If the bit $c_{A}=1$, then Alice decides to ``test'' Bob. She samples
trits $x,y$, and queries her box with $x$ to get outcome $(a_{0},a_{1},a_{2})$,
and sends $y$ to Bob. An honest Bob is then supposed to query his
box with $y$, and send the output $(b_{0},b_{1},b_{2})$ to Alice.
Alice checks if $b_{x}=a_{y}$ holds. If so, then both Alice and Bob
run \cref{alg:XOR-OT-Prot-1-fav-Bob}, in which Alice samples a fresh
set of bits $(a'_{0},a'_{1},a'_{2})$ and sends them all to Bob. If
$b_{x}\neq a_{y}$ then Alice aborts.
\item If the bit $c_{A}=0$, then Alice is okay to run \cref{alg:XOR-OT-Prot-3}
(whether they actually run \cref{alg:XOR-OT-Prot-3} depends on Bob's
action as will be explained momentarily).
\item If Bob was dishonest, then he could have tampered with the boxes before
the protocol began. Intuitively, since there is a small chance that
he might fail the ``test'', which can happen with some probability,
his cheating probability can be expected to be strictly less than
1.
\end{itemize}
\item The same idea can be applied for security against a dishonest Alice.
Bob starts with a parameter $q_{B}\in(0,1)$, that is known to Alice.
\begin{itemize}
\item Once Alice samples the bit $c_{A}$, if $c_{A}=1$, then an honest
Bob will always pass Alice's ``test'', which means that both Alice
and Bob run \cref{alg:XOR-OT-Prot-1-fav-Bob} (in which Bob does not
reveal the trit he samples). Note that a malicious Alice does not
gain anything from reporting the outcome $c_{A}=1$, as she knows
that Bob is honest and will always pass the test.
\item If $c_{A}=0$, then Bob samples his own bit $c_{B}$, which is 0 with
probability $1-q_{B}$ and 1 with probability $q_{B}$. 
\item If $c_{B}=1$, then Bob decides to ``test'' Alice. He samples trits
$x,y$, and queries his box with $y$, to get outcome $(b_{0},b_{1},b_{2})$,
and sends $x$ to Alice. Alice then sends bits $(a_{0},a_{1},a_{2})$
to Bob, who checks if $b_{x}=a_{y}$. If so, then both Alice and Bob
run \cref{alg:XOR-OT-Prot-2-fav-Alice}.
\item If $c_{B}=0$, then Alice and Bob run \cref{alg:XOR-OT-Prot-3}.
\item Similar to the above case, we can expect Alice's cheating probability
to be strictly less than 1 as apriori, she does not know whether the
device in their possession will be used for running \cref{alg:XOR-OT-Prot-3},
or for testing.
\end{itemize}
\item Note that once Alice samples $c_{A}$, she sends it to Bob so that
he knows whether he is being tested or note. Similarly when Bob samples
$c_{B}$, he sends it to Alice.
\item This protocol is formalised as follows (see \cref{alg:XOR-OT-Prot-4}).
\end{itemize}
}

\renewcommand{\thealgorithm}{$\mathsf{OT}_4$}
\begin{algorithm}[H]
\caption{\label{alg:XOR-OT-Prot-4} A Fully Device Independent Protocol for
XOR-OT (Protocol 5 in \cite{Kundu2022deviceindependent})}

Consider a bipartite quantum device (see \Cref{def:Devices-and-Boxes})
$(\B{}_{1},\B{}_{2})$ corresponding to the optimal quantum strategy
for the magic square game (see \Cref{def:Magic-Square-Game}). Alice
starts with box $\B{}_{1}$, and Bob starts with box $\B{}_{2}$ from
this device. Both Alice and Bob start with parameters $q_{A},q_{B}\in(0,1)$
(known to both the parties).
\begin{enumerate}
\item Alice samples a bit $c_{A}$ which is 0 with probability $1-q_{A}$
and 1 with probability $q_{A}$.
\item If $c_{A}=1$:
\begin{enumerate}
\item Alice samples trits $x,y\in\{0,1,2\}$ uniformly at random and queries
$\B{}_{1}$ with $x$ to get outcome $(a_{0},a_{1},a_{2})$. Alice
sends $y$ to Bob.
\item Bob queries $\B{}_{2}$ with $y$ to get outcome $(b_{0},b_{1},b_{2})$,
which he then sends to Alice.
\item If $a_{y}=b_{x}$, then Alice and Bob run \cref{alg:XOR-OT-Prot-1-fav-Bob}.
Else Alice aborts.
\end{enumerate}
\item If $c_{A}=0$:
\begin{enumerate}
\item Bob samples a bit $c_{B}$ which is 0 with probability $1-q_{B}$
and 1 with probability $q_{B}$.
\item If $c_{B}=1$:
\begin{enumerate}
\item Bob samples trits $x,y\in\{0,1,2\}$ uniformly at random and queries
$\B{}_{2}$ with $y$ to get outcome $(b_{0},b_{1},b_{2})$. Bob sends
$x$ to Alice.
\item Alice queries $\B{}_{1}$ with $x$ to get outcome $(a_{0},a_{1},a_{2})$,
which she then sends to Bob.
\item If $a_{y}=b_{x}$, then Alice and Bob run \cref{alg:XOR-OT-Prot-2-fav-Alice}.
Else Bob aborts.
\end{enumerate}
\item If $c_{B}=0$: Both Alice and Bob run \cref{alg:XOR-OT-Prot-3}.
\end{enumerate}
\end{enumerate}
\end{algorithm}

It turns out that both $p^{*}_{A}(\mathsf{OT}_{4}),p^{*}_{B}(\mathsf{OT}_{4})<1$
in the fully device-independent setting for any choice of $q_{A},q_{B}>0$
(Theorem 4 in \cite{Kundu2022deviceindependent}). In fact, the authors
use the NPA hierarchy to give an upper bound on Alice and Bob's cheating
probabilities. The upper bounds reported are: $p^{*}_{A}(\mathsf{OT}_{4})\leq0.96440$
and $p^{*}_{B}(\mathsf{OT}_{4})\leq0.99204$ for parameters\footnote{In \cite{Kundu2022deviceindependent}, different choices of $q_{A},q_{B}$
were tried in intervals of $0.1$. The best upper bounds were obtained
for when $q_{A}=q_{B}=0.6$.} $q_{A}=q_{B}=0.6$.

In \Cref{subsec:Improving-DI-XOR-OT}, we show how the prior self-testing
phase can be incorporated in \cref{alg:XOR-OT-Prot-4} to give protocols
with lower cheating probabilities.

\section{Improved DI-2PC Protocols\label{sec:Improved-DI-2PC-Protocols}}

\branchcolor{darkgray}{\begin{itemize}
\item In this section we show how variants of the NPA hierarchy can be used
to analyse device-independent protocols involving 2 parties (DI-2PC
protocols). 
\item These techniques allow us to give a complete analysis of known DI-2PC
protocols (we say this because various prior protocols had incomplete
analyses and had to rely on conjectures/assumptions), and even help
design improved versions of these protocols. 
\item We first warm up by introducing what we call sequentially-symmetric
algebraic strategies that use letters of the form $\fk f_{\veb a|\veb x}$
instead of generating algebras using separate letters $\fk f_{a_{1}|x_{1}}\ ,\dots,\ \fk f_{a_{k}|x_{k}}$,
as we did when we defined commuting algebraic strategies (see \Cref{def:Alg-Strat-NL-Games}).
\item Then, we discuss how one can upper bound the winning probabilities
of malicious parties in device independent weak coin flipping and
device independent XOR oblivious transfer by defining algebraic strategies
that correspond to these protocols. 
\item Finally, we show concretely how these techniques allow us to give
complete analyses (compared to prior work) and also where it results
in improved security. 
\end{itemize}
}

\subsection{Sequentially-Symmetric Algebraic Strategies\label{subsec:Sequentially-Symmetric-Algebraic}}

\branchcolor{darkgray}{\begin{itemize}
\item In this section we show an alternate formulation of algebraic strategies
for nonlocal games. 
\item Recall the sequential interactions a referee can have as described
in the technical overview. 
\item We borrow the term \emph{sequential} from \cite{baroni2026bounding}
where they analyse so-called \emph{compiled games}. For readers familiar
with their work, recall that the notion of sequential strategies was
introduced for games in which players are queried by the referee in
sequence. To enforce no-signalling from say player $i$ back to player
$i-1$, they include sequential no-signalling constraints in the relations
that define the $C^{*}$-algebra. To enforce no-signalling from player
$i$ to $i+1$, they introduce the idea of operational no-signalling,
which is imposed under computational assumptions. 
\item In this work, since these assumptions are not required, we bake in
both sequential and operational no-signalling constraints in the relations
that give us the $C^{*}$-algebra, which leads to a simpler formulation
of sequential strategies. 
\item Before describing sequentially-symmetric algebraic strategies formally,
we first discuss the following shorthand notation. 
\end{itemize}
}
\begin{notation}
Consider alphabets $\Sigma_{1},\dots,\Sigma_{\ell}$ (we typically
use $\ell=k$, and $A_{1},\dots A_{k}$ for outputs or $X_{1},\dots X_{k}$
for inputs). Then, the tuple $u=(u_{1},\dots,u_{\ell})\in\ \bigtimes_{i\in[\ell]}\Sigma_{i}$
is written as $\veb u_{[\ell]}$ or $\veb u$ when the context is
clear. If $S\subseteq[\ell]$ is a subset of indices, then we use
$\veb u_{S}\in\Sigma_{S}$ to denote the tuple $(u_{i})_{i\in S}$,
where $u_{i}\in\Sigma_{i}$ and $\Sigma_{S}:=\bigtimes_{i\in S}\Sigma_{i}$.
Given $\veb u_{S_{1}}$ and $\veb u_{S_{2}}$ where $S_{1},S_{2}\subseteq[\ell]$
are disjoint subsets of indices, we use $\veb u_{S_{1}}\veb u_{S_{2}}$
to denote the tuple $(u_{i})_{i\in S_{1}\cup S_{2}}$. If, say $S_{2}$
has only one element $i$, then $\veb u_{[\ell]\backslash\{i\}}u'_{i}$
denotes the tuple $(u_{1},\dots,u_{i-1},u'_{i},u_{i+1},\dots,u_{\ell})$. 
\end{notation}

\begin{defn}[Sequentially Symmetric Algebraic Strategies \& Correlations $\cal C_{\alg\of\ss}$]
\label{def:ss-Alg-Strat-NL-Games} Let $(X_{i},A_{i})_{i\in[k]}$
be as in \Cref{def:Nonlocal-Games}. A \emph{sequentially-symmetric
algebraic strategy} is specified by $(\Alg,\phi)$ where $\Alg$ is
a $C^{*}$-algebra, whose elements are generated by
\[
\mathscr{F}:=\left\{ \mathfrak{f}_{\veb a|\veb x}:a_{i}\in A_{i},x_{i}\in X_{i}\right\} \cup\{\fk 1\}
\]
 subject to the relations $R$: for each $\veb a,\veb a'\in A_{[k]}$
and $\veb x\in X_{[k]}$,
\begin{enumerate}
\item $\fk f^{*}_{\veb a|\veb x}=\fk f_{\veb a|\veb x}$\hfill{}(self-adjointness),
\item $\fk f_{\veb a|\veb x}\fk f_{\veb a'|\veb x}=\delta_{\veb a,\veb a'}\fk f_{\veb a|\veb x}$\hfill{}(orthogonality),
\item $\sum_{\veb a\in A_{[k]}}\fk f_{\veb a|\veb x}=\fk 1$\hspace*{\fill}(normalisation), 
\item for all subsets $S\subseteq[k]$, \hspace*{\fill}(primed-sum)
\[
\sum_{\veb a_{S}\in A_{S}}\fk f_{\veb a|\veb x_{[k]\backslash S}\veb x_{S}}=\sum_{\veb a_{S}\in A_{S}}\fk f_{\veb a|\veb x{}_{[k]\backslash S}\veb x'_{S}}
\]
for all $\veb a_{[k]\backslash S}\in A_{[k]\backslash S}$, $\veb x_{[k]\backslash S}\in X_{[k]\backslash S}$,
and $\veb x_{S},\veb x'_{S}\in X_{S}$,
\end{enumerate}
and $\phi:\Alg\to\mathbb{C}$ is a state. The corresponding correlations
are given by $p(\veb a|\veb x):=\phi(\fk f_{\veb a|\veb x})$ and
the set of all such correlations is denoted by $\cal C_{\alg\of\ss}$.
\end{defn}

\branchcolor{darkgray}{It turns out that for the primed-sum constraints to hold, it is sufficient
to consider subsets that are singleton sets.}
\begin{prop}
\label{prop:Singleton-Sufficient-SSAlg}For any sequentially-symmetric
algebraic strategy, the constraints
\[
\begin{aligned}\sum_{a_{i}\in A_{i}}\fk f_{\veb a|\veb x_{[k]\backslash\{i\}}x_{i}}=\sum_{a_{i}\in A_{i}}\fk f_{\veb a|\veb x_{[k]\backslash\{i\}}x_{i}'}\ \ \  & \text{ for all \ensuremath{i\in[k]},}\end{aligned}
\]
imply the primed-sum constraints, as in \Cref{def:ss-Alg-Strat-NL-Games}.
\end{prop}

\branchcolor{blue}{\begin{proof}
This follows from a simple observation that for any $S:=\{s_{1},\dots,s_{\ell}\}\subseteq[k]$
and $s\in S$, the variable $x_{s}$ can be changed to $x'_{s}$ one
at at time, i.e. 
\begin{align*}
\sum_{\veb a_{S}\in A_{S}}\fk f_{\veb a_{[k]\backslash S}\veb a_{S}|\veb x_{[k]\backslash S}\veb x_{S}} & =\sum_{\veb a_{S\backslash\{s_{1}\}}\in A_{S\backslash\{s_{1}\}}}\bigg(\sum_{a_{s_{1}}\in A_{s_{1}}}\fk f_{\veb a_{[k]\backslash S}\veb a_{S\backslash\{s_{1}\}}a_{s_{1}}|\veb x_{[k]\backslash S}\veb x_{S\backslash\{s_{1}\}}x_{s_{1}}}\bigg)\\
 & =\sum_{\veb a_{S\backslash\{s_{1}\}}\in A_{S\backslash\{s_{1}\}}}\bigg(\sum_{a_{s_{1}}\in A_{s_{1}}}\fk f_{\veb a_{[k]\backslash S}\veb a_{S\backslash\{s_{1}\}}a_{s_{1}}|\veb x_{[k]\backslash S}\veb x_{S\backslash\{s_{1}\}}x'_{s_{1}}}\bigg)\\
 & =\sum_{\veb a_{S}\in A_{S}}\fk f_{\veb a_{[k]\backslash S}\veb a_{S}|\veb x_{[k]\backslash S}\veb x_{S\backslash\{s_{1}\}}x'_{s_{1}}}\\
 & \vdots\text{\ \ \ \ \ \ \ \ \ \ \ \ \ \ \ \ \ \ \ \ \ \ \ \ \ for all \ensuremath{s_{2},\dots,s_{\ell}}}\\
 & =\sum_{\veb a_{S}\in A_{S}}\fk f_{\veb a_{[k]\backslash S}\veb a_{S}|\veb x_{[k]\backslash S}\veb x'_{S}}
\end{align*}
for all $\veb a_{[k]\backslash S}\in A_{[k]\backslash S}$, $\veb x_{S}\in X_{[k]\backslash S}$,
and $\veb x_{S},\veb x'_{S}\in X_{S}$. 
\end{proof}

}

\branchcolor{darkgray}{Now we show that the correlations produced by sequentially-symmetric
algebraic strategies is the same as those produced by commuting algebraic
strategies.}
\begin{thm}[Sequentially-symmetric is Commuting Algebraic]
 \label{thm:ss-is-commuting-alg-NL-Games} Let $(X_{i},A_{i})$ be
as in \Cref{def:Nonlocal-Games}. Then, the correlations produced
by a commuting algebraic strategy is the same as the ones produced
by sequentially-symmetric algebraic strategies, i.e. 
\[
\cal C_{\alg}=\cal C_{\alg\of\ss}.
\]
\end{thm}

\branchcolor{blue}{\begin{proof}
We proceed by establishing both containments. 

\textbf{$(\ \subseteq\ )$ Showing $C_{\alg}\subseteq C_{\ss}$ .}\\
For this direction, we give the proof for when $k=2$ as the proof
for the general $k$ players case follows analogously. Consider a
commuting algebraic strategy $(\Alg,\phi)$ generated by letters $\fk f_{a_{i}|x_{i}}$
that satisfies relations $R$ in \Cref{def:Alg-Strat-NL-Games}. Define
the set of generators
\[
\mathscr{F}_{\ss}:=\{\fk f_{\veb a|\veb x}:\veb a\in A_{[k]},\veb x\in X_{[k]}\}
\]
where $\fk f_{\veb a|\veb x}:=\fk f_{a_{1}|x_{1}}\fk f_{a_{2}|x_{2}}$.
These operators satisfy the relations $R_{\ss}$ in \Cref{def:ss-Alg-Strat-NL-Games}: 
\begin{enumerate}
\item Self-Adjointness:
\[
\fk f^{*}_{\veb a|\veb x}=(\fk f_{a_{1}|x_{1}}\fk f_{a_{2}|x_{2}})^{*}=\fk f^{*}_{a_{2}|x_{2}}\fk f^{*}_{a_{1}|x_{1}}=\fk f_{a_{2}|x_{2}}\fk f_{a_{1}|x_{1}}=\fk f_{a_{1}|x_{1}}\fk f_{a_{2}|x_{2}}=\fk f_{\veb a|\veb x}
\]
where the third and fourth equalities follow from self-adjointness
and the commuting relations in \Cref{def:Alg-Strat-NL-Games}.
\item Orthogonality:
\[
\fk f_{\veb a|\veb x}\fk f_{\veb a'|\veb x}=\fk f_{a_{1}|x_{1}}\fk f_{a_{2}|x_{2}}\ \fk f_{a'_{1}|x_{1}}\fk f_{a'_{2}|x_{2}}=\fk f_{a_{1}|x_{1}}\fk f_{a'_{1}|x_{1}}\ \fk f_{a_{2}|x_{2}}\fk f_{a'_{2}|x_{2}}=\delta_{a_{1},a'_{1}}\delta_{a_{2},a'_{2}}\fk f_{a_{1}|x_{1}}\fk f_{a_{2}|x_{2}}=\delta_{\veb a,\veb a'}\fk f_{\veb a|\veb x}
\]
where the second and third equalities follow from the commuting relations
and orthogonality in \Cref{def:Alg-Strat-NL-Games}.
\item Normalisation:
\[
\sum_{\veb a}\fk f_{\veb a|\veb x}=\sum_{a_{1},a_{2}}\fk f_{a_{1}|x_{1}}\fk f_{a_{2}|x_{2}}=\biggg(\sum_{a_{1}}\fk f_{a_{1}|x_{1}}\biggg)\biggg(\sum_{a_{2}}\fk f_{a_{2}|x_{2}}\biggg)=\fk 1
\]
where the third equality follows from normalisation in \Cref{def:Alg-Strat-NL-Games}.
\item Primed-Sum Constraints: for player $1$,
\[
\sum_{a_{1}\in A_{1}}\fk f_{a_{1}a_{2}|x_{1}x_{2}}=\underbrace{\biggg(\sum_{a_{1}\in A_{1}}\fk f_{a_{1}|x_{1}}\biggg)}_{\fk 1}\fk f_{a_{2}|x_{2}}=\underbrace{\biggg(\sum_{a_{1}\in A_{1}}\fk f_{a_{1}|x'_{1}}\biggg)}_{\fk 1}\fk f_{a_{2}|x_{2}}=\sum_{a_{1}\in A_{1}}\fk f_{a_{1}a_{2}|x'_{1}x_{2}}
\]
A similar argument holds for player $2$. By \Cref{prop:Singleton-Sufficient-SSAlg},
the primed-sum constraints hold.\footnote{For $k=3$ for instance, one proceeds analogously and shows that $\sum_{a_{1}\in A_{1}}\fk f_{a_{1}a_{2}a_{3}|x_{1}x_{2}x_{3}}=\sum_{a_{1}\in A_{1}}\fk f_{a_{1}a_{2}a_{3}|x_{1}'x_{2}x_{3}}$
which, together with \Cref{prop:Singleton-Sufficient-SSAlg} proves
that the primed-sum constraints hold. }
\end{enumerate}
Let us denote by $\Alg_{\ss}$, the $C^{*}$-algebra generated by
$\mathscr{F}_{\ss}$ subject to $R_{\ss}$. Clearly, $\Alg_{\ss}\subseteq\Alg$
and therefore we define $\phi_{\ss}$ to be $\phi$ restricted to
$\Alg_{\ss}$. One can verify that $\phi_{\ss}$ is a state on $\Alg_{\ss}$.
 This gives the required sequentially-symmetric algebraic strategy
which has the same correlation, i.e.
\[
p(\veb a|\veb x)=\phi_{\ss}(\fk f_{a_{1}a_{2}|x_{1}x_{2}})=\phi(\fk f_{a_{1}|x_{1}}\fk f_{a_{2}|x_{2}}).
\]
Therefore, every correlation in $\cal C_{\alg}$ can be generated
in $\cal C_{\alg\of\ss}$, i.e. $\cal C_{\alg}\subseteq\cal C_{\alg\of\ss}$.

\textbf{$(\ \supseteq\ )$ Showing $C_{\alg}\supseteq C_{\ss}$ .}

Here, it is important to consider the $k=3$ case---the general case
follows analogously. Now, given a sequentially symmetric strategy
$(\Alg'_{\ss},\phi'_{\ss})$ generated\footnote{We are using $\Alg'$ instead of $\Alg$ to avoid confusion with the
previous case.} by letters $\fk f_{\veb a|\veb x}$ that satisfy relations $R_{\ss}$
in \Cref{def:ss-Alg-Strat-NL-Games}, one can define $\fk f_{a_{1}|x_{1}}:=\sum_{a_{2},a_{3}}\fk f_{a_{1}a_{2}a_{3}|x_{1}x^{(1)}_{2}x^{(1)}_{3}}$
for some fixed $x^{(1)}_{2},x^{(1)}_{3}$ (due to the primed-sum constraints
in \Cref{def:ss-Alg-Strat-NL-Games}, it does not matter which of
these are taken). Similarly, define $\fk f_{a_{2}|x_{2}}:=\sum_{a_{1},a_{3}}\fk f_{a_{1}a_{2}a_{3}|x^{(2)}_{1}x_{2}x^{(2)}_{3}}$
and $\fk f_{a_{3}|x_{3}}:=\sum_{a_{1},a_{2}}\fk f_{a_{1}a_{2}a_{3}|x^{(3)}_{1}x^{(3)}_{2}x_{3}}$
for some fixed $x^{(2)}_{1},x^{(3)}_{1},x^{(3)}_{2},x^{(2)}_{3}$.
Then, these operators satisfy the relations in \Cref{def:Alg-Strat-NL-Games}:
\begin{enumerate}
\item Self-Adjointness: by linearity, we have $\fk f^{*}_{a_{i}|x_{i}}=\fk f_{a_{i}|x_{i}}$
for all $i\in[k]$. 
\item Orthogonality: for player $1$,
\begin{align*}
\fk f_{a_{1}|x_{1}}\fk f_{a'_{1}|x_{1}} & =\sum_{a_{2},a'_{2},a_{3}a'_{3}}\fk f_{a_{1}a_{2}a_{3}|x_{1}x^{(1)}_{2}x^{(1)}_{3}}\fk f_{a_{1}a'_{2}a'_{3}|x_{1}x^{(1)}_{2}x^{(1)}_{3}}\\
 & =\sum_{a_{2},a_{3}}\delta_{a_{2},a'_{2}}\delta_{a_{3},a'_{3}}\fk f_{a_{1}a_{2}a_{3}|x_{1}x^{(1)}_{2}x^{(1)}_{3}}=\delta_{a_{2},a'_{2}}\delta_{a_{3},a'_{3}}\fk f_{a_{1}|x_{1}}.
\end{align*}
By a similar argument, orthogonality holds for players $2$ and $3$.
\item Normalisation: for player $1$,
\[
\sum_{a_{1}}\fk f_{a_{1}|x_{1}}=\sum_{a_{1},a_{2},a_{3}}\fk f_{a_{1}a_{2}a_{3}|x_{1}x^{(1)}_{2}x^{(1)}_{3}}=\fk 1.
\]
By a similar argument, normalisation holds for players $2$ and $3$.
\item Commutation Relations: between players $1$ and $2$,
\begin{align*}
\fk f_{a_{1}|x_{1}}\fk f_{a_{2}|x_{2}} & =\bigg(\sum_{a'_{2},a'_{3}}\fk f_{a_{1}a'_{2}a'_{3}|x_{1}x^{(1)}_{2}x^{(1)}_{3}}\bigg)\bigg(\sum_{a''_{1},a''_{3}}\fk f_{a''_{1}a_{2}a''{}_{3}|x^{(2)}_{1}x_{2}x^{(2)}_{3}}\bigg)\\
 & =\bigg(\sum_{a'_{2},a'_{3}}\fk f_{a_{1}a'{}_{2}a'{}_{3}|x_{1}x_{2}x^{(1)}_{3}}\bigg)\bigg(\sum_{a''_{1},a''_{3}}\fk f_{a''_{1}a_{2}a''{}_{3}|x_{1}x_{2}x^{(1)}_{3}}\bigg)\\
 & =\sum_{a'_{2},a'_{3},a''_{1},a''_{3}}\delta_{a_{1},a''{}_{1}}\delta_{a'_{2},a_{2}}\delta_{a'_{3},a''{}_{3}}\fk f_{a_{1}a'{}_{2}a'{}_{3}|x_{1}x_{2}x^{(1)}_{3}}\\
 & =\sum_{a'_{3}}\fk f_{a_{1}a_{2}a'_{3}|x_{1}x_{2}x^{(1)}_{3}}\\
 & =\fk f_{a_{2}|x_{2}}\fk f_{a_{1}|x_{1}}
\end{align*}
where in the second line we use the primed-sum constraints from \Cref{def:ss-Alg-Strat-NL-Games},
and the last line follows by expanding $\fk f_{a_{2}|x_{2}}\fk f_{a_{1}|x_{1}}$
in a similar way. By a similar argument, the commutation relations
hold between players $1,3$ and $2,3$.
\end{enumerate}
Let us denote by $\Alg'$, the $C^{*}$-algebra generated by $\{\fk f_{a_{i}|x_{i}}\}$
subject to relations in \Cref{def:Alg-Strat-NL-Games}. Clearly,
$\Alg'\subseteq\Alg'_{\ss}$ and therefore we define $\phi'$ to be
$\phi'_{\ss}$ restricted to $\Alg'$. One can verify that $\phi'$
is a state on $\Alg'$. This gives the required commuting algebraic
strategy which has the same correlation, i.e.
\begin{align*}
p(\veb a|\veb x) & =\phi'(\fk f_{a_{1}|x_{1}}\fk f_{a_{2}|x_{2}}\fk f_{a_{3}|x_{3}})\\
 & =\phi'_{\ss}\bigg(\bigg(\sum_{a'_{2},a'_{3}}\fk f_{a_{1}a'_{2}a'_{3}|x_{1}x^{(1)}_{2}x^{(1)}_{3}}\bigg)\bigg(\sum_{a''_{1},a''_{3}}\fk f_{a'_{1}a_{2}a'_{3}|x^{(2)}_{1}x_{2}x^{(2)}_{3}}\bigg)\bigg(\sum_{a'''_{1},a'''_{2}}\fk f_{a'''_{1}a'''_{2}a_{3}|x^{(3)}_{1}x^{(3)}_{2}x_{3}}\bigg)\bigg)\\
 & =\phi'_{\ss}\bigg(\sum_{a'_{2},a'_{3},a''_{1},a''_{3},a'''_{1},a'''_{2}}\fk f_{a_{1}a'_{2}a'_{3}|x_{1}x_{2}x_{3}}\fk f_{a'_{1}a_{2}a'_{3}|x_{1}x_{2}x_{3}}\fk f_{a'''_{1}a'''_{2}a_{3}|x_{1}x_{2}x_{3}}\bigg)\\
 & =\phi'_{\ss}(\fk f_{a_{1}a_{2}a_{3}|x_{1}x_{2}x_{3}}),
\end{align*}
where in the third equality we use the primed-sum constraints to match
the inputs for the letters, and in the last equality we use orthogonality
in from \Cref{def:ss-Alg-Strat-NL-Games}.

\end{proof}

}

\branchcolor{darkgray}{Note how the use of projectiveness of the operators was crucial in
this proof. Without it, it is unclear whether such a simple description
can be obtained.}

\subsection{Improving Device Independent Weak Coin Flipping}

\branchcolor{darkgray}{\begin{itemize}
\item In this section, similar to how we did for nonlocal games, we define
the various quantum and algebraic strategies a malicious party can
use in DI weak coin flipping.
\item We first analyse \cref{alg:Protocol-W}, which is straightforward
once we define the algebraic strategy that corresponds to the malicious
party. 
\item Then, we turn to \cref{alg:Protocol-P,alg:Protocol-Q}, which involve
the prior self-testing phase. 
\item One of the key insights of this work is to realise that one can model
this by introducing what we call \emph{ghost operators} and adding
them to the algebraic strategy for \cref{alg:Protocol-W}. Intuitively,
these allow us to capture the existence of boxes that enforce the
GHZ guarantee on the honest party's boxes (see \Cref{prop:Prior-Self-Test-Guarantee}).
\end{itemize}
}

\subsubsection{Analysis for Protocol W---Honest Alice\label{subsec:Analysis-Prot-W-Honest-Alice}}

\begin{figure}[p]
\begin{centering}
\subfloat[\label{fig:Alice-as-Verifier-Prot-W} Honest Alice as a verifier (or
referee) while interacting with an honest Bob in \cref{alg:Protocol-W}
(assuming that Bob wins).]{\begin{centering}
\noindent\begin{minipage}[t]{1\columnwidth}%
\begin{center}
\includegraphics[scale=0.85]{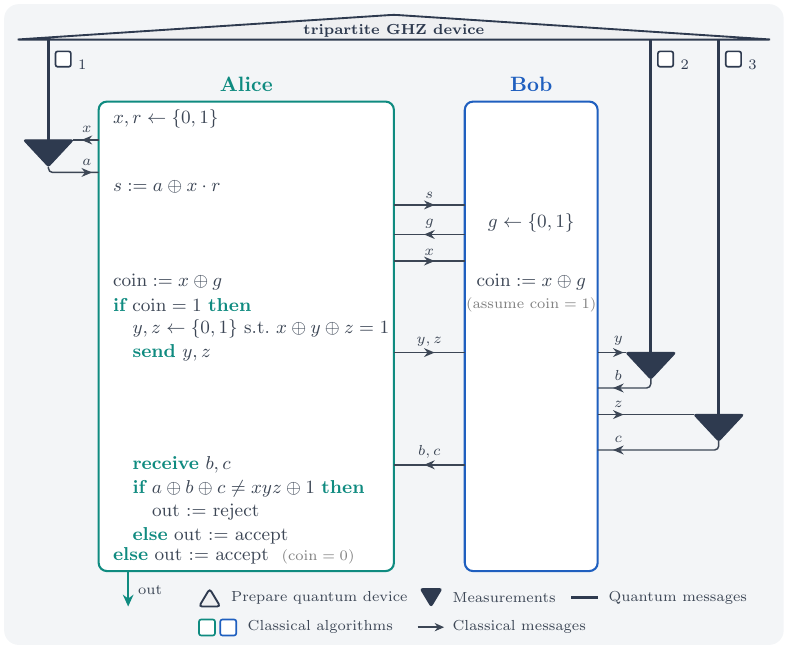}
\par\end{center}%
\end{minipage}
\par\end{centering}
}
\par\end{centering}
\subfloat[\label{fig:Alice-as-Verifier-Mal-Bob-Prot-W} Honest Alice as a verifier
(or referee) while interacting with a malicious Bob in \cref{alg:Protocol-W}.
A simple observation holds: Alice's box can be pushed to Bob's side
as it is assumed to be created by the adversary. After Alice's box
has been created and the protocol begins, the adversary cannot interact
with it. The round where Alice sends bit $x$ is removed without loss
of generality.]{\begin{centering}
\noindent\begin{minipage}[t]{1\columnwidth}%
\begin{center}
\includegraphics[scale=0.85]{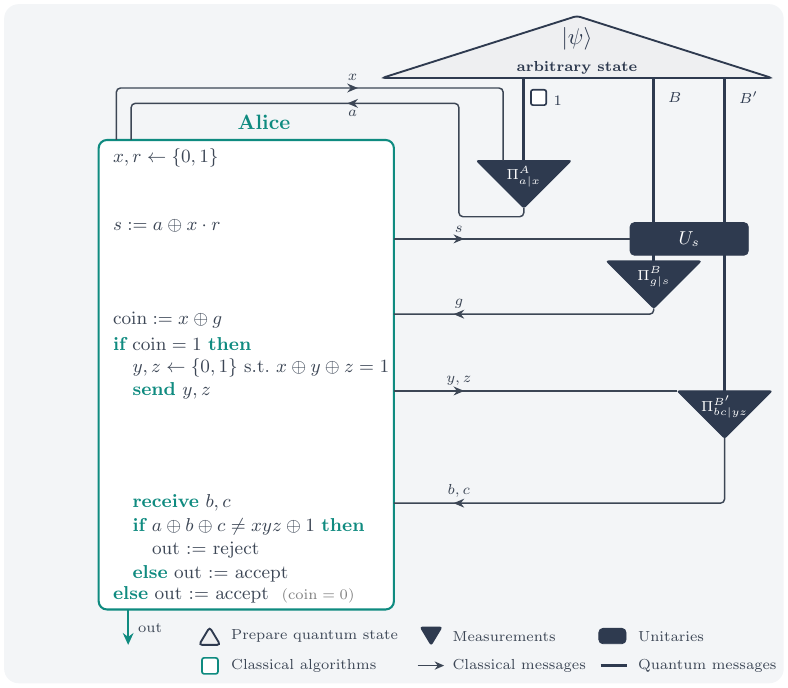}
\par\end{center}%
\end{minipage}
\par\end{centering}

}\caption{Analysing \cref{alg:Protocol-W} when Alice is honest and Bob is malicious.\label{fig:AnalysingW-maliciousBob}}

\end{figure}

\branchcolor{darkgray}{We first present the analysis for when Alice is honest. 
\begin{itemize}
\item For that we need to define Bob's tensor product strategy which can
be used in the protocol, and then derive Bob's cheating probability. 
\item Recall that \cref{alg:Protocol-W} starts with Alice holding 1 box
$\B{}_{1}$ and Bob holding 2 boxes $\B{}_{2},\B{}_{3}$, constituting
some quantum device $(\B{}_{1},\B{}_{2},\B{}_{3})$ that is ideally
supposed to correspond to the optimal GHZ strategy. 
\item We model the Hilbert space corresponding to Alice's box $\B_{1}$
by $\cal H_{A}$.\footnote{We use $\cal H_{A}$ instead of $\cal H_{\B{}_{1}}$ for convenience.}
\item Since we are analysing the case where Alice is honest and Bob is malicious,
we simply model Bob as having two registers, with Hilbert spaces $\cal H_{B}$
and $\cal H_{B'}$. This way the states over $\cal H_{A},\cal H_{B},$
and $\cal H_{B'}$ can be arbitrarily entangled. Bob's Hilbert space
is split into two registers to model a stateful interaction, that
allows Bob to measure part of his system (say register $B$) to produce
the first response, and then use the rest (say register $B'$) for
the second response in \cref{alg:Protocol-W}.
\item Crucially, we do not place any restrictions on the dimensions of these
Hilbert spaces in our analysis. In particular, they can even be infinite
dimensional.
\item We model the interaction between an honest Alice and an arbitrary
malicious Bob as follows (see \Cref{fig:AnalysingW-maliciousBob}).
\begin{itemize}
\item Once the protocol begins, Alice queries her box with a uniformly sampled
random bit $x$ and receives a bit $a$. 
\item Then, she samples a bit $r$ uniformly at random and sends the ``commitment''
$s:=a\oplus x.r$ to Bob. 
\item Malicious Bob implements the unitary $U_{s}:\cal H_{B}\otimes\cal H_{B'}\to\cal H_{B}\otimes\cal H_{B'}$
which depends on the bit \textbf{$s$} sent by Alice. 
\item Then, he performs a projective measurement on $\cal H_{B}$, and sends
the outcome bit $g$ to Alice. 
\item Once Alice receives $g$, she computes $x\oplus g$ which is the value
of the coin, and sends $x$ to Bob. 
\begin{itemize}
\item Since Bob is malicious, and this protocol models \textcolor{gray}{\emph{weak
coin flipping}}, we only need to analyse the $x\oplus g=1$ case.
\item Assuming that Bob has won, Alice will perform a test at her end to
see if Bob had cheated. For this reason, once the protocol proceeds
beyond this point, we can assume that malicious Bob knows $x$ from
the fact that $x\oplus g=1$, which means that we can ignore the round
in which Alice sends the bit $x$ without loss of generality.
\end{itemize}
\item Alice samples bits $y$ and $z$ uniformly at random, such that $x\oplus y\oplus z=1$,
and sends them to Bob. 
\item If Bob was honest, then he would query his two boxes from the GHZ
device.
\item Since Bob is malicious, his behaviour is instead characterised by
a projective measurement on the whole space $\cal H_{B'}$, which
can include other quantum states along with the two boxes he owns,
and which gives two bits $b,c$ as the outcome. 
\end{itemize}
\item By design, a malicious Bob can tamper with Alice's box (i.e. the quantum
state over $\cal H_{A}$) only \emph{before} the protocol begins.
One can view an honest Alice as a verifier who interacts with Bob
in \cref{alg:Protocol-W} (see \Cref{fig:Alice-as-Verifier-Prot-W}).
Then, one can think of pushing Alice's box into Bob's laboratory under
the constraint that the measurement applied on the box, that is based
on Alice's input, \emph{commutes} with the rest of Bob's operations
once the protocol begins (see \Cref{fig:Alice-as-Verifier-Mal-Bob-Prot-W}). 
\item This way, Alice acts as a purely classical referee who interacts with
the adversary in control of spaces $\cal H_{A},\cal H_{B},$ and $\cal H_{B'}$
under the constraints that once the interaction begins, the operators
the adversary can apply on $\cal H_{A}$ commute with operators it
can apply on $\cal H_{B}$ and $\cal H_{B'}$.
\item The operators that capture the measurement applied on the box in Alice's
possession are also referred to as Alice's ``box-operators''.
\end{itemize}
}
\begin{defn}[Bob's Tensor Product Strategy \& Correlations $\cal C^{\text{Bob}}_{\qs}(\text{W})$]
 \label{def:Bobs-TP-Strat-Prot-W} Let $\Sigma:=\{0,1\}$. \emph{Bob's
tensor product strategy for Protocol W} is specified by 
\begin{enumerate}
\item Hilbert spaces $\cal H_{A},\cal H_{B},\cal H_{B'}$,
\item a pure state $\ket{\psi}\in\cal H_{A}\otimes\cal H_{B}\otimes\cal H_{B'}$,
\item a unitary $U_{s}$ on $\cal H_{B}\otimes\cal H_{B'}$ for all $s$,
and
\item projective measurements:
\begin{enumerate}
\item \label{enu:AliceBoxOperator-protocolW-honest-alice}$\{\Pi^{A}_{a|x}:a\in\Sigma\}_{x\in\Sigma}$
on $\cal H_{A}$,\hfill{}(Alice's box-operators for $\Box_{1}$)
\item $\{\Pi^{B}_{g|s}:g\in\Sigma\}_{s\in\Sigma}$ on $\cal H_{B}$,\hfill{}(Bob's
operator, first message)
\item $\{\Pi^{B'}_{bc|yz}:b,c\in\Sigma\}_{y,z\in\Sigma}$ on $\cal H_{B'}$\hfill{}(Bob's
operator, second message).
\end{enumerate}
\end{enumerate}
The corresponding correlations are given by
\begin{align*}
p(a,g,b,c|x,s,y,z) & =\bra{\psi}U^{\dagger}_{s}\Pi^{A}_{a|x}\Pi^{B}_{g|s}\Pi^{B'}_{bc|yz}U_{s}\ket{\psi}
\end{align*}
and the set of all such correlations is denoted by $\cal C^{\text{Bob}}_{\qs}(\text{W})$.
\end{defn}

\branchcolor{darkgray}{\begin{notation}
Here we omit the identity operator for better readability, e.g. $\Pi^{A}_{a|x}\otimes\mathbf{1}_{\cal H_{BB'}}$
is written as $\Pi^{A}_{a|x}$. Furthermore, without loss of generality,
one could have dropped the $s$ dependence in $\Pi^{B}_{g|s}$ and
absorbed it in $U_{s}$. However, we keep it because that way the
notation stays consistent with other measurements. 
\end{notation}

It is easy to see how the correlation in \Cref{def:Bobs-TP-Strat-Prot-W}
is derived:
\begin{align*}
p(a,g,b,c|x,s,y,z) & =\left\Vert \Pi^{B'}_{bc|yz}\Pi^{B}_{g|s}U_{s}\Pi^{A}_{a|x}\ket{\psi}\right\Vert ^{2}\\
 & =\bra{\psi}\Pi^{A}_{a|x}U^{\dagger}_{s}\Pi^{B}_{g|s}\Pi^{B'}_{bc|yz}\Pi^{B'}_{bc|yz}\Pi^{B}_{g|s}U_{s}\Pi^{A}_{a|x}\ket{\psi}=\bra{\psi}U^{\dagger}_{s}\Pi^{A}_{a|x}\Pi^{B}_{g|s}\Pi^{B'}_{bc|yz}U_{s}\ket{\psi},
\end{align*}
as these are projective measurements that all act on disjoint Hilbert
spaces (and therefore commute). }

\branchcolor{darkgray}{\begin{itemize}
\item Note that when malicious Bob performs the measurement $\Pi^{B}_{g|s}$,
he should be able to record the measurement outcome in space $\cal H_{B'}$.
The formulation we present is without loss of generality, as a malicious
Bob can always entangle registers over $\cal H_{B}$ and $\cal H_{B'}$
(using the unitary $U_{s}$) to hold the measurement outcome $g$.
\item While in practice, it suffices to model Bob using tensor product strategies,
we also define what it means for Bob to use a commuting strategy for
this protocol. We use this as an intermediate step towards defining
the algebraic strategy---which we then bound using NPA as explained
in \Cref{subsec:The-NPA-Hierarchy}. 
\end{itemize}
}

\begin{defn}[Bob's Quantum Commuting Operator Strategy \& Correlations $\cal C^{\text{Bob}}_{\qc}(\text{W})$]
 \label{def:Bobs-Comm-Strat-Prot-W} Let $\Sigma:=\{0,1\}$. \emph{Bob's
quantum commuting operator strategy for Protocol W} is specified by
\begin{enumerate}
\item a Hilbert space $\cal H$,
\item a pure state $\ket{\psi}\in\cal H$, and
\item projective measurements:
\begin{enumerate}
\item $\{\Pi^{A}_{a|x}:a\in\Sigma\}_{x\in\Sigma}$ on $\cal H$,\hfill{}(Alice's
box-operators for $\Box_{1}$)
\item $\{\Pi^{B}_{gbc|syz}:g,b,c\in\Sigma\}_{s,y,z\in\Sigma}$ on $\cal H$,\hfill{}(models
stateful Bob)
\end{enumerate}
\end{enumerate}
which are subject to the constraints:
\begin{enumerate}
\item Alice's and Bob's measurements commute: i.e., for all $a,x,g,b,c,s,y,z\in\Sigma$
we have,
\[
[\Pi^{A}_{a|x},\Pi^{B}_{gbc|syz}]=0,
\]
\item sequential no-signalling for Bob: i.e., for all $g,s,y,y',z,z'\in\Sigma$
we have,
\[
\sum_{b,c}\Pi^{B}_{gbc|syz}=\sum_{b,c}\Pi^{B}_{gbc|sy'z'}.
\]
\end{enumerate}
The corresponding correlations are given by
\[
p(a,g,b,c|x,s,y,z)=\bra{\psi}\Pi^{A}_{a|x}\Pi^{B}_{gbc|syz}\ket{\psi},
\]
and the set of all such correlations is denoted by $\cal C^{\text{Bob}}_{\qc}(\text{W})$.
\end{defn}

\branchcolor{darkgray}{It is easy to see that Bob's tensor product strategies form a special
case of his commuting operator strategies for \cref{alg:Protocol-W}.}
\begin{prop}
\label{prop:Prot-W-Cqs-is-C-qc-Bob} For any tensor product strategy
used by Bob in Protocol W, there is a quantum commuting operator strategy
which produces the same correlation, i.e.
\[
\cal C^{\text{Bob}}_{\qs}(\text{W})\subseteq\cal C^{\text{Bob}}_{\qc}(\text{W}).
\]
\end{prop}

\branchcolor{blue}{\begin{proof}
We start with a tensor product strategy as in \Cref{def:Bobs-TP-Strat-Prot-W}
specified by: a state $\ket{\psi}\in\cal H_{A}\otimes\cal H_{B}\otimes\cal H_{B'}$,
a unitary $U_{s}$ on $\cal H_{B}\otimes\cal H_{B'}$, and projective
measurements $\{\Pi^{A}_{a|x}\}_{x}$, $\{\Pi^{B}_{g|s}\}_{s}$, $\{\Pi^{B'}_{bc|yz}\}_{y,z}$
where $a,x,g,b,c,s,y,z\in\Sigma$ (recall $\Sigma=\{0,1\}$). Define
the projective measurements 
\[
\{\Pi_{a|x}\}_{x},\quad\text{where}\quad\Pi_{a|x}:=\Pi^{A}_{a|x}\otimes\mathbf{1}_{BB'}
\]
 and 
\[
\{\Pi_{gbc|syz}\}_{s,y,z},\quad\text{where}\quad\Pi_{gbc|syz}:=\mathbf{1}_{A}\otimes\bigg(U^{\dagger}_{s}\left(\Pi^{B}_{g|s}\otimes\Pi^{B'}_{bc|yz}\right)U_{s}\bigg)
\]
that act on the space $\cal H:=\cal H_{A}\otimes\cal H_{B}\otimes\cal H_{B'}$.
By construction, the commutation relations hold: $\Pi_{a|x}\Pi_{gbc|syz}=\Pi_{gbc|syz}\Pi_{a|x}$
for all $a,x,g,b,c,s,y,z\in\Sigma$. We also have sequential no-signalling
for Bob, i.e. for all $g,s,y,y',z,z'$,
\begin{align}
\sum_{b,c}\Pi_{gbc|syz} & =\mathbf{1}_{A}\otimes\sum_{b,c}\bigg(U^{\dagger}_{s}\left(\Pi^{B}_{g|s}\otimes\Pi^{B'}_{bc|yz}\right)U_{s}\bigg)\label{eq:seq-ns-Bob-Prop30}\\
 & =\mathbf{1}_{A}\otimes\bigg(U^{\dagger}_{s}\bigg(\Pi^{B}_{g|s}\otimes\sum_{b,c}\Pi^{B'}_{bc|yz}\bigg)U_{s}\bigg)\nonumber \\
 & =\mathbf{1}_{A}\otimes\bigg(U^{\dagger}_{s}\bigg(\Pi^{B}_{g|s}\otimes\sum_{b,c}\Pi^{B'}_{bc|y'z'}\bigg)U_{s}\bigg)\nonumber \\
 & =\sum_{b,c}\Pi_{gbc|sy'z'}\nonumber 
\end{align}
where the third line follows from normalisation of the projective
measurements $\{\Pi^{B'}_{bc|yz}\}_{y,z}$ in \Cref{def:Bobs-TP-Strat-Prot-W},
i.e. $\sum_{bc}\Pi^{B'}_{bc|yz}=\sum_{bc}\Pi^{B'}_{bc|y'z'}=\mathbf{1}_{B'}$.

Finally, the correlation produced is also the same:
\[
p(a,g,b,c|x,s,y,z)=\bra{\psi}\Pi_{a|x}\Pi_{gbc|syz}\ket{\psi}=\bra{\psi}U^{\dagger}_{s}\Pi^{A}_{a|x}\Pi^{B}_{g|s}\Pi^{B'}_{bc|yz}U_{s}\ket{\psi}.
\]
\end{proof}

}

\branchcolor{darkgray}{One can abstract away the algebraic structure of the commuting operator
strategy above and write it as the following commuting algebraic strategy. }

\begin{defn}[Bob's Commuting Algebraic Strategy \& Correlations $\cal C^{\text{Bob}}_{\alg}(\text{W})$]
 \label{def:Bobs-CommAlg-Strat-Prot-W} Let $\Sigma:=\{0,1\}$. \emph{Bob's
commuting algebraic strategy for Protocol W} is specified by $(\Alg,\phi)$
where $\Alg$ is a $C^{*}$-algebra, whose elements are generated
by 
\[
\mathscr{F}:=\left\{ \fk s_{a|x}:a,x\in\Sigma\right\} \cup\left\{ \fk f_{gbc|syz}:g,b,c,s,y,z\in\Sigma\right\} \cup\{\fk 1\}
\]
subject to the relations $R$: for all $a,a',x,g,g',b,b',c,c',s,y,y',z,z'\in\Sigma$, 
\begin{enumerate}
\item $\mathfrak{s}^{*}_{a|x}=\mathfrak{s}_{a|x}\ \ \text{ and }\ \ \mathfrak{f}^{*}_{gbc|syz}=\mathfrak{f}_{gbc|syz}$\hspace*{\fill}(self-adjointness),
\item $\mathfrak{s}_{a|x}\mathfrak{s}_{a'|x}=\delta_{a,a'}\mathfrak{s}_{a|x}\ \ \text{ and }\ \ \mathfrak{f}_{gbc|syz}\mathfrak{f}_{g'b'c'|syz}=\delta_{g,g'}\delta_{b,b'}\delta_{c,c'}\mathfrak{f}_{gbc|syz}$\hspace*{\fill}(orthogonality),
\item $\sum_{b,c}\mathfrak{f}_{gbc|syz}=\sum_{b,c}\mathfrak{f}_{gbc|sy'z'}$\hspace*{\fill}(sequential
no-signalling within Bob's operators),
\item $[\mathfrak{s}_{a|x},\mathfrak{f}_{gbc|syz}]=0,$\hspace*{\fill}(commutation
b/w Alice's box-operator and Bob's operators),
\item $\sum_{a}\mathfrak{s}_{a|x}=\sum_{g,b,c}\mathfrak{f}_{gbc|syz}=\mathfrak{1}$\hspace*{\fill}(normalisation),
\end{enumerate}
and $\phi:\Alg\to\mathbb{C}$ is a state. The corresponding correlations
are given by 
\[
p(a,g,b,c|x,s,y,z)=\phi(\mathfrak{s}_{a|x}\mathfrak{f}_{gbc|syz}),
\]
 and the set of all such correlations is denoted by $\cal C^{\text{Bob}}_{\alg}(\text{W})$. 
\end{defn}

\branchcolor{darkgray}{It is not hard to see, that every commuting operator strategy can
be realised using a commuting algebraic strategy. }
\begin{prop}
\label{prop:Prot-W-QC-Alg-Bob} For Protocol W we have 
\[
\cal C^{\text{Bob}}_{\qc}(\text{W})\subseteq\cal C^{\text{Bob}}_{\alg}(\text{W}).
\]
\end{prop}

\branchcolor{blue}{\begin{proof}
Given a commuting operator strategy with a state $\ket{\psi}\in\cal H$,
and projective measurements $\{\Pi^{A}_{a|x}\}_{x},\{\Pi^{B}_{gbc|syz}\}_{s,y,z}$
that satisfy the commuting and no-signalling constraints in \Cref{def:Bobs-Comm-Strat-Prot-W},
we can construct a commuting algebraic strategy as described in \Cref{def:Bobs-CommAlg-Strat-Prot-W}
by taking $\Alg\subseteq\cal B(\cal H)$ generated by 
\[
\mathscr{F}:=\left\{ \fk s_{a|x}:a,x\in\Sigma\right\} \cup\left\{ \fk f_{gbc|syz}:g,b,c,s,y,z\in\Sigma\right\} \cup\{\fk 1\},
\]
where $\mathfrak{s}_{a|x}:=\Pi^{A}_{a|x}$ and $\mathfrak{f}_{gbc|syz}:=\Pi^{B}_{gbc|syz}$.
The relations in \Cref{def:Bobs-CommAlg-Strat-Prot-W} are trivially
satisfied. We also have a state $\phi:\Alg\to\mathbb{C}$ which is
defined on it with $\phi(\cdot):=\bra{\psi}(\cdot)\ket{\psi}$, which
produces the same correlation as the quantum commuting operator strategy,
i.e.
\[
p(a,g,b,c|x,s,y,z)=\phi(\mathfrak{s}_{a|x}\mathfrak{f}_{gbc|syz})=\bra{\psi}\Pi^{A}_{a|x}\Pi^{B}_{gbc|syz}\ket{\psi}.
\]

\end{proof}

}

\begin{figure}
\begin{centering}
\includegraphics{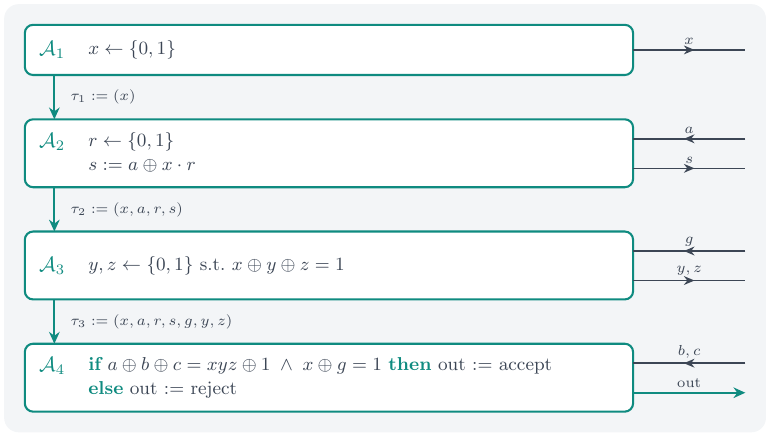}
\par\end{centering}
\caption{\label{fig:W-Honest-Alice-referee} Honest Alice as a classical verifier/referee
in \cref{alg:Protocol-W}. }

\end{figure}

\branchcolor{darkgray}{Now we derive the expression that gives us Bob's winning probability
for \cref{alg:Protocol-W} given a correlation $p$.}

Alice's behaviour can be characterised using classical algorithms
$\cal A_{1},\cal A_{2},\cal A_{3},\cal A_{4}$ (see \cref{fig:W-Honest-Alice-referee}).
The first algorithm $\cal A_{1}$ randomly samples a bit $x$, sends
it to Bob, and forwards the ``transcript so far'' as a string that
encodes $\tau_{1}:=(x)$ to $\cal A_{2}$. Then, $\cal A_{2}$ receives
$a$ from Bob, randomly samples $r$, computes $s:=a\oplus x.r$,
sends $s$ to Bob, and forwards $\tau_{2}:=(x,a,r,s)$ to $\cal A_{3}$.
Algorithm $\cal A_{3}$ receives $g$ from Bob, uniformly samples
bits $y,z$ such that $x\oplus y\oplus z=1$, sends them to Bob, and
forwards $\tau_{3}:=(x,a,r,s,g,y,z)$ to $\cal A_{4}$. Finally, Bob
then sends bits $b,c$ to Alice, and $\cal A_{4}$ checks if the GHZ
predicate, $a\oplus b\oplus c=xyz\oplus1$, is true. If the GHZ predicate
is true, then it outputs \emph{accept} and otherwise outputs \emph{reject}.
Bob wins if $\cal A_{4}$ outputs accept, which is when $x\oplus g=1$
and $a\oplus b\oplus c=xyz\oplus1$.

\branchcolor{darkgray}{Given this interaction and a correlation $p$, Bob's winning probability
can be expressed as follows (we simply write down the conditional
probabilities associated with each interaction separately).\footnote{One could alternatively, treat $a,g,b,c,x,s,y,z$ as random variables
arising from the interaction described above and successively writing
conditional probabilities corresponding to them; see ??.{[}REF Appendix{]}}}
\begin{align}
 & \omega^{\text{Bob}}(\text{W},p)\nonumber \\
 & :=\sum_{\text{all variables}}p(a,g,b,c|x,s,y,z)\pr[x,\tau_{1}]\pr[s,\tau_{2}|a,\tau_{1}]\pr[y,z,\tau_{3}|g,\tau_{2}]\pr[\cal A_{4}\to\text{accept}|b,c,\tau_{3}]\nonumber \\
 & =\sum_{\text{all variables}}p(a,g,b,c|x,s,y,z)\pr[x]\pr[s,r|a,x]\pr[y,z|g,x,a,r,s]\pr[x\oplus g=1,a\oplus b\oplus c=xyz\oplus1|b,c,x,a,r,s,g,y,z]\nonumber \\
 & =\sum_{\text{all variables}}p(a,g,b,c|x,s,y,z)\frac{1}{2}\frac{1}{2}\delta_{s,a\oplus x.r}\frac{1}{2}\delta_{x\oplus y\oplus z,1}\delta_{x\oplus g,1}\delta_{a\oplus b\oplus c,xyz\oplus1}\nonumber \\
 & =\sum_{\text{all variables}}\beta^{\text{Bob}}_{agbc|xsyz}(\text{W})p(a,g,b,c|x,s,y,z).\label{eq:bobs-cheat-prob-prot-W}
\end{align}

Here the last line follows by taking

\begin{equation}
\beta^{\text{Bob}}_{agbc|xsyz}(\text{W}):=\frac{1}{8}\sum_{r}\delta_{x\oplus g,1}\delta_{a\oplus b\oplus c,xyz\oplus1}\delta_{s,a\oplus x.r}\delta_{x\oplus y\oplus z,1}.\label{eq:beta-bobs-winning-prob-prot-W}
\end{equation}

Taking $\text{type}\in\{\qs,\qc,\alg\}$, Bob's winning probability
in \cref{alg:Protocol-W} is defined as 
\[
\omega^{\text{Bob}}_{\text{type}}(\text{W}):=\sup_{p\in\cal C^{\text{Bob}}_{\text{type}}(\text{W})}\omega^{\text{Bob}}(\text{W},p).
\]

A malicious Bob's winning probability (or simply Bob's cheating probability)
in \cref{alg:Protocol-W} is defined as
\begin{equation}
p^{*}_{B}(\text{W}):=\omega^{\text{Bob}}_{\qs}(\text{W}).\label{eq:Prot-W-mal-bob-win-prob}
\end{equation}

\branchcolor{darkgray}{Given an algebraic strategy for Bob $(\Alg,\phi)$, we can now define
the NPA hierarchy to upper bound his winning probability. Since Bob's
winning probability is given by his state $\phi(\mathfrak{s}_{a|x}\mathfrak{f}_{agbc|xsyz})$,
we can express it using elements $\Gamma^{(\ell)}_{\mathfrak{1},\mathfrak{s}_{a|x}\mathfrak{f}_{agbc|xsyz}}$
of a moment matrix, which are present at all levels $\ell\geq1$.\footnote{At $\ell=1$, one can use the fact that $\Gamma^{(\ell)}_{\mathfrak{1},\mathfrak{s}_{a|x}\mathfrak{f}_{agbc|xsyz}}=\Gamma^{(\ell)}_{\mathfrak{s}_{a|x},\mathfrak{f}_{agbc|xsyz}}$
to express the winning probability.} More concretely, we have the following NPA hierarchy.}

Take the $C^{*}$-algebra $\Alg$ generated by 
\begin{equation}
\mathscr{F}^{\text{Bob}}(\text{W}):=\left\{ \fk s_{a|x}:a,x\in\Sigma\right\} \cup\left\{ \fk f_{gbc|syz}:g,b,c,s,y,z\in\Sigma\right\} \cup\{\fk 1\}\label{eq:Bobs-Comm-Alg-Generator-NPA}
\end{equation}
 that satisfies the relations in \Cref{def:Bobs-CommAlg-Strat-Prot-W},
and define the NPA hierarchy as done in \Cref{def:The-NPA-Hierarchy}
with the following objective function:
\begin{equation}
\omega^{(\ell)}_{\text{Bob's NPA}}(\text{W}):=\max_{\Gamma^{(\ell)}}\omega^{(\ell)}_{\text{Bob's NPA}}(\text{W},\Gamma^{(\ell)}),\label{eq:Bobs-NPA-Prot-W}
\end{equation}
where 
\begin{equation}
\omega^{(\ell)}_{\text{Bob's NPA}}(\text{W},\Gamma^{(\ell)}):=\sum_{\text{all variables}}\beta^{\text{Bob}}_{agbc|xsyz}(\text{W})\Gamma^{(\ell)}_{\mathfrak{1},\mathfrak{s}_{a|x}\mathfrak{f}_{gbc|syz}}.\label{eq:Bobs-NPA-Prot-W-Gamma}
\end{equation}

\branchcolor{darkgray}{Unsurprisingly, it turns out that Bob's NPA hierarchy upper bounds
the winning probability obtained using any commuting algebraic strategy.}

\begin{prop}[Bob's NPA hierarchy for Protocol W]
\label{prop:Bobs-NPA-for-Prot-W} For any level $\ell$, it holds
that 
\begin{equation}
\omega^{\text{Bob}}_{\alg}(\text{W})\leq\omega^{(\ell)}_{\text{Bob's NPA}}(\text{W}).\label{eq:Prot-W-Bobs-Alg-leq-NPA}
\end{equation}
\end{prop}

\branchcolor{blue}{\begin{proof}
Taking $\ell'=1$, the $C^{*}$-algebra $\Alg$ generated by $\mathscr{F}^{\text{Bob}}(\text{W})$
(as in \Cref{eq:Bobs-Comm-Alg-Generator-NPA}) that satisfies the
relations in \Cref{def:Bobs-CommAlg-Strat-Prot-W}, and the objective
function $\obj:=\omega^{(\ell)}_{\text{Bob's NPA}}(\text{W})$ (as
in \Cref{eq:Bobs-NPA-Prot-W}), this directly follows from \Cref{thm:Essentially-NPA}.
\end{proof}

}

\branchcolor{darkgray}{Putting \Cref{prop:Prot-W-Cqs-is-C-qc-Bob,prop:Prot-W-QC-Alg-Bob,prop:Bobs-NPA-for-Prot-W},
and \Cref{eq:Prot-W-mal-bob-win-prob} together we get the following
theorem.}
\begin{thm}
\label{thm:main-thm-prot-W-mal-Bob}For Protocol W, Bob's winning
probability is bounded as follows:
\[
p^{*}_{B}(\text{W})=\omega^{\text{Bob}}_{\qs}(\text{W})\leq\omega^{\text{Bob}}_{\qc}(\text{W})\leq\omega^{\text{Bob}}_{\alg}(\text{W})\leq\omega^{(\ell)}_{\text{Bob's NPA}}(\text{W})
\]
for all levels $\ell$.
\end{thm}

\subsubsection{Analysis for Protocol W---Honest Bob\label{subsec:Analysis-Prot-W-Honest-Bob}}

\begin{figure}[h]
\begin{centering}
\includegraphics{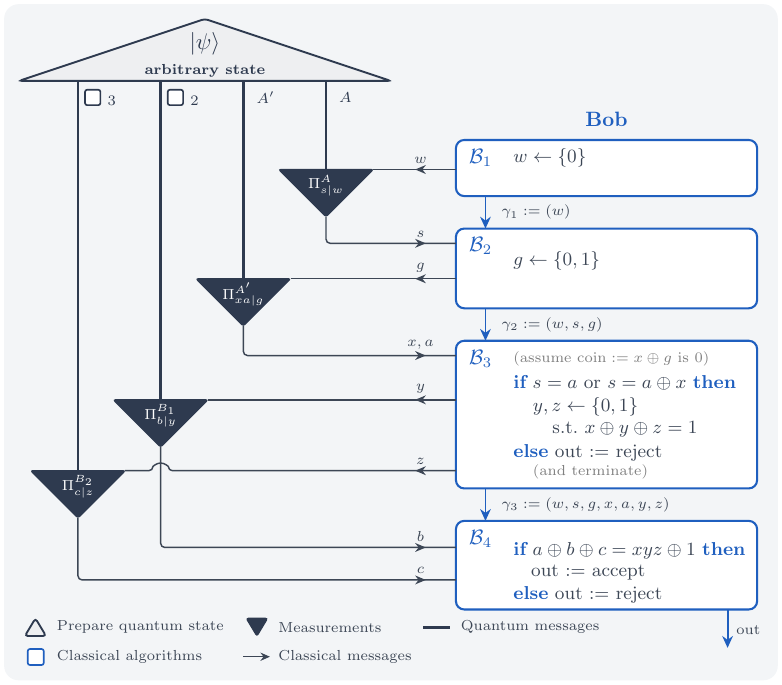}
\par\end{centering}
\caption{Analysing \cref{alg:Protocol-W} when Bob is honest and Alice is malicious.\label{fig:W-Bob-honest}.
Here, register $B_{1}=\protect\B{}_{2}$ and $B_{2}=\protect\B{}_{3}$
where the untrusted device was $(\protect\B{}_{1},\protect\B{}_{2},\protect\B{}_{3})$
with Alice holding $\protect\B{}_{1}$ and Bob holding $\protect\B{}_{2},\protect\B{}_{3}$.}
\end{figure}

\branchcolor{darkgray}{Now we present the analysis for when Bob is honest.
\begin{itemize}
\item Recall that in \cref{alg:Protocol-W}, Alice starts with box $\B{}_{1}$
and Bob starts with boxes $\B{}_{2},\B{}_{3}$, constituting a quantum
device $(\B{}_{1},\B{}_{2},\B{}_{3})$ that is ideally supposed to
correspond to the GHZ strategy.
\item Since Bob is honest, we denote by $\cal H_{B_{1}}$ and $\cal H_{B_{2}}$
the Hilbert spaces corresponding to his boxes $\B{}_{2}$ and $\B{}_{3}$
respectively.\footnote{Again, instead of using $\cal H_{\B{}_{1}},\cal H_{\B{}_{2}}$ we
use $\cal H_{B_{1}},\cal H_{B_{2}}$ for convenience.}
\item Alice, on the other hand is malicious, and we model Alice as a stateful
adversary as we did in \Cref{subsec:Analysis-Prot-W-Honest-Alice}
by ascribing to it the Hilbert spaces $\cal H_{A}$ and $\cal H_{A'}$.
\item As before, these Hilbert spaces may even be infinite dimensional.
\item Bob interacts with any malicious Alice can be modelled as follows
(see \Cref{fig:W-Bob-honest}):
\begin{itemize}
\item Before the protocol begins, the adversary can prepare an arbitrary
state $\ket{\psi}\in\cal H_{A}\otimes\cal H_{A'}\otimes\cal H_{B_{1}}\otimes\cal H_{B_{2}}$.
\item To be consistent with our notation, it helps to start with the honest
party sending the first message. We therefore model this by having
Bob send a fixed string $w$ (i.e. the sample space is a singleton)
to Alice. 
\item Alice sends Bob a bit $s$, which in the honest case should be the
``commitment'' $s:=a\oplus x.r$, where bits $x,r$ are uniformly
sampled and $a$ is the outcome of $\B{}_{1}$ (from a GHZ device
corresponding to the optimal strategy) when queried with $x$.
\item Bob samples a bit $g$ uniformly at random and sends it to Alice. 
\item Since Alice is malicious, and this protocol is for \textcolor{gray}{\emph{weak
coin flipping}}\textcolor{gray}{, we only need to analyse the $x\oplus g=0$
case.}
\begin{itemize}
\item Alice sends bit $x$ to Bob such that $x\oplus g=0$.
\item Given that Alice has won, Bob will perform a test at his end to see
if Alice has cheated.
\item Bob asks Alice to send the bit $a$ (which should correspond to the
output of her box in the honest case)
\item Since we know that Alice is malicious (and only cares about the outcome
where Bob accepts she won), we can compress these 2 steps into one
and assume that on receiving bit $g$, Alice sends the pair $(x,a)$
to Bob.
\item This allows us to model malicious Alice's behaviour using a projective
measurement that takes bit $g$ as input and outputs the pair $(x,a)$.
\end{itemize}
\item Bob checks if $s=a$ or $s=a\oplus x$. If not, he aborts.
\item Finally, Bob samples bits $y,z$ uniformly (such that $x\oplus y\oplus z=1$),
and then checks if the GHZ predicate holds true by querying his two
registers over $\cal H_{B_{1}}$ and $\cal H_{B_{2}}$ with inputs
$y$ and $z$ respectively. Note that Bob queries his two boxes by
shielding them from each other.
\item Alice wins if the GHZ test passes. Otherwise, Bob aborts.
\end{itemize}
\item By design, a malicious Alice can tamper with Bob's two registers only
\emph{before} the protocol begins. As we did in \Cref{subsec:Analysis-Prot-W-Honest-Alice},
we can view this interaction as pushing Bob's registers over $\cal H_{B_{1}}$
and $\cal H_{B_{2}}$ into Alice's (adversary's) laboratory under
the following constraints:
\begin{itemize}
\item The measurement on $\cal H_{B_{1}}$ commutes with Alice's measurements
on spaces $\cal H_{A}$ and $\cal H_{A'}$. Similarly, the measurement
on $\cal H_{B_{2}}$ also commutes with those on spaces $\cal H_{A}$
and $\cal H_{A'}$. 
\item The measurements on $\cal H_{B_{1}}$ commute with those on $\cal H_{B_{2}}$. 
\end{itemize}
\item The operators that capture the measurements applied on the boxes in
Bob's possession are also referred to as Bob's ``box-operators''.
\end{itemize}
This leads to Alice's tensor product strategy for \cref{alg:Protocol-W}.}

\begin{defn}[Alice's Tensor Product Strategy \& Correlations $\cal C^{\text{Alice}}_{\qs}(\text{W})$]
 \label{def:Alice-TP-Strat-Prot-W} Let $\Sigma_{1}=\{0\}$ and $\Sigma_{2}=\{0,1\}$.
\emph{Alice's tensor product strategy for Protocol W} is specified
by
\begin{enumerate}
\item Hilbert spaces $\cal H_{A},\cal H_{A'},\cal H_{B_{1}},\cal H_{B_{2}}$,
\item a pure state $\ket{\psi}\in\cal H_{A}\otimes\cal H_{A'}\otimes\cal H_{B_{1}}\otimes\cal H_{B_{2}}$,
and
\item projective measurements:
\begin{enumerate}
\item $\{\Pi^{A}_{s|w}:s\in\Sigma_{2}\}_{w\in\Sigma_{1}}$ on $\cal H_{A}$,\hfill{}(Alice's
operator, first message)
\item $\{\Pi^{A'}_{xa|g}:x,a\in\Sigma_{2}\}_{g\in\Sigma_{2}}$ on $\cal H_{A'}$,\hfill{}(Alice's
operator, second message)
\item $\{\Pi^{B_{1}}_{b|y}:b\in\Sigma_{2}\}_{y\in\Sigma_{2}}$ on $\cal H_{B_{1}}$,\hfill{}(Bob's
box operators for $\Box_{2}$) 
\item $\{\Pi^{B_{2}}_{c|z}:c\in\Sigma_{2}\}_{z\in\Sigma_{2}}$ on $\cal H_{B_{2}}$\hfill{}(Bob's
box operators for $\Box_{3}$).
\end{enumerate}
\end{enumerate}
The corresponding correlations are given by
\[
p(s,x,a,g,c|w,g,y,z)=\bra{\psi}\Pi^{A}_{s|w}\Pi^{A'}_{xa|g}\Pi^{B_{1}}_{b|y}\Pi^{B_{2}}_{c|z}\ket{\psi}
\]
and the set of all such correlations is denoted by $\cal C^{\text{Alice}}_{\qs}(\text{W})$.
\end{defn}

\branchcolor{darkgray}{In case the alphabet $\Sigma_{1}$ was not a singleton set, we would
have to account for sequentiality by using a unitary $U_{w}$ in Alice's
tensor product startegies, similar to what we did in \Cref{def:Bobs-TP-Strat-Prot-W}.

Also notice how for the malicious Bob scenario, the adversary measured
honest Alice's register at the beginning of the protocol, and here,
in the malicious Alice scenario, the adversary measured honest Bob's
registers at the end of the protocol. This shows that it is possible
to model other protocols using our techniques with small modifications.

Similar to \Cref{def:Bobs-Comm-Strat-Prot-W}, we have the following.}

\begin{defn}[Alice's Quantum Commuting Operator Strategy \& Correlations $\cal C^{\text{Alice}}_{\qc}(\text{W})$]
 \label{def:Alice-Comm-Strat-Prot-W} Let $\Sigma_{1}=\{0\}$ and
$\Sigma_{2}=\{0,1\}$. \emph{Alice's quantum commuting strategy for
Protocol W} is specified by
\begin{enumerate}
\item a Hilbert space $\cal H$,
\item a pure state $\ket{\psi}\in\cal H$, and
\item projective measurements:
\begin{enumerate}
\item for $w\in\Sigma_{1},g\in\Sigma_{2}$, $\{\Pi^{A}_{sxa|wg}:s,x,a\in\Sigma_{2}\}_{w,g}$
on $\cal H$,\hfill{}(models stateful Alice)
\item for $y\in\Sigma_{2}$, $\{\Pi^{B_{1}}_{b|y}:b\in\Sigma_{2}\}_{y}$
on $\cal H$,\hfill{}(Bob's box-operators for $\Box_{2}$)
\item for $z\in\Sigma_{2}$, $\{\Pi^{B_{2}}_{c|z}:c\in\Sigma_{2}\}_{z}$
on $\cal H$,\hfill{}(Bob's box-operators for $\Box_{3}$)
\end{enumerate}
\end{enumerate}
which are subject to the constraints:
\begin{enumerate}
\item Alice's and Bob's measurements commute: i.e., for all $w\in\Sigma_{1}$
and $s,x,a,g,b,y,c,z\in\Sigma_{2}$ we have,
\[
[\Pi^{A}_{sxa|wg},\Pi^{B_{1}}_{b|y}]=[\Pi^{A}_{sxa|wg},\Pi^{B_{2}}_{c|z}]=0,
\]
\item Bob's operators commute: i.e. for all $b,y,c,z\in\Sigma_{2}$ we have,
\[
[\Pi^{B_{1}}_{b|y},\Pi^{B_{2}}_{c|z}]=0,
\]
\item sequential no-signalling for Alice: i.e., for all $w\in\Sigma_{1}$,
$s,g,g'\in\Sigma_{2}$ we have,
\[
\sum_{x,a}\Pi^{A}_{sxa|wg}=\sum_{x,a}\Pi^{A}_{sxa|wg'}.
\]
\end{enumerate}
The corresponding correlations are given by
\[
p(s,x,a,g,c|w,g,y,z)=\bra{\psi}\Pi^{A}_{sxa|wg}\Pi^{B_{1}}_{b|y}\Pi^{B_{2}}_{c|z}\ket{\psi},
\]
and the set of all such correlations is denoted by $\cal C^{\text{Alice}}_{\qc}(\text{W})$.
\end{defn}

\begin{rem}[Commuting instead of sequential directly]
 \label{rem:Alice-Strat-Commuting-Instead-of-Seq}Note that since
$\Sigma_{1}$ is a singleton, the no-signalling condition (see constraint
3 above) also holds trivially in the other direction, i.e. $\sum_{s}\Pi^{A}_{sxa|wg}=\sum_{s}\Pi^{A}_{sxa|w'g}$
simply because $w=w'$ (as $w,w'\in\Sigma_{1}=\{0\}$). One could
therefore have used different operators $\Pi^{A'}_{xa|g},\Pi^{A}_{s|w}$
both acting on $\cal H$ and with $[\Pi^{A'}_{xa|g},\Pi^{A}_{s|w}]=0$
while ensuring that the tensor product strategy is a special case
even now. Let us call it the ``second approach'' to contrast with
\Cref{def:Alice-Comm-Alg-Strat-Prot-W}. Thus, regardless of which
formalisation one uses, the resulting algebraic strategies can be
shown to produce the same correlations (by proceeding as we did in
\Cref{thm:ss-is-commuting-alg-NL-Games}---that showed sequentially
symmetric algebraic strategies were the same as commuting algebraic
strategies). Interestingly, continuing the analysis with the ``second
approach'' would result in just a standard NPA. However, here in
\Cref{def:Alice-Comm-Alg-Strat-Prot-W}, we stick to the more generalisable
approach.
\end{rem}

\branchcolor{darkgray}{Similar to \Cref{prop:Prot-W-Cqs-is-C-qc-Bob}, Alice's tensor product
strategies form a special case of her commuting operator strategies
for \cref{alg:Protocol-W}.}

\begin{prop}
\label{prop:Prot-W-Cqs-is-C-qc-Alice} For any tensor product strategy
used by Alice in Protocol W, there is a quantum commuting operator
strategy which produces the same correlation, i.e.
\[
\cal C^{\text{Alice}}_{\qs}(\text{W})\subseteq\cal C^{\text{Alice}}_{\qc}(\text{W}).
\]
\end{prop}

\branchcolor{blue}{\begin{proof}
The proof follows directly by taking a tensor product strategy given
by $\ket{\psi}\in\cal H_{A}\otimes\cal H_{A'}\otimes\cal H_{B_{1}}\otimes\cal H_{B_{2}}$
and projective measurements $\{\Pi^{A}_{s|w}:s\in\Sigma_{2}\}_{w\in\Sigma_{1}},\{\Pi^{A'}_{xa|g}:x,a\in\Sigma_{2}\}_{g\in\Sigma_{2}},\{\Pi^{B_{1}}_{b|y}:b\in\Sigma_{2}\}_{y\in\Sigma_{2}},\{\Pi^{B_{2}}_{c|z}:c\in\Sigma_{2}\}_{z\in\Sigma_{2}}$
as in \Cref{def:Alice-TP-Strat-Prot-W}, defining 
\[
\Pi_{sxa|wg}:=\Pi^{A}_{s|w}\otimes\Pi^{A'}_{xa|g}\otimes\mathbf{1}_{B_{1}B_{2}},\quad\Pi_{b|y}:=\Pi^{B_{1}}_{b|y}\otimes\mathbf{1}_{AA'B_{2}},\quad\Pi_{c|z}:=\Pi^{B_{2}}_{c|z}\otimes\mathbf{1}_{AA'B}
\]
over the Hilbert space $\cal H:=\cal H_{A}\otimes\cal H_{A'}\otimes\cal H_{B_{1}}\otimes\cal H_{B_{2}}$
and using similar arguments as in \Cref{prop:Prot-W-Cqs-is-C-qc-Bob}.
\end{proof}

}

\branchcolor{darkgray}{\begin{itemize}
\item Note how the measurements over Bob's two box-operators commute as
he is honest.
\item The way we defined Bob's commuting algebraic strategy (see \Cref{def:Bobs-CommAlg-Strat-Prot-W}),
we can also define Alice's algebraic strategy analogously.
\end{itemize}
}
\begin{defn}[Alice's Commuting Algebraic Strategy \& Correlations $\cal C^{\text{Alice}}_{\alg}(\text{W})$]
 \label{def:Alice-Comm-Alg-Strat-Prot-W} Let $\Sigma_{1}=\{0\}$
and $\Sigma_{2}=\{0,1\}$. \emph{Alice's commuting algebraic strategy
for Protocol W} is specified by $(\Alg,\phi)$ where $\Alg$ is a
$C^{*}$-algebra, whose elements are generated by
\[
\mathscr{F}:=\{\mathfrak{f}_{sxa|wg}:w\in\Sigma_{1},\ s,x,a,g\in\Sigma_{2}\}\cup\{\mathfrak{s}_{b|y}:b,y\in\Sigma_{2}\}\cup\{\mathfrak{t}_{c|z}:c,z\in\Sigma_{2}\}\cup\{\fk 1\}
\]
subject to relations $R$: for all $w\in\Sigma_{1}$ and $s,x,a,g,b,y,c,z\in\Sigma_{2}$
together with their primes, $s',x',a',g',b',c'\in\Sigma_{2}$,
\begin{enumerate}
\item $\mathfrak{f}^{*}_{sxa|wg}=\mathfrak{f}_{sxa|wg}\text{ , }\mathfrak{s}^{*}_{b|y}=\mathfrak{s}_{b|y}\text{ and, }\mathfrak{t}^{*}_{c|z}=\mathfrak{t}_{c|z}$\hspace*{\fill}(self-adjointness),
\item $\mathfrak{f}_{sxa|wg}\mathfrak{f}_{s'x'a'|wg}=\delta_{s,s'}\delta_{x,x'}\delta_{a,a'}\mathfrak{f}_{sxa|wg}\text{ , }\mathfrak{s}_{b|y}\mathfrak{s}_{b'|y}=\delta_{b,b'}\mathfrak{s}_{b|y}\text{ and, }\mathfrak{t}_{c|z}\mathfrak{t}_{c'|z}=\delta_{c,c'}\mathfrak{f}_{c|z}$\hspace*{\fill}(orthogonality),
\item $\sum_{x,a}\mathfrak{f}_{sxa|wg}=\sum_{x,a}\mathfrak{f}_{sxa|wg'}$\hspace*{\fill}(sequential
no-signalling within Alice's operators),
\item $[\mathfrak{f}_{sxa|wg},\mathfrak{s}_{b|y}]=[\mathfrak{f}_{sxa|wg},\mathfrak{t}_{c|z}]=0$\hspace*{\fill}(commutation
relations between Alice and Bob's box-operators),
\item $[\mathfrak{s}_{b|y},\mathfrak{t}_{c|z}]=0$\hspace*{\fill}(commutation
relations between Bob's box-operators),
\item $\sum_{s,x,a}\mathfrak{f}_{sxa|wg}=\sum_{b}\mathfrak{s}_{b|y}=\sum_{c}\mathfrak{t}_{c|z}=\mathfrak{1}$\hspace*{\fill}(normalisation),
\end{enumerate}
and $\phi:\Alg\to\mathbb{C}$ is a state. The corresponding correlations
are given by
\[
p(s,x,a,b,c|w,g,y,z)=\phi(\mathfrak{f}_{sxa|wg}\mathfrak{s}_{b|y}\mathfrak{t}_{c|z}),
\]
and the set of all such correlations is denoted by $\cal C^{\text{Alice}}_{\alg}(\text{W})$.
\end{defn}

\branchcolor{darkgray}{Similar to \Cref{prop:Prot-W-QC-Alg-Bob}, we have the following.}
\begin{prop}
\label{prop:Prot-W-QC-Alg-Alice} For Protocol W we have 
\[
\cal C^{\text{Alice}}_{\qc}(\text{W})\subseteq\cal C^{\text{Alice}}_{\alg}(\text{W}).
\]
\end{prop}

\branchcolor{blue}{\begin{proof}
This follows directly by generating the algebra $\Alg\subseteq\cal B(\cal H)$
using generators $\fk f_{xsa|wg}:=\Pi^{A}_{xsa|wg},\fk s_{b|y}:=\Pi^{B_{1}}_{b|y}$
and $\fk t_{c|z}:=\Pi^{B_{2}}_{c|z}$ which will satisfy the relations
in \Cref{def:Alice-Comm-Alg-Strat-Prot-W}, and taking a state $\phi:\Alg\to\mathbb{C}$,
such that $\phi(\cdot):=\bra{\psi}(\cdot)\ket{\psi}$; where $\Pi^{A}_{xsa|wg},\Pi^{B_{1}}_{b|y}$
and $\Pi^{B_{2}}_{c|z}$ are projective measurements, and $\ket{\psi}$
is a state that comes from a quantum commuting strategy (over a Hilbert
space $\cal H$) as in \Cref{def:Alice-Comm-Strat-Prot-W}.
\end{proof}

}

 \branchcolor{darkgray}{We now derive the expression that gives Alice's winning probability
for \cref{alg:Protocol-W} given a correlation $p$.}

Bob's behaviour can be characterised using classical algorithms $\cal B_{1},\cal B_{2},\cal B_{3},\cal B_{4}$
(see \Cref{fig:W-Bob-honest}). First $\cal B_{1}$ sends a fixed
input $w$ to Alice and forwards the string $\gamma_{1}:=(w)$ to
$\cal B_{2}$. $\cal B_{2}$ receives Alice's bit $s$, randomly samples
bit $g$, sends it to Alice, and forwards $\gamma_{2}:=(w,s,g)$ to
$\cal B_{3}$. $\cal B_{3}$ then receives $x,a$, checks if $s=a$
or $s=a\oplus x$. If not, then Bob aborts. $\cal B_{3}$ then samples
bits $y,z$ such that $x\oplus y\oplus z=1$, and sends $y$ to the
register over $\cal H_{B_{1}}$ and $z$ to the register over $\cal H_{B_{2}}$,
ensuring that these registers are shielded from each other. $\cal B_{3}$
forwards the string $\gamma_{3}:=(w,s,g,x,a,y,z)$ to $\cal B_{4}$.
Finally, $\cal B_{4}$ receives the output bits $b$ and $c$ from
the two registers and outputs \emph{accept} if $a\oplus b\oplus c=xyz\oplus1$.
Alice wins if $\cal B_{4}$ outputs accept, which is when $x\oplus g=0$,
$s=a$ or $s=a\oplus x$, and $a\oplus b\oplus c=xyz\oplus1$. Given
this interaction and a correlation $p$, Alice's winning probability
is given by, 
\begin{align}
 & \omega^{\text{Alice}}(\text{W},p)\nonumber \\
 & :=\sum_{\text{all variables}}p(s,x,a,b,c|w,g,y,z)\pr[w,\gamma_{1}]\pr[g,\gamma_{2}|s,\gamma_{1}]\pr[y,z,\gamma_{3}|x,a,\gamma_{2}]\pr[\cal B_{4}\to\text{accept}|b,c,\gamma_{3}]\nonumber \\
 & =\sum_{\text{all variables}}\beta^{\text{Alice}}_{sxabc|wgyz}(\text{W})p(s,x,a,b,c|w,g,y,z).\label{eq:alices-cheat-prob-prot-W}
\end{align}

Here we use
\[
\beta^{\text{Alice}}_{sxabc|wgyz}(\text{W}):=\frac{1}{4}(\delta_{s,a}+\delta_{s,a\oplus x})\delta_{x\oplus y\oplus z,1}\delta_{x\oplus g,0}\delta_{a\oplus b\oplus c=xyz\oplus1}
\]

Taking $\text{type}\in\{\qs,\qc,\alg\}$, Alice's winning probability
in \cref{alg:Protocol-W} in is given by 
\[
\omega^{\text{Alice}}_{\text{type}}(\text{W}):=\sup_{p\in\cal C^{\text{Alice}}_{\text{type}}(\text{W})}\omega^{\text{Alice}}(\text{W},p).
\]

A malicious Alice's winning probability (or simply Alice's cheating
probability) for \cref{alg:Protocol-W} is defined as
\begin{equation}
p^{*}_{A}(\text{W}):=\omega^{\text{Alice}}_{\qs}(\text{W}).\label{eq:Prot-W-mal-alice-win-prob}
\end{equation}

\branchcolor{darkgray}{Given an algebraic strategy for Alice $(\Alg,\phi)$, we can now define
the NPA hierarchy to upper bound her winning probability. Since Alice's
winning probability is given by $\phi(\mathfrak{f}_{sxa|wg}\mathfrak{s}_{b|y}\mathfrak{t}_{c|z})$,
we can express it using elements $\Gamma^{(\ell)}_{\fk 1,\mathfrak{f}_{sxa|wg}\mathfrak{s}_{b|y}\mathfrak{t}_{c|z}}$
of a moment matrix for any level $\ell\geq2$. More concretely, we
have the following NPA hierarchy.}

Take the $C^{*}$-algebra $\Alg$ generated by 
\begin{equation}
\mathscr{F}^{\text{Alice}}(\text{W}):=\{\mathfrak{f}_{sxa|wg}:w\in\Sigma_{1},\ s,x,a,g\in\Sigma_{2}\}\cup\{\mathfrak{s}_{b|y}:b,y\in\Sigma_{2}\}\cup\{\mathfrak{t}_{c|z}:c,z\in\Sigma_{2}\}\cup\{\fk 1\}\label{eq:Alices-Comm-Alg-Generator-NPA}
\end{equation}
that satisfies the relations in \Cref{def:Alice-Comm-Alg-Strat-Prot-W},
and define the NPA hierarchy as done in \Cref{def:The-NPA-Hierarchy}
with the following objective function:
\begin{equation}
\omega^{(\ell)}_{\text{Alice's NPA}}(\text{W}):=\max_{\Gamma^{(\ell)}}\omega^{(\ell)}_{\text{Alice's NPA}}(\text{W},\Gamma^{(\ell)}),\label{eq:Alice-NPA-Prot-W}
\end{equation}
where 
\begin{equation}
\omega^{(\ell)}_{\text{Alice's NPA}}(\text{W},\Gamma^{(\ell)}):=\sum_{\text{all variables}}\beta^{\text{Alice}}_{sxabc|wgyz}(\text{W})\Gamma^{(\ell)}_{\fk 1,\mathfrak{f}_{sxa|wg}\mathfrak{s}_{b|y}\mathfrak{t}_{c|z}}.\label{eq:Alice-NPA-Prot-W-Gamma}
\end{equation}

\branchcolor{darkgray}{ Similar to \Cref{prop:Bobs-NPA-for-Prot-W}, we have the following.}
\begin{prop}[Alice's NPA hierarchy for Protocol W]
\label{prop:Alices-NPA-for-Prot-W} For any level $\ell\geq2$, it
holds that 
\begin{equation}
\omega^{\text{Alice}}_{\alg}(\text{W})\leq\omega^{(\ell)}_{\text{Alice's NPA}}(\text{W}).\label{eq:Prot-W-Alice-Alg-leq-NPA}
\end{equation}
\end{prop}

\branchcolor{blue}{\begin{proof}
Taking $\ell'=2$, the $C^{*}$-algebra $\Alg$ generated by $\mathscr{F}^{\text{Alice}}(\text{W})$
(as in \Cref{eq:Alices-Comm-Alg-Generator-NPA}) that satisfies the
relations in \Cref{def:Alice-Comm-Alg-Strat-Prot-W}, and the objective
function $\obj:=\omega^{(\ell)}_{\text{Alice's NPA}}(\text{W})$ (as
in \Cref{eq:Alice-NPA-Prot-W}), this directly follows from \Cref{thm:Essentially-NPA}.
\end{proof}

}

\branchcolor{darkgray}{Putting \Cref{prop:Prot-W-Cqs-is-C-qc-Alice,prop:Prot-W-QC-Alg-Alice,prop:Alices-NPA-for-Prot-W},
and \Cref{eq:Prot-W-mal-alice-win-prob} together we get the following
theorem.}
\begin{thm}
\label{thm:main-thm-prot-W-mal-Alice} For Protocol W, Alice's winning
probability is bounded as follows:
\[
p^{*}_{A}(\text{W})=\omega^{\text{Alice}}_{\qs}(\text{W})\leq\omega^{\text{Alice}}_{\qc}(\text{W})\leq\omega^{\text{Alice}}_{\alg}(\text{W})\leq\omega^{(\ell)}_{\text{Alice's NPA}}(\text{W})
\]
for all levels $\ell\geq2$.
\end{thm}

\subsubsection{Analysis for Protocols P and Q\label{subsec:Analysis-for-Protocols-P-and-Q}}

\branchcolor{darkgray}{In this section we discuss how to handle the guarantee an honest party
has from implementing the prior self-testing phase as described in
\Cref{prop:Prior-Self-Test-Guarantee}.}

\textbf{Analysis for Protocol P: }Since Bob does not perform the prior
self-test in \cref{alg:Protocol-P}, he does not have a guarantee
on his boxes. This means that the analysis for an honest Bob is the
same as in \Cref{subsec:Analysis-Prot-W-Honest-Bob}.

\begin{figure}
\begin{centering}
\includegraphics{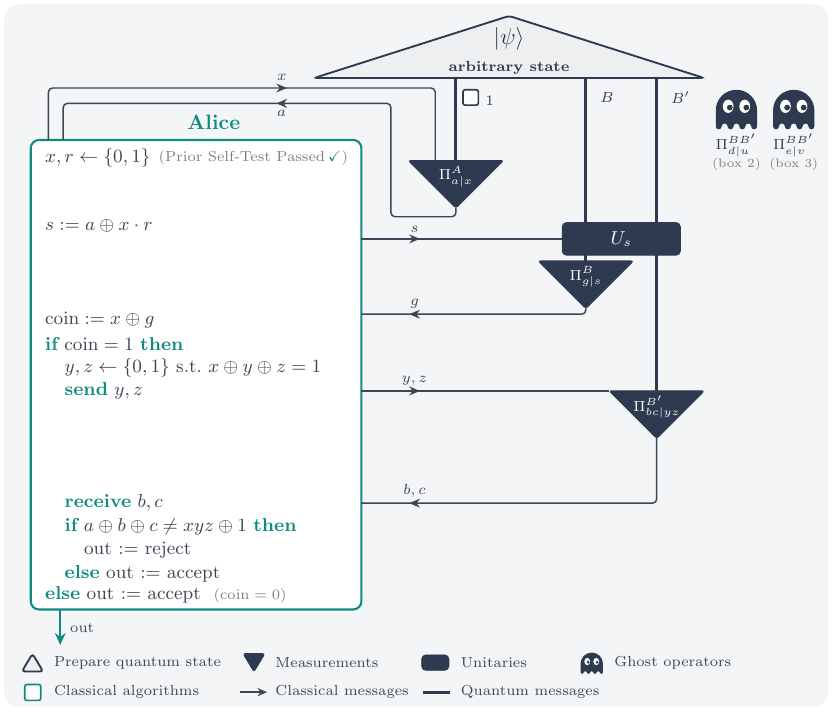}
\par\end{centering}
\caption{Analysing \cref{alg:Protocol-P} when Bob is malicious and Alice has
the prior self-test guarantee, enforced using ghost operators. \label{fig:P-Alice-honest} }
\end{figure}

\branchcolor{darkgray}{\begin{itemize}
\item Recall \cref{alg:Protocol-P}. Here, Alice performs prior self-testing:
i.e she samples a random index $j$, asks Bob to send his boxes from
all other devices, and performs the GHZ test on them. If all the tests
pass, then she has the guarantee that the $j$-th device will satisfy
the GHZ predicate with probability at least $1-\epsilon$. This parameter
$\epsilon$ depends on the number of devices tested during the prior
self-test. After the prior self-test is complete, and the devices
pass the test, Alice runs \cref{alg:Protocol-W} with the $j$-th
device to complete the task of weak coin flipping.
\item The analysis for honest Alice in \cref{alg:Protocol-P} is as follows:
\begin{itemize}
\item It follows the same structure as in \Cref{subsec:Analysis-Prot-W-Honest-Alice},
where the adversary has control over Hilbert spaces $\cal H_{A},\cal H_{B},\cal H_{B'}$. 
\item The adversary prepares a pure state $\ket{\psi}$ over these Hilbert
spaces. As done in \Cref{subsec:Analysis-Prot-W-Honest-Alice}, Alice's
box is measured using the box-operators $\Pi^{A}_{a|x}$ (see \Cref{enu:AliceBoxOperator-protocolW-honest-alice},
\Cref{def:Bobs-TP-Strat-Prot-W}).
\item Now, the prior self-testing guarantee from \Cref{prop:Prior-Self-Test-Guarantee}
asserts that the states in the tested device will satisfy the GHZ
predicate with probability $1-\epsilon$.
\item More concretely, this guarantee \textcolor{gray}{\emph{asserts }}\textcolor{gray}{the
existence of measurement operators $\Pi^{BB'}_{d|u}$ and $\Pi^{BB'}_{e|v}$
( see \Cref{fig:P-Alice-honest}) over Bob's Hilbert space $\cal H_{BB'}$
such that, $[\Pi^{BB'}_{d|u},\Pi^{BB'}_{e|v}]=0$ and}\footnote{One could insist on the tensor product structure and require the existence
of registers $G,G'$ such that $B\otimes B'=G\otimes G'$ and $\Pi_{d|u}$
acts non-trivially on $G$ while $\Pi_{e|v}$ acts non-trivially on
$G'$. For us, this will not matter (since we only care about an upper
bound in this work) and so we directly consider the simpler requirement
that $\Pi_{d|u}$ and $\Pi_{e|v}$ both act on $B\otimes B'$, and
commute with each other.}\textcolor{gray}{
\[
\frac{1}{4}\sum_{a,x,d,u,e,v}\delta_{x\oplus u\oplus v,1}\delta_{a\oplus d\oplus e,xuv\oplus1}\bra{\psi}\Pi^{A}_{a|x}\Pi^{BB'}_{d|u}\Pi^{BB'}_{e|v}\ket{\psi}\geq1-\epsilon.
\]
}
\item As we did in \Cref{subsec:Analysis-Prot-W-Honest-Alice}, we can view
Alice as a classical referee that interacts with the adversary in
control of spaces $\cal H_{A},\cal H_{B},$ and $\cal H_{B'}$. 
\item We call these additional operators, \textcolor{gray}{\emph{ghost operators}}\textcolor{gray}{{}
as their existence is guaranteed }from \Cref{prop:Prior-Self-Test-Guarantee},
but a malicious Bob may or may not use them during the protocol. \textcolor{gray}{}
\end{itemize}
\item As in \Cref{subsec:Analysis-Prot-W-Honest-Alice}, the operators that
capture the measurement applied on the box in Alice's possession are
also referred to as Alice's ``box-operators''.
\item This gives us the following definition for Bob's tensor product strategy.
\end{itemize}
}

\emph{}

\begin{defn}[Bob's Tensor Product Strategy \& Correlations $\cal C^{\text{Bob}}_{\qs}(\text{P},\epsilon)$ ]
 \label{def:Bobs-TP-Strat-Prot-P} Let $\Sigma=\{0,1\}$. \emph{Bob's
tensor product strategy for Protocol P with an $\epsilon$-prior self-test
}is specified by
\begin{enumerate}
\item Hilbert spaces $\cal H_{A},\cal H_{B},\cal H_{B'}$,
\item a state $\ket{\psi}\in\cal H_{A}\otimes\cal H_{B}\otimes\cal H_{B'}$, 
\item a unitary $U_{s}$ on $\cal H_{B}\otimes\cal H_{B'}$ for all $s$,
and
\item projective measurements:
\begin{enumerate}
\item $\{\Pi^{A}_{a|x}:a\in\Sigma\}_{x\in\Sigma}$ on $\cal H_{A}$,\hfill{}(Alice's
box-operators for $\Box_{1}$)
\item $\{\Pi^{B}_{g|s}:g\in\Sigma\}_{s\in\Sigma}$ on $\cal H_{B}$,\hfill{}(Bob's
operator, first message)
\item $\{\Pi^{B'}_{bc|yz}:b,c\in\Sigma\}_{y,z\in\Sigma}$ on $\cal H_{B'}$,\hfill{}(Bob's
operator, second message)
\item $\{\Pi^{BB'}_{d|u}:d\in\Sigma\}_{u\in\Sigma}$ on $\cal H_{BB'}$,\hfill{}(Bob's
ghost operators for box 2)
\item $\{\Pi^{BB'}_{e|v}:e\in\Sigma\}_{v\in\Sigma}$ on $\cal H_{BB'}$,\hfill{}(Bob's
ghost operators for box 3)
\end{enumerate}
\end{enumerate}
subject to the constraints:\footnote{Notational clarification: $\Box_{1}$ is the register that is actually
held by Alice and Bob's ghost operators for boxes 2 and 3 are modelled
as acting over the Hilbert space $\cal H_{BB'}$.}
\begin{enumerate}
\item the prior self-test guarantee,
\begin{equation}
\frac{1}{4}\sum_{a,x,d,u,e,v}\delta_{x\oplus u\oplus v,1}\delta_{a\oplus d\oplus e,xuv\oplus1}\bra{\psi}\Pi^{A}_{a|x}\Pi^{BB'}_{d|u}\Pi^{BB'}_{e|v}\ket{\psi}\geq1-\epsilon,\label{eq:Prot-P-prior-ST-Guarantee}
\end{equation}
\item Bob's ghost operators commute with each other, i.e. for all $d,u,e,v\in\Sigma$,
\[
[\Pi^{BB'}_{d|u},\Pi^{BB'}_{e|v}]=0.
\]
\end{enumerate}
The corresponding correlations are given by
\begin{align*}
p_{\epsilon}(a,g,b,c|x,s,y,z) & =\bra{\psi}U^{\dagger}_{s}\Pi^{A}_{a|x}\Pi^{B}_{g|s}\Pi^{B'}_{bc|yz}U_{s}\ket{\psi}
\end{align*}
and the set of all such correlations is denoted by $\cal C^{\text{Bob}}_{\qs}(\text{P},\epsilon)$.
\end{defn}

\branchcolor{darkgray}{\begin{itemize}
\item Here \Cref{eq:Prot-P-prior-ST-Guarantee} comes from the value of
the GHZ game, which is at least $1-\epsilon$.
\item The fact that the ghost operators commute with the measurement applied
on Alice's box is immediate due to the tensor product structure.
\item Similar to \Cref{def:Bobs-Comm-Strat-Prot-W}, one can define the
quantum commuting operator strategy for \cref{alg:Protocol-P}.
\end{itemize}
}
\begin{defn}[Bob's Quantum Commuting Operator Strategy \& Correlations $\cal C^{\text{Bob}}_{\qc}(\text{P},\epsilon)$]
 \label{def:Bobs-Comm-Strat-Prot-P} Let $\Sigma:=\{0,1\}$. \emph{Bob's
quantum commuting operator strategy for Protocol P with an $\epsilon$-prior
self-test} is specified by
\begin{enumerate}
\item a Hilbert space $\cal H$,
\item a pure state $\ket{\psi}\in\cal H$, and
\item projective measurements:
\begin{enumerate}
\item $\{\Pi^{A}_{a|x}:a\in\Sigma\}_{x\in\Sigma}$ on $\cal H$,\hfill{}(Alice's
box-operator for $\Box_{1}$) 
\item $\{\Pi^{B}_{gbc|syz}:g,b,c\in\Sigma\}_{s,y,z\in\Sigma}$ on $\cal H$,\hfill{}(models
stateful Bob)
\item $\{\Pi^{B}_{d|u}:d\in\Sigma\}_{u\in\Sigma}$ on $\cal H$,\hfill{}(Bob's
ghost operators for box 2)
\item $\{\Pi^{B}_{e|v}:e\in\Sigma\}_{v\in\Sigma}$ on $\cal H$,\hfill{}(Bob's
ghost operators for box 3)
\end{enumerate}
\end{enumerate}
which are subject to the constraints:
\begin{enumerate}
\item Alice's and Bob's measurements commute: i.e., for all $a,x,g,b,c,s,y,z\in\Sigma$
we have,
\[
[\Pi^{A}_{a|x},\Pi^{B}_{gbc|syz}]=0,
\]
\item sequential no-signalling for Bob: i.e., for all $g,s,y,y',z,z'\in\Sigma$
we have,
\[
\sum_{b,c}\Pi^{B}_{gbc|syz}=\sum_{b,c}\Pi^{B}_{gbc|sy'z'},
\]
\item the prior self-test guarantee,
\begin{equation}
\frac{1}{4}\sum_{a,x,d,u,e,v}\delta_{x\oplus u\oplus v,1}\delta_{a\oplus d\oplus e,xuv\oplus1}\bra{\psi}\Pi^{A}_{a|x}\Pi^{B'}_{d|u}\Pi^{B}_{e|v}\ket{\psi}\geq1-\epsilon,\label{eq:Prot-P-prior-ST-Guarantee-qc}
\end{equation}
\item Bob's ghost operators commute with each other: i.e. for all $d,u,e,v\in\Sigma$,
\[
[\Pi^{B}_{d|u},\Pi^{B}_{e|v}]=0,
\]
\item Alice's box operator commutes with Bob's ghost operators: i.e. for
all $a,x,d,u,e,v\in\Sigma$,
\[
[\Pi^{A}_{a|x},\Pi^{B}_{d|u}]=[\Pi^{A}_{a|x},\Pi^{B}_{e|v}]=0.
\]
\end{enumerate}
The corresponding correlations are given by
\[
p_{\epsilon}(a,g,b,c|x,s,y,z)=\bra{\psi}\Pi^{A}_{a|x}\Pi^{B}_{gbc|syz}\ket{\psi},
\]
and the set of all such correlations is denoted by $\cal C^{\text{Bob}}_{\qc}(\text{P},\epsilon)$.
\end{defn}

\branchcolor{darkgray}{It is easy to see that Bob's tensor product strategies form a special
case of his commuting operator strategies for \cref{alg:Protocol-P}.}
\begin{prop}
\label{prop:Prot-P-Cqs-is-in-Cqc-Bob} For any tensor product strategy
used by Bob in Protocol P, there is a quantum commuting operator strategy
which produces the same correlation, i.e.
\[
\cal C^{\text{Bob}}_{\qs}(\text{P},\epsilon)\subseteq\cal C^{\text{Bob}}_{\qc}(\text{P},\epsilon).
\]
\end{prop}

\branchcolor{blue}{\begin{proof}
This proof follows directly from \Cref{prop:Prot-W-Cqs-is-C-qc-Bob}
and taking the ghost operators 
\[
\{\Pi_{d|u}\}_{u},\quad\text{where}\quad\Pi_{d|u}:=\Pi^{BB'}_{d|u}\otimes\mathbf{1}_{A},
\]
\[
\{\Pi_{e|v}\}_{v},\quad\text{where}\quad\Pi_{e|v}:=\Pi^{BB'}_{e|v}\otimes\mathbf{1}_{A}.
\]

It is easy to see by direct substitution that these operators satisfy
the commuting relations and the prior self-testing guarantee in \Cref{def:Bobs-TP-Strat-Prot-P}.
\end{proof}

}

\branchcolor{darkgray}{To define Bob's algebraic strategy for \cref{alg:Protocol-P}, we
use a unital $C^{*}$-algebra with elements $\mathfrak{s}_{a|x},\mathfrak{f}_{gbc|syz}$
as we did in \Cref{def:Bobs-CommAlg-Strat-Prot-W}.

To capture the existence of operators (that dishonest Bob may or may
not use) that characterise his two boxes, we introduce elements $\mathfrak{g}_{d|g},\mathfrak{h}_{e|h}$
as the \emph{ghost operators} into the set of generators that generate
this algebra. More formally, we have the following definition.}
\begin{defn}[Bob's Commuting Algebraic Strategy \& Correlations $\cal C^{\text{Bob}}_{\alg}(\text{P},\epsilon)$]
 \label{def:Bobs-Alg-Strat-Prot-P} Consider the alphabet $\Sigma:=\{0,1\}$.
\emph{Bob's commuting algebraic strategy for Protocol P with an $\epsilon$-prior
self-test }is specified by $(\Alg,\phi)$ where $\Alg$ is a $C^{*}$-algebra,
whose elements are generated by 
\[
\mathscr{F}:=\left\{ \fk s_{a|x}:a,x\in\Sigma\right\} \cup\left\{ \fk f_{gbc|syz}:g,b,c,s,y,z\in\Sigma\right\} \cup\left\{ \fk g_{d|u}:d,u\in\Sigma\right\} \cup\left\{ \fk h_{e|v}:e,v\in\Sigma\right\} \cup\{\fk 1\}
\]
subject to the relations $R$: for all $a,a',x,g,g',b,b',c,c',s,y,y',z,z',d,d',u,e,e',v\in\Sigma$, 
\begin{enumerate}
\item $\mathfrak{s}^{*}_{a|x}=\mathfrak{s}_{a|x},\mathfrak{f}^{*}_{gbc|syz}=\mathfrak{f}_{gbc|syz},\fk g^{*}_{d|u}=\fk g_{d|u},\text{ and }\fk h^{*}_{e|v}=\fk h_{e|v}$\hspace*{\fill}(self-adjointness),
\item $\mathfrak{s}_{a|x}\mathfrak{s}_{a'|x}=\delta_{a,a'}\mathfrak{s}_{a|x},\mathfrak{f}_{gbc|syz}\mathfrak{f}_{g'b'c'|syz}=\delta_{g,g'}\delta_{b,b'}\delta_{c,c'}\mathfrak{f}_{gbc|syz}$\hspace*{\fill}(orthogonality),\medskip{}
\\
$\fk g_{d|u}\fk g_{d'|u}=\delta_{d,d'}\fk g_{d|u},\text{ and }\fk h_{e|v}\fk h_{e'|v}=\delta_{e,e'}\fk h_{e|v}$
\item $\sum_{b,c}\mathfrak{f}_{gbc|syz}=\sum_{b,c}\mathfrak{f}_{gbc|sy'z'}$\hspace*{\fill}(sequential
no-signalling within Bob's operators),
\item $[\mathfrak{s}_{a|x},\mathfrak{f}_{gbc|syz}]=0,$\hspace*{\fill}(commutation
b/w Alice's box-operator and Bob's operators),
\item $\sum_{a}\mathfrak{s}_{a|x}=\sum_{g,b,c}\mathfrak{f}_{gbc|syz}=\sum_{d}\fk g_{d|u}=\sum_{e}\fk h_{e|v}=\mathfrak{1}$\hspace*{\fill}(normalisation),
\item $\frac{1}{4}\sum_{a,x,d,u,e,v}\delta_{x\oplus u\oplus v,1}\delta_{a\oplus d\oplus e,xuv\oplus1}\phi(\fk s_{a|x}\fk g_{d|u}\fk h_{e|v})\geq1-\epsilon$\hspace*{\fill}(prior
self-test guarantee),
\item $[\fk g_{d|u},\fk h_{e|v}]=0$\hspace*{\fill}(commutation b/w Bob's
ghost operators),
\item $[\fk s_{a|x},\fk g_{d|u}]=[\fk s_{a|x},\fk h_{e|v}]=0$\hspace*{\fill}(commutation
b/w Alice's box-operator and Bob's ghost operators).
\end{enumerate}
and $\phi:\Alg\to\mathbb{C}$ is a state. The corresponding correlations
are given by 
\[
p_{\epsilon}(a,g,b,c|x,s,y,z)=\phi(\mathfrak{s}_{a|x}\mathfrak{f}_{gbc|syz}),
\]
 and the set of all such correlations is denoted by $\cal C^{\text{Bob}}_{\alg}(\text{P},\epsilon)$. 
\end{defn}

\branchcolor{darkgray}{Now we show that any correlation realised by a quantum commuting strategy
can be realised by using an algebraic one.}
\begin{prop}
\label{prop:Prot-P-QC-Alg-Bob} For Protocol P we have 
\[
\cal C^{\text{Bob}}_{\qc}(\text{P},\epsilon)\subseteq\cal C^{\text{Bob}}_{\alg}(\text{P},\epsilon).
\]
\end{prop}

\branchcolor{blue}{\begin{proof}
We are given a quantum commuting strategy specified by $\ket{\psi}\in\cal H$,
and projective measurements $\{\Pi^{A}_{a|x}:a\in\Sigma\}_{x\in\Sigma}$,
$\{\Pi^{B}_{gbc|syz}:g,b,c\in\Sigma\}_{s,y,z\in\Sigma}$, $\{\Pi^{B}_{d|u}:d\in\Sigma\}_{u\in\Sigma}$,
and $\{\Pi^{B}_{e|v}:e\in\Sigma\}_{v\in\Sigma}$ on $\cal H$ that
satisfy the constraints in \Cref{def:Bobs-Comm-Strat-Prot-P} (recall
$\Sigma:=\{0,1\}$). The proof follows by the same arguments used
in \Cref{prop:Prot-W-QC-Alg-Bob}, by taking the generator set
\[
\mathscr{F}:=\left\{ \fk s_{a|x}:a,x\in\Sigma\right\} \cup\left\{ \fk f_{gbc|syz}:g,b,c,s,y,z\in\Sigma\right\} \cup\left\{ \fk g_{d|u}:d,u\in\Sigma\right\} \cup\left\{ \fk h_{e|v}:e,v\in\Sigma\right\} \cup\{\fk 1\}
\]
where $\mathfrak{s}_{a|x}:=\Pi^{A}_{a|x}$, $\mathfrak{f}_{gbc|syz}:=\Pi^{B}_{gbc|syz}$,
$\fk g_{d|u}:=\Pi^{B}_{d|u}$, and $\fk h_{e|v}:=\Pi^{B}_{e|v}$ to
generate an algebra $\Alg$ that satisfies the relations in\Cref{def:Bobs-Alg-Strat-Prot-P}.
The commutation relations between the ghost operators and the prior
self-testing guarantee follow by direct substitution. Taking the state
$\phi:\Alg\to\mathbb{C}$, as $\phi(\cdot):=\bra{\psi}(\cdot)\ket{\psi}$,
it is easy to see that the correlations produced are the same,
\[
p_{\epsilon}(a,g,b,c|x,s,y,z)=\phi(\mathfrak{s}_{a|x}\mathfrak{f}_{gbc|syz})=\bra{\psi}\Pi^{A}_{a|x}\Pi^{B}_{gbc|syz}\ket{\psi}.
\]
\end{proof}

}

\branchcolor{darkgray}{\begin{itemize}
\item Note how adding the ghost operators does not change the expression
that gives us the correlation.
\item What does change is that now Alice's box operator $\fk s_{a|x}$ is
constrained by the prior self-testing guarantee which means that the
space of strategies a malicious Bob can use is smaller than in \cref{alg:Protocol-W}. 
\item In other words, 
\[
\cal C^{\text{Bob}}_{\alg}(\text{P},\epsilon)\subseteq\cal C^{\text{Bob}}_{\alg}(\text{W})
\]
for all $\epsilon\in[0,1]$.
\item For $\epsilon_{1}<\epsilon_{2}$, the following trivially follows:
\[
\cal C^{\text{Bob}}_{\alg}(\text{P},\epsilon_{1})\subseteq\cal C^{\text{Bob}}_{\alg}(\text{P},\epsilon_{2}).
\]
\end{itemize}
}

Bob's winning probability for \cref{alg:Protocol-P} is given by,

\[
\omega^{\text{Bob}}_{\text{type}}(\text{P},\epsilon):=\sup_{p_{\epsilon}\in\cal C^{\text{Bob}}_{\text{type}}(\text{P},\epsilon)}\omega^{\text{Bob}}(\text{W},p_{\epsilon}).
\]

for $\text{type}\in\{\qs,\qc,\alg\}$.

A malicious Bob's winning probability (or simply Bob's cheating probability)
for \cref{alg:Protocol-P}, given that Alice has an $\epsilon$-prior
self-test guarantee, is defined as
\begin{equation}
p^{*}_{B}(\text{P},\epsilon):=\omega^{\text{Bob}}_{\qs}(\text{P},\epsilon).\label{eq:Prot-P-mal-bob-win-prob}
\end{equation}

\branchcolor{darkgray}{One can then define the NPA hierarchy as we did in \Cref{eq:Bobs-NPA-Prot-W}.}

Take the $C^{*}$-algebra $\Alg$ generated by 
\begin{equation}
\mathscr{F}^{\text{Bob}}(\text{P},\epsilon):=\left\{ \fk s_{a|x}:a,x\in\Sigma\right\} \cup\left\{ \fk f_{gbc|syz}:g,b,c,s,y,z\in\Sigma\right\} \cup\left\{ \fk g_{d|u}:d,u\in\Sigma\right\} \cup\left\{ \fk h_{e|v}:e,v\in\Sigma\right\} \cup\{\fk 1\}\label{eq:Bobs-Comm-Alg-Generator-NPA-ProtP}
\end{equation}
 that satisfies the relations in \Cref{def:Bobs-Alg-Strat-Prot-P},
and define the NPA hierarchy as done in \Cref{def:The-NPA-Hierarchy}
with the following objective function:
\begin{equation}
\omega^{(\ell)}_{\text{Bob's NPA}}(\text{P},\epsilon):=\max_{\Gamma^{(\ell)}}\omega^{(\ell)}_{\text{Bob's NPA}}(\text{W},\Gamma^{(\ell)})\label{eq:Bobs-NPA-Prot-P}
\end{equation}

Note that here while maximising over the possible moment matrices,
the prior self-test constraint becomes especially important, i.e.
\[
\frac{1}{4}\sum_{a,x,d,u,e,v}\delta_{x\oplus u\oplus v,1}\delta_{a\oplus d\oplus e,xuv\oplus1}\Gamma^{(\ell)}_{\fk 1,\fk s_{a|x}\fk g_{d|u}\fk h_{e|v}}\geq1-\epsilon.
\]

\branchcolor{darkgray}{The following proposition follows directly from \Cref{prop:Bobs-NPA-for-Prot-W}.}
\begin{prop}[Bob's NPA hierarchy for Protocol P]
\label{prop:Bobs-NPA-for-Prot-P} For any level $\ell$ and $\epsilon\in[0,1]$,
it holds that 
\begin{equation}
\omega^{\text{Bob}}_{\alg}(\text{P},\epsilon)\leq\omega^{(\ell)}_{\text{Bob's NPA}}(\text{P},\epsilon).\label{eq:Prot-P-Bobs-Alg-leq-NPA}
\end{equation}
\end{prop}

\branchcolor{darkgray}{Putting \Cref{prop:Prot-P-Cqs-is-in-Cqc-Bob,prop:Prot-P-QC-Alg-Bob,prop:Bobs-NPA-for-Prot-P},
and \Cref{eq:Prot-P-mal-bob-win-prob} together we get the following
theorem.}
\begin{thm}
\label{thm:main-thm-prot-P-mal-Bob} For Protocol P, Bob's winning
probability (given an $\epsilon$-prior self-test guarantee for honest
Alice) is bounded as follows:
\[
p^{*}_{B}(\text{P},\epsilon)=\omega^{\text{Bob}}_{\qs}(\text{P},\epsilon)\leq\omega^{\text{Bob}}_{\qc}(\text{P},\epsilon)\leq\omega^{\text{Bob}}_{\alg}(\text{P},\epsilon)\leq\omega^{(\ell)}_{\text{Bob's NPA}}(\text{P},\epsilon)
\]
for all levels $\ell$.
\end{thm}

\textbf{Analysis for Protocol Q:} The analysis for \cref{alg:Protocol-Q}
follows analogously. Since the analysis for honest Alice stays the
same as in \Cref{subsec:Analysis-Prot-W-Honest-Alice}, we only consider
the case in which Bob is honest.

\begin{figure}[h]
\begin{centering}
\includegraphics{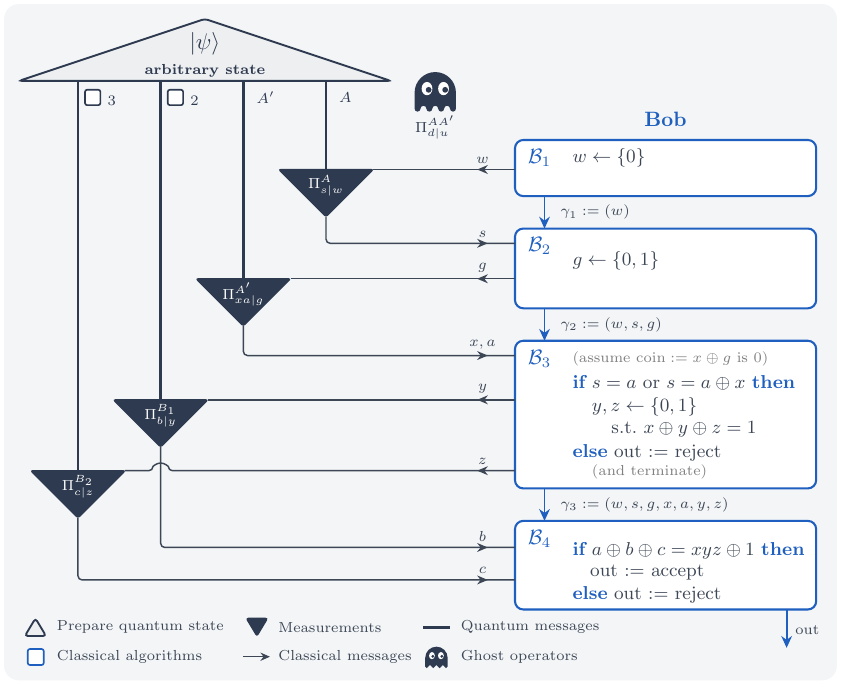}
\par\end{centering}
\caption{Analysing \cref{alg:Protocol-Q} when Alice is malicious and Bob has
the prior self-test guarantee, enforced using ghost operators. \label{fig:Q-Bob-honest}}
\end{figure}

\branchcolor{darkgray}{\begin{itemize}
\item Recall that in \cref{alg:Protocol-Q}, Bob performs the prior self-test.
Say Bob picks an index $j$, asks Alice to send her box from all but
the $j$-th device, and performs the prior self-test with those devices.
Then, both Alice and Bob use the $j$-th device to run \cref{alg:Protocol-W}
to perform weak coin flipping.
\item The analysis for honest Bob is as follows:
\begin{itemize}
\item It follows the same structure as in \Cref{subsec:Analysis-Prot-W-Honest-Bob},
where the adversary has control over Hilbert spaces $\cal H_{A},\cal H_{A'},\cal H_{B_{1}},\cal H_{B_{2}}$.
The adversary prepares a pure state $\ket{\psi}$ over these Hilbert
spaces.
\item As seen in \Cref{subsec:Analysis-Prot-W-Honest-Bob}, Bob's two boxes
are measured with box-operators $\Pi^{B_{1}}_{b|y}$ and $\Pi^{B_{2}}_{c|z}$
respectively.
\item As we saw in the analysis for honest Alice in \cref{alg:Protocol-P},
the prior self-testing guarantee \textcolor{gray}{\emph{asserts }}\textcolor{gray}{the
existence of measurement operators $\Pi^{AA'}_{d|u}$ (see \Cref{fig:Q-Bob-honest})over
Alice's Hilbert space $\cal H_{AA'}$ such that the GHZ predicate
is satsfied with the states in the tested device, i.e.}
\item As we saw in the analysis for honest Alice in \cref{alg:Protocol-P},
the prior self-test guarantee implies that the states in the tested
device (i.e. device $j$) will satisfy the GHZ predicate with probability
$1-\epsilon$. More concretely, the prior self-testing guarantee \textcolor{gray}{\emph{asserts
}}\textcolor{gray}{the existence of measurement operators $\Pi^{AA'}_{d|u}$,
called }\textcolor{gray}{\emph{ghost operators}}\textcolor{gray}{,
over Alice's Hilbert space $\cal H_{AA'}$ such that, 
\[
\frac{1}{4}\sum_{a,x,d,u,e,v}\delta_{x\oplus u\oplus v,1}\delta_{a\oplus d\oplus e,xuv\oplus1}\bra{\psi}\Pi^{AA'}_{d|u}\Pi^{B_{1}}_{b|y}\Pi^{B_{2}}_{c|z}\ket{\psi}\geq1-\epsilon.
\]
}
\end{itemize}
\item As we did in \Cref{subsec:Analysis-Prot-W-Honest-Bob}, we can view
Bob as a classical referee that interacts with the adversary in control
of spaces $\cal H_{A},\cal H_{A'},\cal H_{B_{1}},\cal H_{B_{2}}$.
As in \Cref{subsec:Analysis-Prot-W-Honest-Bob}, the operators that
capture the measurement applied on the boxes in Bob's possession are
also referred to as Bob's ``box-operators''.
\item This gives us the following definition for Alice's tensor product
strategy.
\end{itemize}
}

\begin{defn}[Alice's Tensor Product Strategy \& Correlations $\cal C^{\text{Alice}}_{\qs}(\text{Q},\epsilon)$]
 \label{def:Alice-TP-Strat-Prot-Q} Let $\Sigma_{1}=\{0\}$ and $\Sigma_{2}=\{0,1\}$.
\emph{Alice's tensor product strategy for Protocol Q with an $\epsilon$-prior
self-test} is specified by
\begin{enumerate}
\item Hilbert spaces $\cal H_{A},\cal H_{A'},\cal H_{B_{1}},\cal H_{B_{2}}$,
\item a pure state $\ket{\psi}\in\cal H_{A}\otimes\cal H_{A'}\otimes\cal H_{B_{1}}\otimes\cal H_{B_{2}}$,
and
\item projective measurements:
\begin{enumerate}
\item $\{\Pi^{A}_{s|w}:s\in\Sigma_{2}\}_{w\in\Sigma_{1}}$ on $\cal H_{A}$,\hfill{}(Alice's
operator, first message)
\item $\{\Pi^{A'}_{xa|g}:x,a\in\Sigma_{2}\}_{g\in\Sigma_{2}}$ on $\cal H_{A'}$,\hfill{}(Alice's
operator, second message)
\item $\{\Pi^{B_{1}}_{b|y}:b\in\Sigma_{2}\}_{y\in\Sigma_{2}}$ on $\cal H_{B_{1}}$,\hfill{}(Bob's
box operators for $\Box_{2}$) 
\item $\{\Pi^{B_{2}}_{c|z}:c\in\Sigma_{2}\}_{z\in\Sigma_{2}}$ on $\cal H_{B_{2}}$\hfill{}(Bob's
box operators for $\Box_{3}$)
\item $\{\Pi^{AA'}_{d|u}:d\in\Sigma_{2}\}_{u\in\Sigma_{2}}$ on $\cal H_{AA'}$\hfill{}(Alice's
ghost operator),
\end{enumerate}
\end{enumerate}
subject to the constraint:
\begin{enumerate}
\item the prior self-test guarantee,
\[
\frac{1}{4}\sum_{a,x,d,u,e,v}\delta_{x\oplus u\oplus v,1}\delta_{a\oplus d\oplus e,xuv\oplus1}\bra{\psi}\Pi^{AA'}_{d|u}\Pi^{B_{1}}_{b|y}\Pi^{B_{2}}_{c|z}\ket{\psi}\geq1-\epsilon.
\]
\end{enumerate}
The corresponding correlations are given by
\[
p_{\epsilon}(s,x,a,g,c|w,g,y,z)=\bra{\psi}\Pi^{A}_{s|w}\Pi^{A'}_{xa|g}\Pi^{B_{1}}_{b|y}\Pi^{B_{2}}_{c|z}\ket{\psi}
\]
and the set of all such correlations is denoted by $\cal C^{\text{Alice}}_{\qs}(\text{Q},\epsilon)$.
\end{defn}

\branchcolor{darkgray}{Analogous to \Cref{def:Alice-Comm-Strat-Prot-W,def:Bobs-Comm-Strat-Prot-P},
one can define a quantum commuting strategy for Alice in \cref{alg:Protocol-Q}.}
\begin{defn}[Alice's Quantum Commuting Operator Strategy \& Correlations $\cal C^{\text{Alice}}_{\qc}(\text{Q},\epsilon)$]
 \label{def:Alice-Comm-Strat-Prot-Q} Let $\Sigma_{1}=\{0\}$ and
$\Sigma_{2}=\{0,1\}$. \emph{Alice's quantum commuting strategy for
Protocol Q with an $\epsilon$-prior self-test} is specified by
\begin{enumerate}
\item a Hilbert space $\cal H$,
\item a pure state $\ket{\psi}\in\cal H$, and
\item projective measurements:
\begin{enumerate}
\item for $w\in\Sigma_{1},g\in\Sigma_{2}$, $\{\Pi^{A}_{sxa|wg}:s,x,a\in\Sigma_{2}\}_{w,g}$
on $\cal H$,\hfill{}(models stateful Alice)
\item for $y\in\Sigma_{2}$, $\{\Pi^{B_{1}}_{b|y}:b\in\Sigma_{2}\}_{y}$
on $\cal H$,\hfill{}(Bob's box-operators for $\Box_{2}$)
\item for $z\in\Sigma_{2}$, $\{\Pi^{B_{2}}_{c|z}:c\in\Sigma_{2}\}_{z}$
on $\cal H$,\hfill{}(Bob's box-operators for $\Box_{3}$)
\item for $u\in\Sigma_{2}$, $\{\Pi^{A}_{d|u}:d\in\Sigma_{2}\}_{u}$ on
$\cal H$,\hfill{}(Alice's ghost operators for box 1)
\end{enumerate}
\end{enumerate}
which are subject to the constraints:
\begin{enumerate}
\item Alice's and Bob's measurements commute: i.e., for all $w\in\Sigma_{1}$
and $s,x,a,g,b,y,c,z\in\Sigma_{2}$ we have,
\[
[\Pi^{A}_{sxa|wg},\Pi^{B_{1}}_{b|y}]=[\Pi^{A}_{sxa|wg},\Pi^{B_{2}}_{c|z}]=0,
\]
\item Bob's operators commute: i.e. for all $b,y,c,z\in\Sigma_{2}$ we have,
\[
[\Pi^{B_{1}}_{b|y},\Pi^{B_{2}}_{c|z}]=0,
\]
\item sequential no-signalling for Alice: i.e., for all $w\in\Sigma_{1}$,
$s,g,g'\in\Sigma_{2}$ we have,
\[
\sum_{x,a}\Pi^{A}_{sxa|wg}=\sum_{x,a}\Pi^{A}_{sxa|wg'}
\]
\item the prior self-test guarantee,
\[
\frac{1}{4}\sum_{a,x,d,u,e,v}\delta_{x\oplus u\oplus v,1}\delta_{a\oplus d\oplus e,xuv\oplus1}\bra{\psi}\Pi^{A}_{d|u}\Pi^{B_{1}}_{b|y}\Pi^{B_{2}}_{c|z}\ket{\psi}\geq1-\epsilon,
\]
\item Alice's ghost operators commute with Bob's box operators,
\[
[\Pi^{A}_{d|u},\Pi^{B_{1}}_{b|y}]=[\Pi^{A}_{d|u},\Pi^{B_{2}}_{c|z}]=0.
\]
\end{enumerate}
The corresponding correlations are given by
\[
p_{\epsilon}(s,x,a,g,c|w,g,y,z)=\bra{\psi}\Pi^{A}_{sxa|wg}\Pi^{B_{1}}_{b|y}\Pi^{B_{2}}_{c|z}\ket{\psi},
\]
and the set of all such correlations is denoted by $\cal C^{\text{Alice}}_{\qc}(\text{Q},\epsilon)$.
\end{defn}

\branchcolor{darkgray}{Using the same arguments as in \Cref{prop:Prot-W-Cqs-is-C-qc-Alice,prop:Prot-P-Cqs-is-in-Cqc-Bob},
we have the following. }
\begin{prop}
\label{prop:Prot-Q-Cqs-is-C-qc-Alice} For any tensor product strategy
used by Alice in Protocol Q, there is a quantum commuting operator
strategy which produces the same correlation, i.e.
\[
\cal C^{\text{Alice}}_{\qs}(\text{Q},\epsilon)\subseteq\cal C^{\text{Alice}}_{\qc}(\text{Q},\epsilon).
\]
\end{prop}

\branchcolor{darkgray}{We now define Alice's commuting algebraic strategy.}
\begin{defn}[Alice's Commuting Algebraic Strategy \& Correlations $\cal C^{\text{Alice}}_{\alg}(\text{Q},\epsilon)$]
 \label{def:Alice-Comm-Alg-Strat-Prot-Q} Let $\Sigma_{1}=\{0\}$
and $\Sigma_{2}=\{0,1\}$. \emph{Alice's commuting algebraic strategy
for Protocol Q with an $\epsilon$-prior self-test} is specified by
$(\Alg,\phi)$ where $\Alg$ is a $C^{*}$-algebra, whose elements
are generated by
\[
\mathscr{F}:=\{\mathfrak{f}_{sxa|wg}:w\in\Sigma_{1},\ s,x,a,g\in\Sigma_{2}\}\cup\{\mathfrak{s}_{b|y}:b,y\in\Sigma_{2}\}\cup\{\mathfrak{t}_{c|z}:c,z\in\Sigma_{2}\}\cup\left\{ \fk g_{d|u}:d,u\in\Sigma_{2}\right\} \cup\{\fk 1\}
\]
subject to relations $R$: for all $w\in\Sigma_{1}$ and $s,s',x,x',a,a',g,g',b,b',y,c,c',z,d,d',u\in\Sigma_{2}$,
\begin{enumerate}
\item $\mathfrak{f}^{*}_{sxa|wg}=\mathfrak{f}_{sxa|wg}\text{ , }\mathfrak{s}^{*}_{b|y}=\mathfrak{s}_{b|y},\mathfrak{t}^{*}_{c|z}=\mathfrak{t}_{c|z},\text{ and }\fk g^{*}_{d|u}=\fk g_{d|u}$\hspace*{\fill}(self-adjointness),
\item $\mathfrak{f}_{sxa|wg}\mathfrak{f}_{s'x'a'|wg}=\delta_{s,s'}\delta_{x,x'}\delta_{a,a'}\mathfrak{f}_{sxa|wg}\text{ , }\mathfrak{s}_{b|y}\mathfrak{s}_{b'|y}=\delta_{b,b'}\mathfrak{s}_{b|y},\mathfrak{t}_{c|z}\mathfrak{t}_{c'|z}=\delta_{c,c'}\mathfrak{f}_{c|z},$
and\hspace*{\fill}(orthogonality),\medskip{}
\\
$\fk g_{d|u}\fk g_{d'|u}=\delta_{d,d'}\fk g_{d|u}$
\item $\sum_{x,a}\mathfrak{f}_{sxa|wg}=\sum_{x,a}\mathfrak{f}_{sxa|wg'}$\hspace*{\fill}(sequential
no-signalling within Alice's operators),
\item $[\mathfrak{f}_{sxa|wg},\mathfrak{s}_{b|y}]=[\mathfrak{f}_{sxa|wg},\mathfrak{t}_{c|z}]=0$\hspace*{\fill}(commutation
b/w between Alice's operators and Bob's box-operators),
\item $[\mathfrak{s}_{b|y},\mathfrak{t}_{c|z}]=0$\hspace*{\fill}(commutation
b/w Bob's box-operators),
\item $\sum_{s,x,a}\mathfrak{f}_{sxa|wg}=\sum_{b}\mathfrak{s}_{b|y}=\sum_{c}\mathfrak{t}_{c|z}=\sum_{d}\fk g_{d|u}=\mathfrak{1}$\hspace*{\fill}(normalisation),
\item $\frac{1}{4}\sum_{a,x,d,u,e,v}\delta_{x\oplus u\oplus v,1}\delta_{a\oplus d\oplus e,xuv\oplus1}\phi(\fk g_{d|u}\fk s_{b|y}\fk t_{c|z})\geq1-\epsilon$\hspace*{\fill}(prior
self-test guarantee),
\item $[\fk g_{d|u},\fk s_{b|y}]=[\fk g_{d|u},\fk t_{c|z}]=0$\hspace*{\fill}(commutation
b/w Alice's ghost operators and Bob's box-operators),
\end{enumerate}
and $\phi:\Alg\to\mathbb{C}$ is a state. The corresponding correlations
are given by
\[
p_{\epsilon}(s,x,a,b,c|w,g,y,z)=\phi(\mathfrak{f}_{sxa|wg}\mathfrak{s}_{b|y}\mathfrak{t}_{c|z}),
\]
and the set of all such correlations is denoted by $\cal C^{\text{Alice}}_{\alg}(\text{Q},\epsilon)$.
\end{defn}

\branchcolor{darkgray}{Using the same arguments as in \Cref{prop:Prot-W-QC-Alg-Alice,prop:Prot-P-QC-Alg-Bob},
we have the following.}
\begin{prop}
\label{prop:Prot-Q-QC-Alg-Alice} For Protocol Q we have 
\[
\cal C^{\text{Alice}}_{\qc}(\text{Q},\epsilon)\subseteq\cal C^{\text{Alice}}_{\alg}(\text{Q},\epsilon).
\]
\end{prop}

\branchcolor{darkgray}{\begin{itemize}
\item Similar to \cref{alg:Protocol-P}, adding the ghost operators does
not change the expression that gives us the correlation. However,
Bob's box operators $\fk s_{b|y}$ and $\fk t_{c|z}$ are constrained
by the prior self-testing guarantee which means that the space of
strategies a malicious Alice can use is smaller than in \cref{alg:Protocol-W}. 
\item In other words,
\[
\cal C^{\text{Alice}}_{\alg}(\text{Q},\epsilon)\subseteq\cal C^{\text{Alice}}_{\alg}(\text{W})
\]
for all $\epsilon\in[0,1]$.
\item For $\epsilon_{1}<\epsilon_{2}$, the following trivially follows:
\[
\cal C^{\text{Alice}}_{\alg}(\text{Q},\epsilon_{1})\subseteq\cal C^{\text{Alice}}_{\alg}(\text{Q},\epsilon_{2}).
\]
\end{itemize}
}

Alice's winning probability for \cref{alg:Protocol-Q} is given by,

\[
\omega^{\text{Alice}}_{\text{type}}(\text{Q},\epsilon):=\sup_{p_{\epsilon}\in\cal C^{\text{Alice}}_{\text{type}}(\text{Q},\epsilon)}\omega^{\text{Alice}}(\text{W},p_{\epsilon}).
\]

for $\text{type}\in\{\qs,\qc,\alg\}$. 

A malicious Alice's winning probability (or simply Alice's cheating
probability) for \cref{alg:Protocol-Q}, given that Bob has an $\epsilon$-prior
self-test guarantee, is defined as
\begin{equation}
p^{*}_{A}(\text{Q},\epsilon):=\omega^{\text{Alice}}_{\qs}(\text{Q},\epsilon).\label{eq:Prot-Q-mal-alice-win-prob}
\end{equation}

\branchcolor{darkgray}{One can then define the NPA hierarchy as we did in \Cref{eq:Alice-NPA-Prot-W}.
Recall $\Sigma_{1}:=\{0\},\Sigma_{2}:=\{0,1\}$.}

Take the $C^{*}$-algebra $\Alg$ generated by 
\begin{equation}
\mathscr{F}^{\text{Alice}}(\text{Q},\epsilon):=\{\mathfrak{f}_{sxa|wg}:w\in\Sigma_{1},\ s,x,a,g\in\Sigma_{2}\}\cup\{\mathfrak{s}_{b|y}:b,y\in\Sigma_{2}\}\cup\{\mathfrak{t}_{c|z}:c,z\in\Sigma_{2}\}\cup\left\{ \fk g_{d|u}:d,u\in\Sigma_{2}\right\} \cup\{\fk 1\}\label{eq:Alice-Comm-Alg-Generator-NPA-ProtQ}
\end{equation}
 that satisfies the relations in \Cref{def:Alice-Comm-Alg-Strat-Prot-Q},
and define the NPA hierarchy as done in \Cref{def:The-NPA-Hierarchy}
with the following objective function:
\begin{equation}
\omega^{(\ell)}_{\text{Alice's NPA}}(\text{Q},\epsilon):=\max_{\Gamma^{(\ell)}}\omega^{(\ell)}_{\text{Alice's NPA}}(\text{W},\Gamma^{(\ell)})\label{eq:Alices-NPA-Prot-Q}
\end{equation}

Note that here while maximising over the possible moment matrices,
the prior self-test constraint becomes especially important, i.e.
\[
\frac{1}{4}\sum_{a,x,d,u,e,v}\delta_{x\oplus u\oplus v,1}\delta_{a\oplus d\oplus e,xuv\oplus1}\Gamma^{(\ell)}_{\fk 1,\fk g_{d|u}\fk s_{b|y}\fk t_{c|z}}\geq1-\epsilon
\]

\branchcolor{darkgray}{The following proposition follows directly from \Cref{prop:Alices-NPA-for-Prot-W}.}
\begin{prop}[Alice's NPA hierarchy for Protocol Q]
\label{prop:Alices-NPA-for-Prot-Q} For any level $\ell\geq2$ and
$\epsilon\in[0,1]$, it holds that 
\begin{equation}
\omega^{\text{Alice}}_{\alg}(\text{Q},\epsilon)\leq\omega^{(\ell)}_{\text{Alice's NPA}}(\text{Q},\epsilon).\label{eq:Prot-Q-Alices-Alg-leq-NPA}
\end{equation}
\end{prop}

\branchcolor{darkgray}{Putting \Cref{prop:Prot-Q-Cqs-is-C-qc-Alice,prop:Prot-Q-QC-Alg-Alice,prop:Alices-NPA-for-Prot-Q},
and \Cref{eq:Prot-Q-mal-alice-win-prob} together we get the following
theorem.}
\begin{thm}
\label{thm:main-thm-prot-Q-mal-Alice} For Protocol Q, Alice's winning
probability (given an $\epsilon$-prior self-test guarantee for honest
Bob) is bounded as follows:
\[
p^{*}_{B}(\text{Q},\epsilon)=\omega^{\text{Alice}}_{\qs}(\text{Q},\epsilon)\leq\omega^{\text{Alice}}_{\qc}(\text{Q},\epsilon)\leq\omega^{\text{Alice}}_{\alg}(\text{Q},\epsilon)\leq\omega^{(\ell)}_{\text{Alice's NPA}}(\text{Q},\epsilon)
\]
for all levels $\ell\geq2$.
\end{thm}

\subsubsection{Numerical Bounds\label{subsec:Numerical-Bounds}}

\branchcolor{darkgray}{In this section we give the numerical upper bounds computed by solving
the respective SDPs for the winning probabilities of malicious parties
in Protocols W, P, and Q, for device-independent weak coin flipping.
We first discuss the results for when no compositions are done, and
the NPA hierarchies defined for the cheating probabilities above are
run directly. Then, we discuss the results for when one considers
compositions.}

\begin{figure}[H]
\begin{centering}
\includegraphics{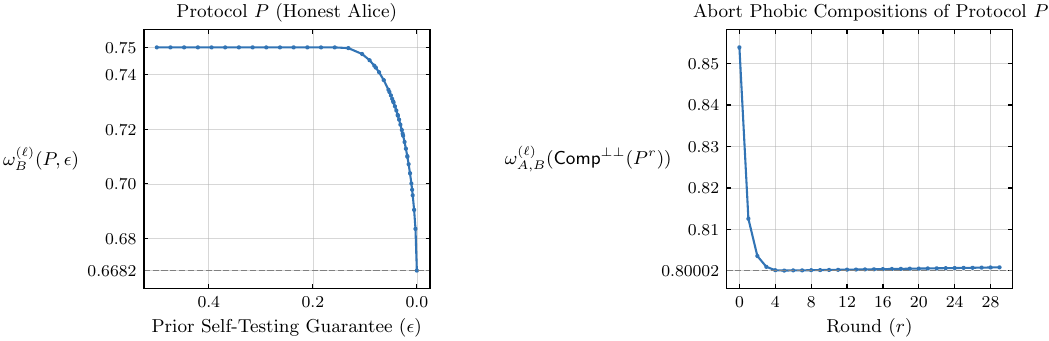}
\par\end{centering}
\caption{\label{fig:Protocol-P-Plots} Left: upper bounds on malicious Bob's
winning probability in \cref{alg:Protocol-P} vs. the value of $\epsilon$
from the $\epsilon$-prior self-testing guarantee. Right: upper bounds
on the maximum cheating probability of Alice or Bob (denoted by $p^{*}_{A,B}(\protect\Comp{}^{\bot\bot}(\text{P}^{r}))$)
when they compose \cref{alg:Protocol-P}, $r$ many times.}
\end{figure}

We first computed the numbers for the following (see \Cref{tab:Protocols_WPQ}):
\begin{enumerate}
\item \emph{Malicious Bob (resp. malicious Alice) for \cref{alg:Protocol-W}
using \Cref{eq:Bobs-NPA-Prot-W} (resp. \Cref{eq:Alice-NPA-Prot-W}).}
Here, the NPA hierarchy matches the analytic values, giving $p^{*}_{B}(W)\approx3/4$
and $p^{*}_{A}(W)\approx\cos^{2}(\pi/8)$. 
\item \emph{Malicious Bob for \cref{alg:Protocol-P} using \Cref{eq:Bobs-NPA-Prot-P}.}
Here, the NPA hierarchy at the 2nd level gives $p^{*}_{B}(P)\leq0.668204$
which is close to $0.667$ (up to numerical precision), the upper
bound found in \cite{arora2024improving}, for the limit $\epsilon\to0$.
Additionally, by simply modifying the value of $\epsilon$ in the
prior self-test constraint in \Cref{def:Bobs-Alg-Strat-Prot-P}, our
NPA framework (with ghost operators) can give quantitative upper bounds
on Bob's cheating probabilities, which was not previously possible.
See \Cref{fig:Protocol-P-Plots} (left) to see how Bob's cheating
probability reduces as $\epsilon$ varies from $0.5$ down to $0$.
\item \emph{Malicious Alice for \cref{alg:Protocol-Q} using \Cref{eq:Alices-NPA-Prot-Q}.}
Here, the NPA hierarchy at the 2nd level gives $p^{*}_{A}(Q)\leq0.749980$
which is close to the analytic value $0.75$ (up to numerical precision),
for the limit $\epsilon\to0$. Again, one can run the SDP for different
values of $\epsilon$. However, since Bob's best cheating strategy
works with the devices that use the optimal GHZ strategy, the NPA
values stay exactly the same (at $0.749980$) for different $\epsilon$.
\end{enumerate}

\begin{table}[H]
\begin{centering}
\begin{tabular}{|c|c|c|c|c|c|}
\hline 
Cheating Probability & NPA Level & $\epsilon$ & NPA Value & Precision & Prev. Work \cite{arora2024improving}\tabularnewline
\hline 
\hline 
$p^{*}_{B}(\text{W})$ & 2 & N.A. & 0.749980 & 1e-4 & 0.75 (analytic)\tabularnewline
\hline 
$p^{*}_{A}(\text{W})$ & 2 & N.A. & 0.853953 & 1e-4 & 0.853553 (analytic)\tabularnewline
\hline 
$p^{*}_{B}(\text{P},\epsilon)$ & 2 & 0 & \textbf{0.668204} & 1e-5 & 0.667 (numeric)\tabularnewline
\cline{3-6}
 &  & 0.0237 & 0.715343 & 1e-5 & N.A.\tabularnewline
\cline{3-6}
 &  & 0.2895 & 0.750000 & 1e-5 & N.A.\tabularnewline
\cline{3-6}
 &  & 0.5 & 0.749999 & 1e-5 & N.A.\tabularnewline
\hline 
$p^{*}_{A}(\text{Q},\epsilon)$ & 2 & 0 & 0.749980 & 1e-4 & 0.75 (analytic)\tabularnewline
\hline 
\end{tabular}
\par\end{centering}
\caption{\label{tab:Protocols_WPQ} Numeric upper bounds on the cheating probabilities
of malicious parties in Protocols W, P, and Q.}

\end{table}

\branchcolor{darkgray}{Next, we consider compositions. We consider two kinds of compositions,
as described in \Cref{subsec:Abort-phobic-compositions}: standard
compositions, and abort phobic compositions (introduced in \cite{arora2024improving}).
In standard compositions, both Alice and Bob are \emph{lenient}, which
means that if the losing party detects cheating, they declare themselves
the winner instead of aborting the whole protocol, thereby giving
the malicious party another chance to win. In abort-phobic compositions,
either Alice or Bob, or both are \emph{strict}, in the sense that
if the party being strict loses and if it detects cheating, then it
aborts the whole protocol. This forces the malicious party to use
a more restricted set of strategies, in a way that avoids this abort,
which gives SDPs that upper bound the new winning probabilities.}

\begin{notation}
When a party is lenient, we denote it by $L$ and when a party is
strict, we denote it by $\bot$. If Alice is lenient and Bob is strict,
and they run a protocol $\cal X$, followed by a protocol $\cal Y$,
then this composition is denoted by $\Comp{}^{L\bot}(\cal X,\cal Y)$.
If a protocol $\cal X$ is \emph{polarised towards Alice }(i.e. $p^{*}_{A}(\cal X)\geq p^{*}_{B}(\cal X)$),
then we write it as $\cal X_{A}$. Analogously, $\cal X_{B}$ denotes
the protocol in which both Alice and Bob run $\cal X$, but now with
their roles swapped (which means that $p^{*}_{B}(\cal X_{B})\geq p^{*}_{A}(\cal X_{B})$). 
\end{notation}

Say Alice and Bob want to run a protocol $\cal X$ (polarised towards
Alice, i.e. $\cal X=\cal X_{A}$), followed by a protocol $\cal Y$
(polarised towards Alice, i.e. $\cal Y=\cal Y_{A}$) for DI-WCF.

\begin{figure}[h]
\centering{}\subfloat[\label{fig:APC-LT} Composing $\protect\cal X$ with $\protect\cal Y$
for when Alice is lenient and Bob is strict,\protect \\
i.e. $\protect\Comp^{L\bot}(\protect\cal X,\protect\cal Y)$. ]{\begin{centering}
\begin{minipage}[t]{0.47\columnwidth}%
\begin{center}
\includegraphics[width=1\columnwidth]{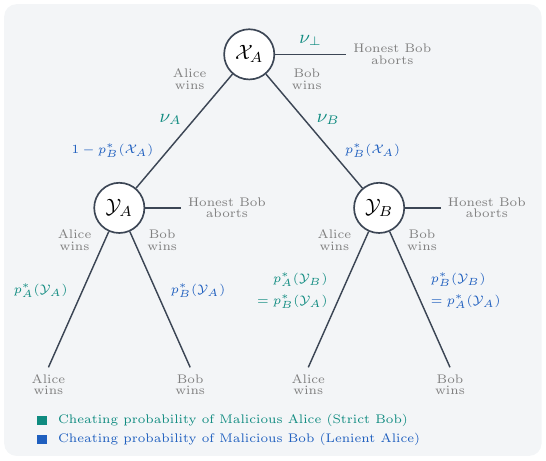}
\par\end{center}%
\end{minipage}
\par\end{centering}
}\subfloat[\label{fig:APC-TL} Composing $\protect\cal X$ with $\protect\cal Y$
for when Alice is strict and Bob is lenient, \protect \\
i.e. $\protect\Comp^{\bot L}(\protect\cal X,\protect\cal Y)$. ]{\begin{centering}
\begin{minipage}[t]{0.47\columnwidth}%
\begin{center}
\includegraphics[width=1\columnwidth]{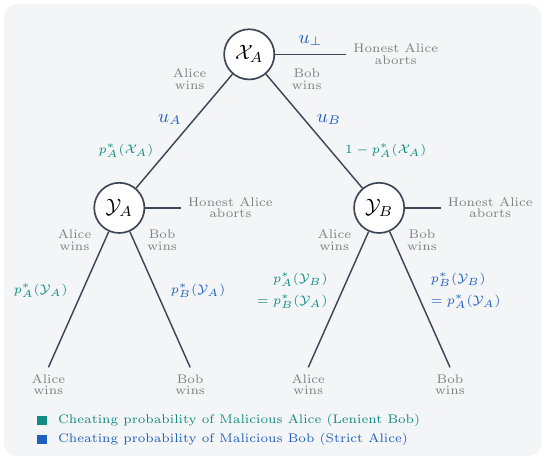}
\par\end{center}%
\end{minipage}
\par\end{centering}
}\caption{\label{fig:Abort-Phobic-Compositions-Trees} Trees depicting standard
and abort-phobic compositions. Here, $\protect\cal X=\protect\cal X_{A}$,
$\protect\cal Y=\protect\cal Y_{A}$, i.e. both $\protect\cal X,\protect\cal Y$
are polarised towards Alice. }
\end{figure}

\branchcolor{darkgray}{Now we using the fact that $\cal X=\cal X_{A},\cal Y=\cal Y_{A}$,
and $p^{*}_{A}(\cal Y_{B})=p^{*}_{B}(\cal Y_{A})$, $p^{*}_{B}(\cal Y_{B})=p^{*}_{A}(\cal Y_{A})$,
to write the cheating probabilities of $\Comp{}^{LL}(\cal X,\cal Y)$
in terms of $\cal X$ and $\cal Y$.}
\begin{enumerate}
\item (Case $LL$): When both Alice and Bob are lenient (i.e. in the case
of standard compositions), their cheating probabilities for $\Comp{}^{LL}(\cal X,\cal Y)$
are given by the following. 
\begin{align}
p^{*}_{A}(\Comp{}^{LL}(\cal X,\cal Y)) & =p^{*}_{A}(\cal X)\cdot p^{*}_{A}(\cal Y)+(1-p^{*}_{A}(\cal X))\cdot p^{*}_{B}(\cal Y)\label{eq:Mal-Alice-Comp-LL}\\
p^{*}_{B}(\Comp{}^{LL}(\cal X,\cal Y)) & =(1-p^{*}_{B}(\cal X))\cdot p^{*}_{B}(\cal Y)+p^{*}_{B}(\cal X)\cdot p^{*}_{A}(\cal Y)\nonumber 
\end{align}
\branchcolor{darkgray}{We already know upper bounds to cheating probabilities of malicious
parties in protocols $\cal X$ and $\cal Y$. Using these, upper bounds
to cheating probabilities for the composed protocol can be computed
easily in this case.}
\item (Case $L\bot$): See \Cref{fig:APC-LT}. When Alice is lenient and
Bob is strict, we have protocol $\Comp{}^{L\bot}(\cal X,\cal Y)$.
Here, 
\[
p^{*}_{B}(\Comp{}^{L\bot}(\cal X,\cal Y))=p^{*}_{B}(\Comp{}^{LL}(\cal X,\cal Y)).
\]
For honest Bob, since he is strict and can abort if he detects cheating,
a malicious Alice's cheating probability is computed as,
\[
p^{*}_{A}(\Comp{}^{L\bot}(\cal X,\cal Y))=\max_{v_{A},v_{B},v_{\bot}}\quad p^{*}_{A}(\cal Y)\cdot v_{A}(\cal X)+p^{*}_{B}(\cal Y)\cdot v_{B}(\cal X)+0\cdot v_{\bot}(\cal X)
\]
where the maximisation is done over probabilities $v_{A}(\cal X),v_{B}(\cal X),v_{\bot}(\cal X)$,
which correspond to Alice winning, Bob winning, and Alice aborting
the protocol respectively. Previously, malicious Alice's objective
in the NPA involved a maximisation of the function $\omega^{(\ell)}_{\text{Alice's NPA}}(\cal X,\Gamma^{(\ell)})$,
over moment matrices $\Gamma^{(\ell)}$. Now the objective becomes,\footnote{The second term in \Cref{eq:Mal-Alice-Obj-Bob-Strict-2} doesn't arise
in the case of standard compositions as $v_{\bot}=0$, which means
that $v_{B}=1-v_{A}$, and one can simply find the best value for
$p^{*}_{A}(\cal X)$ and use \Cref{eq:Mal-Alice-Comp-LL}. }
\begin{align}
 & \omega^{(\ell)}_{\text{Alice's NPA}}(\Comp{}^{L\bot}(\cal X,\cal Y))\label{eq:Mal-Alice-Obj-Bob-Strict}\\
 & :=\max_{\Gamma^{(\ell)}}\quad p^{*}_{A}(\cal Y)\cdot\omega^{(\ell)}_{\text{Alice's NPA}}(\cal X,\Gamma^{(\ell)})+p^{*}_{B}(\cal Y)\bigg(\frac{1}{4}\sum_{\text{all variables}}\delta_{x\oplus g,1}\delta_{x\oplus y\oplus z,1}\Gamma^{(\ell)}_{\fk 1,\mathfrak{f}_{sxa|wg}\mathfrak{s}_{b|y}\mathfrak{t}_{c|z}}\bigg).\label{eq:Mal-Alice-Obj-Bob-Strict-2}
\end{align}
Why does the $1/4$ factor appear? Honest Bob samples a bit $g$ uniformly
at random, and once he receives $x$ from Alice, he needs to sample
another bit $y$, after which bit $z$ gets fixed as $x\oplus y\oplus z=1$.
$\delta_{x\oplus g,1}$ appears as Bob wins in this scenario. Since
Bob wins in this scneario, no other tests are done by him. This works
for all protocols $\cal X\in\{\text{W,P,Q}\}$ as the objectives are
the same. Protocol $\cal Y$ is immaterial as its cheating probabilities
are compute beforehand.
\item (Case $\bot L$): See \Cref{fig:APC-TL}. When Alice is strict and
Bob is lenient, we have protocol $\Comp{}^{\bot L}(\cal X,\cal Y)$.
Here,
\[
p^{*}_{A}(\Comp{}^{\bot L}(\cal X,\cal Y))=p^{*}_{A}(\Comp{}^{LL}(\cal X,\cal Y)).
\]
For honest Alice, since she is strict, Bob's cheating probability
is computed as 
\[
p^{*}_{B}(\Comp{}^{\bot L}(\cal X,\cal Y))=\max_{u_{A},u_{B},u_{\bot}}\quad p^{*}_{B}(\cal Y)\cdot u_{A}(\cal X)+p^{*}_{A}(\cal Y)\cdot u_{B}(\cal X)+0\cdot u_{\bot}(\cal X)
\]
where the maximisation is done over probabilities $u_{A}(\cal X),u_{B}(\cal X),u_{\bot}(\cal X)$,
which correspond to Alice winning, Bob winning, and Alice aborting
the protocol respectively. Previously, malicious Bob's objective in
the NPA involved a maximisation of the objective $\omega^{(\ell)}_{\text{Bob's NPA}}(\cal X,\Gamma^{(\ell)})$,
over moment matrices $\Gamma^{(\ell)}$. Now we have,
\begin{align*}
 & \omega^{(\ell)}_{\text{Bob's NPA}}(\Comp{}^{\bot L}(\cal X,\cal Y))\\
 & :=\max_{\Gamma^{(\ell)}}\quad p^{*}_{B}(\cal Y)\bigg(\frac{1}{8}\sum_{\text{all variables}}\delta_{x\oplus g,0}\delta_{x\oplus y\oplus z,1}\delta_{s,a\oplus x.r}\Gamma^{(\ell)}_{\mathfrak{1},\mathfrak{s}_{a|x}\mathfrak{f}_{gbc|syz}}\bigg)+p^{*}_{A}(\cal Y)\cdot\omega^{(\ell)}_{\text{Bob's NPA}}(\cal X,\Gamma^{(\ell)}).
\end{align*}
Here, the factor $1/8$ appears as: honest Alice samples bits $x,r,y$
uniformly at random, and since $x\oplus y\oplus z=1$, bit $z$ gets
fixed. $\delta_{x\oplus g,0}$ appears as Alice wins in this scenario,
and $\delta_{s,a\oplus x.r}$ appears as she is honest and computes
the ``commitment'' using bits $a,x,r$. Since Alice wins in this
scneario, no other tests are done by her, and this objective works
for all protocols $\cal X\in\{\text{W,P,Q}\}$.
\item (Case $\bot\bot$): When both Alice and Bob are strict, we have protocol
$\Comp{}^{\bot\bot}(\cal X,\cal Y)$. Here,
\begin{align*}
p^{*}_{A}(\Comp{}^{\bot\bot}(\cal X,\cal Y)) & =p^{*}_{A}(\Comp{}^{L\bot}(\cal X,\cal Y)),\\
p^{*}_{B}(\Comp{}^{\bot\bot}(\cal X,\cal Y)) & =p^{*}_{B}(\Comp{}^{\bot L}(\cal X,\cal Y)).
\end{align*}
Previously, it was not known how to analyse the $\bot\bot$ case.
Our framework makes it easy to do so.
\end{enumerate}

To handle multiple compositions one can use dynamic programming (as
done in \cite{arora2024improving}): simply start with the protocols
at the leaves, for which the cheating probabilities have already been
computed (in \Cref{subsec:Analysis-Prot-W-Honest-Alice,subsec:Analysis-Prot-W-Honest-Bob,subsec:Analysis-for-Protocols-P-and-Q}),
and then compute the SDPs in \Cref{eq:Mal-Alice-Comp-LL,eq:Mal-Alice-Obj-Bob-Strict}
upwards till the values for the root (i.e. the first protocol in the
composition) are computed. Note that for a protocol $\cal Z$, the
objectives $\omega^{(\ell)}_{\text{Alice's NPA}}(\cal Z)$ and $\omega^{(\ell)}_{\text{Bob's NPA}}(\cal Z)$
will always upper bound $p^{*}_{A}(\cal Z)$ and $p^{*}_{B}(\cal Z)$
respectively as any tensor product strategy for a malicious Alice
or Bob can be used to construct a valid moment matrix that gets considered
in the optimisation.
\begin{notation}
If protocols $\cal X,\cal Y,\cal Z$ are being composed, then the
final protocol is denoted by $\Comp(\cal X\cal Y\cal Z)$ for brevity.
Similarly, if a protocol $\cal X$ is being composed with itself $r$
times then we denote the final protocol by $\Comp(\cal X^{r})$, or
simply $\Comp(\cal X)$ if the values have converged. Finally, $p^{*}_{A,B}(\Comp(\cdot))$
is used to denote the maximum cheating probability of Alice or Bob
in the composed protocol. 
\end{notation}

\Cref{tab:Compositions-Prot-W} lists the convergence values for Alice
and Bob when one composes \cref{alg:Protocol-W} with itself. Previously
it was unknown how to get upper bounds for abort-phobic compositions
of \cref{alg:Protocol-W}. For all the cases, the upper bounds converged
with less than 5 compositions.

\begin{table}[H]
\begin{centering}
\begin{tabular}{|c|c|c|c|}
\hline 
Cheating Probability & NPA Level & NPA Value & Prev. Work \cite{arora2024improving} (numeric)\tabularnewline
\hline 
\hline 
$p^{*}_{A,B}(\Comp{}^{LL}(\text{W}))$ & 2 & 0.83701 & 0.836\tabularnewline
\hline 
$p^{*}_{A,B}(\Comp{}^{\bot L}(\text{W}))$ & 2 & 0.83586 & N.A.\tabularnewline
\hline 
$p^{*}_{A,B}(\Comp{}^{L\bot}(\text{W}))$ & 2 & 0.82904 & N.A.\tabularnewline
\hline 
$p^{*}_{A,B}(\Comp{}^{\bot\bot}(\text{W}))$ & 2 & \textbf{0.82864} & N.A.\tabularnewline
\hline 
\end{tabular}
\par\end{centering}
\caption{\label{tab:Compositions-Prot-W}Upper bounds on cheating probabilities
for Alice and Bob when composing \cref{alg:Protocol-W} with itself.
(Precision: 1e-4) }

\end{table}

Similarly, for \cref{alg:Protocol-P}, \Cref{tab:Compositions-Prot-P}
lists the convergence values for Alice and Bob. Previous work (i.e.
\cite{arora2024improving}) was only able to compute the bound $p^{*}_{A,B}(\Comp{}^{\bot L}(\text{P}))\leq0.81459$
for when $\epsilon\to0$. Our techniques (NPA with the ghost operators)
match this number and also allow us to compute upper bounds for $\epsilon\in[0,1]$,
along with compositions of type $L\bot$ and $\bot\bot$. Composing
\cref{alg:Protocol-P} with itself many times when both Alice and
Bob are strict gives us an upper bound of $0.80002$. \Cref{fig:Protocol-P-Plots}
shows how (upper bounds on) Alice and Bob's cheating probabilities
reduce when one composes \cref{alg:Protocol-P} with itself many times.

\begin{table}[H]
\begin{centering}
\begin{tabular}{|c|c|c|c|c|}
\hline 
Cheating Probability & NPA Level & $\epsilon$ & NPA Value & \begin{cellvarwidth}[t]
\centering
Prev. Work \cite{arora2024improving}\\
(numeric and with continuity conjectures)
\end{cellvarwidth}\tabularnewline
\hline 
\hline 
$p^{*}_{A,B}(\Comp{}^{LL}_{\epsilon}(\text{P}))$ & 2 & 0 & 0.82068 & 0.8199\tabularnewline
\hline 
 &  & 0.1 & 0.83649 & N.A.\tabularnewline
\hline 
$p^{*}_{A,B}(\Comp{}^{\bot L}_{\epsilon}(\text{P}))$ & 2 & 0 & 0.81368 & 0.81459\tabularnewline
\hline 
 &  & 0.1 & 0.82351 & N.A.\tabularnewline
\hline 
$p^{*}_{A,B}(\Comp{}^{L\bot}_{\epsilon}(\text{P}))$ & 2 & 0 & 0.80815 & N.A.\tabularnewline
\hline 
 &  & 0.1 & 0.82824 & N.A.\tabularnewline
\hline 
$p^{*}_{A,B}(\Comp{}^{\bot\bot}_{\epsilon}(\text{P}))$ & 2 & 0 & \textbf{0.80002} & N.A.\tabularnewline
\hline 
 &  & 0.1 & 0.82735 & N.A.\tabularnewline
\hline 
\end{tabular}
\par\end{centering}
\caption{\label{tab:Compositions-Prot-P}Upper bounds on cheating probabilities
for Alice and Bob when composing \cref{alg:Protocol-P} with itself.
(Precision: 1e-4)}

\end{table}

Our techniques also allow us to compose \cref{alg:Protocol-Q} with
itself, which gives the numbers in \Cref{tab:Compositions-Prot-Q}.
In \cite{arora2024improving}, it was possible to analyse only the
case of standard compositions and $L\bot$ compositions. It is also
clear from \Cref{tab:Compositions-Prot-Q} that composing \cref{alg:Protocol-Q}
with itself does not offer a clear advantange compared to composing
\cref{alg:Protocol-W} with itself.

\begin{table}[H]
\begin{centering}
\begin{tabular}{|c|c|c|c|c|}
\hline 
Cheating Probability & NPA Level & $\epsilon$ & NPA Value & \begin{cellvarwidth}[t]
\centering
Prev. Work \cite{arora2024improving}\\
(numeric and with continuity conjectures)
\end{cellvarwidth}\tabularnewline
\hline 
\hline 
$p^{*}_{A,B}(\Comp{}^{LL}_{\epsilon}(\text{Q}))$ & 2 & 0 & 0.83678 & 0.836\tabularnewline
\hline 
 &  & 0.1 & 0.83690 & N.A\tabularnewline
\hline 
$p^{*}_{A,B}(\Comp{}^{\bot L}_{\epsilon}(\text{Q}))$ & 2 & 0 & 0.83565 & N.A\tabularnewline
\hline 
 &  & 0.1 & 0.83577 & N.A\tabularnewline
\hline 
$p^{*}_{A,B}(\Comp{}^{L\bot}_{\epsilon}(\text{Q}))$ & 2 & 0 & 0.82885 & 0.822655\tabularnewline
\hline 
 &  & 0.1 & 0.82899 & N.A\tabularnewline
\hline 
$p^{*}_{A,B}(\Comp{}^{\bot\bot}_{\epsilon}(\text{Q}))$ & 2 & 0 & 0.82846 & N.A\tabularnewline
\hline 
 &  & 0.1 & 0.82858 & N.A\tabularnewline
\hline 
\end{tabular}
\par\end{centering}
\caption{\label{tab:Compositions-Prot-Q}Upper bounds on cheating probabilities
for Alice and Bob when composing \cref{alg:Protocol-Q} with itself.
(Precision: 1e-4)}

\end{table}

We are also able to compose these protocols arbitrarily with each
other. For instance, \Cref{tab:Compositions-Prot-Mix} shows the upper
bounds for when one composes \cref{alg:Protocol-W} (or \cref{alg:Protocol-Q})
with itself many times, and then runs \cref{alg:Protocol-P} in the
end. \Cref{tab:Compositions-Prot-Mix} shows that one can effectively
run \cref{alg:Protocol-W} many times (which requires no self-testing
overhead), and then end with \cref{alg:Protocol-P}.

\begin{table}[H]
\begin{centering}
\begin{tabular}{|c|c|c|c|c|}
\hline 
Cheating Probability & NPA Level & $\epsilon$ & NPA Value & \begin{cellvarwidth}[t]
\centering
Prev. Work \cite{arora2024improving}\\
(numeric and with continuity conjectures)
\end{cellvarwidth}\tabularnewline
\hline 
\hline 
$p^{*}_{A,B}(\Comp{}^{L\bot}_{\epsilon}(\text{Q}^{r-1},\text{P}))$ & 2 & 0 & 0.80810 & 0.791044\tabularnewline
\hline 
$p^{*}_{A,B}(\Comp{}^{\bot\bot}_{\epsilon}(\text{Q}^{r-1},\text{P}))$ & 2 & 0 & 0.80955 & N.A.\tabularnewline
\hline 
$p^{*}_{A,B}(\Comp{}^{\bot\bot}_{\epsilon}(\text{W}^{r-1},\text{P}))$ & 2 & 0 & 0.81027 & N.A\tabularnewline
\hline 
\end{tabular}
\par\end{centering}
\caption{\label{tab:Compositions-Prot-Mix}Upper bounds on cheating probabilities
for Alice and Bob when composing \cref{alg:Protocol-Q} with itself.
(Precision: 1e-4)}

\end{table}

All the above compositions converged to their reported values with
less than 5 rounds which means that in practice the one does not need
many rounds to observe results similar to the converged value. We
observed that the protocol $\Comp(\text{P}^{r})$, for $r\approx5$,
gives the smallest upper bound on both Alice and Bob's cheating probabilities,
which is around $0.80002$, which gives us a DI-WCF protocol with
bias $\varepsilon\leq0.30002$. This is close to the bias reported
in \cite{arora2024improving}, which is $\approx0.291044$.

\branchcolor{darkgray}{By running the NPA at higher levels, one might expect tighter upper
bounds on these protocols. However, this will requires more compute. } The key numerical results for DI-WCF using our techniques are as
follows:
\begin{enumerate}
\item For \cref{alg:Protocol-P}, when Alice is honest, we have $p^{*}_{B}(\text{P},\epsilon=0)\leq0.668204$,
which matches $0.667$ from \cite{arora2024improving}.
\item One can compute upper bounds for $\bot\bot$ type abort-phobic compositions
of \cref{alg:Protocol-W} with itself, which requires no overhead
from prior self-testing. Previously SDPs were now known that can handle
stateful adversaries that are required to model this. We observe that
$p^{*}_{A,B}(\Comp{}^{\bot\bot}(\text{W}))\approx0.82864$.
\item Instead of composing \cref{alg:Protocol-Q} with itself $r-1$ times
and then running \cref{alg:Protocol-P} at the end (where $p^{*}_{A,B}(\Comp{}^{L\bot}_{\epsilon}(\text{Q}^{r-1},\text{P}))\leq0.80810$),
which requires $r$ rounds of prior self-testing, one can simply compose
\cref{alg:Protocol-W} with itself $r-1$ times and then run \cref{alg:Protocol-P}
at the end (where $p^{*}_{A,B}(\Comp{}^{\bot\bot}_{\epsilon}(\text{W}^{r-1},\text{P}))\leq0.81027$)
when $\epsilon=0$.
\item One can even analyse \cref{alg:Protocol-P} composed with itself with
$\bot\bot$ type compositions to get $p^{*}_{A,B}(\Comp{}^{\bot\bot}_{\epsilon}(\text{P}))\leq0.80002$
when $\epsilon=0$.
\item As a corollary, one can compose $p^{*}_{A,B}(\Comp{}^{\bot\bot}_{\epsilon}(\text{P}))$
with the strong coin flipping protocol $\text{S}$ described in \cite{silman2011fully}
to get a strong coin flipping protocol where a malicious Alice's (or
malicious Bob's) cheating probability is
\[
p^{*}(\Comp{}^{\bot\bot}_{\epsilon}(\text{P}),\text{S})=0.80002\times\cos^{2}(\pi/8)+(1-0.80002)\times0.75=0.8328448.
\]
\end{enumerate}

\subsection{Improving Device Independent XOR Oblivious Transfer\label{subsec:Improving-DI-XOR-OT}}

\branchcolor{darkgray}{\begin{itemize}
\item In this section we show how one can design a better protocol for DI-XOR-OT
by incorporating the prior self-testing phase into \cref{alg:XOR-OT-Prot-4}.
\item We first present the analysis for \cref{alg:XOR-OT-Prot-4}, after
which one can incorporate ghost operators as we did in \Cref{subsec:Analysis-for-Protocols-P-and-Q}.
\end{itemize}
}

\subsubsection{Analysis for \cref{alg:XOR-OT-Prot-4}---Honest Alice\label{subsec:Prot-OT4-Honest-Alice}}

\begin{figure}[p]
\begin{centering}
\subfloat[\label{fig:Alice-as-Verifier-Prot-OT-4-cA=00003D1} Honest Alice's
interaction, as a verifier, when she ``tests'' Bob in \cref{alg:XOR-OT-Prot-4},
i.e. $c_{A}=1$, which happens with probability $q_{A}$.]{\begin{centering}
\noindent\begin{minipage}[t]{1\columnwidth}%
\begin{center}
\includegraphics[scale=0.9]{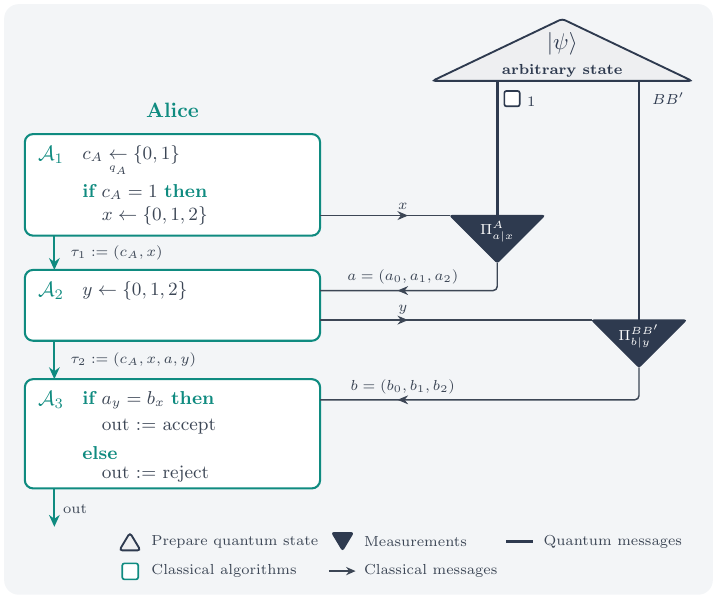}
\par\end{center}%
\end{minipage}
\par\end{centering}
}
\par\end{centering}
\subfloat[\label{fig:Alice-as-Verifier-Prot-OT-4-cA=00003D0} Honest Alice's
interaction, as a verifier, when $c_{A}=0$ in \cref{alg:XOR-OT-Prot-4}.
This is essentially \cref{alg:XOR-OT-Prot-3}.]{\begin{centering}
\noindent\begin{minipage}[t]{1\columnwidth}%
\begin{center}
\includegraphics[scale=0.85]{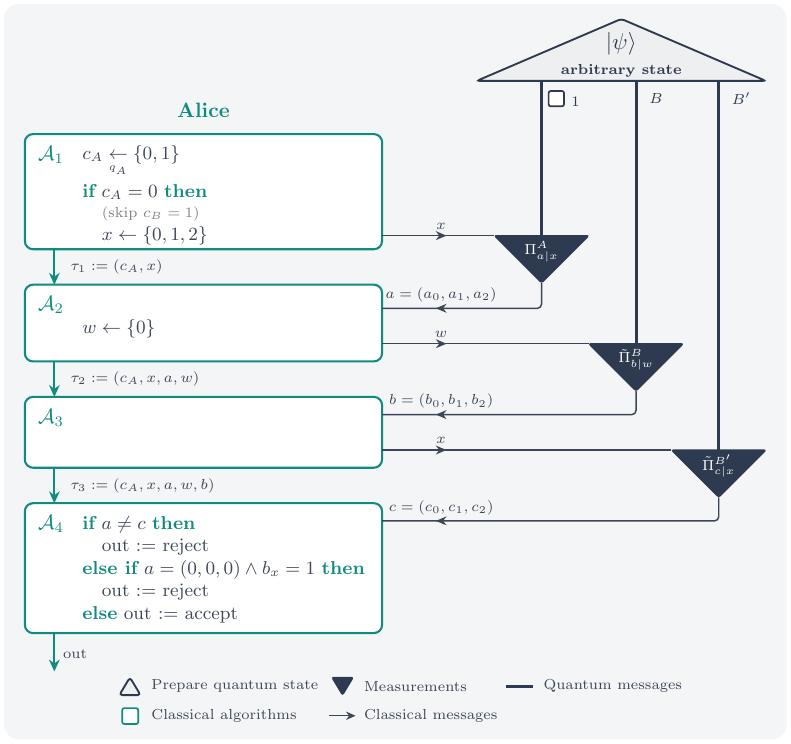}
\par\end{center}%
\end{minipage}
\par\end{centering}
}\caption{Analysing \cref{alg:XOR-OT-Prot-4} when Alice is honest and Bob is
malicious.\label{fig:Analysing-OT4-maliciousBob}}
\end{figure}

\branchcolor{darkgray}{\begin{itemize}
\item While this analysis is similar to the NPA techniques applied in \cite{Kundu2022deviceindependent},
we consider algebraic strategies that parties can use in order to
define the NPA hierarchy.
\item Recall \cref{alg:XOR-OT-Prot-4}. Alice holds $\B{}_{1}$ and Bob
holds $\B{}_{2}$, constituting some quantum device $(\B{}_{1},\B{}_{2})$
that is ideally supposed to correspond to the optimal strategy in
the magic square game (see \Cref{def:Magic-Square-Game}).
\item We model the Hilbert space corresponding to Alice's box $\B{}_{1}$
by $\cal H_{A}$. Bob is modelled to have registers $B$ and $B'$
associated with a Hilbert spaces $\cal H_{B}$ and $\cal H_{B'}$
respectively.
\item The goal of \emph{Alice as a verifier} is to know whether Bob has
learned her bits at the end of the protocol or not. This verifier
is modelled in a way that it outputs \emph{accept} if Bob has successfully
learned Alice's bits without triggering an abort from Alice's side.
If Bob is unable to learn her bits without getting caught, the verifier
outputs \emph{reject}.
\item In the analysis, honest Alice (as a verifier) starts with a parameter
$q_{A}\in(0,1)$, which is known to Bob. She samples a bit $c_{A}$
which is 0 with probability $1-q_{A}$ and 1 otherwise. The rest of
the protocol branches into 2 cases depending on the value of $c_{A}$.
\item If $c_{A}=1$, then Alice ``tests'' Bob (see \Cref{fig:Alice-as-Verifier-Prot-OT-4-cA=00003D1}).
\begin{itemize}
\item Alice samples a trit $x$ uniformly at random, and queries $\B{}_{1}$
with it to obtain outcome $a:=(a_{0},a_{1},a_{2})$. This is modelled
by applying a projector $\Pi^{A}_{a|x}$, also called \textcolor{gray}{\emph{Alice's
box-operator}}, on $\cal H_{A}$.
\item Alice samples a trit $y$ and sends it to Bob, who measures registers
$B,B'$ using a projective measurement $\Pi^{BB'}_{b|y}$ on $\cal H_{BB'}$
to get an outcome \textcolor{gray}{$b:=(b_{0},b_{1},b_{2})$. Bob
sends $b$ to Alice.}
\item If $a_{y}=b_{x}$, then Alice outputs \textcolor{gray}{\emph{accept}}\textcolor{gray}{.
Otherwise she outputs }\textcolor{gray}{\emph{reject}}\textcolor{gray}{.}
\end{itemize}
\item If $c_{A}=0$, then Alice and Bob run \cref{alg:XOR-OT-Prot-3} (see
\Cref{fig:Alice-as-Verifier-Prot-OT-4-cA=00003D0}). 
\begin{itemize}
\item Without loss of generality, we can assume that Bob never reports $c_{B}=1$
and call for a ``test''. This is because since Alice is honest,
she will always pass the test and Alice and Bob will have to run \cref{alg:XOR-OT-Prot-2-fav-Alice}
in which Bob learns nothing about the bits she will output at the
end.
\item Alice samples a trit $x$ uniformly at random and queries $\B{}_{1}$
with $x$ to obtain outcome $a:=(a_{0},a_{1},a_{2})$. In \cref{alg:XOR-OT-Prot-4},
this step is done towards the end, but since the measurement on $\B{}_{1}$
commutes with Bob's operations, Alice can choose to do this earlier.
\item Then, Alice sends a fixed input $w\in\{0\}$ to Bob.\footnote{We use a fixed input for better readability and consistency as without
it, Bob will have to send the first message and apply an operator
$\Pi^{B}_{b}$, which is different from the projector $\Pi^{B}_{b|y}$
that is applied when $c_{A}=1$. This is similar to how we modelled
the honest Bob case in \Cref{subsec:Analysis-Prot-W-Honest-Bob}.} 
\item Bob performs the projective measurement $\tilde{\Pi}^{B}_{b|w}$ on
$\cal H_{B}$ to get an outcome $b:=(b_{0},b_{1},b_{2})$, and sends
$b$ to Alice.
\item Alice sends $x$ to Bob, who then sends bits $c:=(c_{0},c_{1},c_{2})$
back to Alice. This is modelled by a projective measurement $\tilde{\Pi}^{B'}_{c|x}$
on $\cal H_{B'}$.
\item If $a\neq c$ she outputs \textcolor{gray}{\emph{reject}}\textcolor{gray}{.
If $a=c=(0,0,0)$ and $b_{x}=1$, she outputs }\textcolor{gray}{\emph{reject}}\textcolor{gray}{.
Otherwise, she outputs }\textcolor{gray}{\emph{accept}}\textcolor{gray}{.}
\end{itemize}
\item In this analysis, it is crucial to view Alice as a verifier. Unlike
in DI-WCF, Alice \emph{does not know} whether Bob has won (i.e. learned
her bits or not), so in the last round, we require malicious Bob to
send the bits he has learned (i.e. $c_{0},c_{1},c_{2}$) to the verifier,
who checks if Alice's bits (i.e. $a_{0},a_{1},a_{2}$) are the same.
This way when we perform the optimisation, a malicious Bob will want
to maximise the probability that Alice as a verifier accepts.
\item Note how Bob's strategy will produce two correlations, which are dependent
on the bit $c_{A}$.
\item Bob's tensor product strategy for \cref{alg:XOR-OT-Prot-4} is formalised
as follows.
\end{itemize}
}

\begin{defn}[Bob's Tensor Product Strategy \& Correlations $\cal C^{\text{Bob}}_{\qs}(\mathsf{OT}_{4})$]
 \label{def:Bobs-TP-Strat-Prot-OT-4} Consider the following alphabets:
$\Sigma_{1}:=\{0\},\Sigma_{3}:=\{0,1,2\}$, and
\begin{align*}
\Sigma^{A}_{2} & :=\{(a_{0},a_{1},a_{2})\in\{0,1\}^{3}|a_{0}\oplus a_{1}\oplus a_{2}=0\},\\
\Sigma^{B}_{2} & :=\{(b_{0},b_{1},b_{2})\in\{0,1\}^{3}|b_{0}\oplus b_{1}\oplus b_{2}=1\}.
\end{align*}
\emph{Bob's tensor product strategy for Protocol $\mathsf{OT}_{4}$}
is specified by 
\begin{enumerate}
\item Hilbert spaces $\cal H_{A},\cal H_{B},\cal H_{B'}$,
\item a pure state $\ket{\psi}\in\cal H_{A}\otimes\cal H_{B}\otimes\cal H_{B'}$,
\item projective measurements:
\begin{enumerate}
\item $\{\Pi^{A}_{a|x}:a\in\Sigma^{A}_{2}\}_{x\in\Sigma_{3}}$ on $\cal H_{A}$,\hfill{}(Alice's
box-operators for $\Box_{1}$)
\item $\{\Pi^{BB'}_{b|y}:b\in\Sigma^{B}_{2}\}_{y\in\Sigma_{3}}$ on $\cal H_{BB'}$,\hfill{}(Bob's
operators, $c_{A}=1$)
\item $\{\tilde{\Pi}^{B}_{b|w}:b\in\Sigma^{B}_{2}\}_{w\in\Sigma_{1}}$ on
$\cal H_{B}$\hfill{}(Bob's operators, $c_{A}=0$, first message)
\item $\{\tilde{\Pi}^{B'}_{c|x}:c\in\Sigma^{A}_{2}\}_{x\in\Sigma_{3}}$
on $\cal H_{B'}$\hfill{}(Bob's operators, $c_{A}=0$, second message).
\end{enumerate}
\end{enumerate}
The corresponding correlations are given by the following. 
\begin{enumerate}
\item Let $p_{1}=(p(a,b|x,y,c_{A}=1))_{abxy}$ with $p(a,b|x,y,c_{A}=1):=\bra{\psi}\Pi^{A}_{a|x}\Pi^{BB'}_{b|y}\ket{\psi}$.
\item Let $p_{0}=(p(a,b,c|x,w,c_{A}=0))_{abcxw}$ with $p(a,b,c|x,w,c_{A}=0):=\bra{\psi}\Pi^{A}_{a|x}\tilde{\Pi}^{B}_{b|w}\tilde{\Pi}^{B'}_{c|x}\ket{\psi}$.
\end{enumerate}
The set of such correlations $(p_{0},p_{1})$ is denoted by $\cal C^{\text{Bob}}_{\qs}(\mathsf{OT}_{4})$.
\end{defn}

Once the bit $c_{A}$ is sampled by Alice, it is implicitly assumed
that this bit is then sent to Bob. For brevity we do not include this
stage in the analysis.

Note that similar to \Cref{rem:Alice-Strat-Commuting-Instead-of-Seq},
since the input $w\in\Sigma_{1}$ is fixed, one can simply write the
standard NPA to compute upper bounds for Bob's strategy. This is the
reason the standard NPA could be used in \cite{Kundu2022deviceindependent}.
For protocols which do not involve a fixed input $w$, one would again
need to incorporate a unitary $U_{w}$ in Bob's tensor product strategy.

\branchcolor{darkgray}{One can then define a quantum commuting operator strategy for malicious
Bob in \cref{alg:XOR-OT-Prot-4}.}
\begin{defn}[Bob's Quantum Commuting Operator Strategy \& Correlations $\cal C^{\text{Bob}}_{\qc}(\mathsf{OT}_{4})$]
 \label{def:Bobs-Comm-Strat-Prot-OT-4} Consider the following alphabets:
$\Sigma_{1}:=\{0\},\Sigma_{3}:=\{0,1,2\}$, and
\begin{align*}
\Sigma^{A}_{2} & :=\{(a_{0},a_{1},a_{2})\in\{0,1\}^{3}|a_{0}\oplus a_{1}\oplus a_{2}=0\},\\
\Sigma^{B}_{2} & :=\{(b_{0},b_{1},b_{2})\in\{0,1\}^{3}|b_{0}\oplus b_{1}\oplus b_{2}=1\}.
\end{align*}
\emph{Bob's quantum commuting operator strategy for Protocol $\mathsf{OT}_{4}$}
is specified by 
\begin{enumerate}
\item a Hilbert space $\cal H$,
\item a pure state $\ket{\psi}\in\cal H$, and
\item projective measurements:
\begin{enumerate}
\item $\{\Pi^{A}_{a|x}:a\in\Sigma^{A}_{2}\}_{x\in\Sigma_{3}}$ on $\cal H$,\hfill{}(Alice's
box-operators for $\Box_{1}$)
\item $\{\Pi^{B}_{b|y}:b\in\Sigma^{B}_{2}\}_{y\in\Sigma_{3}}$ on $\cal H$,\hfill{}(Bob's
operator, $c_{A}=1$)
\item $\{\tilde{\Pi}^{B}_{bc|wx}:b\in\Sigma^{B}_{2},c\in\Sigma^{A}_{2}\}_{w\in\Sigma_{1}}$
on $\cal H$,\hfill{}(Bob's operator, $c_{A}=0$)
\end{enumerate}
\end{enumerate}
which are subject to the constraints:
\begin{enumerate}
\item Alice's and Bob's measurements commute: i.e., for all $w\in\Sigma_{1},x,y\in\Sigma_{3},a,c\in\Sigma^{A}_{2},b\in\Sigma^{B}_{2}$
we have,
\[
[\Pi^{A}_{a|x},\Pi^{B}_{b|y}]=[\Pi^{A}_{a|x},\tilde{\Pi}^{B}_{bc|wx}]=0,
\]
\item sequential no-signalling for Bob: i.e., for all $w\in\Sigma_{1},x\in\Sigma_{3},b\in\Sigma^{B}_{2}$
we have,
\[
\sum_{c}\tilde{\Pi}^{B}_{bc|wx}=\sum_{c}\tilde{\Pi}^{B}_{bc|wx'}.
\]
\end{enumerate}
The corresponding correlations are given by the following.
\begin{enumerate}
\item Let $p_{1}=(p(a,b|x,y,c_{A}=1))_{abxy}$ with $p(a,b|x,y,c_{A}=1):=\bra{\psi}\Pi^{A}_{a|x}\Pi^{B}_{b|y}\ket{\psi}$. 
\item Let $p_{0}=(p(a,b,c|x,w,c_{A}=0))_{abcx}$ with $p(a,b,c|x,w,c_{A}=0):=\bra{\psi}\Pi^{A}_{a|x}\tilde{\Pi}^{B}_{bc|wx}\ket{\psi}$.
\end{enumerate}
The set of such correlations $(p_{0},p_{1})$ is denoted by $\cal C^{\text{Bob}}_{\qc}(\mathsf{OT}_{4})$.

\end{defn}

\branchcolor{darkgray}{Similar to \Cref{prop:Prot-W-Cqs-is-C-qc-Bob,prop:Prot-W-Cqs-is-C-qc-Alice,prop:Prot-P-Cqs-is-in-Cqc-Bob,prop:Prot-Q-Cqs-is-C-qc-Alice},
it easily follows by considering each distribution $p_{0}$ and $p_{1}$
separately, that the correlations from any tensor product strategy
can be obtained using a quantum commuting one. }
\begin{prop}
\label{prop:Prot-OT4-Cqs-is-C-qc-Bob} For any tensor product strategy
used by Bob in Protocol $\mathsf{OT}_{4}$, there is a quantum commuting
operator strategy which produces the same correlation, i.e.
\[
\cal C^{\text{Bob}}_{\qs}(\mathsf{OT}_{4})\subseteq\cal C^{\text{Bob}}_{\qc}(\mathsf{OT}_{4}).
\]
\end{prop}

\branchcolor{darkgray}{Bob's algebraic strategy can also be defined analogously.}
\begin{defn}[Bob's Commuting Algebraic Strategy \& Correlations $\cal C^{\text{Bob}}_{\alg}(\mathsf{OT}_{4})$]
 \label{def:Bobs-CommAlg-Strat-Prot-OT4} Consider the following
alphabets: $\Sigma_{1}:=\{0\},\Sigma_{3}:=\{0,1,2\}$, and
\begin{align*}
\Sigma^{A}_{2} & :=\{(a_{0},a_{1},a_{2})\in\{0,1\}^{3}|a_{0}\oplus a_{1}\oplus a_{2}=0\},\\
\Sigma^{B}_{2} & :=\{(b_{0},b_{1},b_{2})\in\{0,1\}^{3}|b_{0}\oplus b_{1}\oplus b_{2}=1\}.
\end{align*}
\emph{Bob's commuting algebraic strategy for Protocol $\mathsf{OT}_{4}$}
is specified by $(\Alg,\phi)$ where $\Alg$ is a $C^{*}$-algebra,
whose elements are generated by 
\[
\mathscr{F}:=\left\{ \fk s_{a|x}:a\in\Sigma^{A}_{2},x\in\Sigma_{3}\right\} \cup\left\{ \fk f_{b|y}:b\in\Sigma^{B}_{2},y\in\Sigma_{3}\right\} \cup\left\{ \fk t_{bc|wx}:b\in\Sigma^{B}_{2},c\in\Sigma^{A}_{2},w\in\Sigma_{1},x\in\Sigma_{3}\right\} \cup\{\fk 1\}
\]
subject to the relations $R$: for all $w\in\Sigma_{1},x,y\in\Sigma_{3},a,c\in\Sigma^{A}_{2},b\in\Sigma^{B}_{2}$, 
\begin{enumerate}
\item $\mathfrak{s}^{*}_{a|x}=\mathfrak{s}_{a|x},\mathfrak{f}^{*}_{b|y}=\mathfrak{f}_{b|y},\text{ and }\fk t^{*}_{bc|wx}=\fk t_{bc|wx}$\hspace*{\fill}(self-adjointness),
\item $\mathfrak{s}_{a|x}\mathfrak{s}_{a'|x}=\delta_{a,a'}\mathfrak{s}_{a|x},\mathfrak{f}_{b|y}\mathfrak{f}_{b'|y}=\delta_{b,b'}\mathfrak{f}_{b|y},\text{ and }\fk t_{bc|wx}\fk t_{b'c'|wx}=\delta_{b,b'}\delta_{c,c'}\fk t_{bc|wx}$\hspace*{\fill}(orthogonality),
\item $[\mathfrak{s}_{a|x},\mathfrak{f}_{b|y}]=[\mathfrak{s}_{a|x},\fk t_{bc|wx}]=0,$\hspace*{\fill}(commutation
b/w Alice's box-operators and Bob's operators),
\item $\sum_{c}\fk t_{bc|wx}=\sum_{c}\fk t_{bc|wx'}$,\hspace*{\fill}(sequential
no-signalling within Bob's operators),
\item $\sum_{a}\mathfrak{s}_{a|x}=\sum_{b}\mathfrak{f}_{b|y}=\sum_{b,c}\fk t_{bc|wx}=\mathfrak{1}$\hspace*{\fill}(normalisation),
\end{enumerate}
and $\phi:\Alg\to\mathbb{C}$ is a state. The corresponding correlations
are given by the following. 
\begin{enumerate}
\item Let $p_{1}=(p(a,b|x,y,c_{A}=1))_{abxy}$ with $p(a,b|x,y,c_{A}=1):=\phi(\mathfrak{s}_{a|x}\mathfrak{f}_{b|y})$.
\item Let $p_{0}=(p(a,b,c|x,w,c_{A}=0))_{abcxw}$ with $p(a,b,c|x,w,c_{A}=0):=\phi(\mathfrak{s}_{a|x}\fk t_{bc|wx})$.
\end{enumerate}
The set of such correlations $(p_{0},p_{1})$ is denoted by $\cal C^{\text{Bob}}_{\alg}(\mathsf{OT}_{4})$.
\end{defn}

\branchcolor{darkgray}{Similar to \Cref{prop:Prot-W-QC-Alg-Bob,prop:Prot-W-QC-Alg-Alice,prop:Prot-P-QC-Alg-Bob,prop:Prot-Q-QC-Alg-Alice},
we have the following.}
\begin{prop}
\label{prop:Prot-OT4-QC-Alg-Bob} For Protocol $\mathsf{OT}_{4}$
we have 
\[
\cal C^{\text{Bob}}_{\qc}(\mathsf{OT}_{4})\subseteq\cal C^{\text{Bob}}_{\alg}(\mathsf{OT}_{4}).
\]
\end{prop}

Alice's behavior as a verifier can be characterised using classical
algorithms $\cal A_{1},\cal A_{2},\cal A_{3},\cal A_{4}$ (see \Cref{fig:Alice-as-Verifier-Prot-OT-4-cA=00003D1,fig:Alice-as-Verifier-Prot-OT-4-cA=00003D0}).
The first algorithm $\cal A_{1}$ randomly samples bit $c_{A}$ which
is 0 with probability $1-q_{A}$ and 1 with probability $q_{A}$.
It also samples a trit $x\in\{0,1,2\}$ uniformly at random, sends
it to Bob, and forwards the transcript $\tau_{1}:=(c_{A},x)$ to $\cal A_{2}$.
Then, $\cal A_{2}$ receives $a:=(a_{0},a_{1},a_{2})$ from Bob. Then,
the analysis splits into the following 2 cases.
\begin{enumerate}
\item If $c_{A}=1$ (see \Cref{fig:Alice-as-Verifier-Prot-OT-4-cA=00003D1}),
then $\cal A_{2}$ samples a trit $y\in\{0,1,2\}$ uniformly at random,
sends it to Bob, and forwards $\tau_{2}:=(c_{A},x,a,y)$ to $\cal A_{3}$.
Finally, $\cal A_{3}$ receives $b:=(b_{0},b_{1},b_{2})$ from Bob,
and outputs \emph{accept} if $a_{y}=b_{x}$, and \emph{reject }otherwise.
\item If $c_{A}=0$ (see \Cref{fig:Alice-as-Verifier-Prot-OT-4-cA=00003D0}),
then $\cal A_{2}$ sends $w\in\{0\}$ to Bob and forwards $\tau_{2}:=(c_{A},x,a,w)$
to $\cal A_{3}$. Next, once $\cal A_{3}$ receives message $b:=(b_{0},b_{1},b_{2})$,
it sends $x$ to Bob, and forwards $\tau_{3}:=\tau_{2}$ to $\cal A_{4}$.
Finally, if $a\neq c$, then $\cal A_{4}$ outputs \emph{reject}.
If $a=c=(0,0,0)$ and $b_{x}=1$, then $\cal A_{4}$ outputs \emph{reject}.
Otherwise, it outputs \emph{accept}.
\end{enumerate}
\branchcolor{darkgray}{Given this interaction and correlations $p_{0},p_{1}$ corresponding
to whether $c_{A}$ is 0 or 1 respectively, Bob's winning probability
can be expressed as follows.}
\begin{align*}
 & \omega^{\text{Bob}}(\mathsf{OT}_{4},p_{0},p_{1})\\
 & :=p(c_{A}=1)\sum_{a,b,x,y}p_{1}(a,b|x,y,c_{A}=1)\pr[x]\pr[y|a,x,c_{A}=1]\pr[\cal A_{3}\to\text{accept}|a,x,y,b,c_{A}=1]\\
 & \quad\quad+p(c_{A}=0)\sum_{a,b,c,x,w}p_{0}(a,b,c|x,w,c_{A}=0)\pr[x]\pr[w|a,x,c_{A}=0]\pr[\cal A_{4}\to\text{accept}|a,x,w,b,c,c_{A}=0]\\
 & =q_{A}\sum_{a,b,x,y}\beta^{\text{Bob},c_{A}=1}_{ab|xy}(\mathsf{OT}_{4})p_{1}(a,b|x,y,c_{A}=1)+(1-q_{A})\sum_{a,b,x,w}\beta^{\text{Bob},c_{A}=0}_{ab|xy}(\mathsf{OT}_{4})p_{0}(a,b|x,w,c_{A}=0)
\end{align*}

Here the last line follows by taking
\[
\beta^{\text{Bob},c_{A}=1}_{ab|xy}(\mathsf{OT}_{4}):=\frac{1}{9}\delta_{a_{y},b_{x}}\quad\text{ and }\quad\beta^{\text{Bob},c_{A}=0}_{ab|xy}(\mathsf{OT}_{4}):=\frac{1}{3}\delta_{a,c}\bigg(1-\delta_{(a_{0},a_{1},a_{2}),(0,0,0)}\delta_{b_{x},1}\bigg)
\]
and $p(c_{A}=1)=q_{A}$.

Taking $\text{type}\in\{\qs,\qc,\alg\}$, Bob's winning probability
in \cref{alg:XOR-OT-Prot-4} is defined as 
\[
\omega^{\text{Bob}}_{\text{type}}(\mathsf{OT}_{4}):=\sup_{(p_{0},p_{1})\in\cal C^{\text{Bob}}_{\text{type}}(\mathsf{OT}_{4})}\omega^{\text{Bob}}(\mathsf{OT}_{4},p_{0},p_{1}).
\]

A malicious Bob's winning probability (or simply Bob's cheating probability)
in \cref{alg:XOR-OT-Prot-4} is defined as
\begin{equation}
p^{*}_{B}(\mathsf{OT}_{4}):=\omega^{\text{Bob}}_{\qs}(\mathsf{OT}_{4}).\label{eq:Prot-OT4-mal-bob-win-prob}
\end{equation}

\branchcolor{darkgray}{Given an algebraic strategy for Bob $(\Alg,\phi)$, we can now define
the NPA hierarchy to upper bound his winning probability.}

Take the $C^{*}$-algebra $\Alg$ generated by 
\begin{equation}
\mathscr{F}^{\text{Bob}}(\mathsf{OT}_{4}):=\left\{ \fk s_{a|x}:a\in\Sigma^{A}_{2},x\in\Sigma_{3}\right\} \cup\left\{ \fk f_{b|y}:b\in\Sigma^{B}_{2},y\in\Sigma_{3}\right\} \cup\left\{ \fk t_{bc|wx}:b\in\Sigma^{B}_{2},c\in\Sigma^{A}_{2},w\in\Sigma_{1},x\in\Sigma_{3}\right\} \cup\{\fk 1\}\label{eq:Bobs-Comm-Alg-Generator-NPA-OT4}
\end{equation}
 that satisfies the relations in \Cref{def:Bobs-CommAlg-Strat-Prot-OT4},
and define the NPA hierarchy as done in \Cref{def:The-NPA-Hierarchy}
with the following objective function:
\begin{equation}
\omega^{(\ell)}_{\text{Bob's NPA}}(\mathsf{OT}_{4}):=\max_{\Gamma^{(\ell)}}\omega^{(\ell)}_{\text{Bob's NPA}}(\mathsf{OT}_{4},\Gamma^{(\ell)}),\label{eq:Bobs-NPA-Prot-OT4}
\end{equation}
where
\begin{align}
 & \omega^{(\ell)}_{\text{Bob's NPA}}(\mathsf{OT}_{4},\Gamma^{(\ell)})\label{eq:Bobs-NPA-Prot-OT4-Gamma}\\
 & :=q_{A}\sum_{a,b,x,y}\beta^{\text{Bob},c_{A}=1}_{ab|xy}(\mathsf{OT}_{4})\Gamma^{(\ell)}_{\fk 1,\fk s_{a|x}\fk f_{b|y}}+(1-q_{A})\sum_{a,b,x,w}\beta^{\text{Bob},c_{A}=0}_{ab|xy}(\mathsf{OT}_{4})\Gamma_{\fk 1,\fk s_{a|x}\fk t_{bc|wx}}.
\end{align}

\branchcolor{darkgray}{Using the same reasoning as in \Cref{prop:Bobs-NPA-for-Prot-W}, we
have the following.}
\begin{prop}[Bob's NPA hierarchy for Protocol $\mathsf{OT}_{4}$]
\label{prop:Bobs-NPA-for-Prot-OT4} For any level $\ell$, it holds
that 
\begin{equation}
\omega^{\text{Bob}}_{\alg}(\mathsf{OT}_{4})\leq\omega^{(\ell)}_{\text{Bob's NPA}}(\mathsf{OT}_{4}).\label{eq:Prot-W-Bobs-Alg-leq-NPA-1}
\end{equation}
\end{prop}

\branchcolor{darkgray}{Putting \Cref{prop:Prot-OT4-Cqs-is-C-qc-Bob,prop:Prot-OT4-QC-Alg-Bob,prop:Bobs-NPA-for-Prot-OT4},
and \Cref{eq:Prot-OT4-mal-bob-win-prob} together we have the following.}
\begin{thm}
\label{thm:main-thm-prot-OT4-mal-Bob}For Protocol $\mathsf{OT}_{4}$,
Bob's winning probability is bounded as follows:
\[
p^{*}_{B}(\mathsf{OT}_{4})=\omega^{\text{Bob}}_{\qs}(\mathsf{OT}_{4})\leq\omega^{\text{Bob}}_{\qc}(\mathsf{OT}_{4})\leq\omega^{\text{Bob}}_{\alg}(\mathsf{OT}_{4})\leq\omega^{(\ell)}_{\text{Bob's NPA}}(\mathsf{OT}_{4})
\]
for all levels $\ell$.
\end{thm}

\subsubsection{Analysis for \cref{alg:XOR-OT-Prot-4}---Honest Bob\label{subsec:Prot-OT4-Honest-Bob}}

\begin{figure}[p]
\begin{centering}
\subfloat[\label{fig:Bob-as-Verifier-Prot-OT-4-cB=00003D1} Honest Bob's interaction,
as a verifier, when he ``tests'' Alice in \cref{alg:XOR-OT-Prot-4},
i.e. $c_{B}=1$.]{\begin{centering}
\noindent\begin{minipage}[t]{1\columnwidth}%
\begin{center}
\includegraphics{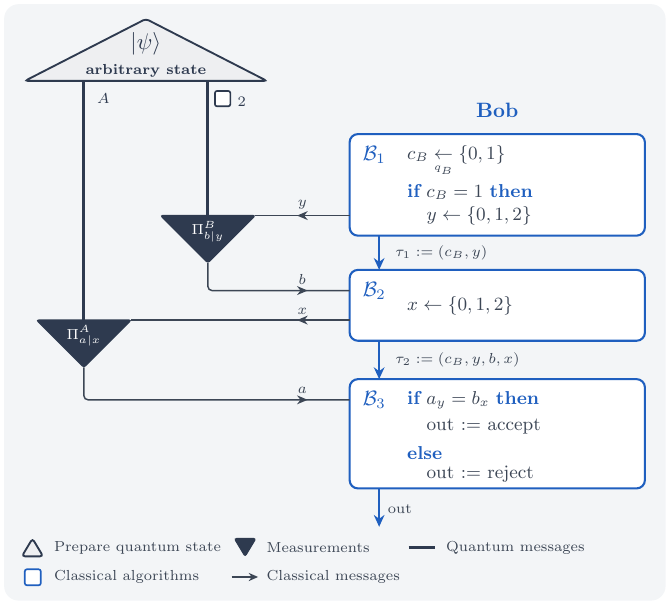}
\par\end{center}%
\end{minipage}
\par\end{centering}
}
\par\end{centering}
\subfloat[\label{fig:Bob-as-Verifier-Prot-OT-4-cB=00003D0} Honest Bob's interaction,
as a verifier, when $c_{B}=0$ in \cref{alg:XOR-OT-Prot-4}.]{\begin{centering}
\noindent\begin{minipage}[t]{1\columnwidth}%
\begin{center}
\includegraphics{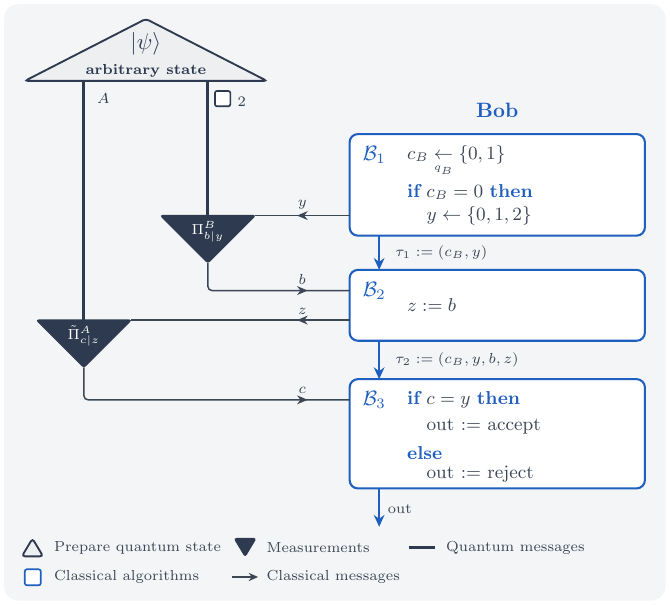}
\par\end{center}%
\end{minipage}
\par\end{centering}
}\caption{Analysing \cref{alg:XOR-OT-Prot-4} when Bob is honest and Alice is
malicious.\label{fig:Analysing-OT4-maliciousAlice}}
\end{figure}

\branchcolor{darkgray}{\begin{itemize}
\item We now present the analysis for \cref{alg:XOR-OT-Prot-4}, for when
Bob is honest and Alice is malicious.
\item Similar to \Cref{subsec:Prot-OT4-Honest-Alice}, we show how \emph{Bob
as a verifier }is modelled in a way that it outputs \emph{accept}
if Alice has successfully learned Bobs trit without triggering an
abort from Bob's side. If Alice is unable to learn Bob's trit without
getting caught, then the verifier outputs \emph{reject}.
\item Bob's box $\B{}_{2}$ is modelled by the Hilbert space $\cal H_{B}$.
\item Alice is modelled to have a register $A$ associated with a Hilbert
space $\cal H_{A}$.
\item Bob starts with a parameter $q_{B}\in(0,1)$, which is known to Alice.
\item When Alice is malicious, without loss of generality we can assume
that she never reports $c_{A}=1$ and call for a ``test''. This
is because an honest Bob will always pass the test and Alice and Bob
will have to run \cref{alg:XOR-OT-Prot-1-fav-Bob} in which Alice
learns nothing about Bob's trit.
\item Bob samples a bit $c_{B}$ which is 0 with probability $1-q_{B}$
and 1 otherwise. The rest of the protocol branches into 2 cases depending
on the value of $c_{B}$.
\item If $c_{B}=1$, then Bob ``tests'' Alice (see \Cref{fig:Bob-as-Verifier-Prot-OT-4-cB=00003D1}).
\begin{itemize}
\item Bob samples a trit $y$ and queries $\B{}_{2}$ with it to obtain
outcome $b:=(b_{0},b_{1},b_{2})$. This is modelled by applying a
projector $\Pi^{B}_{b|y}$, also called \textcolor{gray}{\emph{Bob's
box-operator}}, on $\cal H_{B}$.
\item Bob samples a trit $x$ and sends it to Alice, who measures register
$A$ using a projective measurement $\Pi^{A}_{a|x}$ on $\cal H_{A}$
to get an outcome $a=(a_{0},a_{1},a_{2})$. Alice sends $a$ to Bob.
\item If $a_{y}=b_{x}$, then Bob outputs \textcolor{gray}{\emph{accept}}\textcolor{gray}{.
Otherwise he outputs }\textcolor{gray}{\emph{reject}}\textcolor{gray}{.}
\end{itemize}
\item If $c_{A}=0$, then Alice and Bob run \cref{alg:XOR-OT-Prot-3} (see
\Cref{fig:Bob-as-Verifier-Prot-OT-4-cB=00003D0}). 
\begin{itemize}
\item Bob samples a trit $y$ uniformly at random and queries $\B{}_{2}$
with it to obtain outcome $b:=(b_{0},b_{1},b_{2})$. This is modelled
by applying a projector $\Pi^{B}_{b|y}$, also called \textcolor{gray}{\emph{Bob's
box-operator}}, on $\cal H_{B}$.
\item Then, Bob sends $b$ to Alice.
\item At this point in the protocol, an honest Alice samples a trit $x$,
and sends it to Bob. She also queries her box with $x$ to obtain
her output bits. Bob does not interact with Alice after this, and
also does not perform any tests in the protocol. This step can be
skipped in the analysis without loss of generality.
\item We want Bob as a verifier to know whether Alice has learned his trit
$y$ or not. Therefore, Bob (as a verifier) asks Alice to send the
trit she has learned (denoted by $c$). Alice sends this to Bob after
he sends her \textcolor{gray}{$b$, which means that this step can
be modelled using a projective measurement $\tilde{\Pi}^{A}_{c|b}$
on $\cal H_{A}$. To avoid confusion with the label $b$ in $\Pi^{B}_{b|y}$,
we say that Bob sets $z:=b$, and sends $z$ to Alice. Then, the projector
is given by $\tilde{\Pi}^{A}_{c|z}$.}
\item If $y=c$, then Bob as a verified outputs \textcolor{gray}{\emph{accept}}\textcolor{gray}{.
Else he outputs }\textcolor{gray}{\emph{reject}}\textcolor{gray}{.}
\end{itemize}
\item Similar to the honest Alice scenario (from \Cref{subsec:Prot-OT4-Honest-Alice}),
here it is crucial to view honest Bob as a verifier. 
\item Note how Alice's strategy will produce two correlations, which are
dependent on the bit $c_{B}$.
\item Alice's tensor product strategy for \cref{alg:XOR-OT-Prot-4} is formalised
as follows.
\end{itemize}
}

\begin{defn}[Alice's Tensor Product Strategy \& Correlations $\cal C^{\text{Alice}}_{\qs}(\mathsf{OT}_{4})$]
 \label{def:Alice-TP-Strat-Prot-OT-4} Consider the following alphabets:
$\Sigma_{1}:=\{0\},\Sigma_{3}:=\{0,1,2\}$, and
\begin{align*}
\Sigma^{A}_{2} & :=\{(a_{0},a_{1},a_{2})\in\{0,1\}^{3}|a_{0}\oplus a_{1}\oplus a_{2}=0\},\\
\Sigma^{B}_{2} & :=\{(b_{0},b_{1},b_{2})\in\{0,1\}^{3}|b_{0}\oplus b_{1}\oplus b_{2}=1\}.
\end{align*}
\emph{Alice's tensor product strategy for Protocol $\mathsf{OT}_{4}$}
is specified by 
\begin{enumerate}
\item Hilbert spaces $\cal H_{A},\cal H_{B}$,
\item a pure state $\ket{\psi}\in\cal H_{A}\otimes\cal H_{B}$,
\item projective measurements:
\begin{enumerate}
\item $\{\Pi^{B}_{b|y}:b\in\Sigma^{B}_{2}\}_{y\in\Sigma_{3}}$ on $\cal H_{B}$,\hfill{}(Bob's
box-operators for $\Box_{2}$)
\item $\{\Pi^{A}_{a|x}:a\in\Sigma^{A}_{2}\}_{x\in\Sigma_{3}}$ on $\cal H_{A}$,\hfill{}(Alice's
operators, $c_{B}=1$)
\item $\{\tilde{\Pi}^{A}_{c|z}:c\in\Sigma_{3}\}_{z\in\Sigma^{B}_{2}}$ on
$\cal H_{A}$,\hfill{}(Alice's operators, $c_{B}=0$).
\end{enumerate}
\end{enumerate}
The corresponding correlations are given by the following. 
\begin{enumerate}
\item Let $p_{1}=(p(b,a|y,x,c_{B}=1))_{bayx}$ with $p(b,a|y,x,c_{B}=1):=\bra{\psi}\Pi^{B}_{b|y}\Pi^{A}_{a|x}\ket{\psi}$.
\item Let $p_{0}=(p(b,c|y,z,c_{B}=0))_{bcyz}$ with $p(b,c|y,z,c_{B}=0):=\bra{\psi}\Pi^{B}_{b|y}\tilde{\Pi}^{A}_{c|z}\ket{\psi}$.
\end{enumerate}
The set of such correlations $(p_{0},p_{1})$ is denoted by $\cal C^{\text{Alice}}_{\qs}(\mathsf{OT}_{4})$.
\end{defn}

Once the bit $c_{B}$ is sampled by Bob, it is implicitly assumed
that this bit is then sent to Alice. For brevity we do not include
this stage in the analysis.

\branchcolor{darkgray}{One can then define a quantum commuting operator strategy for malicious
Alice in \cref{alg:XOR-OT-Prot-4}.}
\begin{defn}[Alice's Quantum Commuting Operator Strategy \& Correlations $\cal C^{\text{Alice}}_{\qc}(\mathsf{OT}_{4})$]
 \label{def:Alice-Comm-Strat-Prot-OT-4} Consider the following alphabets:
$\Sigma_{1}:=\{0\},\Sigma_{3}:=\{0,1,2\}$, and
\begin{align*}
\Sigma^{A}_{2} & :=\{(a_{0},a_{1},a_{2})\in\{0,1\}^{3}|a_{0}\oplus a_{1}\oplus a_{2}=0\},\\
\Sigma^{B}_{2} & :=\{(b_{0},b_{1},b_{2})\in\{0,1\}^{3}|b_{0}\oplus b_{1}\oplus b_{2}=1\}.
\end{align*}
\emph{Alice's quantum commuting operator strategy for Protocol $\mathsf{OT}_{4}$}
is specified by 
\begin{enumerate}
\item a Hilbert space $\cal H$,
\item a pure state $\ket{\psi}\in\cal H$, and
\item projective measurements:
\begin{enumerate}
\item $\{\Pi^{B}_{b|y}:b\in\Sigma^{B}_{2}\}_{y\in\Sigma_{3}}$ on $\cal H$,\hfill{}(Bob's
box-operators for $\Box_{2}$)
\item $\{\Pi^{A}_{a|x}:a\in\Sigma^{A}_{2}\}_{x\in\Sigma_{3}}$ on $\cal H$,\hfill{}(Alice's
operators, $c_{B}=1$)
\item $\{\tilde{\Pi}^{A}_{c|z}:c\in\Sigma_{3}\}_{z\in\Sigma^{B}_{2}}$ on
$\cal H$,\hfill{}(Alice's operators, $c_{B}=0$)
\end{enumerate}
\end{enumerate}
which are subject to the constraint:
\begin{enumerate}
\item Alice's and Bob's measurements commute: i.e., for all $x,y,c\in\Sigma_{3},a\in\Sigma^{A}_{2},b,z\in\Sigma^{B}_{2}$
\[
[\Pi^{B}_{b|y},\Pi^{A}_{a|x}]=[\Pi^{B}_{b|y},\tilde{\Pi}^{A}_{c|z}]=0
\]
\end{enumerate}
The corresponding correlations are given by the following. 
\begin{enumerate}
\item Let $p_{1}=(p(b,a|y,x,c_{B}=1))_{bayx}$ with $p(b,a|y,x,c_{B}=1):=\bra{\psi}\Pi^{B}_{b|y}\Pi^{A}_{a|x}\ket{\psi}$.
\item Let $p_{0}=(p(b,c|y,z,c_{B}=0))_{bcyz}$ with $p(b,c|y,z,c_{B}=0):=\bra{\psi}\Pi^{B}_{b|y}\tilde{\Pi}^{A}_{c|z}\ket{\psi}$.
\end{enumerate}
The set of such correlations $(p_{0},p_{1})$ is denoted by $\cal C^{\text{Alice}}_{\qc}(\mathsf{OT}_{4})$.
\end{defn}

\branchcolor{darkgray}{Similar to \Cref{prop:Prot-W-Cqs-is-C-qc-Bob,prop:Prot-W-Cqs-is-C-qc-Alice,prop:Prot-P-Cqs-is-in-Cqc-Bob,prop:Prot-Q-Cqs-is-C-qc-Alice,prop:Prot-OT4-Cqs-is-C-qc-Bob},
it easily follows by considering each distribution $p_{0}$ and $p_{1}$
separately, that the correlations from any tensor product strategy
can be obtained using a quantum commuting one.}
\begin{prop}
\label{prop:Prot-OT4-Cqs-is-C-qc-Alice} For any tensor product strategy
used by Alice in Protocol $\mathsf{OT}_{4}$, there is a quantum commuting
operator strategy which produces the same correlation, i.e.
\[
\cal C^{\text{Alice}}_{\qs}(\mathsf{OT}_{4})\subseteq\cal C^{\text{Alice}}_{\qc}(\mathsf{OT}_{4}).
\]
\end{prop}

\branchcolor{darkgray}{Alice's algebraic strategy can also be defined analogously.}
\begin{defn}[Alice's Commuting Algebraic Strategy \& Correlations $\cal C^{\text{Alice}}_{\alg}(\mathsf{OT}_{4})$]
 \label{def:Alice-CommAlg-Strat-Prot-OT4} Consider the following
alphabets: $\Sigma_{1}:=\{0\},\Sigma_{3}:=\{0,1,2\}$, and
\begin{align*}
\Sigma^{A}_{2} & :=\{(a_{0},a_{1},a_{2})\in\{0,1\}^{3}|a_{0}\oplus a_{1}\oplus a_{2}=0\},\\
\Sigma^{B}_{2} & :=\{(b_{0},b_{1},b_{2})\in\{0,1\}^{3}|b_{0}\oplus b_{1}\oplus b_{2}=1\}.
\end{align*}
\emph{Alice's commuting algebraic strategy for Protocol $\mathsf{OT}_{4}$}
is specified by $(\Alg,\phi)$ where $\Alg$ is a $C^{*}$-algebra,
whose elements are generated by 
\[
\mathscr{F}:=\left\{ \fk f_{b|y}:b\in\Sigma^{B}_{2},y\in\Sigma_{3}\right\} \cup\left\{ \fk s_{a|x}:a\in\Sigma^{A}_{2},x\in\Sigma_{3}\right\} \cup\left\{ \fk t_{c|z}:c\in\Sigma_{3},z\in\Sigma^{B}_{2}\right\} \cup\{\fk 1\}
\]
subject to the relations $R$: for all $x,y,c\in\Sigma_{3},a\in\Sigma^{A}_{2},b,z\in\Sigma^{B}_{2}$, 
\begin{enumerate}
\item $\mathfrak{f}^{*}_{b|y}=\mathfrak{f}_{b|y},\mathfrak{s}^{*}_{a|x}=\mathfrak{s}_{a|x},\text{ and }\fk t^{*}_{c|z}=\fk t_{c|z}$\hspace*{\fill}(self-adjointness),
\item $\mathfrak{f}_{b|y}\mathfrak{f}_{b'|y}=\delta_{b,b'}\mathfrak{f}_{b|y},\mathfrak{s}_{a|x}\mathfrak{s}_{a'|x}=\delta_{a,a'}\mathfrak{s}_{a|x},\text{ and }\fk t_{c|z}\fk t_{c'|z}=\delta_{c,c'}\fk t_{c|z}$\hspace*{\fill}(orthogonality),
\item $[\mathfrak{f}_{b|y},\mathfrak{s}_{a|x}]=[\mathfrak{f}_{b|y},\fk t_{c|z}]=0,$\hspace*{\fill}(commutation
b/w Bob's box-operators and Alice's operators),
\item $\sum_{b}\mathfrak{f}_{b|y}=\sum_{a}\mathfrak{s}_{a|x}=\sum_{c}\fk t_{c|z}=\mathfrak{1}$\hspace*{\fill}(normalisation),
\end{enumerate}
and $\phi:\Alg\to\mathbb{C}$ is a state. The corresponding correlations
are given by the following. 
\begin{enumerate}
\item Let $p_{1}=(p(b,a|y,x,c_{B}=1))_{bayx}$ with $p(b,a|y,x,c_{B}=1):=\phi(\fk f_{b|y}\fk s_{a|x})$.
\item Let $p_{0}=(p(b,c|y,z,c_{B}=0))_{bcyz}$ with $p(b,c|y,z,c_{B}=0):=\phi(\fk f_{b|y}\fk t_{c|z})$.
\end{enumerate}
The set of such correlations $(p_{0},p_{1})$ is denoted by $\cal C^{\text{Alice}}_{\alg}(\mathsf{OT}_{4})$.
\end{defn}

\branchcolor{darkgray}{Similar to \Cref{prop:Prot-W-QC-Alg-Bob,prop:Prot-W-QC-Alg-Alice,prop:Prot-P-QC-Alg-Bob,prop:Prot-Q-QC-Alg-Alice,prop:Prot-OT4-QC-Alg-Bob},
we have the following.}
\begin{prop}
\label{prop:Prot-OT4-QC-Alg-Alice} For Protocol $\mathsf{OT}_{4}$
we have 
\[
\cal C^{\text{Alice}}_{\qc}(\mathsf{OT}_{4})\subseteq\cal C^{\text{Alice}}_{\alg}(\mathsf{OT}_{4}).
\]
\end{prop}

Bob's behavior as a verifier can be characterised using classical
algorithms $\cal B_{1},\cal B_{2},\cal B_{3}$ (see \Cref{fig:Bob-as-Verifier-Prot-OT-4-cB=00003D1,fig:Bob-as-Verifier-Prot-OT-4-cB=00003D0}).
The first algorithm $\cal B_{1}$ randomly samples a bit $c_{B}$
which is 0 with probability $1-q_{B}$ and 1 with probability $q_{B}$.
It also samples a trit $y\in\{0,1,2\}$ uniformly at random, sends
it to Bob, and forwards the transcript $\gamma_{1}:=(c_{B},y)$ to
$\cal B_{2}$. Then, $\cal B_{2}$ receives $b:=(b_{0},b_{1},b_{2})$
from Alice. The analysis splits into the following 2 cases.
\begin{enumerate}
\item If $c_{B}=1$ (see \Cref{fig:Bob-as-Verifier-Prot-OT-4-cB=00003D1}),
then $\cal B_{2}$ samples a trit $x\in\{0,1,2\}$ uniformly at random,
sends it to Alice, and forwards $\gamma_{2}:=(c_{B},y,b,x)$ to $\cal B_{3}$.
Finally, $\cal B_{3}$ receives $a:=(a_{0},a_{1},a_{2})$ from Alice,
and outputs \emph{accept }if $a_{y}=b_{x}$, and \emph{reject }otherwise.
\item If $c_{B}=0$ (see \Cref{fig:Bob-as-Verifier-Prot-OT-4-cB=00003D0}),
then $\cal B_{2}$ sends $z:=b$ to Alice and forwards $\gamma_{2}:=(c_{B},y,b,z)$
to $\cal B_{3}$. Then, $\cal B_{3}$ receives a trit $c$ from Alice
and checks if $c=y$ holds true. If so, then it outputs \emph{accept},
and otherwise it outputs \emph{reject}. 
\end{enumerate}
\branchcolor{darkgray}{Given this interaction and correlations $p_{0},p_{1}$ corresponding
to whether $c_{A}$ is 0 or 1 respectively, Alice's winning probability
can be expressed as follows.}

\begin{align*}
 & \omega^{\text{Bob}}(\mathsf{OT}_{4},p_{0},p_{1})\\
 & :=p(c_{B}=1)\sum_{b,a,y,x}p_{1}(b,a|y,x,c_{B}=1)\pr[y]\pr[x|y,b]\pr[\cal B_{3}\to\text{accept}|y,b,x,a]\\
 & \quad\quad+p(c_{B}=0)\sum_{b,c,y,z}p_{0}(b,c|y,z,c_{B}=0)\pr[y]\pr[z|y,b]\pr[\cal B_{3}\to\text{accept}|y,b,z,c]\\
 & =q_{B}\sum_{b,a,y,x}\beta^{\text{Alice},c_{B}=1}_{ba|yx}(\mathsf{OT}_{4})p_{1}(b,a|y,x,c_{B}=1)+(1-q_{B})\sum_{b,c,y,z}\beta^{\text{Alice},c_{B}=0}_{bc|yz}(\mathsf{OT}_{4})p_{0}(b,c|y,z,c_{B}=0)
\end{align*}

Here the last line follows by taking
\[
\beta^{\text{Alice},c_{B}=1}_{ba|yx}(\mathsf{OT}_{4}):=\frac{1}{9}\delta_{a_{y},b_{x}}\quad\text{ and }\quad\beta^{\text{Alice},c_{B}=0}_{bc|yz}(\mathsf{OT}_{4}):=\frac{1}{3}\delta_{z,b}\delta_{c,y}
\]
 and $p(c_{B}=1)=q_{B}$.

Taking $\text{type}\in\{\qs,\qc,\alg\}$, Alice's winning probability
in \cref{alg:XOR-OT-Prot-4} is defined as 
\[
\omega^{\text{Alice}}_{\text{type}}(\mathsf{OT}_{4}):=\sup_{(p_{0},p_{1})\in\cal C^{\text{Alice}}_{\text{type}}(\mathsf{OT}_{4})}\omega^{\text{Alice}}(\mathsf{OT}_{4},p_{0},p_{1}).
\]

A malicious Alice's winning probability (or simply Alice's cheating
probability) in \cref{alg:XOR-OT-Prot-4} is defined as
\begin{equation}
p^{*}_{A}(\mathsf{OT}_{4}):=\omega^{\text{Alice}}_{\qs}(\mathsf{OT}_{4}).\label{eq:Prot-OT4-mal-alice-win-prob}
\end{equation}

\branchcolor{darkgray}{Given an algebraic strategy for Bob $(\Alg,\phi)$, we can now define
the NPA hierarchy to upper bound his winning probability.}

Take the $C^{*}$-algebra $\Alg$ generated by 
\begin{equation}
\mathscr{F}^{\text{Alice}}(\mathsf{OT}_{4}):=\left\{ \fk f_{b|y}:b\in\Sigma^{B}_{2},y\in\Sigma_{3}\right\} \cup\left\{ \fk s_{a|x}:a\in\Sigma^{A}_{2},x\in\Sigma_{3}\right\} \cup\left\{ \fk t_{c|z}:c\in\Sigma_{3},z\in\Sigma^{B}_{2}\right\} \cup\{\fk 1\}\label{eq:Alices-Comm-Alg-Generator-NPA-OT4}
\end{equation}
 that satisfies the relations in \Cref{def:Alice-CommAlg-Strat-Prot-OT4},
and define the NPA hierarchy as done in \Cref{def:The-NPA-Hierarchy}
with the following objective function:
\begin{equation}
\omega^{(\ell)}_{\text{Alice's NPA}}(\mathsf{OT}_{4}):=\max_{\Gamma^{(\ell)}}\omega^{(\ell)}_{\text{Alice's NPA}}(\mathsf{OT}_{4},\Gamma^{(\ell)}),\label{eq:Alices-NPA-Prot-OT4}
\end{equation}
where
\begin{align}
 & \omega^{(\ell)}_{\text{Alice's NPA}}(\mathsf{OT}_{4},\Gamma^{(\ell)})\label{eq:Alices-NPA-Prot-OT4-Gamma}\\
 & :=q_{B}\sum_{b,a,y,x}\beta^{\text{Alice},c_{B}=1}_{ba|yx}(\mathsf{OT}_{4})\Gamma^{(\ell)}_{\fk 1,\fk f_{b|y}\fk s_{a|x}}+(1-q_{B})\sum_{b,c,y,z}\beta^{\text{Alice},c_{B}=0}_{bc|yz}(\mathsf{OT}_{4})\Gamma^{(\ell)}_{\fk 1,\fk f_{b|y}\fk t_{c|z}}.
\end{align}

\branchcolor{darkgray}{Using the same reasoning as in \Cref{prop:Bobs-NPA-for-Prot-W}, we
have the following.}
\begin{prop}[Alice's NPA hierarchy for Protocol $\mathsf{OT}_{4}$]
\label{prop:Alices-NPA-for-Prot-OT4} For any level $\ell$, it holds
that 
\begin{equation}
\omega^{\text{Alice}}_{\alg}(\mathsf{OT}_{4})\leq\omega^{(\ell)}_{\text{Alice's NPA}}(\mathsf{OT}_{4}).\label{eq:Prot-W-Bobs-Alg-leq-NPA-1-1}
\end{equation}
\end{prop}

\branchcolor{darkgray}{Putting \Cref{prop:Prot-OT4-Cqs-is-C-qc-Alice,prop:Prot-OT4-QC-Alg-Alice,prop:Alices-NPA-for-Prot-OT4},
and \Cref{eq:Prot-OT4-mal-alice-win-prob} together we have the following.}
\begin{thm}
\label{thm:main-thm-prot-OT4-mal-Alice}For Protocol $\mathsf{OT}_{4}$,
Alice's winning probability is bounded as follows:
\[
p^{*}_{A}(\mathsf{OT}_{4})=\omega^{\text{Alice}}_{\qs}(\mathsf{OT}_{4})\leq\omega^{\text{Alice}}_{\qc}(\mathsf{OT}_{4})\leq\omega^{\text{Alice}}_{\alg}(\mathsf{OT}_{4})\leq\omega^{(\ell)}_{\text{Alice's NPA}}(\mathsf{OT}_{4})
\]
for all levels $\ell$.
\end{thm}

\subsubsection{Improved Protocols for DI-XOR-OT (using prior self-testing)\label{subsec:Improved-Protocols-for-OT}}

In this section we describe how one can use the prior self-testing
phase to give one of Alice or Bob a guarantee on the box in their
possession.

\branchcolor{darkgray}{\begin{itemize}
\item The idea is quite straightforward: one simply adds a prior self-test
phase (as done in \cref{alg:Protocol-P,alg:Protocol-Q}), for Alice
or Bob, after which they both run \cref{alg:XOR-OT-Prot-4}.
\item The protocol in which Alice performs the prior self-testing phase
goes as follows. Alice and Bob both start with parameters $q_{A},q_{B}\in(0,1)$.
\begin{itemize}
\item Alice and Bob start with $n$ devices $(\B{}^{(i)}_{1},\B{}^{(i)}_{2})_{i\in[n]}$
that are designed to play the magic square game.
\item Alice samples an index $j\leftarrow[n]$ and asks Bob to send boxes
labelled with indices in $[n]\backslash\{j\}$.
\item Then, Alice performs a test on all devices $i\in[n]\backslash\{j\}$
by querying the boxes $\B{}^{(i)}_{1},\B{}^{(i)}_{2}$ in the $i$-th
device with randomly sampled trits $x_{i}$ and $y_{i}$ respectively.
The $i$-th device's boxes then output $a^{(i)}_{0},a^{(i)}_{1},a^{(i)}_{2}$
and $b^{(i)}_{0},b^{(i)}_{1},b^{(i)}_{2}$ respectively. If $a^{(i)}_{y}\ne b^{(i)}_{x}$
for any $i$, then Alice aborts the protocol. Otherwise the prior
self-test passes.
\item If the prior self-test passes, then Alice and Bob run \cref{alg:XOR-OT-Prot-4}
with parameters $q_{A}$ and $q_{B}$.
\end{itemize}
\item Note that since Alice has a prior self-test guarantee on her box (see
\Cref{prop:Prior-Self-Test-Guarantee}), we can essentially set $q_{A}=0$,
as Alice does not need to ``test'' Bob once \cref{alg:XOR-OT-Prot-4}
starts. 
\end{itemize}
}

\renewcommand{\thealgorithm}{$\mathsf{OT}_4^A$}
\begin{algorithm}[H]
\caption{\label{alg:Protocol-OT4A} DI-XOR-OT with Prior Self-Testing by Alice}

Alice and Bob start with $n$ devices designed to play the magic square
game, where the $i$-th device is denoted by the tuple of boxes $(\B{}^{(i)}_{1},\B{}^{(i)}_{2})$
for $i\in[n]$. At the beginning, Alice holds $\B{}^{(i)}_{1}$ for
all $i\in[n]$, and Bob holds the rest.
\begin{enumerate}
\item Alice uniformly samples an index $j\leftarrow[n]$, and sends it to
Bob.
\item Bob sends boxes $\B{}^{(i)}_{2}$ to Alice, for all $i\in[n]\backslash\{j\}$.
\item Alice performs the magic square game test on all devices $(\B{}^{(i)}_{1},\B{}^{(i)}_{2})$
for all $i\in[n]\backslash\{j\}$. If any of these fail the magic
square game's predicate, then she aborts.
\item If she did not abort, Alice announces to Bob that the tests passed,
and they use device $j$ and run \cref{alg:XOR-OT-Prot-4}.
\end{enumerate}
\end{algorithm}

\branchcolor{darkgray}{The analysis follows directly from \Cref{subsec:Prot-OT4-Honest-Alice}
and the idea of \emph{ghost operators} used in \Cref{subsec:Analysis-for-Protocols-P-and-Q}.
\begin{itemize}
\item The adversary has control over Alice's box $\B{}_{1}$ (over $\cal H_{A}$),
registers $B,B'$ (over $\cal H_{B}$ and $\cal H_{B'}$ resp.) and
has prepared a pure state $\ket{\psi}$ over these Hilbert spaces.
\item Recall the alphabets: $\Sigma_{1}:=\{0\},\Sigma_{3}:=\{0,1,2\}$,
and
\begin{align*}
\Sigma^{A}_{2} & :=\{(a_{0},a_{1},a_{2})\in\{0,1\}^{3}|a_{0}\oplus a_{1}\oplus a_{2}=0\},\\
\Sigma^{B}_{2} & :=\{(b_{0},b_{1},b_{2})\in\{0,1\}^{3}|b_{0}\oplus b_{1}\oplus b_{2}=1\}.
\end{align*}
\item The projective measurements involved are $\Pi^{A}_{a|x},\Pi^{BB'}_{b|y},\tilde{\Pi}^{B}_{b|w},$
and $\tilde{\Pi}^{B'}_{c|x}$ as in \Cref{subsec:Prot-OT4-Honest-Alice}.
\item Now, the prior self-testing guarantee from \Cref{prop:Prior-Self-Test-Guarantee}
asserts that the states in the tested device will satisfy the magic
square game's predicate with probability $1-\epsilon$.
\item More concretely, this guarantee \textcolor{gray}{\emph{asserts }}\textcolor{gray}{the
existence of measurement operators, called }\emph{ghost operators}\textcolor{gray}{,
$\Pi^{BB'}_{d|u}$ on $\cal H_{BB'}$ such that 
\[
\frac{1}{9}\sum_{a,x,d,u}\delta_{a_{u},d_{x}}\bra{\psi}\Pi^{A}_{a|x}\Pi^{BB'}_{d|u}\ket{\psi}\geq1-\epsilon.
\]
where $x,u\in\Sigma_{3}$, $a\in\Sigma^{A}_{2}$, and $d\in\Sigma^{B}_{2}$.}
\item This gives us the following definition for Bob's tensor product strategy.
\end{itemize}
}
\begin{defn}[Bob's Tensor Product Strategy \& Correlations $\cal C^{\text{Bob}}_{\qs}(\mathsf{OT}^{A}_{4},\epsilon)$]
 \label{def:Bobs-TP-Strat-Prot-OT-4-1} Consider the following alphabets:
$\Sigma_{1}:=\{0\},\Sigma_{3}:=\{0,1,2\}$, and
\begin{align*}
\Sigma^{A}_{2} & :=\{(a_{0},a_{1},a_{2})\in\{0,1\}^{3}|a_{0}\oplus a_{1}\oplus a_{2}=0\},\\
\Sigma^{B}_{2} & :=\{(b_{0},b_{1},b_{2})\in\{0,1\}^{3}|b_{0}\oplus b_{1}\oplus b_{2}=1\}.
\end{align*}
\emph{Bob's tensor product strategy for Protocol $\mathsf{OT}^{A}_{4}$
with an $\epsilon$-prior self-test} is specified by 
\begin{enumerate}
\item Hilbert spaces $\cal H_{A},\cal H_{B},\cal H_{B'}$,
\item a pure state $\ket{\psi}\in\cal H_{A}\otimes\cal H_{B}\otimes\cal H_{B'}$,
\item projective measurements:
\begin{enumerate}
\item $\{\Pi^{A}_{a|x}:a\in\Sigma^{A}_{2}\}_{x\in\Sigma_{3}}$ on $\cal H_{A}$,\hfill{}(Alice's
box-operators for $\Box_{1}$)
\item $\{\Pi^{BB'}_{b|y}:b\in\Sigma^{B}_{2}\}_{y\in\Sigma_{3}}$ on $\cal H_{BB'}$,\hfill{}(Bob's
operators, $c_{A}=1$)
\item $\{\tilde{\Pi}^{B}_{b|w}:b\in\Sigma^{B}_{2}\}_{w\in\Sigma_{1}}$ on
$\cal H_{B}$,\hfill{}(Bob's operators, $c_{A}=0$, first message)
\item $\{\tilde{\Pi}^{B'}_{c|x}:c\in\Sigma^{A}_{2}\}_{x\in\Sigma_{3}}$
on $\cal H_{B'}$,\hfill{}(Bob's operators, $c_{A}=0$, second message)
\item $\{\Pi^{BB'}_{d|u}:d\in\Sigma^{B}_{2}\}_{u\in\Sigma_{3}}$ on $\cal H_{BB'}$,\hfill{}(Bob's
ghost operators for box 2)
\end{enumerate}
\end{enumerate}
subject to the constraint:
\begin{enumerate}
\item the prior self-test guarantee,
\[
\frac{1}{9}\sum_{a,x,d,u}\delta_{a_{u},d_{x}}\bra{\psi}\Pi^{A}_{a|x}\Pi^{BB'}_{d|u}\ket{\psi}\geq1-\epsilon.
\]
\end{enumerate}
The corresponding correlations are given by the following.
\begin{enumerate}
\item Let $p_{1}=(p(a,b|x,y,c_{A}=1))_{abxy}$ with $p(a,b|x,y,c_{A}=1):=\bra{\psi}\Pi^{A}_{a|x}\Pi^{BB'}_{b|y}\ket{\psi}$.
\item Let $p_{0}=(p(a,b,c|x,w,c_{A}=0))_{abcxw}$ with $p(a,b,c|x,w,c_{A}=0):=\bra{\psi}\Pi^{A}_{a|x}\tilde{\Pi}^{B}_{b|w}\tilde{\Pi}^{B'}_{c|x}\ket{\psi}$.
\end{enumerate}
The set of such correlations $(p_{0},p_{1})$ is denoted by $\cal C^{\text{Bob}}_{\qs}(\mathsf{OT}^{A}_{4},\epsilon)$.
\end{defn}

\branchcolor{darkgray}{One can then define a quantum commuting operator strategy for malicious
Bob in \cref{alg:Protocol-OT4A}.}
\begin{defn}[Bob's Quantum Commuting Operator Strategy \& Correlations $\cal C^{\text{Bob}}_{\qc}(\mathsf{OT}^{A}_{4},\epsilon)$]
 \label{def:Bobs-Comm-Strat-Prot-OT-4A} Consider the following alphabets:
$\Sigma_{1}:=\{0\},\Sigma_{3}:=\{0,1,2\}$, and
\begin{align*}
\Sigma^{A}_{2} & :=\{(a_{0},a_{1},a_{2})\in\{0,1\}^{3}|a_{0}\oplus a_{1}\oplus a_{2}=0\},\\
\Sigma^{B}_{2} & :=\{(b_{0},b_{1},b_{2})\in\{0,1\}^{3}|b_{0}\oplus b_{1}\oplus b_{2}=1\}.
\end{align*}
\emph{Bob's quantum commuting operator strategy for Protocol $\mathsf{OT}^{A}_{4}$
with an $\epsilon$-prior self-test} is specified by 
\begin{enumerate}
\item a Hilbert space $\cal H$,
\item a pure state $\ket{\psi}\in\cal H$, and
\item projective measurements:
\begin{enumerate}
\item $\{\Pi^{A}_{a|x}:a\in\Sigma^{A}_{2}\}_{x\in\Sigma_{3}}$ on $\cal H$,\hfill{}(Alice's
box-operators for $\Box_{1}$)
\item $\{\Pi^{B}_{b|y}:b\in\Sigma^{B}_{2}\}_{y\in\Sigma_{3}}$ on $\cal H$,\hfill{}(Bob's
operator, $c_{A}=1$)
\item $\{\tilde{\Pi}^{B}_{bc|wx}:b\in\Sigma^{B}_{2},c\in\Sigma^{A}_{2}\}_{w\in\Sigma_{1}}$
on $\cal H$,\hfill{}(Bob's operator, $c_{A}=0$)
\item $\{\Pi^{B}_{d|u}:d\in\Sigma^{B}_{2}\}_{u\in\Sigma_{3}}$ on $\cal H$,\hfill{}(Bob's
ghost operators for box 2)
\end{enumerate}
\end{enumerate}
which are subject to the constraints:
\begin{enumerate}
\item Alice's and Bob's measurements commute: i.e., for all $w\in\Sigma_{1},x,y\in\Sigma_{3},a,c\in\Sigma^{A}_{2},b\in\Sigma^{B}_{2}$
we have,
\[
[\Pi^{A}_{a|x},\Pi^{B}_{b|y}]=[\Pi^{A}_{a|x},\tilde{\Pi}^{B}_{bc|wx}]=0,
\]
\item sequential no-signalling for Bob: i.e., for all $w\in\Sigma_{1},x\in\Sigma_{3},b\in\Sigma^{B}_{2}$
we have,
\[
\sum_{c}\tilde{\Pi}^{B}_{bc|wx}=\sum_{c}\tilde{\Pi}^{B}_{bc|wx'},
\]
\item Alice's box-operators commute with Bob's ghost operators: i.e. for
all $a\in\Sigma^{A}_{2},d\in\Sigma^{B}_{2},x,u\in\Sigma_{3}$
\[
[\Pi^{A}_{a|x},\Pi^{B}_{d|u}]=0
\]
\item the prior self-test guarantee,
\[
\frac{1}{9}\sum_{a,x,d,u}\delta_{a_{u},d_{x}}\bra{\psi}\Pi^{A}_{a|x}\Pi^{B}_{d|u}\ket{\psi}\geq1-\epsilon.
\]
\end{enumerate}
The corresponding correlations are given by the following.
\begin{enumerate}
\item Let $p_{1}=(p(a,b|x,y,c_{A}=1))_{abxy}$ with $p(a,b|x,y,c_{A}=1):=\bra{\psi}\Pi^{A}_{a|x}\Pi^{B}_{b|y}\ket{\psi}$. 
\item Let $p_{0}=(p(a,b,c|x,w,c_{A}=0))_{abcx}$ with $p(a,b,c|x,w,c_{A}=0):=\bra{\psi}\Pi^{A}_{a|x}\tilde{\Pi}^{B}_{bc|wx}\ket{\psi}$.
\end{enumerate}
The set of such correlations $(p_{0},p_{1})$ is denoted by $\cal C^{\text{Bob}}_{\qc}(\mathsf{OT}^{A}_{4},\epsilon)$.
\end{defn}

\branchcolor{darkgray}{Similar to \Cref{prop:Prot-W-Cqs-is-C-qc-Bob,prop:Prot-W-Cqs-is-C-qc-Alice,prop:Prot-P-Cqs-is-in-Cqc-Bob,prop:Prot-Q-Cqs-is-C-qc-Alice,prop:Prot-OT4-Cqs-is-C-qc-Bob,prop:Prot-OT4-Cqs-is-C-qc-Alice},
it easily follows by considering each distribution $p_{0}$ and $p_{1}$
separately, that the correlations from any tensor product strategy
can be obtained using a quantum commuting one.}
\begin{prop}
\label{prop:Prot-OT4A-Cqs-is-C-qc-Bob} For any tensor product strategy
used by Bob in Protocol $\mathsf{OT}^{A}_{4}$, there is a quantum
commuting operator strategy which produces the same correlation, i.e.
\[
\cal C^{\text{Bob}}_{\qs}(\mathsf{OT}^{A}_{4},\epsilon)\subseteq\cal C^{\text{Bob}}_{\qc}(\mathsf{OT}^{A}_{4},\epsilon).
\]
\end{prop}

\branchcolor{darkgray}{Bob's algebraic strategy can also be defined analogously.}
\begin{defn}[Bob's Commuting Algebraic Strategy \& Correlations $\cal C^{\text{Bob}}_{\alg}(\mathsf{OT}^{A}_{4},\epsilon)$]
 \label{def:Bobs-CommAlg-Strat-Prot-OT4A} Consider the following
alphabets: $\Sigma_{1}:=\{0\},\Sigma_{3}:=\{0,1,2\}$, and
\begin{align*}
\Sigma^{A}_{2} & :=\{(a_{0},a_{1},a_{2})\in\{0,1\}^{3}|a_{0}\oplus a_{1}\oplus a_{2}=0\},\\
\Sigma^{B}_{2} & :=\{(b_{0},b_{1},b_{2})\in\{0,1\}^{3}|b_{0}\oplus b_{1}\oplus b_{2}=1\}.
\end{align*}
\emph{Bob's commuting algebraic strategy for Protocol $\mathsf{OT}^{A}_{4}$
with an $\epsilon$-prior self-test} is specified by $(\Alg,\phi)$
where $\Alg$ is a $C^{*}$-algebra, whose elements are generated
by
\begin{align*}
\mathscr{F} & :=\left\{ \fk s_{a|x}:a\in\Sigma^{A}_{2},x\in\Sigma_{3}\right\} \cup\left\{ \fk f_{b|y}:b\in\Sigma^{B}_{2},y\in\Sigma_{3}\right\} \\
 & \quad\quad\cup\left\{ \fk t_{bc|wx}:b\in\Sigma^{B}_{2},c\in\Sigma^{A}_{2},w\in\Sigma_{1},x\in\Sigma_{3}\right\} \cup\left\{ \fk g_{d|u}:d\in\Sigma^{B}_{2},u\in\Sigma_{3}\right\} \cup\{\fk 1\}
\end{align*}
subject to the relations $R$: for all $w\in\Sigma_{1},x,y,u\in\Sigma_{3},a,c\in\Sigma^{A}_{2},b,d\in\Sigma^{B}_{2}$, 
\begin{enumerate}
\item $\mathfrak{s}^{*}_{a|x}=\mathfrak{s}_{a|x},\mathfrak{f}^{*}_{b|y}=\mathfrak{f}_{b|y},\fk t^{*}_{bc|wx}=\fk t_{bc|wx},\text{ and }\fk g^{*}_{d|u}=\fk g_{d|u}$\hspace*{\fill}(self-adjointness),
\item $\mathfrak{s}_{a|x}\mathfrak{s}_{a'|x}=\delta_{a,a'}\mathfrak{s}_{a|x},\mathfrak{f}_{b|y}\mathfrak{f}_{b'|y}=\delta_{b,b'}\mathfrak{f}_{b|y},\fk t_{bc|wx}\fk t_{b'c'|wx}=\delta_{b,b'}\delta_{c,c'}\fk t_{bc|wx}$,
and\hspace*{\fill}(orthogonality),\\
$\fk g_{d|u}\fk g_{d'|u}=\delta_{d,d'}\fk g_{d|u}$
\item $[\mathfrak{s}_{a|x},\mathfrak{f}_{b|y}]=[\mathfrak{s}_{a|x},\fk t_{bc|wx}]=0,$\hspace*{\fill}(commutation
b/w Alice's box-operators and Bob's operators),
\item $[\fk s_{a|x},\fk g_{d|u}]=0$\hspace*{\fill}(commutation b/w Alice's
box-operators and Bob's ghost operators),
\item $\frac{1}{9}\sum_{a,x,d,u}\delta_{a_{u},d_{x}}\phi(\fk s_{a|x}\fk g_{d|u})\geq1-\epsilon.$\hspace*{\fill}(prior
self-test guarantee),
\item $\sum_{c}\fk t_{bc|wx}=\sum_{c}\fk t_{bc|wx'}$,\hspace*{\fill}(sequential
no-signalling within Bob's operators),
\item $\sum_{a}\mathfrak{s}_{a|x}=\sum_{b}\mathfrak{f}_{b|y}=\sum_{b,c}\fk t_{bc|wx}=\sum_{d}\fk g_{d|u}=\mathfrak{1}$\hspace*{\fill}(normalisation),
\end{enumerate}
and $\phi:\Alg\to\mathbb{C}$ is a state. The corresponding correlations
are given by the following. 
\begin{enumerate}
\item Let $p_{1}=(p(a,b|x,y,c_{A}=1))_{abxy}$ with $p(a,b|x,y,c_{A}=1):=\phi(\mathfrak{s}_{a|x}\mathfrak{f}_{b|y})$.
\item Let $p_{0}=(p(a,b,c|x,w,c_{A}=0))_{abcxw}$ with $p(a,b,c|x,w,c_{A}=0):=\phi(\mathfrak{s}_{a|x}\fk t_{bc|wx})$.
\end{enumerate}
The set of such correlations $(p_{0},p_{1})$ is denoted by $\cal C^{\text{Bob}}_{\alg}(\mathsf{OT}^{A}_{4},\epsilon)$.
\end{defn}

\branchcolor{darkgray}{Similar to \Cref{prop:Prot-W-QC-Alg-Bob,prop:Prot-W-QC-Alg-Alice,prop:Prot-P-QC-Alg-Bob,prop:Prot-Q-QC-Alg-Alice,prop:Prot-OT4-QC-Alg-Bob,prop:Prot-OT4-QC-Alg-Alice},
we have the following.}
\begin{prop}
\label{prop:Prot-OT4A-QC-Alg-Bob} For Protocol $\mathsf{OT}^{A}_{4}$
we have 
\[
\cal C^{\text{Bob}}_{\qc}(\mathsf{OT}^{A}_{4},\epsilon)\subseteq\cal C^{\text{Bob}}_{\alg}(\mathsf{OT}^{A}_{4},\epsilon).
\]
\end{prop}

\branchcolor{darkgray}{\begin{itemize}
\item Note how adding the ghost operators does not change the expression
that gives us the correlation.
\item What does change is that now Alice’s box operator $\fk s_{a|x}$ constrained
by the prior self-testing guarantee which means that the space of
strategies a malicious Bob can use is smaller than in \cref{alg:XOR-OT-Prot-4}.
\item In other words,
\[
\cal C^{\text{Bob}}_{\alg}(\mathsf{OT}^{A}_{4},\epsilon)\subseteq\cal C^{\text{Bob}}_{\alg}(\mathsf{OT}_{4})
\]
 for all $\epsilon\in[0,1]$.
\end{itemize}
}

Bob's winning probability for \cref{alg:Protocol-OT4A} is given by,

\[
\omega^{\text{Bob}}_{\text{type}}(\mathsf{OT}^{A}_{4},\epsilon):=\sup_{(p_{0},p_{1})\in\cal C^{\text{Bob}}_{\text{type}}(\mathsf{OT}^{A}_{4},\epsilon)}\omega^{\text{Bob}}(\mathsf{OT}_{4},p_{0},p_{1})
\]
for $\text{type}\in\{\qs,\qc,\alg\}$.

A malicious Bob’s winning probability (or simply Bob’s cheating probability)
for \cref{alg:Protocol-OT4A}, given that Alice has an $\epsilon$-prior
self-test guarantee, is defined as
\begin{equation}
p^{*}_{B}(\mathsf{OT}^{A}_{4},\epsilon):=\omega^{\text{Bob}}_{\qs}(\mathsf{OT}^{A}_{4},\epsilon).\label{eq:Prot-OT4A-mal-bob-win-prob}
\end{equation}

\branchcolor{darkgray}{One can then define the following NPA hierarchy. }

Take the $C^{*}$-algebra $\Alg$ generated by 
\begin{align}
\mathscr{F}^{\text{Bob}}(\mathsf{OT}^{A}_{4},\epsilon) & :=\left\{ \fk s_{a|x}:a\in\Sigma^{A}_{2},x\in\Sigma_{3}\right\} \cup\left\{ \fk f_{b|y}:b\in\Sigma^{B}_{2},y\in\Sigma_{3}\right\} \label{eq:Bobs-Comm-Alg-Generator-NPA-OT4-1}\\
 & \quad\quad\cup\left\{ \fk t_{bc|wx}:b\in\Sigma^{B}_{2},c\in\Sigma^{A}_{2},w\in\Sigma_{1},x\in\Sigma_{3}\right\} \cup\left\{ \fk g_{d|u}:d\in\Sigma^{B}_{2},u\in\Sigma_{3}\right\} \cup\{\fk 1\}
\end{align}
 that satisfies the relations in \Cref{def:Bobs-CommAlg-Strat-Prot-OT4A},
and define the NPA hierarchy as done in \Cref{def:The-NPA-Hierarchy}
with the following objective function:
\begin{equation}
\omega^{(\ell)}_{\text{Bob's NPA}}(\mathsf{OT}^{A}_{4},\epsilon):=\max_{\Gamma^{(\ell)}}\omega^{(\ell)}_{\text{Bob's NPA}}(\mathsf{OT}_{4},\Gamma^{(\ell)}).\label{eq:Bobs-NPA-Prot-OT4A}
\end{equation}
 Note that here while maximising over the possible moment matrices,
the prior self-test constraint becomes especially important, i.e.
\[
\frac{1}{9}\sum_{a,x,d,u}\delta_{a_{y},b_{x}}\Gamma^{(\ell)}_{\fk 1,\fk s_{a|x}\fk g_{d|u}}\geq1-\epsilon.
\]

\branchcolor{darkgray}{The following proposition follows directly from \Cref{prop:Bobs-NPA-for-Prot-OT4}. }
\begin{prop}[Bob's NPA hierarchy for Protocol $\mathsf{OT}^{A}_{4}$]
\label{prop:Bobs-NPA-for-Prot-OT4A} For any level $\ell$, it holds
that 
\begin{equation}
\omega^{\text{Bob}}_{\alg}(\mathsf{OT}^{A}_{4},\epsilon)\leq\omega^{(\ell)}_{\text{Bob's NPA}}(\mathsf{OT}^{A}_{4},\epsilon).\label{eq:Prot-W-Bobs-Alg-leq-NPA-1-2}
\end{equation}
\end{prop}

\branchcolor{darkgray}{Putting \Cref{prop:Prot-OT4A-Cqs-is-C-qc-Bob,prop:Prot-OT4A-QC-Alg-Bob,prop:Bobs-NPA-for-Prot-OT4A},
and \Cref{eq:Prot-OT4A-mal-bob-win-prob} together we have the following.}
\begin{thm}
\label{thm:main-thm-prot-OT4A-mal-Bob}For Protocol $\mathsf{OT}^{A}_{4}$,
Bob's winning probability is bounded as follows:
\[
p^{*}_{B}(\mathsf{OT}^{A}_{4},\epsilon)=\omega^{\text{Bob}}_{\qs}(\mathsf{OT}^{A}_{4},\epsilon)\leq\omega^{\text{Bob}}_{\qc}(\mathsf{OT}^{A}_{4},\epsilon)\leq\omega^{\text{Bob}}_{\alg}(\mathsf{OT}^{A}_{4},\epsilon)\leq\omega^{(\ell)}_{\text{Bob's NPA}}(\mathsf{OT}^{A}_{4},\epsilon)
\]
for all levels $\ell$.
\end{thm}

The analysis for honest Bob in \cref{alg:Protocol-OT4A} is the same
as that of \cref{alg:XOR-OT-Prot-4} as done in \Cref{subsec:Prot-OT4-Honest-Bob}.

Now we describe how one can use the prior self-testing phase to give
Bob a guarantee on the box in his possession.

\branchcolor{darkgray}{This protocol is similar to \cref{alg:Protocol-OT4A}, except that
now Bob performs the prior self-test in the beginning.}

\renewcommand{\thealgorithm}{$\mathsf{OT}_4^B$}
\begin{algorithm}[H]
\caption{\label{alg:Protocol-OT4B} DI-XOR-OT with Prior Self-Testing by Bob}

Alice and Bob start with $n$ devices designed to play the magic square
game, where the $i$-th device is denoted by the tuple of boxes $(\B{}^{(i)}_{1},\B{}^{(i)}_{2})$
for $i\in[n]$. At the beginning, Alice holds $\B{}^{(i)}_{1}$ for
all $i\in[n]$, and Bob holds the rest.
\begin{enumerate}
\item Bob uniformly samples an index $j\leftarrow[n]$, and sends it to
Alice.
\item Alice sends boxes $\B{}^{(i)}_{1}$ to Bob, for all $i\in[n]\backslash\{j\}$.
\item Bob performs the magic square game test on all devices $(\B{}^{(i)}_{1},\B{}^{(i)}_{2})$
for all $i\in[n]\backslash\{j\}$. If any of these fail the magic
square game's predicate, then he aborts.
\item If he did not abort, Bob announces to Alice that the tests passed,
and they use device $j$ and run \cref{alg:XOR-OT-Prot-4}.
\end{enumerate}
\end{algorithm}

\branchcolor{darkgray}{The analysis follows directly from \cref{subsec:Prot-OT4-Honest-Bob}
and the idea of \emph{ghost operators} used in \Cref{subsec:Analysis-for-Protocols-P-and-Q}.
\begin{itemize}
\item The adversary has control over Bob's box $\B{}_{2}$ (over $\cal H_{B}$),
register $A$ over $\cal H_{A}$, and has prepared a pure state $\ket{\psi}$
over these Hilbert spaces.
\item Recall the alphabets: $\Sigma_{1}:=\{0\},\Sigma_{3}:=\{0,1,2\}$,
and
\begin{align*}
\Sigma^{A}_{2} & :=\{(a_{0},a_{1},a_{2})\in\{0,1\}^{3}|a_{0}\oplus a_{1}\oplus a_{2}=0\},\\
\Sigma^{B}_{2} & :=\{(b_{0},b_{1},b_{2})\in\{0,1\}^{3}|b_{0}\oplus b_{1}\oplus b_{2}=1\}.
\end{align*}
\item The projective measurements involved are $\Pi^{B}_{b|y},\Pi^{A}_{a|x}$,
and $\tilde{\Pi}^{A}_{c|z},$ as in \Cref{subsec:Prot-OT4-Honest-Bob}.
\item Now, the prior self-testing guarantee from \Cref{prop:Prior-Self-Test-Guarantee}
asserts that the states in the tested device will satisfy the magic
square game's predicate with probability $1-\epsilon$.
\item More concretely, this guarantee \textcolor{gray}{\emph{asserts }}\textcolor{gray}{the
existence of measurement operators, called }\emph{ghost operators}\textcolor{gray}{,
$\Pi^{A}_{d|u}$ on $\cal H_{A}$ such that 
\[
\frac{1}{9}\sum_{b,y,d,u}\delta_{b_{u},d_{y}}\bra{\psi}\Pi^{B}_{b|y}\Pi^{A}_{d|u}\ket{\psi}\geq1-\epsilon.
\]
}
\item This gives us the following definition for Alice's tensor product
strategy. 
\end{itemize}
}
\begin{defn}[Alice's Tensor Product Strategy \& Correlations $\cal C^{\text{Alice}}_{\qs}(\mathsf{OT}^{B}_{4},\epsilon)$]
 \label{def:Alice-TP-Strat-Prot-OT-4B} Consider the following alphabets:
$\Sigma_{1}:=\{0\},\Sigma_{3}:=\{0,1,2\}$, and
\begin{align*}
\Sigma^{A}_{2} & :=\{(a_{0},a_{1},a_{2})\in\{0,1\}^{3}|a_{0}\oplus a_{1}\oplus a_{2}=0\},\\
\Sigma^{B}_{2} & :=\{(b_{0},b_{1},b_{2})\in\{0,1\}^{3}|b_{0}\oplus b_{1}\oplus b_{2}=1\}.
\end{align*}
\emph{Alice's tensor product strategy for Protocol $\mathsf{OT}_{4}$}
\emph{with an $\epsilon$-prior self-test} is specified by 
\begin{enumerate}
\item Hilbert spaces $\cal H_{A},\cal H_{B}$,
\item a pure state $\ket{\psi}\in\cal H_{A}\otimes\cal H_{B}$,
\item projective measurements:
\begin{enumerate}
\item $\{\Pi^{B}_{b|y}:b\in\Sigma^{B}_{2}\}_{y\in\Sigma_{3}}$ on $\cal H_{B}$,\hfill{}(Bob's
box-operators for $\Box_{2}$)
\item $\{\Pi^{A}_{a|x}:a\in\Sigma^{A}_{2}\}_{x\in\Sigma_{3}}$ on $\cal H_{A}$,\hfill{}(Alice's
operators, $c_{B}=1$)
\item $\{\tilde{\Pi}^{A}_{c|z}:c\in\Sigma_{3}\}_{z\in\Sigma^{B}_{2}}$ on
$\cal H_{A}$,\hfill{}(Alice's operators, $c_{B}=0$)
\item $\{\Pi^{A}_{d|u}:d\in\Sigma^{A}_{2}\}_{u\in\Sigma_{3}}$ on $\cal H_{A}$,\hfill{}(Alice's
ghost operators for box 1)
\end{enumerate}
\end{enumerate}
subject to the constraint:
\begin{enumerate}
\item the prior self-test guarantee,
\[
\frac{1}{9}\sum_{b,y,d,u}\delta_{b_{u},d_{y}}\bra{\psi}\Pi^{B}_{b|y}\Pi^{A}_{d|u}\ket{\psi}\geq1-\epsilon.
\]
\end{enumerate}
The corresponding correlations are given by the following. 
\begin{enumerate}
\item Let $p_{1}=(p(b,a|y,x,c_{B}=1))_{bayx}$ with $p(b,a|y,x,c_{B}=1):=\bra{\psi}\Pi^{B}_{b|y}\Pi^{A}_{a|x}\ket{\psi}$.
\item Let $p_{0}=(p(b,c|y,z,c_{B}=0))_{bcyz}$ with $p(b,c|y,z,c_{B}=0):=\bra{\psi}\Pi^{B}_{b|y}\tilde{\Pi}^{A}_{c|z}\ket{\psi}$.
\end{enumerate}
The set of such correlations $(p_{0},p_{1})$ is denoted by $\cal C^{\text{Alice}}_{\qs}(\mathsf{OT}^{B}_{4},\epsilon)$.
\end{defn}

\branchcolor{darkgray}{One can then define a quantum commuting operator strategy for malicious
Bob in \cref{alg:Protocol-OT4B}.}
\begin{defn}[Alice's Quantum Commuting Operator Strategy \& Correlations $\cal C^{\text{Alice}}_{\qc}(\mathsf{OT}^{B}_{4},\epsilon)$]
 \label{def:Alice-Comm-Strat-Prot-OT-4B} Consider the following
alphabets: $\Sigma_{1}:=\{0\},\Sigma_{3}:=\{0,1,2\}$, and
\begin{align*}
\Sigma^{A}_{2} & :=\{(a_{0},a_{1},a_{2})\in\{0,1\}^{3}|a_{0}\oplus a_{1}\oplus a_{2}=0\},\\
\Sigma^{B}_{2} & :=\{(b_{0},b_{1},b_{2})\in\{0,1\}^{3}|b_{0}\oplus b_{1}\oplus b_{2}=1\}.
\end{align*}
\emph{Alice's quantum commuting operator strategy for Protocol $\mathsf{OT}_{4}$
with an $\epsilon$-prior self-test} is specified by 
\begin{enumerate}
\item a Hilbert space $\cal H$,
\item a pure state $\ket{\psi}\in\cal H$, and
\item projective measurements:
\begin{enumerate}
\item $\{\Pi^{B}_{b|y}:b\in\Sigma^{B}_{2}\}_{y\in\Sigma_{3}}$ on $\cal H$,\hfill{}(Bob's
box-operators for $\Box_{2}$)
\item $\{\Pi^{A}_{a|x}:a\in\Sigma^{A}_{2}\}_{x\in\Sigma_{3}}$ on $\cal H$,\hfill{}(Alice's
operators, $c_{B}=1$)
\item $\{\tilde{\Pi}^{A}_{c|z}:c\in\Sigma_{3}\}_{z\in\Sigma^{B}_{2}}$ on
$\cal H$,\hfill{}(Alice's operators, $c_{B}=0$)
\item $\{\Pi^{A}_{d|u}:d\in\Sigma^{A}_{2}\}_{u\in\Sigma_{3}}$ on $\cal H$,\hfill{}(Alice's
ghost operators for box 1)
\end{enumerate}
\end{enumerate}
which are subject to the constraint:
\begin{enumerate}
\item Alice's and Bob's measurements commute: i.e., for all $x,y,c\in\Sigma_{3},a\in\Sigma^{A}_{2},b,z\in\Sigma^{B}_{2}$
\[
[\Pi^{B}_{b|y},\Pi^{A}_{a|x}]=[\Pi^{B}_{b|y},\tilde{\Pi}^{A}_{c|z}]=0,
\]
\item Alice's ghost operators commute with Bob's box-operators: i.e., for
all $d\in\Sigma^{A}_{2},b\in\Sigma^{B}_{2},y,u\in\Sigma_{3}$,
\[
[\Pi^{B}_{b|y},\Pi^{A}_{d|u}]=0,
\]
\item the prior self-test guarantee,
\[
\frac{1}{9}\sum_{b,y,d,u}\delta_{b_{u},d_{y}}\bra{\psi}\Pi^{B}_{b|y}\Pi^{A}_{d|u}\ket{\psi}\geq1-\epsilon.
\]
\end{enumerate}
The corresponding correlations are given by the following. 
\begin{enumerate}
\item Let $p_{1}=(p(b,a|y,x,c_{B}=1))_{bayx}$ with $p(b,a|y,x,c_{B}=1):=\bra{\psi}\Pi^{B}_{b|y}\Pi^{A}_{a|x}\ket{\psi}$.
\item Let $p_{0}=(p(b,c|y,z,c_{B}=0))_{bcyz}$ with $p(b,c|y,z,c_{B}=0):=\bra{\psi}\Pi^{B}_{b|y}\tilde{\Pi}^{A}_{c|z}\ket{\psi}$.
\end{enumerate}
The set of such correlations $(p_{0},p_{1})$ is denoted by $\cal C^{\text{Alice}}_{\qc}(\mathsf{OT}^{B}_{4},\epsilon)$.
\end{defn}

\branchcolor{darkgray}{Similar to \Cref{prop:Prot-W-Cqs-is-C-qc-Bob,prop:Prot-W-Cqs-is-C-qc-Alice,prop:Prot-P-Cqs-is-in-Cqc-Bob,prop:Prot-Q-Cqs-is-C-qc-Alice,prop:Prot-OT4-Cqs-is-C-qc-Bob,prop:Prot-OT4-Cqs-is-C-qc-Alice,prop:Prot-OT4A-Cqs-is-C-qc-Bob},
it easily follows by considering each distribution $p_{0}$ and $p_{1}$
separately, that the correlations from any tensor product strategy
can be obtained using a quantum commuting one.}
\begin{prop}
\label{prop:Prot-OT4B-Cqs-is-C-qc-Alice} For any tensor product strategy
used by Alice in Protocol $\mathsf{OT}^{B}_{4}$, there is a quantum
commuting operator strategy which produces the same correlation, i.e.
\[
\cal C^{\text{Alice}}_{\qs}(\mathsf{OT}^{B}_{4},\epsilon)\subseteq\cal C^{\text{Alice}}_{\qc}(\mathsf{OT}^{B}_{4},\epsilon).
\]
\end{prop}

\branchcolor{darkgray}{Alice's algebraic strategy can also be defined analogously.}
\begin{defn}[Alice's Commuting Algebraic Strategy \& Correlations $\cal C^{\text{Alice}}_{\alg}(\mathsf{OT}^{B}_{4},\epsilon)$]
 \label{def:Alice-CommAlg-Strat-Prot-OT4B} Consider the following
alphabets: $\Sigma_{1}:=\{0\},\Sigma_{3}:=\{0,1,2\}$, and
\begin{align*}
\Sigma^{A}_{2} & :=\{(a_{0},a_{1},a_{2})\in\{0,1\}^{3}|a_{0}\oplus a_{1}\oplus a_{2}=0\},\\
\Sigma^{B}_{2} & :=\{(b_{0},b_{1},b_{2})\in\{0,1\}^{3}|b_{0}\oplus b_{1}\oplus b_{2}=1\}.
\end{align*}
\emph{Alice's commuting algebraic strategy for Protocol $\mathsf{OT}_{4}$}
\emph{with an $\epsilon$-prior self-test} is specified by $(\Alg,\phi)$
where $\Alg$ is a $C^{*}$-algebra, whose elements are generated
by 
\[
\mathscr{F}:=\left\{ \fk f_{b|y}:b\in\Sigma^{B}_{2},y\in\Sigma_{3}\right\} \cup\left\{ \fk s_{a|x}:a\in\Sigma^{A}_{2},x\in\Sigma_{3}\right\} \cup\left\{ \fk t_{c|z}:c\in\Sigma_{3},z\in\Sigma^{B}_{2}\right\} \cup\left\{ \fk g_{d|u}:d\in\Sigma^{A}_{2},u\in\Sigma_{3}\right\} \cup\{\fk 1\}
\]
subject to the relations $R$: for all $x,y,c,u\in\Sigma_{3},a,d\in\Sigma^{A}_{2},b,z\in\Sigma^{B}_{2}$, 
\begin{enumerate}
\item $\mathfrak{f}^{*}_{b|y}=\mathfrak{f}_{b|y},\mathfrak{s}^{*}_{a|x}=\mathfrak{s}_{a|x},\fk t^{*}_{c|z}=\fk t_{c|z},\fk g^{*}_{d|u}=\fk g_{d|u}$\hspace*{\fill}(self-adjointness),
\item $\mathfrak{f}_{b|y}\mathfrak{f}_{b'|y}=\delta_{b,b'}\mathfrak{f}_{b|y},\mathfrak{s}_{a|x}\mathfrak{s}_{a'|x}=\delta_{a,a'}\mathfrak{s}_{a|x},\fk t_{c|z}\fk t_{c'|z}=\delta_{c,c'}\fk t_{c|z}$
and,\hspace*{\fill}(orthogonality),\\
$\fk g_{d|u}\fk g_{d'|u}=\delta_{d,d'}\fk g_{d|u}$
\item $[\mathfrak{f}_{b|y},\mathfrak{s}_{a|x}]=[\mathfrak{f}_{b|y},\fk t_{c|z}]=0$\hspace*{\fill}(commutation
b/w Bob's box-operators and Alice's operators),
\item $[\fk f_{b|y},\fk g_{d|u}]=0$\hspace*{\fill}(commutation b/w Bob's
box-operators and Alice's ghost operators),
\item $\frac{1}{9}\sum_{b,y,d,u}\delta_{b_{u},d_{y}}\phi(\fk f_{b|y}\fk g_{d|u})\geq1-\epsilon.$\hspace*{\fill}(prior
self-test guarantee),
\item $\sum_{b}\mathfrak{f}_{b|y}=\sum_{a}\mathfrak{s}_{a|x}=\sum_{c}\fk t_{c|z}=\mathfrak{1}$\hspace*{\fill}(normalisation),
\end{enumerate}
and $\phi:\Alg\to\mathbb{C}$ is a state. The corresponding correlations
are given by the following. 
\begin{enumerate}
\item Let $p_{1}=(p(b,a|y,x,c_{B}=1))_{bayx}$ with $p(b,a|y,x,c_{B}=1):=\phi(\fk f_{b|y}\fk s_{a|x})$.
\item Let $p_{0}=(p(b,c|y,z,c_{B}=0))_{bcyz}$ with $p(b,c|y,z,c_{B}=0):=\phi(\fk f_{b|y}\fk t_{c|z})$.
\end{enumerate}
The set of such correlations $(p_{0},p_{1})$ is denoted by $\cal C^{\text{Alice}}_{\alg}(\mathsf{OT}^{B}_{4},\epsilon)$.
\end{defn}

\branchcolor{darkgray}{Similar to \Cref{prop:Prot-W-QC-Alg-Bob,prop:Prot-W-QC-Alg-Alice,prop:Prot-P-QC-Alg-Bob,prop:Prot-Q-QC-Alg-Alice,prop:Prot-OT4-QC-Alg-Bob,prop:Prot-OT4-QC-Alg-Alice,prop:Prot-OT4A-QC-Alg-Bob},
we have the following.}
\begin{prop}
\label{prop:Prot-OT4B-QC-Alg-Alice} For Protocol $\mathsf{OT}^{B}_{4}$
we have 
\[
\cal C^{\text{Alice}}_{\qc}(\mathsf{OT}^{B}_{4},\epsilon)\subseteq\cal C^{\text{Alice}}_{\alg}(\mathsf{OT}^{B}_{4},\epsilon).
\]
\end{prop}

Alice's winning probability for \cref{alg:Protocol-OT4B} is given
by,

\[
\omega^{\text{Alice}}_{\text{type}}(\mathsf{OT}^{B}_{4},\epsilon):=\sup_{(p_{0},p_{1})\in\cal C^{\text{Alice}}_{\text{type}}(\mathsf{OT}^{B}_{4},\epsilon)}\omega^{\text{Alice}}(\mathsf{OT}_{4},p_{0},p_{1})
\]
for $\text{type}\in\{\qs,\qc,\alg\}$.

A malicious Alice’s winning probability (or simply Alice’s cheating
probability) for \cref{alg:Protocol-OT4B}, given that Bob has an
$\epsilon$-prior self-test guarantee, is defined as
\begin{equation}
p^{*}_{A}(\mathsf{OT}^{B}_{4},\epsilon):=\omega^{\text{Alice}}_{\qs}(\mathsf{OT}^{B}_{4},\epsilon).\label{eq:Prot-OT4B-mal-alice-win-prob}
\end{equation}

\branchcolor{darkgray}{One can then define the following NPA hierarchy.}

Take the $C^{*}$-algebra $\Alg$ generated by 
\begin{align}
\mathscr{F}^{\text{Alice}}(\mathsf{OT}^{B}_{4},\epsilon) & :=\left\{ \fk f_{b|y}:b\in\Sigma^{B}_{2},y\in\Sigma_{3}\right\} \cup\left\{ \fk s_{a|x}:a\in\Sigma^{A}_{2},x\in\Sigma_{3}\right\} \label{eq:Alice-Comm-Alg-Generator-NPA-OT4B}\\
 & \quad\quad\cup\left\{ \fk t_{c|z}:c\in\Sigma_{3},z\in\Sigma^{B}_{2}\right\} \cup\left\{ \fk g_{d|u}:d\in\Sigma^{A}_{2},u\in\Sigma_{3}\right\} \cup\{\fk 1\}
\end{align}
 that satisfies the relations in \Cref{def:Alice-CommAlg-Strat-Prot-OT4B},
and define the NPA hierarchy as done in \Cref{def:The-NPA-Hierarchy}
with the following objective function:
\begin{equation}
\omega^{(\ell)}_{\text{Alice's NPA}}(\mathsf{OT}^{B}_{4},\epsilon):=\max_{\Gamma^{(\ell)}}\omega^{(\ell)}_{\text{Alice's NPA}}(\mathsf{OT}_{4},\Gamma^{(\ell)}).\label{eq:Alices-NPA-Prot-OT4B}
\end{equation}
 Note that here while maximising over the possible moment matrices,
the prior self-test constraint becomes especially important, i.e.
\[
\frac{1}{9}\sum_{b,y,d,u}\delta_{b_{u},d_{y}}\Gamma^{(\ell)}_{\fk 1,\fk f_{b|y}\fk g_{d|u}}\geq1-\epsilon.
\]

\branchcolor{darkgray}{The following proposition follows directly from \Cref{prop:Alices-NPA-for-Prot-OT4}.}
\begin{prop}[Alice's NPA hierarchy for Protocol $\mathsf{OT}^{B}_{4}$]
\label{prop:Alices-NPA-for-Prot-OT4B} For any level $\ell$, it
holds that 
\begin{equation}
\omega^{\text{Alice}}_{\alg}(\mathsf{OT}^{B}_{4},\epsilon)\leq\omega^{(\ell)}_{\text{Alice's NPA}}(\mathsf{OT}^{B}_{4},\epsilon).\label{eq:Prot-OT4B-Alices-Alg-leq-NPA}
\end{equation}
\end{prop}

\branchcolor{darkgray}{Putting \Cref{prop:Prot-OT4B-Cqs-is-C-qc-Alice,prop:Prot-OT4B-QC-Alg-Alice,prop:Alices-NPA-for-Prot-OT4B},
and \Cref{eq:Prot-OT4B-mal-alice-win-prob} together we have the following.}
\begin{thm}
\label{thm:main-thm-prot-OT4A-mal-Bob-1}For Protocol $\mathsf{OT}^{A}_{4}$,
Bob's winning probability is bounded as follows:
\[
p^{*}_{B}(\mathsf{OT}^{A}_{4},\epsilon)=\omega^{\text{Bob}}_{\qs}(\mathsf{OT}^{A}_{4},\epsilon)\leq\omega^{\text{Bob}}_{\qc}(\mathsf{OT}^{A}_{4},\epsilon)\leq\omega^{\text{Bob}}_{\alg}(\mathsf{OT}^{A}_{4},\epsilon)\leq\omega^{(\ell)}_{\text{Bob's NPA}}(\mathsf{OT}^{A}_{4},\epsilon)
\]
for all levels $\ell$.
\end{thm}

The analysis for honest Alice for \cref{alg:Protocol-OT4B} is the
same as in \Cref{subsec:Prot-OT4-Honest-Alice}.

\subsubsection{Numerical Bounds}

In this section we give the numerical upper bounds computed by solving
the respective SDPs for the winning probabilities of malicious parties
in Protocols $\mathsf{OT}_{4},\mathsf{OT}^{A}_{4},$ and $\mathsf{OT}^{B}_{4}$.
\begin{enumerate}
\item \emph{Malicious Bob (resp. malicious Alice) for \cref{alg:XOR-OT-Prot-4}
using \Cref{eq:Bobs-NPA-Prot-OT4} (resp. \Cref{eq:Alices-NPA-Prot-OT4}).}
Here, the NPA hierarchy (at the 2nd level) matches the numerical values
given in \cite{Kundu2022deviceindependent}, giving $p^{*}_{A}(\mathsf{OT}_{4})\approx0.96089$
and $p^{*}_{B}(\mathsf{OT}_{4})\approx0.98253$, for when $q_{A}=q_{B}=0.6$.
\item \emph{Malicious Bob for \cref{alg:Protocol-OT4A} using \Cref{eq:Bobs-NPA-Prot-OT4A}.
}Here, the NPA hierarchy (at the 2nd level) gives $p^{*}_{B}(\mathsf{OT}^{A}_{4},\epsilon=0)\approx0.97503$
for when $q_{A}=0.6$.
\item \emph{Malicious Alice for \Cref{alg:Protocol-OT4B} using \Cref{eq:Alices-NPA-Prot-OT4B}.
}Here, the NPA hierarchy (at the 2nd level) gives $p^{*}_{A}(\mathsf{OT}^{B}_{4},\epsilon=0)\approx0.93700$
for when $q_{B}=0.6$. \emph{Additionally, }since we consider the
$\epsilon=0$ case, one can fully neglect Bob's ``test'' in c\Cref{alg:Protocol-OT4B}
by taking $q_{B}=0$, and run the NPA hierarchy at the 2nd level.
As one might expect, this gives $p^{*}_{A}(\mathsf{OT}^{B}_{4},\epsilon=0)\approx0.83600$
which is approximately equal to Alice's cheating probability for \cref{alg:XOR-OT-Prot-3}
in the device-dependent setting, where an honest Bob trusts his state
and measurements.
\end{enumerate}
This is summarised in the following table (see \Cref{tab:Protocols_OT}).

\begin{table}[H]
\begin{centering}
\begin{tabular}{|c|c|c|c|c|}
\hline 
Adversarial Setting & Protocol & \begin{cellvarwidth}[t]
\centering
Prev. Work \cite{Kundu2022deviceindependent}\\
Upper Bounds on $(p^{*}_{A},p^{*}_{B})$ 
\end{cellvarwidth} & \begin{cellvarwidth}[t]
\centering
NPA Value\\
Malicious Alice
\end{cellvarwidth} & \begin{cellvarwidth}[t]
\centering
NPA Value\\
Malicious Bob
\end{cellvarwidth}\tabularnewline
\hline 
\hline 
Device-Dependent & $\mathsf{OT}_{3}$ & $(0.83333,\quad0.93628)$ & --- & ---\tabularnewline
\hline 
Device-Independent & $\mathsf{OT}_{3}$ & $(1,\quad1)$ & --- & ---\tabularnewline
\cline{2-5}
 & $\mathsf{OT}_{4}(q_{A}=0.6,q_{B}=0.6)$ & $(0.96440,\quad0.99204)$ & 0.96089 & 0.98253\tabularnewline
\cline{2-5}
 & $\mathsf{OT}^{A}_{4}(q_{A}=0.6,q_{B}=0.6,\epsilon=0)$ & N.A. & 0.96089  & 0.97503\tabularnewline
\cline{2-5}
 & $\mathsf{OT}^{B}_{4}(q_{A}=0.6,q_{B}=0.6,\epsilon=0)$ & N.A. & 0.93700 & 0.98253\tabularnewline
\cline{2-5}
 & $\mathsf{OT}^{B}_{4}(q_{A}=0.6,q_{B}=0,\epsilon=0)$ & N.A. & \textbf{0.83600} & \textbf{0.98271}\tabularnewline
\hline 
\end{tabular}
\par\end{centering}
\caption{\label{tab:Protocols_OT} Numeric upper bounds on the cheating probabilities
of malicious parties in Protocols $\mathsf{OT}_{4},\mathsf{OT}^{A}_{4},$
and $\mathsf{OT}^{B}_{4}$. The NPA values were computed at the 2nd
level with a precision of 1e-4.}
\end{table}

\branchcolor{darkgray}{Say in the case of honest Bob, if he has the prior self-test, why
would he consider keeping $q_{B}>0$? This would make sense in the
case in which Bob does not have a ``full'' guarantee on his device,
i.e. when $\epsilon>0$ in his prior self-test. We leave it for future
work to see how Alice's cheating probability changes depending on
different values of $\epsilon$ for when Bob has the $\epsilon$-prior
self-test guarantee vs the value of $q_{B}$ in \cref{alg:Protocol-OT4B}.}

The numerics confirm that one can apply the prior self-test for either
Alice and Bob, and obtain better protocols for DI-XOR-OT.

\clearpage{}

\newpage{}

\bibliographystyle{alpha}
\bibliography{cry}

\newpage{}

\end{document}